\documentclass[11pt,letterpaper]{article}
\usepackage[T1]{fontenc}
\usepackage[letterpaper,textwidth=6.36in,textheight=9.12in,headheight=15pt,headsep=15pt,footskip=28pt]{geometry}
\usepackage{newtxtext}
\usepackage{mathtools,amsthm}
\usepackage[varg]{newtxmath}
\usepackage{microtype,booktabs,tikz,caption,fancyhdr,needspace,enumitem,array}
\setlist{itemsep=2pt,topsep=4pt,parsep=0pt,leftmargin=*}
\usepackage{xcolor}
\definecolor{ink}{RGB}{22,62,86}
\definecolor{sea}{RGB}{0,101,98}
\definecolor{rust}{RGB}{158,70,28}
\usepackage[unicode,colorlinks,linkcolor=ink,citecolor=ink,urlcolor=sea,bookmarksnumbered=true,bookmarksopen=true,bookmarksopenlevel=1]{hyperref}
\usepackage{bookmark}
\hypersetup{pdfauthor={Qichao Wang and Daoyu Dong},
  pdftitle={Fixed-order stabilization in the Belgian chocolate problem},
  pdfsubject={Sharp degree bounds and the construction of stabilizing controllers},
  pdfkeywords={simultaneous stabilization, Hurwitz polynomials, harmonic measure, binary trees}}
\input{glyphtounicode}
\allowdisplaybreaks[1]
\numberwithin{equation}{section}
\newtheorem{theorem}{Theorem}[section]
\newtheorem{lemma}[theorem]{Lemma}

\makeatletter
\newcommand{\step}[1]{%
  \par\Needspace{3.5\baselineskip}\addvspace{.65\baselineskip}%
  \refstepcounter{subsection}\pdfbookmark[2]{\thesubsection\space #1}{head.\thesubsection}%
  \noindent{\bfseries\color{ink}\thesubsection\quad #1\@addpunct{.}}\enspace\ignorespaces}
\makeatother
\newcommand{\R}{\mathbb R}
\newcommand{\HH}{\mathbb H}
\newcommand{\T}{\mathcal T}
\newcommand{\Tree}{\mathfrak T}
\newcommand{\D}{\delta^*}
\newcommand{\dn}[1]{\delta_{#1}^*}
\newcommand{\ap}{a_\delta^+}
\newcommand{\Res}{\operatorname{Res}}
\newcommand{\capH}{\operatorname{hcap}}

\newcommand{\eps}{\varepsilon}
\newcommand{\dist}{\operatorname{dist}}

\newcounter{tocpart}
\newcommand{\readgroup}[2]{%
  \par\addvspace{.82em}\noindent{\large\bfseries\color{ink}#1}\par\nobreak
  \vspace{.25em}{\noindent #2\par}\nobreak\vspace{.4em}}
\newcommand{\quantities}{%
  \par\addvspace{1.45em}\noindent
  {\bfseries\color{ink}Four ways to measure the same tree}\par\nobreak
  \vspace{.2em}\noindent
  At order $2m$ the tree has $m$ leaves and $m-1$ splits. Its balance
  $\sigma$ determines the height $\alpha$, the squared height $G$,
  the log height $g$ and the plant parameter $\delta$ by
  \[
    \alpha=\tan(\pi\sigma),\qquad G=\alpha^2,\qquad
    g=\log(\alpha/\sqrt3),\qquad \delta=\sin(\pi\sigma).
  \]
  All four increase with $\sigma$. The finite comparisons use $g$.
  Pricing uses $G$ minus the price times the number of leaves.\par}
\newcommand{\tocgroup}[2]{%
  \par\Needspace{7\baselineskip}%
  \stepcounter{tocpart}\pdfbookmark[0]{#1}{part.\arabic{tocpart}}%
  \addtocontents{toc}{\protect\readgroup{#1}{#2}}}
\makeatletter
\renewcommand*\l@section[2]{\@dottedtocline{1}{.5em}{2.05em}{#1}{#2}}
\makeatother

\begin{document}
\thispagestyle{plain}
\begin{center}
{\fontsize{23}{26}\selectfont\bfseries Fixed-order stabilization in the\\
Belgian chocolate problem\par}
\vspace{10pt}
{\large Qichao Wang\textsuperscript{1}\qquad Daoyu Dong\textsuperscript{2}\par}
\vspace{4pt}
{\small \textsuperscript{1}Hebei University of Technology, Tianjin, China\\
\textsuperscript{2}University of Electronic Science and Technology of China, Chengdu, China\par}
\end{center}

\begin{abstract}
We determine the stabilization threshold at every order in the
Belgian chocolate problem. Ordered binary trees prescribe the
root multiplicities in a polynomial identity giving all even optima.
Seven is the last odd order to improve the threshold. The winning
tree is unique at every even order through $8192$ and at infinitely
many larger orders. Maximizing squared height minus a fixed
price per leaf skips a positive proportion of sizes. The loss at order $n$ is
$\mathcal C/n+\mathcal D/n^{4/3}+O_\eta(n^{-3/2+\eta})$,
with $\mathcal C>0$ and $\mathcal D<0$.
For every $\eta>0$ we approximate the threshold to $O_\eta(n^{-2-16/99+\eta})$
in polynomial time and encode an optimum in quasipolynomial time.
\end{abstract}

\section{How much order is needed?}\label{sec:result}

For $0<\delta<1$, consider the plant and controller
\[
  \frac{b(s)}{a_\delta(s)}=\frac{s^2-1}{s^2-2\delta s+1},
  \qquad \frac{y(s)}{x(s)}.
\]
Blondel's problem \cite[pp.~149--150]{Blondel} asks for real
polynomials $x,y$ such that
\begin{equation}\label{eq:plant}
  x,\quad y,\quad z=a_\delta x+by
  \quad\text{are Hurwitz},\qquad \deg y\le\deg x\le n .
\end{equation}
Here Hurwitz means nonzero with all roots in the open left half-plane.
Constants are allowed, and the numerator may have the same degree as
the denominator. Write $F_n$ for the set of such $\delta$ and put
$\dn n=\sup F_n$, $\D=\sup_n\dn n$.

\begin{theorem}[Order thresholds, computer-assisted]\label{th:order}
For every $n\ge1$, $F_n=(0,\dn n)$. The thresholds satisfy
\begin{equation}\label{eq:main}
 \dn1<\dn2<\cdots<\dn7<\dn8,\qquad
 \dn{2m-1}<\dn{2m}=\dn{2m+1}\quad(m\ge4).
\end{equation}
\end{theorem}

To eight decimal places, $\dn7\simeq0.96316318$ and
$\dn8=\dn9\simeq0.97028831$.
Thus $\delta=0.97$ requires order eight. At $\delta=\dn8$ itself
one needs order ten. More generally, for $\dn7\le\delta<\D$ the answer is
\[
               2\min\{m\ge4:\dn{2m}>\delta\}.
\]
At the threshold the construction allows imaginary-axis roots.
One substitution moves all roots strictly to the left and realizes
any smaller positive parameter.

The unrestricted threshold comes from the harmonic measure of a
slit domain \cite{JWY,Liu}. At fixed order the lower semicircle of
that domain breaks into finitely many arcs. Which arcs are possible,
and how do they specify a controller?

We start with the construction for $0.97$. For the converse
put three lists of roots on a segment. At an even optimum only
one critical point lies off the lists. It determines the slit,
and the remaining geometry determines the tree.

\clearpage
\begingroup
\markboth{Contents}{}
\pdfbookmark[1]{Contents}{contents}
\tableofcontents
\par\addvspace{.97em}\noindent
{\bfseries\color{ink}When can a price select a size?}\par\nobreak
\vspace{.2em}\noindent
Let $G_j$ be the largest $G$ at $j$ leaves. A price $\mu>0$ selects $m$
when $G_m-\mu m=\max_j(G_j-\mu j)$. No price selects three leaves.
Indeed $G=\delta^2/(1-\delta^2)$ and Appendix~\ref{sec:small} give
$G_3<12.76<(9.47+16.08)/2<(G_2+G_4)/2$.
\par
\endgroup
\clearpage
\tocgroup{I.\quad Construction and the even-order theorem}{%
For a given target, Section~\ref{sec:construct} gives the polynomial equations
and the substitution that makes the controller strict. Sections~\ref{sec:lists}--\ref{sec:even}
prove the converse by identifying the branch points of a rational map.}

\section{From a tree to a controller}\label{sec:construct}

At the endpoint we allow zeros in the closed left half-plane and impose
the separate degree bounds $n,n,n+2$ on the three nonzero polynomials.
Call such a triple \emph{relaxed}. Common nonzero scaling preserves
these conditions, as does reversal at order $n$,
\[
 (x,y,z)\longmapsto
 \big(s^nx(1/s),-s^ny(1/s),s^{n+2}z(1/s)\big).
\]
All coefficients of a real polynomial with roots in the closed left
half-plane have one weak sign, by grouping conjugate roots. We may
therefore take $x(1),y(1)>0$, whence $z(1)=2(1-\delta)x(1)>0$.
We call this the positive orientation.

\step{The polynomial identity}
Put $u=s^2$, $\ap(s)=a_\delta(-s)$ and
\[
  T=4\delta^2-2,\qquad Q(u)=u^2-Tu+1=a_\delta(s)\ap(s).
\]
The factorization proposed by Charles and Boston
\cite[(5.2)--(5.4), Conjecture~7.1]{CB} leads to
\begin{equation}\label{eq:factors}
 (x,y,z)=\big(\ap(s)H(u),K(u),L(u)\big),\qquad
 L=QH+(u-1)K .
\end{equation}
An ordered binary tree tells us which factors to put in each polynomial.

Start with the interval $[0/1,1/1]$. Each split of $[a/b,c/d]$
inserts the mediant $(a+c)/(b+d)$. The $m$ final intervals are the
leaves. Draw the partition points in order around a polygon and join
each new point to its two parents. Give $0$ the label $K$ and $1$ the
label $L$. Each new vertex takes the unused label in $\{H,K,L\}$.
Let $j_v$ count the triangles at $v$, adding one at $0$ and two at $1$.

For each interior vertex choose $A_v>0$, strictly decreasing in
vertex order. With $k>0$, set
\begin{equation}\label{eq:rule}
 H=\prod_{v:H}(u+A_v)^{j_v},\quad
 K=k\prod_{v:K}(u+A_v)^{j_v},\quad
 L=u^{j_1}\prod_{v:L}(u+A_v)^{j_v}.
\end{equation}
Products here run over interior vertices only. Every triangle contains
all three labels, so the degrees are $m-1,m-j_0,m+1$, respectively.
For $m=1$ there are no triangles and we take $(H,K,L)=(1,1,u^2)$.

\begin{theorem}[Construction and equality cases]\label{th:tree}
For each full ordered binary tree $\T$ with $m\ge2$ leaves,
coefficient comparison in \eqref{eq:factors}--\eqref{eq:rule} has
exactly one solution with the indicated order and signs and
$3/\sqrt{10}\le\delta<1$. Write $\delta(\T)$ for this value and
use $\sqrt3/2$ for one leaf. Then
\[
                  \dn{2m}=\max_{\T\in\Tree_m}\delta(\T),
\]
where $\Tree_m$ consists of all such trees with $m$ leaves.
Up to scaling and reversal, the maximizing trees give exactly the
relaxed maximizers at order $2m$, each once. At $2m+1\ge9$ multiply
all three entries by $1$ or $s+a$, $a\ge0$. These are all the relaxed
maximizers there. At each of $1,3,5,7$ there is a single maximizer
up to the same symmetries, given in Appendix~\ref{sec:small}.
\end{theorem}

There are $\binom{2m-2}{m-1}/m$ systems, one per tree. Each
system has $m-1$ root parameters, the scale $k$ and $\delta$.
A tie could arise only between different trees. We certify uniqueness
through order $8192$ and at infinitely many larger even orders.
Uniqueness at every even order remains open.

For a proper triple of the form \eqref{eq:factors} the denominator
has even degree. At an odd order bound such a triple already fits
the preceding even bound. Thus this family attains an odd threshold
in the relaxation exactly for $n\ge9$.

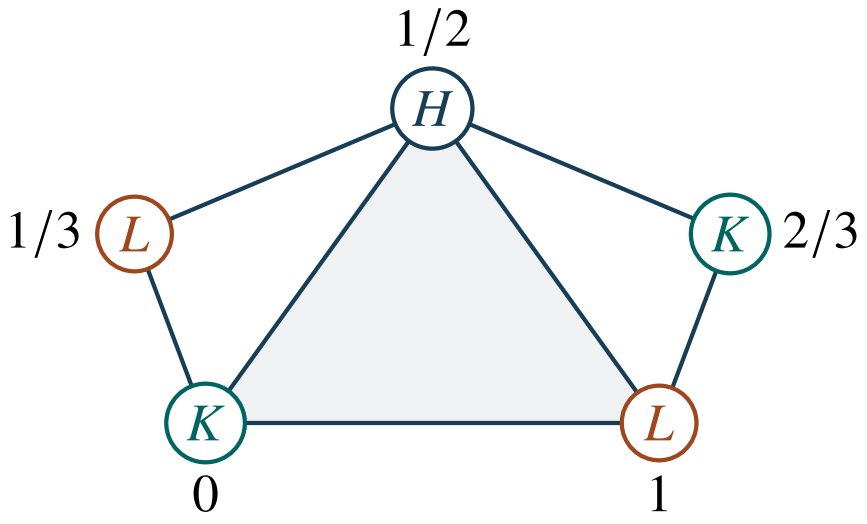
\begin{figure}[ht]
\centering
\begin{tikzpicture}[font=\small,line join=round]
  \coordinate (a) at (0,0);
  \coordinate (b) at (-.47,1.25);
  \coordinate (c) at (1.50,2.08);
  \coordinate (d) at (3.47,1.25);
  \coordinate (e) at (3,0);
  \fill[ink!7] (a)--(c)--(e)--cycle;
  \draw[ink,thick] (a)--(b)--(c)--(d)--(e)--cycle (a)--(c)--(e);
  \foreach \v/\s/\labeltext/\tone in {a/below/0/sea,b/left/{1/3}/rust,c/above/{1/2}/ink,d/right/{2/3}/sea,e/below/1/rust}{
    \node[\s=6pt] at (\v) {$\labeltext$};}
  \foreach \v/\letter/\tone in {a/K/sea,b/L/rust,c/H/ink,d/K/sea,e/L/rust}{
    \node[circle,fill=white,draw=\tone,text=\tone,inner sep=1.7pt,line width=.8pt] at (\v) {$\letter$};}
  \node[anchor=west,inner sep=0pt] at (5.15,1.04) {%
  \renewcommand{\arraystretch}{1.2}%
  \begin{tabular}{@{}lccccc@{}}
  \toprule
  Vertex $v$ & $0$ & $1/3$ & $1/2$ & $2/3$ & $1$\\
  \midrule
  Label & $K$ & $L$ & $H$ & $K$ & $L$\\
  Triangles & 2 & 1 & 3 & 1 & 2\\
  $j_v$ & 3 & 1 & 3 & 1 & 4\\
  \bottomrule
  \end{tabular}};
\end{tikzpicture}
\caption{Four leaves give the order-eight optimum. The first split
creates the shaded triangle. The three triangles at $1/2$ give a
cube in $H$, and the two at $1$ give the factor $u^{2+2}$ in $L$.}
\label{fig:polygon}
\end{figure}

\step{Order eight}
Split at $1/2$, then once on each side. With $p=A_{1/2}$,
Figure~\ref{fig:polygon} gives
\begin{equation}\label{eq:eight}
 \begin{aligned}
 &3p^3+3p^2-8p-6=0,\quad 1.55<p<1.56,\qquad T=p+\frac{1}{3p},\\
 &H=(u+p)^3,\qquad K=2p(p^2-1)u+p^3,\qquad L=u^4(u+3p-T).
 \end{aligned}
\end{equation}
The $u^3$ term fixes $T$, the constant and $u^2$ terms fix $K$, and
the linear term gives the cubic. It increases through zero here, giving
$\delta>0.97$. Section~\ref{sec:cert} proves optimality by comparing all five trees.

\step{A strict controller}
For a relaxed triple at $\delta$ and a target $0<\eta<\delta$ put
\begin{equation}\label{eq:mobius}
 \lambda=\frac{\delta-\eta}
 {1-\delta\eta+\sqrt{(1-\delta^2)(1-\eta^2)}},\qquad
 \varphi=\frac{s+\lambda}{1+\lambda s},\qquad
 M=1+\lambda^2-2\delta\lambda .
\end{equation}
Then $0<\lambda<1$, $(1+\lambda s)^2a_\delta(\varphi)=Ma_\eta(s)$
and $(1+\lambda s)^2 b(\varphi)=(1-\lambda^2)b(s)$. Use
\begin{equation}\label{eq:strict}
 \frac{y_\eta(s)}{x_\eta(s)}
   =\frac{(1-\lambda^2)y(\varphi)}{M x(\varphi)} .
\end{equation}
Clear numerator and denominator by $(1+\lambda s)^n$.
The new characteristic polynomial is $(1+\lambda s)^{n+2}z(\varphi)$.
The map $\varphi$ sends the closed right half-plane into its interior
and sends infinity to $1/\lambda>0$. Hence all three polynomials
are Hurwitz and have full degrees, even if the original degrees
were smaller \cite[Sec.~6]{CB}.

For a rational example at $\eta=97/100$, set $\lambda=1/1000$
and solve \eqref{eq:mobius} for $\delta$ to get
\[
 \delta=\frac{\eta(1+\lambda^2)+2\lambda}{1+\lambda^2+2\eta\lambda},
 \qquad 1.764<T=4\delta^2-2<1.765 .
\]
Take $H=(2u+3)^2(3u+5)$ and truncate $QH/(1-u)$ after $u^2$ to get $K$.
Then \eqref{eq:factors} reads
\[
 \begin{aligned}
 K&=45+(132-45T)u+(233-132T)u^2,\\
 L&=u^3\big(332-188T+(56-12T)u+12u^2\big).
 \end{aligned}
\]
Both $K$ and $L/u^3$ are positive at $0$ and near $-\infty$, and
negative at $-1$. Each therefore has two negative roots. Thus
\eqref{eq:strict} gives a rational controller of order eight, the least
possible by Appendix~\ref{sec:small}.

For algebraic $0<\eta<\D$ double $n$ from one until $\dn n>\eta$,
then bisect. Nesting finds the least order in $O(\log(n+1))$ algebraic
comparisons (Theorem~\ref{th:tree} and Appendix~\ref{sec:small}).
Apply \eqref{eq:strict} once.

\step{Why the interval is open}
Every relaxed value is at most $\dn n$ by \eqref{eq:strict}.
In particular $\dn n\ge1/\sqrt2$ by taking $\delta=1/\sqrt2$ and
$(x,y,z)=(s+\delta,\delta,s^3)$.

Normalize a maximizing sequence by $x(1)=1$. The coefficient
sums of $x,z$ are $1,2(1-\delta)$ and their coefficients are
nonnegative. Division by the fixed monic polynomial $b$ bounds $y$.
Pass to a coefficientwise limit. Every nonzero limit has roots
in the closed left half-plane by Rouch\'e's theorem. If $\delta\to1$,
then $z=0$ and $(s-1)x=-(s+1)y$. This forces $y(1)=0$, impossible
for a nonzero polynomial with coefficients of one sign. Thus $z\ne0$,
and $y\ne0$ since $a_\delta x$ has a root in the open right half-plane.
This gives the relaxed maximum.

In a strict triple put $j=\deg x$. We have $j\ge1$ by the linear
coefficient of $z$. If $\deg z=j+2$, a small increase of $\delta$
preserves stability at fixed $x,y$. Otherwise $\deg y=j$. Keep $z$
fixed and add to $x$ the affine correction making
$x_\eta(\pm1)=z(\pm1)/a_\eta(\pm1)$ for $\eta$ just above $\delta$.
Then $y_\eta=(z-a_\eta x_\eta)/b$ is a polynomial.
Both $x_\eta,y_\eta$ converge to polynomials of degree $j$ and
stay Hurwitz. In either case the parameter can be increased.
This proves the interval assertion of Theorem~\ref{th:order}.

\section{The three real root lists}\label{sec:lists}

Every controller gives the polynomial identity in \eqref{eq:factors}
twice. At an even maximum this will force the full factorization.
Indeed, multiply \eqref{eq:plant} by $\ap$ and write
\[
 (x,\ap y,\ap z)=(H_e,K_e,L_e)(u)+s(H,K,L)(u).
\]
Now $\ap z=Qx+(u-1)\ap y$. Equating the two
parts separately gives
\begin{equation}\label{eq:rows}
 L=QH+(u-1)K,\qquad L_e=QH_e+(u-1)K_e .
\end{equation}
In the positive orientation $K,L$ are nonzero since $\ap$ has
three positive coefficients. Evaluating at $u=1$ gives $H(1)>0$.

\step{Interlacing}
For a polynomial $J=E(u)+sB(u)$ with nonnegative coefficients
and $B\ne0$, all roots lie in the closed left half-plane exactly
when $B$ has only real nonpositive roots and
\begin{equation}\label{eq:ratio}
 \frac{E}{B}=a+bu+\sum_j c_j\frac{u}{u+\gamma_j},
 \qquad a,b,c_j\ge0,\quad\gamma_j>0.
\end{equation}
Indeed, remove the factors $s^\ell$ and $s^2+\gamma$ coming
from imaginary roots. For the remaining Hurwitz factor $J_0$,
the argument of $J_0(i\omega)$ increases from $0$ to
$\frac\pi2\deg J_0$ as $\omega$ runs from $0$ to infinity.
A root $-\sigma+i\nu$ contributes
$\sigma/(\sigma^2+(\omega-\nu)^2)$ to its derivative. The integer
and half-integer multiples of $\pi$ give all roots of the odd
and even parts in $u$, simple and alternating. The ratio is
$E_0/B_0$ or $uB_0/E_0$ according to the parity of $\ell$.
For instance,
$J_0(i\omega)=E_0(-\omega^2)+i\omega B_0(-\omega^2)$.
At $\omega B_0=0$ with $\omega>0$, the positive angular derivative
says $-2\omega^2 B_0'/E_0>0$. At $E_0=0$ it says $2 E_0'/B_0>0$.
Hence the residues of $E_0/B_0$ and $uB_0/E_0$ are negative. The value at zero and the slope at infinity are
nonnegative. A constant $J_0$ gives the zero ratio when $B\ne0$.
Conversely, \eqref{eq:ratio} makes $J/(sB)$ a sum of $1$ and
nonnegative multiples of $1/s$, $s$ and
$\tfrac12((s+i\sqrt\gamma)^{-1}+(s-i\sqrt\gamma)^{-1})$.
Its real part is positive for $\Re s>0$.

\step{Putting the roots on one segment}
Set
\[
 t=\frac{u+1}{u-1},\qquad \alpha=\frac{\delta}{\sqrt{1-\delta^2}},
 \qquad Q=(1-\delta^2)(u-1)^2(t^2+\alpha^2).
\]
The nonpositive $u$-axis, including infinity, becomes $[-1,1]$.
For $d=\lceil n/2\rceil+1$ the degrees of $H,K,L$ are at most
$d-2,d-1,d$. Multiply the first identity in \eqref{eq:rows} by
$(t-1)^d/L(1)$. Its three terms become
\begin{equation}\label{eq:segment}
 R=P+(t^2+\alpha^2)S,\qquad
 f=\frac{P}{R}=\frac{(u-1)K}{L},\qquad 1-f=\frac{QH}{L}.
\end{equation}
Here $R,S$ are monic of degrees $d,d-2$ and $P$ has degree
$d-1$ with positive leading coefficient. The three root lists
lie on the segment by interlacing. A missing degree in $u$ gives a root at $t=1$.
A common root cancels from all three lists.

We call any coprime pair with these degree, sign and root
conditions in \eqref{eq:segment} a \emph{segment map} of
height $\alpha$. Its \emph{marks} are the preimages of
$0,1,\infty$. Besides the real lists, these comprise a simple
zero at infinity and two simple one-points at $\pm i\alpha$.
If the reduced degree is $D$,
the inverse formulas, up to common scale, are
\begin{equation}\label{eq:back}
 H=\frac{(u-1)^{D-2}S(t)}{1-\delta^2},\qquad
 K=(u-1)^{D-1}P(t),\qquad L=(u-1)^D R(t),
\end{equation}
with the reduced polynomials on the right. Each real mark $v$
contributes $(1-v)u+1+v$. So \eqref{eq:factors} gives a
relaxed triple of order at most $2D-2$. The order-$2m$ problem
is therefore to maximize $\alpha$ over segment maps of degree
at most $m+1$.

For instance, the real marks of \eqref{eq:eight} in increasing
$t$ have labels and multiplicities
\[
  \underbrace{L^4}_{-1}\quad K\quad H^3\quad L\quad
  \underbrace{K^3}_{1}.
\]
Here $K,H,L$ mean $f=0,1,\infty$, respectively. This is the last
row of Figure~\ref{fig:polygon} read from right to left, since
$u=-A$ gives $t=(A-1)/(A+1)$.

\step{Recovering the other row}
There is also a direct algebraic test at either parity.
Use the \emph{unreduced} lists in \eqref{eq:segment} and write
$q_H=H_e/H$, $q_K=K_e/K$, $q_L=L_e/L$ as functions of $t$.
For each quotient, let $I$ be the corresponding list of $S,P,R$,
respectively. Append one extra $1$ to each $I$ if $n$ is even.
The three quotients have unknown constants and weights satisfying
the linear conditions
\begin{align}
 q(t)&=q_0+\sum_{v\in I}\frac{(1+v)w_v}{t-v},
       \qquad w_v\ge0,\quad \sum_{v\in I}w_v\le q_0 ,
       \label{eq:res}\\
 q_L R&=q_H(R-P)+q_K P,\qquad
 q_K(i\alpha)=\delta-i\sqrt{1-\delta^2} .\label{eq:couple}
\end{align}
Indeed \eqref{eq:res} is \eqref{eq:ratio} in the new coordinate.
The residues are positive at actual poles, $q(-1)\ge0$, and a
pole at $1$ uses one spare degree in $u$. The even parts have
one extra degree available exactly at even $n$. The last condition
comes from the root $\xi=-\delta+i\sqrt{1-\delta^2}$ of $\ap$,
since $u=\xi^2$ corresponds to $t=i\alpha$. It holds also for $q_L$
because $P(i\alpha)=R(i\alpha)\ne0$.

Conversely, use \eqref{eq:back} with $D=d$ before cancellation.
The polynomials $(s+q_H)H,(s+q_K)K,(s+q_L)L$ have the required
root locations by \eqref{eq:ratio}. Divide the last two by $\ap$,
which is exact by \eqref{eq:couple} and conjugation. This recovers
\eqref{eq:plant} in the relaxation. The test needs $O(n)$ variables
and $O(n^2)$ arithmetic operations to form the equations, by
multiplying the linear factors successively and dividing once by
each potential pole. For clarity, a term $c u/(u+\gamma)$ gives
$v=(\gamma-1)/(\gamma+1)$ and $w_v=c/(1+\gamma)$ in
\eqref{eq:res}. The term $bu$ uses $v=1,w_1=b$. A redundant
weight at $-1$ may be set to zero. The unused part of $q_0$ is
the constant $a$. This also shows that the pole restrictions
are sufficient for the degree bounds after multiplication by the
corresponding row. At even order the common
choice $q=(1+u)/(2\delta)$ always works. We next show that at an
even maximum it is forced.

\section{Why the even optima are trees}\label{sec:even}

A rational map of degree $d$ has $2d-2$ critical points with
multiplicity. At a maximum all but one are forced by repeated
marks. The remaining point will become the tip of the slit.

\step{Varying the height}
Fix a reduced map of degree $d$, write $e$ for the number of marked
endpoints and count the critical points off the marks with
multiplicity as $r$. At any map admitting no path of increasing
height at this degree,
\begin{equation}\label{eq:dimension}
                         r\le e-1\le1 .
\end{equation}
Indeed, varying $P$ and the monic $R$ gives
$\dot f=W/R^2$ with $W=\dot P R-P\dot R$. By coprimality and
dimension, $W$ ranges over all real polynomials of degree at most
$2d-1$. Preserve the multiplicity $j_v$ of each finite real mark $v$
and fix the marked endpoints. The linearized conditions are
\[
 B\mid W,\qquad
 B=\prod_v(t-v)^{j_v-1}\prod_{\substack{v=\pm1\\v\text{ marked}}}(t-v).
\]
To see this, at a zero of multiplicity $j$ differentiate
$P^{(k)}(v)=0$ for $0\le k<j$. The first $j-1$ equations are
vanishings of $\dot P$. In the last, the coefficient of $\dot v$
is $P^{(j)}(v)\ne0$. Multiplication by the unit $R$ identifies
these conditions with the divisibility of $W$ there. Use $R$
or $R-P$ in place of $P$ at a pole or a one-point. Fixing $v$
adds the last condition on $W$. The conditions
at different roots are independent by division modulo $B$.
Indeed $P'R-PR'$ has degree $2d-2$ and includes the multiple
poles, so $\deg B=2d-2-r+e\le2d$. If the remaining dimension
$2+r-e$ were at least two, $B,tB$ would give arbitrary complex
values at $i\alpha$. The implicit function theorem would let
us move the one-points to $\pm i\alpha'$ for $\alpha'>\alpha$
nearby. All other roots have been accounted for. This proves
\eqref{eq:dimension}.

When $r=1$ an extra degree allows a strict improvement.
Multiply $P,R$ by $t-b_0$ with $b_0$ an unmarked interior point.
For variations $U,V$ of the enlarged pair, $UR-PV$ runs through
all degrees up to $2d$, since its kernel is spanned by $(P,R)$.
At the old marks the extra factor is a unit. At $i\alpha$
the first variation of the quotient is
$(UR-PV)/((t-b_0)R^2)$. Now $\deg B=2d-1$,
so both directions are available again. Each new root near $b_0$
remains real by simplicity.

\step{The outside face}
Cut the lower $t$-half-plane along the curves on which $f$ is real.
Under \eqref{eq:dimension} every critical point is real by conjugation.
Each face maps bijectively to a value half-plane by proper local
inversion. Its inverse extends to the real circle, since a boundary
cluster set is connected and lies in a finite fiber. In particular
each closed face has a unique point over $1$.

\begin{lemma}\label{lem:face}
Suppose $r\le1$. The face at infinity meets $-i\alpha$ if
$\alpha\ge4$, or if $\alpha\ge3$ and $f$ decreases without a critical
point from $0$ to $-\infty$ on $(-\infty,-1)$.
\end{lemma}
\begin{proof}
The following monodromy argument adapts \cite[Prop.~4.2]{JWY}.
Map the upper value
half-plane conformally to the ideal triangle in $0<\Re\tau<1$
above the semicircle on $[0,1]$, with $0,1,\infty$ going to
$\infty,0,1$. Across $U=(0,1)$, $V=(-\infty,0)$, $W=(1,\infty)$
the boundary reflections act by
\[
 R_U(x)=-x,\qquad R_V(x)=2-x,\qquad R_W(x)=\frac{x}{2x-1}.
\]
In the half-plane use the same formulas with $\bar\tau$ in place
of $x$. The Riemann map extends to the three boundary arcs by
the Jordan boundary theorem. Schwarz reflection continues it along
any path avoiding $0,1,\infty$ in the value sphere. In a lower
half-plane piece apply the original map to the conjugate value.
Crossing a side appends its reflection on the right, since the
reflection in the current side is the original one conjugated by
the product already traversed.
Put $F(w)=f((w+w^{-1})/2)$ and $\rho=\sqrt{1+\alpha^2}-\alpha$.
In the unit disk $F$ has just the simple zero $0$ and the simple
one-points $\pm i\rho$, with no poles. The upper half-disk
corresponds to the lower $t$-half-plane bijectively, because
the two inverse roots are reciprocal. Also $F'(0)>0$.

Continue the triangle coordinate of $F$ from just above a small
negative real base point towards $i\rho$ along a simple upper
path. The vertex reached over $1$ is $a/q$, with $a$ even and
$q>0$ odd, since the reflections are unimodular and trivial
modulo two. Write
\[
 A=\begin{pmatrix}1&2\\0&1\end{pmatrix},\qquad
 C(a,q)=\begin{pmatrix}1-2aq&2a^2\\-2q^2&1+2aq\end{pmatrix}.
\]
A positive loop at zero gives $R_VR_U=A$. At vertex $0$ a positive loop gives $R_UR_W$, represented by
$\left(\begin{smallmatrix}1&0\\-2&1\end{smallmatrix}\right)$.
The product along the upper path has second column $(a,q)^t$ up
to sign. Conjugating this loop by the product, using its inverse
loop for determinant $-1$, gives $C(a,q)$. The answer is
independent of the upper tail, since the punctured upper half-disk
has cyclic fundamental group. The reflected
lower path gives $R_V C(a,q)^{-1}R_V=C(2q-a,q)$.
A positive circuit of a thin neighborhood of the three tails,
starting to the left of the base and heading down, visits the
lower, central and upper loops in that order. Its monodromy has trace
\[
 \operatorname{tr}\big(C(2q-a,q)A C(a,q)\big)
             =2-8q^2-16q^2a(a-q).
\]
For $q\ge3$, $1+2a(a-q)$ is an odd integer, so the modulus
is at least $8q^2-2\ge70$. For $q=1$ it is $6$ at $a=0$,
$38$ at $a=2$ and at least $70$ otherwise.

The ellipses $w=i\rho(\xi+\xi^{-1})/2$, $1<|\xi|<R_0$,
surround the three points and stay in the disk for $R_0=16$ if
$\alpha\ge4$, or $R_0=12$ if $\alpha\ge3$. On the covering
strip in $\log\xi$, translation by $2\pi i$ acts on the continued
coordinate by this monodromy $M$. Schwarz--Pick on the midline
bounds its hyperbolic translation length by
$2\pi^2/\log R_0$, since the midline density is $\pi/\log R_0$.
A hyperbolic real matrix of determinant one acts, after conjugation,
by dilation by the square of the larger absolute eigenvalue. Thus
$\operatorname{arcosh}(|\operatorname{tr}M|/2)\le\pi^2/\log R_0$
when $|\operatorname{tr}M|>2$. Since
$\operatorname{arcosh}19>\pi^2/\log16$ and
$\operatorname{arcosh}35>\pi^2/\log12$, the vertex is $0$
in the first case and $0$ or $2$ in the second.

If the outside face misses $-i\alpha$, choose the path along
a shortest chain of adjacent faces to one meeting it. No two
successive crossings have the same label. Indeed, the nonreal
part of a side is connected, as a transition to the real axis
requires a critical point and at most one simple one is available.
The last crossing must be $V$, since $U,W$ there both lead to
the other face at $-i\alpha$. Reading the product from the right
starts at $R_V(0)=2$. Each different next reflection lands
strictly in $(-\infty,0),(1,\infty),(0,1)$ for $U,V,W$,
respectively. The result cannot be $0$. Under the additional
ray hypothesis the first side $V$ is entirely real, so the
first crossing cannot be $V$ and the result cannot be $2$ either.
\end{proof}

\step{Locating the remaining critical point}
For $m\ge4$, \eqref{eq:eight} gives $T>30/17$ at the maximum,
so $\alpha^2=(2+T)/(2-T)>16$. To the right of the last real mark
we have $0<f<1$ and $f$ decreases near infinity. If the ray were monotone, the last mark would be a real point
over $1$ on the outside face, contrary to Lemma~\ref{lem:face}.
Thus $r=1$ and $e=2$. The simple turn $c$ lies in $(1,\infty)$
and forces $f(1)=0$. The left ray is negative and decreasing, so
$f(-1)=\infty$.

For $m\le3$ a short coefficient check gives both endpoints directly.
Write $v=T-1$, $\Delta=2-T$ and use lower-case letters for
coefficients in ascending order, extended by zeros. Summing
\eqref{eq:rows} through degree $j$ gives
\begin{equation}\label{eq:prefix}
 h_j-vh_{j-1}+\Delta\sum_{i=0}^{j-2}h_i
       =k_j+\sum_{i=0}^j l_i\ge0 .
\end{equation}
At $m=1$ take $j=1$ to get $T\le1$. At $m=2$, $T>1$ requires
$H=u+a$ up to scale, with $1\ge va$ and $\Delta a\ge v$.
Hence $T\le(1+\sqrt5)/2$. At equality both inequalities
are sharp. In each case the last zero prefix forces all
coefficients of $L$ below its leading term to vanish, and
\eqref{eq:rows} fixes $K$.

The table gives the first three optima with $H$ monic.
Here $A$ is the root of $1+2A-2A^2-2A^3=0$ in
$(0.854637,0.854638)$.
\begin{center}
\begin{tabular}{@{}ccccc@{}}
\toprule
$m$ & $T$ & $H$ & $K$ & $L$\\
\midrule
$1$ & $1$ & $1$ & $1$ & $u^2$\\
$2$ & $(1+\sqrt5)/2$ & $u+T$ & $T$ & $u^3$\\
$3$ & $2A$ & $(u+A)^2$ & $(3A^2-1)u+A^2$ & $u^4$\\
\bottomrule
\end{tabular}
\end{center}
Ji, Wang and Yu use the third row to separate constant and
variable numerators \cite[Example~6.1]{JWY}. Substitution verifies
the identity. To prove optimality over all proper controllers
of order at most six, suppose $T\ge2A$.
If $\deg H<2$, the same prefixes $j=1,2$ give
$T\le(1+\sqrt5)/2<2A$, regardless of the degrees of $K,L$.
Thus write $H=u^2+bu+a$, with $0\le a\le b^2/4$
by its real nonpositive roots. By \eqref{eq:prefix},
\[
     b\ge va,\qquad 1+\Delta a\ge vb,\qquad
                   \Delta(1+b+a)\ge1 .
\]
Thus $(v-\Delta/v)b\le1$ and $b<4$. If $b\le T$ the last
inequality gives $\Delta(1+T/2)^2\ge1$. If $b>T$ the middle
one gives $\Delta(1+b/2)^2-(1+b-T)\ge0$, whose left side
decreases strictly on $[T,4]$. But $(2-T)(1+T/2)^2$ decreases
from $1$ at $T=2A$. This forces $b=T=2A$ and $a=A^2$.
Equality at $j=3$ gives $L=u^4$ and fixes $K$. Equivalently
$\dn6$ is the largest real root of $16\delta^6-16\delta^4+1=0$.

Each row has a zero at $t=1$ and a pole at $-1$, with one turn
between $1$ and infinity by \eqref{eq:dimension}. At every order
the degree is therefore full by the extra-degree variation.
For $d=m+1$, the real marks have total multiplicity $3d-3$
and account for $2d-3$ critical points with multiplicity.
There are exactly $d$ distinct finite real marks.

\step{Recovering every maximizer}
The projection has no cancellation. The pole at $-1$ and zero at
$1$ give $H(0)K(0)>0$, $L(0)=0$, $\deg H=m-1$,
$\deg K\le m-1$, $\deg L=m+1$. From \eqref{eq:couple} form
\[
 V=\frac{f(q_K-q_L)}{f'}=\frac{(1-f)(q_L-q_H)}{f'}.
\]
The first expression is regular at all real zeros and poles of $f$,
since $f/f'$ has a simple zero and the quotients have at most simple
poles. It vanishes at $-1$. The second is regular over $1$ and
vanishes at $\pm i\alpha$. The only possible finite pole is simple
at $c$, and $V=O(t)$ at infinity. Thus $(t-c)V$ has degree at most
two and three zeros. The three quotients coincide.

Indeed the point $-1$ corresponds to $u=0$, where all three
quotients are regular. At infinity in $t$ they are regular too,
since $u=1$ there. These observations give the asserted extra
zero and growth bound. Coprimality makes the common quotient a polynomial in $u$, at most
affine by \eqref{eq:ratio}. Since $\ap$ divides $(s+q)K(s^2)$
and $K(s^2)$ has only imaginary roots, $s+q=\ap/(2\delta)$.
This proves \eqref{eq:factors} up to scale. The denominator $x$
has full degree and nonzero constant term in either orientation.
A relaxed optimum at the preceding odd order could therefore never
attain the same value. We have proved $\dn{2m-1}<\dn{2m}$.

\begin{figure}[htb]
\centering
\begin{tikzpicture}[font=\small,line cap=round]
\begin{scope}[x=2.9cm,y=2.9cm]
\draw[gray,->] (-1.08,0)--(1.1,0) node[right] {$x$};
\draw[ink,thick] (-1,0) arc(180:0:.5);
\foreach \a/\b in {0/0.333333,0.333333/0.5,0.5/0.666667,0.666667/1}{
\draw[sea,thick] plot[domain=0:180,samples=48] ({(\a+\b+(\b-\a)*cos(\x))/2},{(\b-\a)*sin(\x)/2});}
\draw[rust,very thick] (0,0)--(0,.36);
\foreach \x/\lab in {-1/-1,0/0,.333333/{\frac13},.5/{\frac12},.666667/{\frac23},1/1}
\node[below] at (\x,0) {$\lab$};
\node[above] at (-.5,.52) {$C$};
\node[above] at (.5,.23) {$L_{\mathcal T}$};
\end{scope}
\draw[->] (3.8,.45)--(5.6,.45) node[midway,above] {$-e^{\pi i\zeta}$};
\begin{scope}[shift={(8.25cm,.65cm)},x=1.95cm,y=1.95cm]
\draw[gray!45,dashed] (-1,0) arc(180:360:1);
\foreach \a/\b/\col in {-1/0/ink,0/.333333/sea,.333333/.5/sea,.5/.666667/sea,.666667/1/sea}{
\draw[\col,thick] plot[domain=0:180,samples=81,variable=\t] ({-exp(-pi*(\b-\a)*sin(\t)/2)*cos(90*(\a+\b+(\b-\a)*cos(\t)))},{-exp(-pi*(\b-\a)*sin(\t)/2)*sin(90*(\a+\b+(\b-\a)*cos(\t)))});}
\draw[rust,very thick] (-1,0)--(-.323,0);
\fill (-.323,0) circle(1pt) node[below] {$-h$};
\fill (0,0) circle(1pt) node[below right] {$0$};
\node[left] at (-1,0) {$-1$};
\node[right] at (1,0) {$1$};
\node[above] at (0,.24) {$C$};
\node[above] at (0,-.735) {$L_{\T}$};
\end{scope}
\end{tikzpicture}
\caption{The partition of Figure~\ref{fig:polygon} and its slit domain.
The vertical segment becomes $[-1,-h]$. We vary its length until
Brownian motion from zero is equally likely to hit the upper arc
or the slit. The dashed semicircle is the limiting lower boundary.}
\label{fig:slit}
\end{figure}
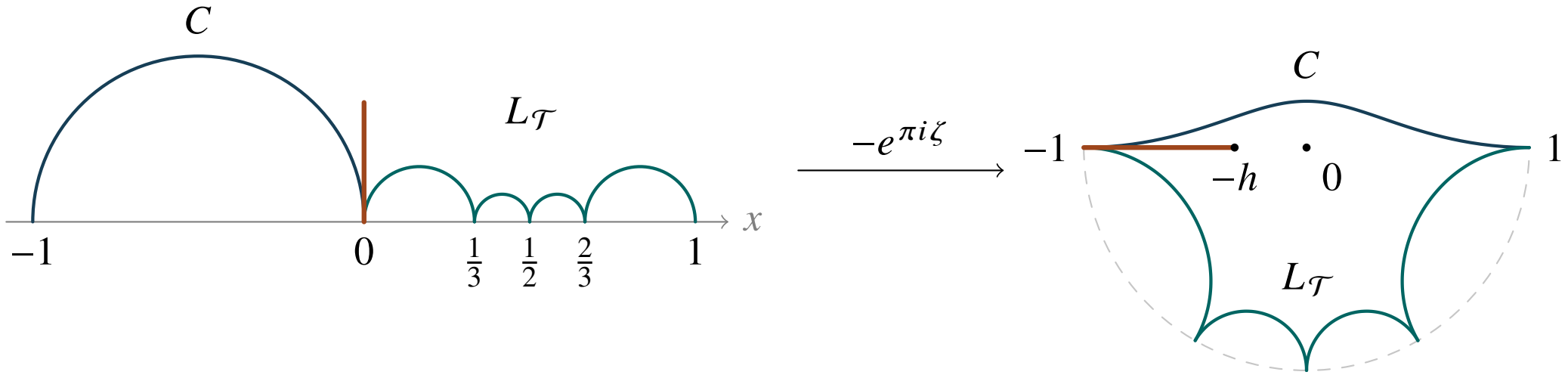

\step{Why the mediants appear}
Each new triangle replaces one exposed side by two shorter
sides. To see their endpoints, use $\zeta=-1/\tau$ and
$z=-\exp(\pi i\zeta)$ as in \cite[Sec.~3]{JWY}.
Write $C[a,b]$ for the image in the $z$-plane of the upper
semicircle on $[a,b]$. Given a tree $\T$, put
\[
    C=C[-1,0],\qquad L_{\T}=\bigcup_{[a,b]\text{ a leaf}}C[a,b].
\]
These two arcs form a Jordan curve. Remove the slit $[-1,-h]$ from
its interior, $0<h<1$, to get $\Omega(\T,h)$
(Figure~\ref{fig:slit}).

We always count the two banks separately at the level of the
boundary parametrization. Equivalently, work in the Jordan domain
obtained by the branch of $\sqrt{z+h}$ with positive real part.
Harmonic measure of a boundary set is the probability that planar
Brownian motion first exits there.

Let $U_\T(h),B_\T(h)$ be the harmonic measures at zero of $C$ and
both banks of the slit, respectively. There is a unique balanced tip
$-h_\T$ with
\begin{equation}\label{eq:balance}
  \sigma(\T)=U_\T(h_\T)=B_\T(h_\T)\in(0,1/2).
\end{equation}
Indeed, shortening the slit strictly increases $U_\T$ and strictly
decreases $B_\T$ by stopping Brownian motion at the old boundary.
A shrinking disk around a fixed tip has hitting probability tending
to zero, giving continuity and $B_\T(1-)=0$. For $h$ small the opened domain contains a fixed half-disk at
the tip. From $\sqrt h$ the chance of reaching its circular arc
before the diameter tends to zero, giving $B_\T(0+)=1$. A split enlarges the domain
along an open lower arc, so it increases both measures at fixed $h$.
The new balance lies between their new values. In particular every
split strictly increases $\sigma$.

In the $\zeta$-coordinate the vertices over $0,1,\infty$ are
$0,\infty,-1$. Exponentiation puts the three sides $U,V,W$ on
$(-1,0),C,(0,1)$. Reflect the triangle across the diameter. The
inverse maps to the two value half-planes agree on the open radii
and give a simple one-point at zero by removability and local
injectivity. Separate the banks along $[-1,-h]$. The lower
triangle has one side available for attachment, over $[0,1]$
in the $\zeta$-coordinate. Across a side on $[a/b,c/d]$, use
\[
                 \zeta\longmapsto\frac{c\zeta+a}{d\zeta+b}.
\]
This puts $0,\infty$ at its endpoints. It has determinant one, takes $-1$ to the old opposite vertex
and $1$ to the mediant. Indeed the column difference gives the old
vertex, initially infinity. After a split, subtracting one parent
column from the new column recovers the other. In this chart the
reflection interchanging the two opposite vertices is reflection
in the imaginary axis. Thus reflection adds
precisely the next triangle of the polygon. Its two exposed sides
bound disjoint half-disks. Continuing gives a meromorphic value map
on $\Omega(\T,h)$.

\step{From the domain to the three lists}
Map the lower $t$-half-plane conformally onto the balanced domain.
Match $\infty,-1,1$ with the three junctions in order, where $C$
meets the upper bank, where $C$ meets $L_\T$, and where $L_\T$
meets the lower bank. The square root at the slit makes this
boundary normalization unambiguous. The rays $(-\infty,-1)$ and
$(1,\infty)$ go to $C$ and the two banks. By the Poisson kernel
their equal measures at the preimage of zero put that point at
$-i\alpha$, where
\begin{equation}\label{eq:height}
 \sigma(\T)=\pi^{-1}\arctan\alpha,\qquad
        \delta(\T)=\sin(\pi\sigma(\T)).
\end{equation}
Compose with the value map and reflect across the real axis.
At each vertex the finitely many incident sectors have the same
spherical limit. Along an open boundary arc the extension is Schwarz reflection.
At a vertex it is bounded in the value or reciprocal chart, so the
singularity is removable. We obtain a rational map on the sphere. Each of the
$m+1$ faces and its mirror contribute exactly one preimage of $i$
between them, so the degree is $m+1$. Infinity is a
simple zero since only one sector meets it and a higher power
would change the sign of the imaginary part there. We have $f>0$ to the right of $1$, and only the simple one-points
$\pm i\alpha$ are nonreal marks.

A real mark of multiplicity $j$ meets $j$ sectors. At vertex $0$
of the partition only the lower central triangle contributes an
extra sector. At vertex $1$ both central triangles do. This explains
the corrections $+1,+2$ in \eqref{eq:rule}. As the partition
points increase, $t_v$ decreases from $1$ to $-1$, so
$A_v=(1+t_v)/(1-t_v)$ decreases too. Equations
\eqref{eq:back} now give exactly the required factors.

\step{Recovering the tree}
Conversely, at the even maximum the outside face meets $-i\alpha$.
For $m\ge2$ use the order-four lower bound $\alpha>3$, the
monotone negative ray and Lemma~\ref{lem:face}. For $m=1$ the two
nonreal one-points already exhaust their fiber. At $c$ the outside
inverse along $U$ turns into the lower half-plane by the simple
quadratic local form. It reaches $-i\alpha$ and continues over $W$
to the pole at $-1$. Indeed the outside face traverses the whole negative
ray and hence has $-1$ as its unique pole. No return to the real
axis is possible before that pole, since it would require another
critical point off the marks. The other face there has $(1,c)$ as the
rest of its $U$ side. We have recovered the two central triangles
and the slit tip.

No cut can close in the open half-plane. There is no pole there
and an extremum along a closed cut would be critical. Every further
cut runs between real marks, traversing a full side because there
are no other turns. The cuts have disjoint interiors and each
separates the half-plane. Thus the face adjacency graph is a tree.
Successive reflections attach the other $m-1$ faces along the
exposed lower sides. On each face the value followed by the corresponding triangle
coordinate is a bijection. These maps agree across every cut by
reflection and at $-i\alpha$ by simplicity. They give a conformal
bijection onto the slit domain. The position of $-i\alpha$ forces
balance by the same Poisson calculation. This recovers the map
uniquely.

This argument applies also to any ordered solution of
\eqref{eq:rule} with $\alpha\ge3$. Its $m+1$ distinct real marks
leave just one turn, necessarily on $(1,\infty)$ since $f>0$
there and vanishes at both ends. The incidence counts determine
the triangulation. Undo the two endpoint corrections and remove
a vertex incident to just one triangle, decreasing its neighbors'
counts by one. Such a vertex exists by taking a leaf of the dual
tree. Induction recovers every triangle, and the base fixes the
root. Finally every tree with $m\ge2$ refines the two-leaf tree,
so its height exceeds $3$. This proves the even part of
Theorem~\ref{th:tree}.

The ordered equations are nonsingular. In the variation above,
$W$ must be a constant multiple of $B$. Thus the velocity
$-\dot f/f'$ at $i\alpha$ is a real multiple of
$(1+\alpha^2)/(i\alpha-c)$. It can be purely imaginary only
when $W=0$. Monic normalization and the distinct positions then
force every parameter velocity to vanish.

\step{Local maxima and distance to the optimal set}\label{st:local}
Every tree triple is a strict local maximum after normalization.
This is relevant to direct coefficient optimization even at orders
with a unique global maximum. Normalize by
$x(1)=1$, use maximum coefficient norm with zero padding, and write
$\mathcal M_n$ for all normalized relaxed optima. For even $n$,
\[
 \frac{2(\dn n-\delta)}{n+3}
       \le\operatorname{dist}((x,y,z),\mathcal M_n)
       \le C_n(\dn n-\delta)
\]
for some finite $C_n$. The left bound follows from $z(1)=2(1-\delta)$.

Fix a tree triple at parameter $\delta_0$. To prove a bound
$h\le C(\delta_0-\delta)$ for all nearby triples at distance
$h$, suppose instead that a sequence has $h\downarrow0$ and
$(\delta_0-\delta)_+=o(h)$. The value of $z(1)$ gives
$\delta-\delta_0=O(h)$. Coprimality persists, and the normalized
pair in \eqref{eq:segment} also varies by $O(h)$.
Take limits of the differences divided by $h$, denoting them by
dots. Near a mark $v$ of multiplicity $j$, let $M_v,S_v$ be the
limiting mean displacement divided by $h$ and mean squared
displacement divided by $2h$. For the corresponding polynomial $B_h$, integrate
$(t-v)^k B_h'/B_h$ around a fixed small circle enclosing just this
cluster, for $k=1,2$. Both power sums are $O(h)$, since the
limiting integrals vanish. Every displacement is $O(\sqrt h)$,
so terms of degree at least three in them are $o(h)$. We pass to
a subsequence where all the indicated limits exist. The logarithmic variation
of its polynomial has principal part
$-jM_v/(t-v)-jS_v/(t-v)^2$. Thus $V=\dot f/f'$ has residue
$-S_v$. At an end all displacements have one sign, so $S_v=0$
and $V(v)=-M_v$.

The residues of $(t-c)V/((t^2-1)(t^2+\alpha^2))$ at all real
marks are nonpositive. The pair at $\pm i\alpha$ contributes
$-c\dot\alpha/(\alpha(1+\alpha^2))\le0$ and there is no residue
at infinity. Indeed at the two ends the residues are
$-(1+c)M_{-1}/(2+2\alpha^2)$ and
$(c-1)M_1/(2+2\alpha^2)$. Their signs follow from
$M_{-1}\ge0\ge M_1$. All poles in the displayed residue test
are simple and their residues sum to zero. Thus $V=0$,
$\dot\alpha=0$, and every endpoint displacement is $o(h)$.
Monicity and coprimality give $\dot P=\dot R=0$, so the original
odd row can only have a common infinitesimal scaling. Consider next the variations of \eqref{eq:ratio} away from
the endpoints. Their only possible finite poles in $u$ are
simple and negative. Indeed residues in a cluster have
one sign, so contour integration bounds each by $O(h)$.
For $\gamma\to0$ or $\infty$ replace $u/(u+\gamma)$ by $1$
or $u/\gamma$. The weighted error is $o(h)$ off the limiting
poles since $\min(\gamma_j,1/\gamma_j)=o(h)$ in these two cases
and evaluation at $u=1$ bounds $c_j/(1+\gamma_j)$. After
subtracting the finite principal parts, the remaining affine
coefficients converge by evaluation at two positive arguments. As $\dot f=0$, differentiation gives
$\dot q_L=(1-f)\dot q_H+f\dot q_K$. The argument with
$f(\dot q_K-\dot q_L)/f'$ now makes the variations a common
affine function. It vanishes at the two squared roots of $\ap$
by \eqref{eq:couple} and $\dot\delta=0$. Only scaling remains, contrary to normalization
and unit distance after division by $h$. Compactness away from the
finitely many optima gives the global
coefficient bound, since reversal preserves the norm and the
compactness argument of Section~\ref{sec:construct} also bounds
all the coefficients.

\tocgroup{II.\quad Why odd order stops helping}{%
An odd improvement would force two ends of a family of maps to be far apart.
Splitting a leaf bounds their separation from above. Sections~\ref{sec:cert}--\ref{sec:evencomp}
give the finite comparisons, with all integer inputs in Appendix~\ref{sec:input}.}
\section{What could an extra odd degree change?}\label{sec:odd}

An extra degree would have to separate two points in a space of
even-order maps. We measure this separation twice, first by the
length on which two real polynomials disagree in sign, then by
the angle between their values at a nonreal point.

Fix $m\ge4$, set $d=m+2$, and take a relaxed maximizer at
$n=2m+1$ in positive orientation. Denote by $\beta$ the height
of the order-$2m$ maximum and by $\alpha$ that of this triple,
so $\alpha\ge\beta>4$. Multiply all three entries by $1-r+rs$,
$0\le r\le1$. The product still has all roots in
the closed left half-plane. Its odd row at order $2m+2$ is
\[
 (H_r,K_r,L_r)=(1-r)(H,K,L)+r(H_e,K_e,L_e).
\]
Before monic normalization this gives the affine family
\begin{equation}\label{eq:pencil}
 (P_r,R_r)=(t-1)^d\big((u-1)K_r,L_r\big),\qquad f_r=P_r/R_r
\end{equation}
of constant height $\alpha$. We retain common factors in taking
the two endpoint limits.

\step{The required separation}
For $X=K,L$ the quotient $q_X$ in \eqref{eq:res} maps the upper
half-plane to the lower one and is positive off the segment on
the real axis. Put $\Gamma_X=\{t:q_X(t)<0\}$ and
$\theta(a)=\arctan(1/a)$. Equation~\eqref{eq:couple} says that
$R_0(i\alpha)$ and $R_1(i\alpha)$ make angle $\theta(\alpha)$.
For $t\notin[-1,1]$ the $u$-coordinate is positive, and
\eqref{eq:ratio} gives $q_X>0$. In the upper half-plane
$-\arg q_X$ is bounded harmonic. Its boundary values are
$\pi$ on $\Gamma_X$ and zero elsewhere apart from finitely many
roots and poles. Evaluating its Poisson integral at $i\alpha$ gives
\begin{equation}\label{eq:length}
 \int_{\Gamma_X}\frac{\alpha\,dt}{\alpha^2+t^2}=\theta(\alpha),
 \qquad |\Gamma_X|\ge\alpha\theta(\alpha)>
             1-\frac1{3\alpha^2}>\frac{47}{48}.
\end{equation}

\step{Cancellation gives exactly the old controllers}
Suppose $P_r,R_r$ have a common root at an interior parameter.
Then $\alpha=\beta$ and the reduced map $f$ is an even maximizer.
It has degree $d-1$, so just one factor $t-b_0$ cancels. For
$B=P_r,R_r,R_r-P_r$, respectively, the logarithmic derivative is
\[
            \frac{\dot B}{B}=\frac{q_X-1}{1-r+r q_X},
                  \qquad X=K,L,H .
\]
The last quotient for $X=H$ uses $R_r-P_r=(t-1)^d QH_r$.
The only possible poles of the right sides occur where
$q_X=1-1/r<0$. For a nonconstant $q_X$ its derivative there is
strictly negative by \eqref{eq:res}. A constant quotient is
nonnegative and contributes no poles. Neither endpoint can give
the required negative value by the exterior limits.
At a reduced mark use the chart $f,1/f$ or $1-f$ vanishing there.
The quotient $V=\dot f_r/f'$ is the logarithmic variation divided
by the logarithmic spatial derivative in that chart. Thus $V$
is regular at every mark and vanishes at $-1,1,\pm i\alpha$.
Away from reduced marks the canceled factor can give a simple pole
at $b_0$, and the turn of the reduced map can give another at $c$.
The latter lies outside the segment. Since $V=O(t)$ at infinity,
$(t-b_0)(t-c)V$ has degree at most three and four distinct zeros.
Thus $V=0$.

In fact $\dot P_r R_r-P_r\dot R_r$ is independent of $r$ by
affineness. Its vanishing at this parameter makes $f_r$ constant. Hence both rows in
\eqref{eq:rows} are multiples of the reduced inverse triple
$(H_*,K_*,L_*)$ by polynomials of degree at most one in $u$.
This follows by coprimality after undoing the change of variable,
since $\deg L_*=d-1$ and both rows have last degree at most $d$.
Thus $(x,\ap y,\ap z)=J(s)(H_*,K_*,L_*)$, $\deg J\le3$.
Since $K_*(s^2)$ has only imaginary roots, $\ap\mid J$.
We recover the even optimum times a constant or a linear
polynomial with nonpositive root. Conversely all these multiples
are admissible in the relaxation.

\step{A single tree for the entire family}
Suppose now that every interior map has degree $d$. Read the marks
in increasing $t$, using letters $H,K,L$ for $1,0,\infty$ and
counting repetitions. A \emph{run} is a maximal string of one
letter. For example, the order-eight map has five runs and
twelve real occurrences. The list stays fixed throughout a connected component
of full-degree maps above or at $\beta$, since different letters
could collide only by cancellation.

Above any cutoff strictly greater than $\beta$ the closed superlevel
set is compact in monic coefficients. Heights are bounded by the
next even optimum. The roots bound $R,S$, hence $P$, and
$P(i\alpha)=R(i\alpha)$ keeps its leading coefficient from zero.
The cutoff excludes cancellation. At a component maximum
\eqref{eq:dimension}, Lemma~\ref{lem:face} and the reconstruction
give a tree with $m+1$ leaves. Its run data determine it uniquely.
Consequently any two components at the same cutoff with these
data contain the same tree, hence are identical. The argument
also covers a full-degree component at cutoff $\beta$ if it
contains a higher member, by first raising the cutoff to the
height of that member. If the entire component is at $\beta$,
a local increasing path is impossible, so every member is a tree. In particular our family belongs to a single
tree $\T$ of height $A>\alpha$. Equality would make every
interior map the same tree, making the two endpoint
denominators positive multiples by continuity. Their angle
is $\theta(\alpha)>0$.

There are $d$ runs from $L$ to $K$. If there are $N$ distinct
marks, the remaining critical multiplicity is $N-d+1$.
Rolle's theorem accounts for one point in each of the $N-d$
open gaps within runs, using $1/f$ at poles, and one on the ray
to the right of the last mark. All are simple. Write $a,b$
for the first and last marks and $c>b$ for the exterior turn.

\step{The domain of a map in this component}\label{st:banks}
The triangle construction still embeds the lower half-plane
in $\Omega(\T,h)$ for some $h$, now possibly with further cuts.
It takes $-i\alpha$ to zero, the rays outside $[a,b]$ to $C$
and the slit banks, and each gap between runs to its prescribed
lower side. Here is the reason for this
boundary correspondence. The distinction between a side and a
new cut will matter when we compare two maps.

Since $\alpha>4$, the vertex calculation of Lemma~\ref{lem:face}
gives the cusp $0$ in $\tau$. Around $-i\alpha$ the continuation
acts by translation by $\pm2$ in $\zeta$, so exponentiation
gives a bounded single-valued map $D_f$ with a simple zero.
Indeed the monodromy is $C(0,1)$ up to inversion, so the winding
has absolute value one. At any other point the chart depends
continuously on the coefficients, by continuing along a fixed
path covered by finitely many neighborhoods missing the three
special values. This applies at a real point of a regular open
side as well.

The reflected triangles in $\zeta$ lie in unit strips. Reflecting
the vertical sides first gives the triangles between consecutive
integers and infinity. In the remaining half-disks the mediant
construction describes all subsequent reflections. The period
of the exponential is two, so distinct open triangles have
disjoint or identical images. Follow the $d$
preimages of $i,-i$ in the lower half-plane. Their images in the
triangle coordinates after exponentiation vary continuously as
a multiset and lie in a countable set of reflected images. They
are constant by connectedness. Indeed a connected subset of
a countable metric space is a singleton, as is seen by taking
distances to a fixed member. At the tree they occupy distinct
triangles. Each face therefore covers its own triangle once,
which implies injectivity even across edges by openness.
The same argument at an interior value of each side between
runs identifies that side, since the gap maps monotonically onto the
whole interval of values between adjacent labels. The left ray
covers the upper arc. On the other ray a single branch of the
chart along $(0,1)$ traces the negative radius up to the image
of $c$ and back, giving the two slit banks. No boundary limit
can be an interior image by continuity of $D_f^{-1}$. Nor can
two regular boundary pieces cover the same exterior side since
their interior images would overlap. These facts give the claimed
inclusion and identify all exterior preimages except at finitely
many junctions.

In the upper central triangle the Green function $G$ of this
image with pole at zero satisfies $G(\bar z)\ge G(z)$ by the
maximum principle. The singularities cancel and the reflected
triangle is contained in the image. Inward derivatives give
the upper bank at most half the total slit measure. In detail,
the difference is zero on the real diameter and nonnegative on
$C$. The Green function tends to zero on the image boundary
since the preimage leaves compact sets. On either open bank its
inward derivative divided by $2\pi$ is the exit density, with
the singularity normalized to $-\log|z|$. Thus
\[
  \frac\pi2-\arctan(c/\alpha)
  \le\tfrac12\big(\tfrac\pi2-\arctan(b/\alpha)\big),
  \qquad c\ge\sqrt{1+\alpha^2}-1>3.
\]

\step{Reduction to the axes}
There are two end losses $a+1,1-b$ and $2d-3$ possible gaps
between successive occurrences within runs. We call these
$2d-1$ positions \emph{slots}. A closed gap has coordinate zero.
An open gap with critical point $k$ has coordinate
$L_k=|g(f(k))|$, using $g(v)=v,v-1,1/v$ for $K,H,L$,
respectively. Call the family with one positive coordinate an
\emph{axis}.

The slot functions are continuous up to closure of the gaps, by
uniform convergence in the indicated chart. Only the tree has
all slots zero, by the uniqueness of the ordered system.

\begin{lemma}\label{lem:axes}
At each height strictly between $\beta$ and $A$, the slot
coordinates divided by their sum give a homeomorphism onto the
closed probability simplex. Every monic pair at that height is a
convex combination of the pairs on the axes.
\end{lemma}
\begin{proof}
On a stratum with $h$ open gaps and $e$ marked ends the count
in \eqref{eq:dimension} gives $h+2-e$ free parameters including
height, one per positive slot, provided this number is positive.
Indeed $r=h+1$ there and imposing the two nonreal conditions
has full rank. Sum the residues of
\[
       \frac{(t-c)V(t)}{(t-a)(t-b)(t^2+\alpha^2)},\qquad
                          V=\dot f/f'.
\]
Every positive slot contributes a strictly negative multiple of
its derivative. In a gap this follows from
$\Res_k V=-\dot L_k/|(g\circ f)''(k)|$, and at an end from
$V(a)=-\dot a$, $V(b)=-\dot b$. The conjugate pair contributes
\[
 -\frac{c(\alpha^2-ab)-\alpha^2(a+b)}
        {\alpha(\alpha^2+a^2)(\alpha^2+b^2)}\,\dot\alpha .
\]
There is no residue at infinity. Since $c>3$, height decreases
strictly in each positive coordinate. If all coordinate velocities
vanish then $\dot\alpha=0$ and the displayed rational function
has no poles, so $V=0$. This proves local invertibility.

For the global assertion fix an intermediate cutoff and a
nonempty support $I$ of open slots. Near the tree the ordinary
distances between successive occurrences in each run, together
with the end losses, are coordinates on a nonnegative orthant.
Indeed specifying them leaves one base position per run, two
anchored by the end losses. Together with the scale and height
there are $d$ unknowns for the $d$ coefficients of the identity
below the leading term. At zero distances the Jacobian is
invertible by Section~\ref{sec:even}. The implicit function
theorem applies to the products even at coincident roots.

Continue the local slot inverse inward along any ray with support
$I$. Height increases. At any positive limiting radius, compactness
gives a limit in the same stratum, whose local inverse continues
the final part of the path. At zero every limit is the tree.
Now take a cube $(0,\eps)^I$ so small that no preimage lies on
the cutoff level. Such a cube exists by compactness at the cutoff.
Above this cube the slot map is a proper local diffeomorphism.
Its image is open and closed and is nonempty by the distance
coordinates. Thus it is a covering of the cube. There is only
one sheet. Indeed every preimage continues inward into the same
connected positive $I$-part of a small distance box over the
cube. Simple connectivity then gives a single inverse. Continue
outward on each ray. The radius stays bounded and local inversion
precludes stopping above the cutoff. Strict monotonicity gives
exactly one point on each intermediate level, for each support
and direction. Compactness gives the homeomorphism. At full degree
on the level $\beta$ the local argument still allows an increase
of height if any slot is positive.

Finally a map with at least two positive slots has a nonzero
tangent at fixed height. In monic coefficient space the straight
line along this tangent preserves the two prescribed nonreal
points and all fixed ends. At a moving mark of multiplicity $j$
it preserves $j-1$ copies exactly, leaving a simple real root
nearby. Both directions therefore remain feasible for small
displacements. The points remain in the component by continuity. Such a pair
cannot be extreme in the compact convex hull. In finite dimensions
this hull is generated by its extreme points, all of which belong
to the original compact set. Only the axes remain.
\end{proof}

\step{The angle test}
Let $Z_j=R_j(i\beta)$ for the monic pairs on the axes in the
limit as the height decreases to $\beta$. The limits exist by
boundedness and semialgebraicity, using the ordered roots to
specify an axis. A loss of degree leaves a preceding even winner. In forming $Z_j$ we retain the canceled factor in $R_j$.
It is essential here, since it changes the argument. A sufficient condition
to exclude the tree is
\begin{equation}\label{eq:sector}
             \Re(Z_j\overline{Z_k})>
                 A\,|\Im(Z_j\overline{Z_k})|\qquad\text{for all }j,k .
\end{equation}
All $Z_j$ are nonzero since the roots are real. The test puts
their arguments within $\theta(A)$ of a fixed one. In that lift
each pair differs by less than $\theta(A)$ as well, since
$2\theta(A)<\pi$. The entire positive cone therefore has aperture
less than $\theta(A)$.

A monic pair at height $\alpha>\beta$ scales to any
height $\gamma\in(\beta,\alpha)$ by
$(P,R)\mapsto \rho^d(P(t/\rho),R(t/\rho))$, $\rho=\gamma/\alpha$.
This preserves the run list and the argument of the denominator
at the nonreal one-point. Lemma~\ref{lem:axes} and passage to
the limit put all these values in the cone spanned by the $Z_j$.
At $\alpha=\beta$ use local increase and take limits. This
works for all interior members of \eqref{eq:pencil} and then
for both endpoints. Condition~\eqref{eq:sector} puts the cone
in a sector of aperture less than $\theta(A)$, contradicting
the required angle $\theta(\alpha)$.

\section{Two ways to bound the separation}\label{sec:separation}
\step{The length test for small trees}
For $X=K,L$ and $\epsilon=\pm1$, let $U_X^\epsilon$ be the
supremum, over maps of this component strictly above $\beta$, of
the sum of the rightmost positions in the $X$-runs, read in the
coordinate $x=\epsilon t$. Then
\begin{equation}\label{eq:sweep}
             U_X^++U_X^-\ge|\Gamma_X|>47/48 .
\end{equation}
Indeed after removing fixed factors the roots of $X_r$ satisfy
$q_X(t)=1-1/r$. The right side increases and $q_X$ decreases
between poles. Thus the ordered roots move left, even as they
pass fixed roots. A sign change requires a root to cross the
point. The interval swept by a run lies between its leftmost
final position and its rightmost initial position. Summing these
lengths proves the bound, using local increase at full degree
if $\alpha=\beta$ and then taking ordered limits.

For an upper bound we can group the runs of a given letter
into singles and pairs and maximize each group separately.
In increasing $x$ take the last occurrence of each selected
run as a target. Bound the last run, if selected,
by $1$ and omit it. For each remaining target designate the last
within-run slot preceding it. A singleton uses the last slot of
the previous run. Both end runs have multiplicity at least two
and adjacent interior singletons would be adjacent ears of a
polygon with more than three vertices. Thus the designated slots
are distinct and alternate with the targets.

We show why it suffices to open just these slots, even when
the end marks can move. Fix an intermediate height, maximize the
target sum and, among maximizers, maximize the sum of the
designated coordinates. Transfer from an open undesignated slot
$k$ to a designated slot $z$, keeping the height and all other
coordinates fixed. Such a small transfer exists by strict
monotonicity and Lemma~\ref{lem:axes}, including from $L_z=0$
by continuity. Write $l,u_0$ for the extreme marks in $x$,
$C_0=\epsilon c$ and use the extreme mark itself as the position
of an end slot. In the open part of the transfer the velocity
of a mark at $x$ is proportional to
\begin{equation}\label{eq:transfer}
 \frac{(x^2+\alpha^2)(x-l)(u_0-x)}
      {|C_0-x|(x-k)(x-z)} .
\end{equation}
The multiplier has the sign of $z-k$. Indeed $-\dot f/f'$ in
the reading coordinate vanishes at the fixed nonreal points and
the stationary ends. Its only possible poles are the three turns
$C_0,k,z$ and it grows at most linearly. For an end transfer
cancel the corresponding factor. These conditions give
\eqref{eq:transfer} since $C_0$ lies outside the interval.
The residue at a shrinking gap is negative, or at a shrinking
end loss the end moves outward. This fixes the sign.

If a target follows $k$, take $z$ just before the next target.
Then $k<z$ and no target lies between them. Otherwise transfer
to the first designated slot. Now $z<k$ and all targets lie
between them. In either case no target decreases, a contradiction.
Thus the end losses vanish and only the designated slots are needed.
To justify starting a transfer at a closed slot, take a slightly
lower cutoff. The radius at its level is a positive continuous
function of direction by Lemma~\ref{lem:axes}. We are therefore
in a relatively open part of the nonnegative orthant. First
decrease $L_k$ a little. For each sufficiently small increase of
$L_z$, continuity and strict monotonicity give a unique compensating
decrease of $L_k$ between zero and that amount. The sign calculation
applies as soon as both slots are open.

Finally open the first designated gap further to lower the height
to the cutoff in the limit. All targets move weakly to the right.
Indeed, in the original coordinate the velocity for increasing
$-\log\delta$ with just gap $k$ varying is
\begin{equation}\label{eq:velocity}
 F_k(t)=\frac{(1-t^2)\big[\alpha^2(c+k-t)+ckt\big]}{(c-t)(t-k)} .
\end{equation}
The two fixed ends, possible simple poles at $k,c$, linear growth
and the prescribed velocity at $i\alpha$ determine this formula.
In fact after taking out $(1-t^2)/((c-t)(t-k))$ the remaining
factor is affine. Its two real coefficients are fixed by
$F_k(i\alpha)=-i\alpha(1+\alpha^2)$. The numerator in brackets
is at least $\alpha^2(c-2)-c>0$. Thus its sign in the interior
after division is that of $t-k$, and the
sign rule persists on reversing the coordinate. With two targets
a transfer along the resulting edge increases one position and
decreases the other. Thus at successive samples $(x_i,y_i)$ in
order of increasing $x_i$, the sum is bounded by $x_{i+1}+y_i$
between them. Including the two single-target bounds $U,V$ gives
\begin{equation}\label{eq:paired}
          X+Y\le\max_{0\le i\le s}(x_{i+1}+y_i),
                 \qquad x_{s+1}=U,\quad y_0=V .
\end{equation}
Indeed take the first sample with $x_i\ge X$ or the bound $U$ if
none exists. A full-degree sample at the cutoff lifts to nearby
levels by varying its positive slots. The finite set of inequalities
therefore passes to ordered limits. A sample need only approach its
recorded position.

\step{A height test for large trees}
For $m\ge43$ a full-degree family \eqref{eq:pencil} requires
\begin{equation}\label{eq:gap}
      \log(A/\beta)>\lambda_m,\qquad \lambda_m=\frac1{260d}.
\end{equation}
Here $\beta>5$ already at $m=10$ by the comparison below.
Suppose $0<\tau=\log(A/\alpha)\le\lambda_m<10^{-4}$. We will
show that any two members agree in numerator sign except on a
set too short for \eqref{eq:length}.

Use upper half-planes by conjugation. Fill the additional cuts
of one member, keeping its slit tip. We obtain $f=F\circ\Phi$,
where $F$ is the rational map of the uncut domain at this tip
and $\Phi$ is the inclusion in half-plane coordinates. It sends
$a,b,\infty$ to $-1,1,\infty$. Reflection at the two open rays
is legitimate also at the turning point, since both coordinates
open the same slit. At infinity the pole is simple by the two
simple zeros of the value maps. The identity $f=F\circ\Phi$ holds
in the outside triangle, then throughout by continuation.
The nonreal one-points of $F$ may have nonzero real part. We need two estimates,
\begin{equation}\label{eq:motion}
 \big|\{t\in[-1,1]:|\Phi(t)-t|\ge22\tau\}\big|\le4.12/18.9,
 \qquad |v-v_*|\le6.1\tau,
\end{equation}
where $v$ is a real mark of $F$ and $v_*$ its balanced position.

We give the argument for variable ends. The half-plane
representation of $\Im\Phi$ and reflection on the exterior rays
give a positive measure $\nu$ on $[-1,1]$ with
\[
 \Phi(z)-z=(1-z^2)\int\frac{d\nu(t)}{t-z}
          =\int(z+t)\,d\nu(t)+\int\frac{d\mu(t)}{t-z},
          \qquad d\mu=(1-t^2)d\nu .
\]
To obtain this representation, transport the positive harmonic
function to the disk. The boundary measures on concentric circles
have bounded mass by the mean value property, so a weak limit
and the Poisson formula give the representation. Back in the
half-plane the point at infinity supplies a real linear term and
harmonic conjugation supplies a real constant. By reflection the
Cauchy measure $\mu$ is supported on $[a,b]$.
Finite exterior limits at $\pm1$ give integrability of
$(1-t^2)^{-1}$ against $\mu$. To match the affine part, put
masses $(-1-\Phi(-1))/2,(\Phi(1)-1)/2$ at $-1,1$ in $\nu$.
Both masses are nonnegative by the ray correspondence.
The two formulas now agree in their Cauchy part and at both
ends, so their affine parts agree. In particular there is no
assumption of stationary ends in \eqref{eq:motion}.

Put $d\omega=(1+\alpha^2)d\nu/(t^2+\alpha^2)$, $M=\int d\omega$,
$x=\int t\,d\omega$. Then $\Phi(i\alpha)=x+i\alpha(1+M)$.
Write $\sigma=\arctan(\alpha)/\pi$, $\sigma_*=\arctan(A)/\pi$.
At this image the left and right ray probabilities are
\[
        p_\mp=\tfrac12-\pi^{-1}\arctan
                  \frac{1\pm x}{\alpha(1+M)}\ge\sigma .
\]
We have $\sigma_*=w p_-+(1-w)p_+$ for $1/2\le w\le2/3$.
In fact on shortening the slit the loss of bank probability is
between one and twice the gain on $C$. Stop on the exposed part
and compare with the symmetric one-leaf domain, where the two
outer exit probabilities are equal. Enlargement below can only
increase the upper exit probability and decrease the lower one.
Thus of the probability lost on the banks between one half and
one goes to $C$. This observation applies to any two tips of
the same tree. Since $|x|\le M$, both arctangent arguments have
modulus at most $1/\alpha$. The minimum derivative of arctangent
and monotonicity of $d\log\alpha/d\sigma$ give
\[
 \tau\ge\pi(\alpha+1/\alpha)(\sigma_*-\sigma)
     \ge\frac{M-(2w-1)x}{1+M},\qquad M<1.501\tau .
\]
Since $1-t^2\le1.0295(1-(2w-1)t)$, the mass of $\mu$ is below
$1.03\tau$. A positive measure of mass $b_0$ has boundary
Cauchy transform of modulus at least $r$ on a set of length
at most $4b_0/r$. To see this, compose the transform with
harmonic measure of $\R\setminus[-r,r]$, which is at least
$1/2$ outside the half-disk. Its value at $iY$ is at least the Poisson integral of its
boundary values. Multiply by $\pi Y$ and use the transform
asymptotic $ib_0/Y$ as $Y\to\infty$.
Here the harmonic measure at $iu$ is
$2\arctan(u/r)/\pi$. One can first decrease $r$ slightly to
avoid exceptional equality at the two real endpoints.
The affine part costs at most $2M$, giving the first bound in
\eqref{eq:motion} with $r=18.9\tau$.

As the tip moves, the cumulative probability through each
corresponding vertex changes monotonically by at most the change
in the entire non-bank probability, at most
$2(\sigma_*-\sigma)$. Indeed if $p_+\le\sigma_*$ the difference is at most
$\sigma_*-\sigma$, and otherwise it is at most
$2(\sigma_*-p_-)$. The cumulative probability is the Poisson
integral of the ray ending at that mark. Thus
\[
 \left|\arctan\frac{v-x}{\alpha(1+M)}-
             \arctan\frac{v_*}{A}\right|\le 2\pi(\sigma_*-\sigma).
\]
Both arguments have modulus at most $1/\alpha$. It follows that
$|(v-x)/(1+M)-e^{-\tau}v_*|\le2\tau$, whence
$|v-v_*|\le2M+\tau+2(1+M)\tau<6.1\tau$.

\step{Where the signs must agree}
Put $r=22\tau$, $h=28.1\tau$. Exclude the $h$-neighborhoods of
all $d$ balanced marks. For each of the three real lists form
$J_X(u)=\sum_{v_*\in X}(u-v_*)^{-1}$ with repetitions and require
\[
         J_X(t-h)<1.57/r,\qquad J_X(t+h)>-1.57/r .
\]
The length where such a sum exceeds $B>0$ is its number of terms
divided by $B$. Its crossings interlace the distinct poles, and
the two leading coefficients of the cleared equation give the
sum of crossing positions minus the sum of pole positions.
Reflection gives the other inequality. Including both exceptional
sets in \eqref{eq:motion}, the total length discarded is at most
\[
     2dh+6dr/1.57+8.24/18.9
     \le (56.2+132/1.57)/260+8.24/18.9<0.977 .
\]

At a remaining $t$ the segment from $t$ to $\Phi(t)$ is in
$|z-t|<r$. For $y=\Im z>0$ on it,
\[
 \frac1{t+h-v_*}\le \frac1y\arg\frac{z-v}{t-v}
                          \le\frac1{t-h-v_*}.
\]
For $D=t-v>r$ put $e=\Re z-t$. Integrating the derivative of
arctangent bounds the middle expression between
$1/(D+e+y^2/(D+e))$ and $1/(D+e)$. Use
$y^2\le (r-e)(r+e)$ and $|v-v_*|\le h-r$.
Reflect for $D<-r$. Thus the change of argument for each real
list is less than $1.57y/r$ in modulus. The conjugate pair
contributes less than $y/2$ since the product is positive on
the real axis and each logarithmic derivative on the vertical
segment has modulus at most $1/(5-r)$. The change for a ratio of two complete lists
is less than $3.14+r/2<\pi$.

Send the interval between the neighboring values of $F$ to
the positive ray by a real fractional linear map taking its
endpoints to zero and infinity. The resulting ratio stays off
the nonpositive ray. Its real inverse on the chosen interval
continues throughout this slit plane. Indeed all critical points
of $F$ are real by the triangle construction, and the inverse
branches from the two half-planes agree along the interval.
Since $F(\Phi(t))$ is real, $\Phi(t)$ belongs to that same real
interval. For the two inclusions this is the same ordered side.
Hence $t$ is between the same runs in both source maps, and the
numerator signs agree. Taking endpoint limits off finitely many
roots leaves disagreement length at most $0.977$, contrary to
\eqref{eq:length}. This proves \eqref{eq:gap}.

\section{What a single triangle changes}\label{sec:cuts}

We need to compare a tree and its refinements without solving
the polynomial system anew at every step. We use the same
deformation twice. Following one triangle to disappearance
locates the ends of certain axes. Following two triangles at
once shows that a split gains more when other splits have
already been made.

\step{Opening a side}\label{st:open}
Attach a triangle to an exposed side of a tree. Cut along the
old side, starting at one endpoint and stopping part way to
the other. Use a real fractional linear value coordinate $g$
sending the initial label to zero and the final label to infinity.
The tip coordinate $\xi=|g(f(k))|$ runs from $0$ at full
attachment to $\infty$ at deletion. Here $k$ is the preimage
of the tip. We may do this on two distinct old sides at once,
starting both cuts from the left in partition order so the
starting vertices are distinct. Assume that the initial tree
has at least two leaves.

Follow both banks of each cut in the lower boundary. The
boundary markings of Section~\ref{sec:even} are unchanged,
using the copy incident to the central triangle at a junction.
At fixed radial tip, shortening a cut strictly increases both
target probabilities. Indeed from an exposed part there is
positive probability of reaching either target. All these
probabilities vary continuously up to deletion, since a
change over a shrinking piece affects only paths reaching
a shrinking neighborhood of the tip. At deletion retain the
component of zero. Bracketing by two radial tips now gives
continuity of the balancing tip and strict monotonicity of
the balance in each cut. In particular $\alpha>3$.

For finite positive cut coordinates, the sector construction
still gives a rational map of the fully refined degree.
Each cut has separated one sector from the others at its starting
vertex. A tip has the local form of a square. Thus the only
turns off the marks are the cut tips and the radial turn $c$.
The Green function comparison of Section~\ref{st:banks} with
rightmost mark $1$ gives
\begin{equation}\label{eq:radial}
 \arctan(\alpha/c)\le\tfrac12\arctan\alpha,\qquad
                   c\ge1+\sqrt{1+\alpha^2}>4 .
\end{equation}
The positions of the marks vary continuously by their cumulative
exit probabilities and the Poisson formula. The numerator scale
is fixed by evaluation at $i\alpha$.

These cut coordinates are smooth in the interior. With $s=1,2$
cuts the multiplicity calculation in Section~\ref{sec:even}
gives $s+1$ dimensions before the nonreal conditions, hence
$s$ with height variable. If all cut values are stationary, the
field $-\dot f/f'$ has no poles at the cuts. It vanishes at both
ends, grows at most linearly, and has at most a simple pole at
$c$. Consequently it is a real multiple of $(1-t^2)/(c-t)$.
Its value at $i\alpha$ must be purely imaginary, so the multiple
vanishes. The inverse function theorem applies. When only one
cut varies, a stationary height would give four zeros, with at
most two poles, again impossible on a nonzero tangent. We may
use $r=-\log\delta$ as parameter with $\partial r/\partial\xi>0$.
The velocity of any real mark is exactly \eqref{eq:velocity},
including in the part of the path below the preceding optimum.

\step{Deleting an ear}\label{st:prune}
A terminal triangle adds a singleton vertex, called an \emph{ear}.
Conversely an interior singleton is such a vertex, since its only
triangle joins its two neighbors. In increasing segment order
write $B,E,D$ for the neighbors and the ear between them.
Delete $E$ and decrease each neighboring multiplicity by one.
A cut starting at $B$ splits off its last copy. The only open
slot is therefore the last one in $B$. At full deletion the
unreduced lists are those of the pruned tree with one extra
entry in \emph{each} list at its position of $D$. Indeed the
probability of entering the disappearing triangle tends to zero,
since entry requires approaching $D$. The bank on the retained
side tends on each truncated open arc to the old side from $B$
to $D$. Thus the extra copy of $B$ and $E$ itself both tend to
the position of $D$ by cumulative harmonic measure, and the
extra copy of $D$ is already there. This argument covers
endpoints as well. Starting at $D$ interchanges the roles.

The pruned height is at most $\beta$, so on the part above
$\beta$ these paths are the two axes facing $E$, by
Lemma~\ref{lem:axes}. When the pruned tree wins, this determines
the limiting axes exactly, including the common factor.
Otherwise the path gives bounds. Each mark stays on one side
of the cut turn. Its velocity has constant sign there, by
$\alpha^2(c-2)>c$ and \eqref{eq:velocity}. Hence its position at
$\beta$ lies between its positions in the two endpoint lists.

\step{Two splits reinforce one another}\label{st:super}
Identify a tree with its finite, ancestor-closed set $S$ of
splits. Write
\[
 g(S)=\log(\alpha(S)/\sqrt3),\qquad G(S)=\alpha(S)^2=3e^{2g(S)} .
\]
Both functions are strictly increasing. We prove that for
incomparable $S,T$,
\begin{equation}\label{eq:super}
 g(S\cup T)+g(S\cap T)>g(S)+g(T).
\end{equation}
The same holds for $G$ by convexity. It suffices to prove the
claim for two different next splits on the same tree. Indeed
insert the elements of $S\setminus T$ in parent-first order,
starting once at $S\cap T$ and once at $T$. At each step the
additional splits of $T$ can be inserted one at a time before
the proposed split, strictly increasing its gain.

Let $k,y$ be the two cut turns, $T_0=\alpha^2$ and
$b_j=\partial r/\partial\xi_j$ for $j=k,y$. For differentiation
hold $\xi_y$ fixed and use $r$ along the other cut. To control the
third derivative at $c$ compare with the two-leaf domain
at the same tip. It lies inside every domain used in this
two-cut deformation. By the representation at
\eqref{eq:motion} its inclusion is
\begin{equation}\label{eq:inclusion}
 \Phi(t)=t+\int_{-1}^1\frac{t^2-1}{t-u}\,d\nu(u),
                                      \qquad\nu\ge0 .
\end{equation}
The two-leaf map $f_2=f\circ\Phi$ is a constant times
$(t-1)^2/(t+1)^3$ by the sector counts, so $c=\Phi(5)\ge5$.
Write $D=f'''(c)/(2f''(c))$. Differentiation at $5$ gives
\begin{equation}\label{eq:turnbound}
 \frac{c+1}6\le\Phi'\le\frac{c-1}4,\qquad
 -\frac{c-5}{128}\le\Phi''\le0,\qquad
              D\Phi'+\frac{3\Phi''}{2\Phi'}=-\frac5{12}.
\end{equation}
Indeed the ratio of kernels for $\Phi'-1$ and $c-5$ is
$(26-10u)/(24(5-u))\in[1/6,1/4]$, and
$\int d\nu\le(c-5)/4$. Thus $-5/(2(c+1))\le D<0$.

Put
\[
 H(x)=\frac{c(1-x^2)(T_0+x^2)}{c-x}.
\]
This is the residue of $F_x$ in \eqref{eq:velocity} at $x$.
Therefore $b_y H(y)|(g_y\circ f)''(y)|=1$, using the chart
of the second cut. The transport equation
$f_r=-F_k f'$ gives $y_r=F_k(y)$ and
$\partial_r\log|(g_y\circ f)''(y)|=-2F_k'(y)$ by two
differentiations including the motion of $y$. At $c$ the same
equation gives $c_r$ equal to the constant Laurent coefficient
of $F_k$ plus $D$ times its residue. Explicitly,
\[
 \begin{aligned}
 A_0&=T_0(1-c^2+2ck-2k^2)+2c^3 k-3c^2 k^2+k^2,\\
 c_r&=\frac{cA_0}{(c-k)^2}
              +D\frac{k(T_0+c^2)(c^2-1)}{c-k}.
 \end{aligned}
\]
Since $\partial_r\log\alpha=-(1+T_0)$, put $B_0=T_0(c+k-y)+cky$
and obtain
\begin{equation}\label{eq:mixed}
\begin{aligned}
 \frac{\partial_{\xi_k}\partial_{\xi_y}\log\alpha}
        {(1+T_0)b_k b_y}
 &=2T_0-2F_k'(y)+\partial_r\log H(y)\\
 &=\frac{2yB_0+2T_0(1-y^2)}{(c-y)(y-k)}
 +\frac{(1-y^2)B_0(2c-3y+k)}{(c-y)^2(y-k)^2}
 -\frac{yc_r}{c(c-y)}.
\end{aligned}
\end{equation}

The sign and the size of this expression follow together
by symmetry. Write
\[
 s=k+y,\quad p=ky,\quad q=1-p,\quad d=(k-y)^2,\quad
 B=(c-k)(c-y),\quad M=c(2c-s)B-c^2d .
\]
Multiplying the right side of \eqref{eq:mixed} by $B^2d$
and collecting terms gives
\begin{align*}
 &\big[T_0q+p(q-d)\big]M
   +d\big[T_0(c^2-cs+k^2+y^2-p^2)+p^2(c^2-cs+1)\big]\\
 &\hspace{22mm}{}-D p(T_0+c^2)(c^2-1)Bd/c .
\end{align*}
Now $d\le q^2\le 2q$, so the first bracket is at least
$(T_0-1)q$ and the second is positive. Since $c\ge5$,
$M/(c^2B)\ge2-2/5-4/16>1$. By \eqref{eq:turnbound} the
last term in absolute value, divided by $(T_0-1)q c^2B$,
is at most
\[
         5\frac{1+T_0/c^2}{T_0-1}\le0.85
                             \qquad(T_0\ge9).
\]
Thus the mixed derivative is positive. In fact the right
side of \eqref{eq:mixed} is $\asymp (1+T_0)q/d$ uniformly,
since $B\asymp c^2$ and the upper bound follows term by term.
Integrate
on growing compact rectangles in the cut square. The rectangular
differences increase and their corner values converge by the
continuity already proved. This proves \eqref{eq:super}.

In particular, if $\mathcal P_j$ consists of the first $j$ entries
of any parent-first list, every subset $S$ closed under ancestry
satisfies the following bound by insertion in list order,
\begin{equation}\label{eq:charges}
 g(S)\le\sum_{j\in S}\big(g(\mathcal P_j)-g(\mathcal P_{j-1})\big).
\end{equation}
We shall also use this inequality with $G-G(\varnothing)$.

\section{The two extreme angles}\label{sec:angles}

Assume $m\ge10$. We will certify $\dn{20}>0.98087$ below, so
for a map of height $\gamma\ge\beta$ we have $\gamma>5$ and
$D=4/(1+\gamma^2)<0.152$. Put
\[
             I_X=\sum_{x\in X}\arctan(x/\gamma),\qquad X=K,H,L,
\]
using all real entries of that letter with repetitions. Then
$d\pi/2+I_L$ is a continuous argument of $R(i\gamma)$.
The changes in $I_K,I_L$ from the tree coincide modulo $2\pi$
by $P(i\gamma)=R(i\gamma)$ and positivity of the leading
coefficients. They therefore agree as real numbers along
every axis, even in an unreduced limit.

\begin{lemma}\label{lem:prune}
At the preceding height $\beta$, the largest axis angle is
attained immediately before an ear in increasing segment order,
and the smallest immediately after one. For each ear $E$ in the tree and
sign $\epsilon$, use the pruned lists of Section~\ref{st:prune}
with the extra entries at the right neighbor for $+$ and the
left neighbor for $-$. Write these entries in order as
$y^{E,\epsilon}_{X,j}$ and the original entries as $x_{X,j}$.
Then the angle range is at most
$\max_E B_{E,+}+\max_E B_{E,-}$, where
\begin{equation}\label{eq:ear}
 B_{E,\epsilon}=\min_{X=K,L}
 \sum_j\left[
 \max\left(\epsilon\arctan\frac{x_{X,j}}\beta,
           \epsilon\arctan\frac{y_{X,j}^{E,\epsilon}}\beta\right)
           -\epsilon\arctan\frac{x_{X,j}}A\right].
\end{equation}
\end{lemma}

The bound follows from the assertion about extrema by monotonicity
of each position along the cut. An enclosure on the actual axis
can sharpen any one term $B_{E,\epsilon}$. We prove the assertion
by comparing consecutive axes at any intermediate height, then
taking limits.

\step{Transfers at constant height}
On the edge from one slot to the next write $k<z$ for the
critical points in the two gaps. For a left or right end loss
use $k=-1$ or $z=1$ as a formal pole, canceling the corresponding
factor before evaluation. Put
\[
                 J(t)=\frac{1-t^2}{(c-t)(t-k)(t-z)} .
\]
The velocity \eqref{eq:transfer} is now a positive multiple of
$(t^2+\gamma^2)J(t)$. Indeed a stationary end is at $-1$ or $1$
and a moving end removes just that zero. With the log leading
numerator coefficient as parameter the multiple is one, by the
leading term of $-\dot f/f'$ at infinity. Thus the sign of the
angle derivative is the sign of the common sum
\begin{equation}\label{eq:Jsum}
 \sum_{x\in K}J(x)=\sum_{x\in L}J(x)
       =\sum_{x\in H}J(x)+2\Re J(i\gamma).
\end{equation}
To verify equality, expand $J$ into simple fractions. At any
actual pole $u$ the three polynomials $P,R,R-P$ have equal
logarithmic derivatives, since $f'(u)=0$ outside the marks.
For each polynomial $B$, summing $(x-u)^{-1}$ over its roots
gives $-B'(u)/B(u)$.

If $K$ or $L$ is absent between the two slots, that sum is
nonnegative. If all three occur, the slots must face a singleton,
since consecutive interior singletons are impossible. It remains
to handle two adjacent runs $K,L$ in either order, with no $H$
between the slots. Both endpoints are then fixed, so
$c\ge1+\sqrt{1+\gamma^2}$ by the bank comparison in
Section~\ref{st:banks} with rightmost mark $1$.

\step{The real one-points outweigh the nonreal pair}
Average over the gap. Since
\[
 \frac1{(x-k)(x-z)}=\frac1{z-k}\int_k^z\frac{dt}{(x-t)^2}
\]
for all the one-points, a nonpositive sum in \eqref{eq:Jsum}
would remain nonpositive with both poles replaced by some
$t\in(k,z)$. Put
\[
 \lambda=\sum_{x<t}\frac{1+x}{1-x},\qquad
 \mu=\sum_{x>t}\frac{1-x}{1+x}
\]
over the real one-points. For $x<t$ use
$t-x\le(1+t)(1-x)/2$ and reflect for $x>t$. Multiplying by
$c+1$ and moving the conjugate pair to the right gives
\[
 \frac{4\lambda}{(1+t)^2}+\frac{4\mu}{(1-t)^2}
 \le U(t)=
 \frac{2(C+p)(1+p^2)\big(C(1-p^2t^2)+2pt\big)}
      {(1+C^2)(1+p^2 t^2)^2},
 \qquad p=1/\gamma,\quad C=c/\gamma .
\]
Here $C>1+p$ and $0<p<1/5$. H\"older and the modulus
of the conjugate term give
\[
 (\lambda^{1/3}+\mu^{1/3})^3\le U(t)
 \le\frac{2(1+p^2)^{3/2}}{1+p^2t^2}<1.29^3 .
\]
Since $2p/C<1/3$, logarithmic differentiation gives
$|(\log U)'|\le(0.08+1/3)/(0.96-1/3)+0.16<1$.
Thus $(1\pm t)^2 U(t)$ is largest at $\pm1$, respectively,
and
\[
 \lambda\le U(1)\le2\sqrt{1+p^2}<2.04,\qquad
 \mu\le U(-1)=\frac{2C(C-p)}{1+C^2}-D<2-D .
\]

Now split the factors of $H$ at this same $t$. Up to a
monomial and scale the product is
\[
 \prod_{x<t}(1+A_x/u)\prod_{x>t}(1+B_xu)=\sum_j a_j u^j ,
       \qquad \sum A_x=\lambda,\quad\sum B_x=\mu ,
\]
where $A_x,B_x$ are the respective summands above. Set
$S_j=\sum_{i\le j}a_i$, $v=a_1/a_0$, $r=a_1/S_0$.
For $j>0$ we have $j a_{-j}\le\lambda a_{1-j}$ by deleting
a factor. On the other side keep the degree in this estimate,
\[
              (j+1)a_{j+1}\le\mu(1-j/m)a_j\quad(0\le j\le m).
\]
Indeed pad the $B_x$ with zeros to length $m$. For their
elementary symmetric functions $e_i$,
$(i+1)e_{i+1}=\sum_x B_x e_i(B\setminus x)\le
\mu(m-i)e_i/m$ since the two factors are oppositely ordered.
Average over all permutations to see the inequality. In a
term of $a_j$ the $B$ degree is at least $j$, proving the bound.
In particular $S_0\le e^\lambda a_0$ and
$1\le a_0\le\sum_{i\ge0}(\lambda\mu)^i/(i!)^2\le e^{\lambda\mu}$.
By \eqref{eq:prefix}, $a_{j+1}\ge a_j-D S_j$. At $j=0,1,2$
this yields, using also $a_1\ge\mu$,
\begin{align*}
 &\mu\ge v\ge1-De^\lambda,\qquad
 r\ge\max(e^{-\lambda}-D,\ \mu e^{-\lambda(1+\mu)}),\\
 &(1-D-\mu/2)r\le D,\qquad
 \left(1-D-\tfrac\mu3(1-2/m)\right)((1-D)r-D)\le D(1+r).
\end{align*}
If $\lambda\ge1$, then $\mu<0.29^3$, so the first line
forces $\lambda>1.85$ and hence $\mu<0.001$. But the prefix
at $-1$ gives
\[
 \lambda\le a_{-1}\le(1-D)a_0+D\sum_j a_j
       \le0.848e^{0.001\lambda}+0.152e^{\lambda+0.001}.
\]
This is less than $\lambda$ at $1.85$ and $2.04$, hence
between them by convexity. Exponentials here may be bounded
by the series through degree twelve with a geometric tail.

Thus $\lambda<1$, giving $\mu>0.58$ and $\lambda<0.1$.
Now $r>0.9-D$, so the first inequality on the second line
forces $\mu>1.2$. Hence $\lambda<0.012$ and $r>0.96\mu$.
In the last inequality the left side minus the right is
increasing in $r$. At $r=0.96\mu$ it is concave in $\mu$.
At $\mu=1.2$ and $\mu=2-D$ it decreases as either
$D$ or $1-2/m$ increases. Indeed both positive factors
decrease with $D$ and $D\mu$ increases. Use the bounds
\[
 \begin{array}{c|ccc}
   m &10\text{--}14&15\text{--}21&\ge22\\ \hline
   D &0.152&0.134&0.124\\
   1-2/m&6/7&19/21&1
 \end{array}
\]
from the trial trees in Section~\ref{st:trials}. At all six
endpoints the difference exceeds $0.01$, a contradiction.

\step{Removing the two end axes}
Along the left or right end axis use \eqref{eq:velocity} with
$k=-1$ or $1$ and cancel the common factor. The stationary end,
values at $\pm i\gamma$ and growth at infinity still determine it.
Direct differentiation gives
\[
 \frac1\gamma\frac{d}{dr}\arctan(x/\gamma)
 =\frac{c+k-(1+ck)x}{(c-x)(x-k)}
 =\begin{cases}(c-1)/(c-x),& k=-1,\\
              -(c+1)/(c-x),& k=1 .
   \end{cases}
\]
So the first angle is above the tree angle and the last below.
In the ordered sequence only steps across ears can decrease.
The largest angle is therefore attained just before such a step
and the smallest just after one. This proves Lemma~\ref{lem:prune}.

\section{How much can a split gain?}\label{sec:gain}

For a leaf $[a,b]$ with endpoint denominators $q,r$, put
\begin{equation}\label{eq:W}
 \ell=b-a=\frac1{qr},\qquad R=\frac\ell2,\qquad
 o=\frac{a+b}2,\qquad \theta=\frac{\min(q,r)}{q+r},\qquad
 W=\ell^2\theta(1-\theta)=\frac1{qr(q+r)^2}.
\end{equation}
Thus $\theta$ is the relative length of the smaller child.
The next bound also controls the infinite tail of any refinement.

\step{One formula for the outgoing probability}
At a fixed slit tip let $A,B$ be the gains in the probabilities
of $C$ and of the banks. Stop on the old arc
$\zeta=o+Re^{i\phi}$ in the periodic coordinate. Suppose the
old exit density per unit length is at most $M\sin\phi$.
The sum $A+B$ integrates the new probability of reaching
either target against this measure.

Take an interior leaf $[a,b]$, so $a,1-b\ge2\ell$ by
the endpoint denominators. Discard all other bottom disks
after the split. Retain the two children, of lengths
$\ell_1,\ell_2$ from left to right. Write $z_0=a+\ell_1$,
$\vartheta=\pi\ell_1/\ell$ and $L=\pi\ell_1\ell_2/\ell$.
Inversion $v=-1/(\zeta-z_0)$ gives the vertical half-strip
$-1/\ell_2<\Re v<1/\ell_1$, mapped to the upper half-plane
by $-\cos(\vartheta+Lv)$. Normalize at infinity to get
\begin{equation}\label{eq:two-disks}
\begin{aligned}
 g(\zeta)&=z_0-\frac L2\cot\vartheta+
       \frac{L\sin\vartheta}{\cos(\vartheta+Lv)-\cos\vartheta}
         =\zeta+\frac{C_0}{\zeta}+O(|\zeta|^{-2}),\\
 C_0&=L^2(1/6+\cot^2\vartheta/4).
\end{aligned}
\end{equation}
On the old arc,
\[
 a-R\le\Re g\le b+R,\qquad
 \int_0^\pi\sin\phi\,\Im g\,d\phi=\frac{\pi}{2R}(R^2-C_0).
\]
For the integral take the first sine coefficient about $o$,
first at larger radii and then by continuity. For the real
bounds set $J(\zeta)=\zeta+R^2/(\zeta-o)$. Both $g\circ J^{-1}$
and $f=g^{-1}$ are upper half-plane self-maps with expansion
$z+O(1/z)$. Subtracting $z$ leaves a positive Cauchy transform
supported between the endpoint images in the source line, by
the same representation as in \eqref{eq:motion}. For the first
map this gives $g(a)\ge a-R$, $g(b)\le b+R$ on taking exterior
limits. For $X<g(a)$, $\Re f(X+iY)\le f(X)<a$, with the reverse
bound by $b$ for $X>g(b)$. This proves the arc bounds. On the
line $\Re\zeta=0$ continuity from infinity gives $\Re g<g(a)$,
since $\Re f(g(a)+iY)\ge g(a)>0$. Thus $\Re g\le0$ there,
and similarly $\Re g\ge1$ on $\Re\zeta=1$.

In coordinates $g=X+iY$ one must therefore exit the vertical
strip before reaching its base. By $-\cos(\pi g)$ and the Poisson
kernel this has probability
\[
 \frac2\pi\arctan\frac{\sinh\pi Y}{\sin\pi X}
 \le \frac{2Y}{\sin\pi X}
 \le Y\left(\cot\frac{\pi(a-R)}2+\tan\frac{\pi(b+R)}2\right).
\]
The first inequality follows by differentiating in $Y$, the second
by $2/\sin t=\cot(t/2)+\tan(t/2)$.  Multiply by $MR\sin\phi$ and integrate to obtain
\begin{equation}\label{eq:outgoing}
 A+B\le\frac{\pi M}2(R^2-C_0)
        \left(\cot\frac{\pi(a-R)}2+\tan\frac{\pi(b+R)}2\right).
\end{equation}
The factor $R^2-C_0$ is exactly the decrease in half-plane
capacity (Section~\ref{st:flat}). For a coarser estimate,
$C_0\ge (1-\theta)^2R^2$ by keeping only the larger child.
Indeed outside both disks $\Im g$ is bounded above by the
corresponding single-disk height by comparison. Read the
coefficient at infinity on the imaginary axis.

\step{A uniform bound}
\begin{lemma}\label{lem:price}
One split increases $\sigma$ by at most $8W$. Among $m$ splits
there is a terminal split with $W\le\pi^2/(4m^2)$. In particular
the increment of the best balance from $m$ to $m+1$ leaves is at
most $2\pi^2/m^2$.
\end{lemma}
\begin{proof}
The first split is immediate. Otherwise keep the old balanced
tip $-h$ fixed. The balanced gain is at most $2(A+B)/3$
by the two-tip comparison used in \eqref{eq:motion}.

Let $\mathcal G$ be the old Green function with pole zero
in the physical disk, normalized to singularity $-\log|z|$.
On the old arc we claim
\begin{equation}\label{eq:flux}
 \frac{\partial_{\rm in}\mathcal G}{2\pi}\le M\sin\phi,\qquad
 M=\begin{cases}
       \min(1,10e),& e=\min(a,1-b)>0,\\
       \min(1,9\ell),&e=0 .
     \end{cases}
\end{equation}
First $\mathcal G\le\pi y$ by disk comparison, hence
\[
 \mathcal G\le\pi\Im\left(\zeta+\frac{R^2}{\zeta-o}\right)
       =\pi y\left(1-\frac{R^2}{|\zeta-o|^2}\right).
\]
The majorant is nonnegative on the boundary and the positive
part of the difference on large semicircles is $O(|\zeta|^{-1})$.
Taking the inward derivative proves \eqref{eq:flux} with $M=1$.

For the improvement near either end, the bank probability
is at least $2/5$ by the two-leaf value. Even in the slit
unit disk it is only $1-(4/\pi)\arctan\sqrt h$.
Indeed send the tip to zero by a real disk automorphism
and take a square root. From $\sqrt h$ in the right half-disk
the probability of the curved side is $(4/\pi)\Re\arctan z$
evaluated there, by its boundary values. Thus $-\log h/\pi>2/5$.
The vertical slit at zero and the disk on $[1,2]$ therefore give
two further majorants by the same comparison,
\begin{equation}\label{eq:twomaj}
 \pi\Im\sqrt{\zeta^2+(2/5)^2},\qquad
 \pi y\left(1-\frac{1/4}{|\zeta-3/2|^2}\right).
\end{equation}
The square root is asymptotic to $\zeta$. Dividing by $\pi y$,
the first is at most $|x|/\sqrt{(2/5)^2-y^2}$ for $y<2/5$,
by squaring. The second is at most $4((1-x)_++y^2)$ near $1$,
by writing the ratio as $4(d+d^2+y^2)/(1+4d+4d^2+4y^2)$
with $d=1-x$.

For $e>0$ the Farey endpoints give $e\ge2\ell$. If $e\le1/10$,
on $|\zeta-o|=2R$ the distance in $x$ to the nearer end is
at most $7e/4$ and $y\le e/2$. Thus $\mathcal G/(\pi y)\le15e/2$
there. At an end with $\ell\le1/9$ the distances are at most
$3\ell/2$ and $\ell$, giving $27\ell/4$. On this outer semicircle
the first disk majorant equals $3\pi y/4$. Compare in the
intervening half-annulus with that majorant times $4/3$ times
the respective bound. Its derivative gives \eqref{eq:flux}.

For an interior leaf use \eqref{eq:outgoing} with
$R^2-C_0\le R^2\theta(2-\theta)$ and
$\cot x\le1/x$ on $(0,\pi/2)$. This gives
\begin{equation}\label{eq:localprice}
 \frac{\Delta\sigma}{W}\le
 M\frac{2-\theta}{6(1-\theta)}
       \left(\frac1{a-R}+\frac1{1-b-R}\right).
\end{equation}
The prefactor is at most $M/2$. For $e\le1/5$ the parentheses
are at most $4/(3e)+1/(1-7e/4)$, and otherwise at most $8/(3e)$.
Together with the cap $M\le1$ this gives the claimed eight.

At an end, write $\ell=1/r$, reflecting horizontally if needed.
The larger child has length $1/(r+1)$ and shares the endpoint.
Retain just this child. Inversion by $1/\bar\zeta$ puts the old arc and this child on
the lines with abscissas $r,r+1$. To reach a vertical side
one must hit abscissa one before $r+1$, of probability at most
$1/r$ from the old arc. Thus
\begin{equation}\label{eq:endprice}
 \Delta\sigma/W\le (2/3)\min(1/\ell,9)(1+\ell)^2\le200/27.
\end{equation}

Finally the area of $qr(q+r)^2\le X$ in the positive quadrant is
$\pi\sqrt X/2$, by substituting $q=vr$ and integrating
$1/(2\sqrt v(1+v))$. Each positive integer pair contributes
a disjoint unit square to its lower left, up to boundaries.
A coprime pair determines its interval uniquely by repeated
subtraction. The smallest $W$ among $m$ splits is therefore at
most $\pi^2/(4m^2)$, and it is terminal by strict decrease
under descent. Removing it in a winning tree proves the last
assertion.
\end{proof}

\step{The weight of a shift of the slit}\label{st:tip}
There is a useful exact differential version of the two-tip
comparison. In the half-plane normalization of Section~\ref{sec:even}
at any tip, balanced or otherwise, let $c$ be the preimage of
the tip. For a shortening with upper gain $u$ and bank loss $v$,
\begin{equation}\label{eq:tipweight}
                 \lim\frac{v}{u+v}=\frac{c+1}{2c}
\end{equation}
as the shortening tends to zero. Stop on the exposed segment.
Integrate on it the new probabilities of reaching $C$ and of
avoiding the banks, against the same old exit measure, to get
$u,v$ respectively. Both vanish on the slit and extend by odd
harmonic reflection in the opened square-root coordinate near the
new tip. Their linear terms along the radius tend, up to a common
conformal factor, to
\[
                       \frac1{\pi(c+1)},\qquad \frac1{\pi(c-1)} .
\]
These are the inward derivatives of the Poisson integrals of
$(-\infty,-1)$ and $(-\infty,1)$ at $c$. The expansions are
uniform by interior derivative estimates in a fixed reflected
disk, since the probabilities converge away from the tip by
stopping at the longer slit. Integrating proves \eqref{eq:tipweight}.
The same proof applies with a circular lower boundary.

Suppose henceforth $qr\ge50$ and the new balance is at least
$0.446$. By Lemma~\ref{lem:price} the old one exceeds $0.445$.
During rebalancing in the new domain both probabilities are at
least $0.445$. If zero corresponds to $x-iy$, then
$(1\pm x)/y\le\cot(0.445\pi)<0.175$, whence $y>5.7$.
The bank comparison gives
$c\ge1+\sqrt{(1-x)^2+y^2}>6.7$ by the half-angle formula.
In \eqref{eq:tipweight} the fraction is between $1/2$ and $0.58$.
Use total variation $u+v$ as parameter and apply the mean value
theorem. The entire change satisfies the same bounds, so
\begin{equation}\label{eq:58}
                           \Delta\sigma\le0.58(A+B).
\end{equation}
Here and below $A,B$ denote the two gains at the old fixed tip.

\step{Comparison with a larger slit domain}\label{st:comparison}
For a sharper bound in \eqref{eq:58} we require control of
the incoming flux on a small arc. Put $h_0=3/25$ and
$\kappa_0=(1+h_0)/(1-h_0)=14/11$. Map the unit disk with
slit ending at $-h_0$ to the upper half-plane by
\[
 \xi=\sqrt{\frac{z+h_0}{1+h_0z}},\qquad Z=i(1/\xi-\xi),
                         \qquad\Re\xi>0 .
\]
The lower and upper semicircles go to $[-2,0]$ and $[0,2]$.
The arc $C$ stays outside $|Z-1|<1$. Indeed
$4/Z^2=1+\kappa_0^2\tan^2(\pi\zeta/2)$. On $C$ write
$\zeta=-x+iy$, $y^2=x(1-x)$ and set
$u=\sin\pi x$, $v=\sinh\pi y$, $w=\cos\pi x+\cosh\pi y$.
Then $\tan(\pi\zeta/2)=(-u+iv)/w$. Squaring shows that
$\Re(2/Z)\le1$ follows from
$\kappa_0^2u^2v^2\le(v^2-u^2)w^2$.
For $t=\min(x,1-x)$ one has $w\ge\pi^2t/2$, by expanding
$\cosh(\pi y)-\cos(\pi t)$ and using $y\ge t$. Also
$u\le\pi t$ and $u^2/v^2\le1/3$, the latter from $t^2/y^2$
if $t\le1/4$ and from $\sinh(\pi\sqrt3/4)>\sqrt3$ otherwise.
Now $\pi^2/6>\kappa_0^2$ suffices.

Replace the obstruction bounded by $C$ by this half-disk and
drop the lower obstructions. The enlarged domain maps to the
upper half-plane by $Q=Z+1/(Z-1)$. With
\[
 B_0=(1-h_0)/\sqrt{h_0},\qquad U=(1+B_0^2)^{-1},\qquad V=B_0(1-U),
\]
the starting point goes to $-U+iV$ and the banks to the two
rays outside $[-7/3,3]$. Their total probability is
\[
 1-\frac1\pi\left(\arctan\frac{3+U}V+
                \arctan\frac{7/3-U}V\right)<0.44481 ,
\]
using $\arctan x=\pi/4+\arctan((x-1)/(x+1))$ and the alternating
series through degree eleven. The old balanced bank probability
is larger, so $h<h_0$ and $-\log h/\pi>0.67$. In particular
\[
 \mathcal G\le \mathcal G_*=\log\left|\frac{Q+U+iV}{Q+U-iV}\right|.
\]

\step{Interior leaves at high balance}\label{st:highprice}
In $0<\Re\zeta<1$ use the branch positive on the base in
\[
 Z=\frac{-2\cos(\pi\zeta/2)}
 {\sqrt{1+(\kappa_0^2-1)\sin^2(\pi\zeta/2)}},\qquad
 P_*=\frac{2V Q'}{\pi((Q+U)^2+V^2)} .
\]
Here $(\partial_x,\partial_y)\mathcal G_*=\pi(\Im P_*,\Re P_*)$.
For $a>0,b<1$ put $T_0=\min(o,1-o)\ge5R$, $p=P_*(o)$, and take
$D_1\ge\sup_{|\zeta-o|\le R}|P_*'|$. In \eqref{eq:flux} we may use
\[
 \eta=\frac{R^2(p+RD_1)}{T_0^2-R^2},\qquad M=p+2RD_1+\eta .
\]
Indeed in the half-annulus of radii $R,T_0$ compare with
\[
 \mathcal G_*(\zeta)-\mathcal G_*\left(o+\frac{R^2}{\bar\zeta-o}\right)
           +\pi\eta y\left(1-\frac{R^2}{|\zeta-o|^2}\right).
\]
This harmonic function vanishes on the inner and flat boundaries.
On the outer one it dominates $\mathcal G_*$ by vertical integration
at the inverted point. Thus it is nonnegative and dominates
$\mathcal G$ even with other obstacles present. At the inner arc
its inward derivative is twice the radial derivative of
$\mathcal G_*$ plus $2\pi\eta\sin\phi$. Use
$|\Im P_*|\le D_1 y$ and $\Re P_*\le p+RD_1$ to get the bound.

Use this $M$ in \eqref{eq:outgoing}. With \eqref{eq:58}
we have proved
\begin{equation}\label{eq:sharpprice}
 \Delta\sigma\le\frac{29}{50}\frac{\pi M}{2}(R^2-C_0)
       \left(\cot\frac{\pi(a-R)}2+\tan\frac{\pi(b+R)}2\right).
\end{equation}

\step{End leaves at high balance}
At either end write $\ell=1/r$, $r\ge50$. The outgoing probability
is at most $1/r$ as in Lemma~\ref{lem:price}. To bound the
incoming mass, put $\chi=\zeta$ on the left and
$\chi=(1-\bar\zeta)/(2-\bar\zeta)$ on the right.
In $u+iv=1/\bar\chi$ the old arc lies on $u=L$, where
$L=r$ on the left and $L=r+1$ on the right. For $|u+iv|\ge8$
the domain side near the arc lies in $0<u<L$, $v>0$.
The side $u=0$ comes from the slit or the neighboring upper arc.
By \eqref{eq:twomaj},
\[
 \mathcal G\le\pi c\frac{uv}{|u+iv|^4},\qquad
          c=1.55\ \text{on the left},\quad 4.13\ \text{on the right}.
\]
Indeed on the left the slit height $0.67$ gives the coefficient
$(0.67^2-1/64)^{-1/2}$. On the right substitution gives
$4/|1-\chi^2|^2$. Use the positive harmonic function
\[
 V_0=\frac{\pi^2}{4L^2}
 \frac{\sin(\pi u/L)\sinh(\pi v/L)}
      {(\cosh(\pi v/L)-\cos(\pi u/L))^2},
\]
a multiple of the negative vertical derivative of the strip
Poisson kernel at zero. On the circle of radius eight,
$V_0\ge0.90uv/|u+iv|^4$, since for $0\le t\le0.503$,
$\sin t\ge0.957t$, $\sinh t\ge t$, $\cosh t-1\le0.511t^2$.
Hence $\mathcal G\le\pi cV_0/0.90$ by the maximum principle.
The integral of the inward derivative of $V_0$ along $u=L$ is
$\pi^2/(8L^2)$ by substituting $\cosh(\pi v/L)$. Multiply by
$c/(2\cdot0.90)$ for the old exit mass and then by $0.58/r$.
Since $W=1/(r(r+1)^2)$ we conclude
\begin{equation}\label{eq:sharpend}
           \Delta\sigma<0.8W\quad(a=0),\qquad
           \Delta\sigma<2W\quad(b=1).
\end{equation}

\section{Certifying a polynomial solution}\label{sec:boxes}

The remaining comparisons are finite. Here are the equations,
error tests and input conventions. All terminating decimals in
the tests are rational. Centers serve only to propose boxes.
For a square residual $F$ and a proposed inverse $B$, the tests
\begin{equation}\label{eq:box}
 \sup_{\|x-x_0\|\le r}\|I-BDF(x)\|\le q<1,\qquad
             \|BF(x_0)\|\le(1-q)r
\end{equation}
make $x\mapsto x-BF(x)$ a contraction of the closed box into
itself. The first inequality forces $B$ invertible, so a fixed
point is a zero. We always check order, multiplicities, degree
sums and signs separately. Unless specified, norms are maximum
norms and induced row sums.

\step{A rational test for small trees}\label{st:smallbox}
Use the variable $u$ from \eqref{eq:factors}. Write $K=kK_0$
with $K_0$ monic and set
\[
 D=L(1)/H(1),\qquad k=H(0)/K_0(0),\qquad
 (P_0,P_1,P_2)=((u-1)K,((u-1)^2+Du)H,-L).
\]
Number $K,H,L$ cyclically as $0,1,2$. At an interior parameter
$A_i$ of color $a$ define
\[
  R_i=-P_{a+1}(-A_i)/P_{a-1}(-A_i),\qquad F_i=\log R_i .
\]
When every $F_i=0$, the sum of the three polynomials vanishes at
all $m-1$ interior arguments and at $0,1$. Its degree is at most
$m$, so it vanishes identically, with $D=4(1-\delta^2)$.

We test all trees with $2\le m\le10$ and the specified trials
through $m=22$. Use relative changes $x_j$ in gaps
$g_j=A_j-A_{j+1}$, $A_m=0$,
so the displaced position is $\sum_{j\ge i}g_j(1+x_j)$.
At the proposed center verify
\[
 0<D<0.39,\qquad \max|R_i-1|\le10^{-22},\qquad
 \|(\lfloor S J\rfloor/S)^{-1}\|<1900,\qquad
 S=10^{29},\quad J=DF(0).
\]
All are rational tests since $dF_i=dR_i/R_i$. The perturbation
in $J$ is at most $22/S$, so $\|J^{-1}\|<2000$.

On the ball $r=10^{-14}$, the logarithm of any factor magnitude
$A_i,1+A_i,|A_i-A_j|$ has absolute first and second derivative
sums below $1.01$ each. Indeed the affine coefficients after
choosing the sign are nonnegative and sum to at most the constant
term. In $\log D$ there are at most $2m$ such factors with
multiplicity. Thus $D<0.4$ with variation below $100r$.
For $U=DA_i/(1+A_i)^2<0.1$ both derivative sums for $\log U$
are below $48$. Those of second order for $\log(1-U)$ are
bounded by $48^2 U/(1-U)^2+48U/(1-U)<290$.
The quadratic logarithm is $2\log(1+A_i)+\log(1-U)$.
All other terms together use at most $5m$ factors, including
$\log k$. Hence $410$ bounds the second derivative sum of
each row. The step at zero has norm below $2.1\cdot10^{-19}$
and $2000\cdot410r<1/2$. This proves \eqref{eq:box}, giving
absolute error below $10^{-12}$ in $D$.

Here is a rational recurrence for the centers, with all floors
toward $-\infty$. Work in increasing leaf count on the grid
$10^{-40}$. Start at $8/5$ for two leaves. Otherwise remove the
interior ear with largest sum of neighboring uncorrected counts,
taking the leftmost tie. Insert in that smaller tree's final
center the average of the two neighbors, or $3/2$ times the
first entry on the far left, $2/3$ times the last on the far
right. Round down. Until the tests pass, solve
\[
 \lfloor SJ\rfloor\,h=
 \left(\left\lfloor-2S\frac{R_i-1}{R_i+1}\right\rfloor\right)_i ,
 \qquad g_j\longleftarrow
    g_j\left(1+\frac{h_j}{\max(1,2\|h\|)}\right)
\]
and round each new gap down to the grid. Recover positions by
suffix sums. The centers used in Section~\ref{st:trials}
all pass within 64 updates.

\step{Axes and edge samples}\label{st:axisbox}
Return to the segment coordinate. Write $K_0,H_0,L_0$ for the
monic products of the repeated real marks of the respective
letters. Use as residual the $d$ coefficients below the canceled
leading term of
\begin{equation}\label{eq:polyres}
                L_0-pK_0-(t^2+T)H_0,\qquad T=\alpha^2 .
\end{equation}
On a tree vary the interior positions, $p$ and $T$. On an axis
fix $T=\beta^2$ from the preceding winning tree and free one
more position by splitting a group or moving one end. On an
edge split two groups and fix one of the targets. Each system
is square. A full-degree solution at the cutoff supplies the
limiting axis or edge sample by the upward continuation in
Lemma~\ref{lem:axes} and \eqref{eq:paired}.

For $d\le11$ use the grid $1/E$, $E=10^{80}$. Require all gaps
and all freed end distances above $10^{-20}$, $1/2<p<20$,
$16+10^{-20}<T<27-10^{-20}$, residual at most $10^{-67}$
and inverse norm below $10^6$ for $\lfloor E J\rfloor/E$.
Verify the inverse by multiplication. The true inverse norm is
below $2\cdot10^6$. On the unit box the second partials in any
row have absolute sum below $13^2(1+21+29)3^{12}<10^{12}$.
Indeed each linear factor has coefficient sum norm at most
three and the two derivatives can be assigned to an ordered
pair of factors. Thus \eqref{eq:box} applies to a tree at
radius $10^{-55}$. For an axis or edge the unknown true $T$
adds at most $3^{10}10^{-55}$ to the residual. At radius
$10^{-40}$ the initial displacement is below $10^{-43}$ and
the derivative norm below $10^{-20}$ with the central inverse.

For reproducibility, start with $t=(A_i-1)/(A_i+1)$ and
$T=4/D-1$, $p=\sum_H t_i-\sum_L t_i$ with repetitions. Solve
$\lfloor EJ\rfloor h=\lfloor E F\rfloor$ and round $z-h$
down to the grid, where $z$ is the vector of variables.
For a split duplicate the old position and move one copy toward
a neighbor by a fraction $1/2,1/4,1/8,1/16,1/32,1/10$ or
$3/4$, trying either direction consistent with fixed ends.
One may also start with $1/3$ and shorten each update to lose
at most $70\%$ of any gap. For an edge, duplicate the unsplit
group on each bounding axis and interpolate the two lists
linearly to the prescribed coordinate. Hold that coordinate fixed.
Accept only the residual and inverse tests, or an exact deletion
as in Section~\ref{st:prune}.

\step{Logarithmic equations for larger lists}\label{st:logbox}
In increasing partition order write $x_1=1>\cdots>x_d=-1$
on a tree. Denote color and multiplicity by $c_i,m_i$. These
can also be read from the fractions. The three column parities
$(0,1),(1,0),(1,1)$ give $K,H,L$ by addition modulo two.
At an interior vertex the sum of the neighboring denominators
divided by its own is its count. This ratio starts at one,
increasing by one at each new incident triangle. At the two
ends use the neighboring denominator and that denominator plus
one, respectively. Put
\begin{equation}\label{eq:logres}
 A_0=e^lK_0,\qquad A_1=(t^2+T)H_0,\qquad A_2=-L_0,\qquad
 F_i=\log\left|\frac{A_{c_i+1}(x_i)}{A_{c_i-1}(x_i)}\right|.
\end{equation}
The two terms in each quotient must have opposite signs.
Vanishing at $d$ distinct positions then proves the identity by
degree. On an ordinary axis use the $d+1$ distinct marks and
omit one equation, holding $T$ in its certified interval.

For the comparisons with $10\le m\le42$ use maximum-norm radius
$r=2^{-120}$ for trees and $2^{-72}$ for axes. With $g$ the
least center gap, verify $g>4r$, $T>9+r$ and
\[
           \|J^{-1}F\|<r/4,\qquad
           64dr\|J^{-1}\|<g^2/2 .
\]
Here $J$ is the square Jacobian at the center. The second
partial sum of a log gap is at most $16/g^2$, with fewer than
$3d$ factors per row. The term $\log(T+x_i^2)$ adds less than
one, proving contraction. Ball arithmetic at 192 bits encloses
the tests, uniformly in the fixed parameter when applicable.

\step{Large trees using two columns}\label{st:two-columns}
The following test takes a quadratic number of operations.
Use it for $d\le16384$. The degrees of $K_0,H_0,L_0$ give
$\sum_i m_i=(d-1)+(d-2)+d=3d-3$.
Temporarily differentiate \eqref{eq:logres} in all positions.
Set $\epsilon_{ab}=1,-1,0$ for $b=a+1,a-1,a$ modulo three,
$a_i=\epsilon_{c_i,0}$, $b_i=\epsilon_{c_i,1}$,
$D=\operatorname{diag}(m_i)$, $X=\operatorname{diag}(x_i)$.
Then
\[
 J_{ij}=-\frac{\epsilon_{c_i,c_j}m_j}{x_i-x_j}\quad(i\ne j),
 \qquad J_{ii}=-\sum_{j\ne i}J_{ij}+\frac{2b_i x_i}{T+x_i^2}.
\]
The parameter columns are $a,f$ with $f_i=b_i/(T+x_i^2)$.
The matrix $DJ$ is symmetric. Entrywise subtraction and summation
using the three degrees give
\[
       [X,J]=(ba^t-ab^t)D,\qquad Jx=-a-2T f .
\]
Take two proposed columns $U,V$, typically by solving against
$a,b$. Put $B=RD$ where
$R_{ij}=(U_iV_j-V_iU_j)/(x_i-x_j)$ for $i\ne j$. Choose
$R_{ii}$ to enforce $(Ba)_i=U_i$ when $a_i\ne0$, $(Bb)_i=V_i$
otherwise. The following are the tests, with
$r=2^{-45}$ and $\varepsilon=2^{-58}$.
\begin{enumerate}[label=(\roman*)]
\item $g>2^{-35}$, $9+2^{-30}<T<60$, $U_1,U_d>1$, and all
entries of $U,V,R$ have modulus below six.
\item Consecutive divided differences in $x$ have modulus below
three for $U$ and below $100$ in every column of $R$, including
both neighbors of each diagonal.
\item $JU-a,JV-b,Ba-U,Bb-V$ have norm below $\varepsilon$ and
$\|F\|<r/(4000d)$.
\end{enumerate}
Let $E=JB-I$. Symmetry of $DRD$ gives the commutator
\[
 [X,E]=\big[(JU-a)V^t-(JV-b)U^t-a(Bb-V)^t+b(Ba-U)^t\big]D .
\]
Thus $|E_{ij}|\le14\varepsilon m_j/g$ off the diagonal. Their
row sums are at most $42d\varepsilon/g$. Also
$\|Ea\|,\|Eb\|\le(6d/g+2)\varepsilon$ from the bound on $J$.
At each index one of $a_i,b_i$ has modulus one, so each diagonal
entry costs at most this bound plus the off-diagonal sum.
Use the weighted norm $|y|_m=\sum_i m_i|y_i|$ for right
sides. The same off-diagonal bound gives weighted column
sums at most $42d\varepsilon/g$, so
$\|E\|_{m\to m}\le(90d/g+2)\varepsilon$.

To restore the fixed ends take $|y|_m\le1$ and put
\[
 \begin{aligned}
 z&=By,\qquad q=-\frac{z_1+z_d}{U_1+U_d},\qquad
 p=\frac{U_1 z_d-U_d z_1}{U_1+U_d},\\
 \Delta x&=z+px+qU,\qquad \Delta l=p-q,\qquad \Delta T=2Tp .
 \end{aligned}
\]
Both end variations vanish. By $Jx=-a-2Tf$ the constrained
derivative returns $y+Ey+q(JU-a)$. Since
$\|z\|_\infty,|p|,|q|\le6$, the error in $|\cdot|_m$ is at
most $(90d/g+2+18d)\varepsilon<1/2$. Measure steps by
\begin{equation}\label{eq:stepnorm}
 \max\left\{\max_{i<d}\frac{|\Delta x_i-\Delta x_{i+1}|}{x_i-x_{i+1}},
                    |\Delta l|,\ |\Delta T|/T\right\}.
\end{equation}
The slopes of $z$ are bounded by $100$, so the step norm is
at most $100+6+6\cdot3=124$, with relative $T$ step at most
$12$. The Neumann series on right sides gives inverse bounds
$248$ and $24$, respectively.

A unit step changes any gap by at most its size by telescoping,
and each position by at most its distance to the nearer end.
Within radius $1/4$ the second derivative of a log gap on two
unit steps is thus at most $16/9$ in modulus. For
$\log(T+x_i^2)$ use $2/(3T/4)+(T+2)^2/(3T/4)^2<4$.
This gives $32d$ per row and $96d^2$ in the weighted norm.
The contraction factor on radius $r$ is at most
$248\cdot96d^2 r<0.182$. With $D_0=|F|_m<3r/4000$ at the
center, the initial step is at most $248 D_0<r/4$.
This proves \eqref{eq:box}. For the actual displacement of norm
$s\le r$, Taylor's formula at the center bounds the nonlinear
remainder by $96d^2rs$ in $|\cdot|_m$. Thus
$s\le248(D_0+96d^2rs)$ and the sharper bound for height gives
\[
       |\Delta T|/T\le24(D_0+96d^2rs)
                    \le24D_0/(1-0.182)\le32D_0 .
\]

\step{Precision and independent checks}\label{st:intcheck}
The large-list tests use outward balls at 128 bits and, for the
inner sums, the following equivalent integer bounds. To propose
centers one can start at $x=(1,1/4,-1)$, $T=9.5$, then interpolate
the positions of the previous tree at the new fractions. Initialize
$e^l$ by $\max(2,\sum_H x_i-\sum_L x_i)$. Solve $J$ against
$a,b,-F$ for $U,V,z$, and use the end correction above, shortening
steps so no gap loses more than $60\%$ and $T$ no more than $40\%$.
Increase precision as the residual decreases. All tests start
anew from the dyadic centers. They may instead be performed
directly with interval arithmetic at higher precision.

Here are details for generating the proposals. For a new interior
mark between two old interior marks try their average. Next to
$1$ use $A=(1+x)/(1-x)$ on the old interior list in decreasing
order and insert $\rho A_1$ first, trying
$\rho=1.5,1.08,1.15,1.03,1.01,2,1.25,1.02$. When $A_1\ge8$,
also try the following stretched list. With
$Y=(A_1,A_1,A_2,\ldots,A_{d-2})$ and
$Z=(A_1,\ldots,A_{d-2},A_{d-2})$ for $d$ old marks, take
\[
      \max\left(Y_i,\ Z_i+
                \frac{\max(0,10Z_i-A_1)}{9\sqrt{A_1}}\right)
\]
and transform back. At $-1$ reverse the list and negate the
positions before and after this rule. A tree of the same size as
a solved prefix can start by piecewise linear interpolation in
the fractions. For a pruning simply remove the deleted position.

For an ordinary axis duplicate the mark to be split, moving one
copy toward the next distinct mark on its side by $0.5,0.2,0.1,
0.75,0.05,0.01,0.9$ or $0.002$ times that gap. Keep both
anchors fixed. Try omitting the equation at either new position
or at the first mark. The remaining $d$ equations suffice
because the residual polynomial has degree at most $d-1$.
Use the square Jacobian of those equations with $T$ fixed.
For every variant, a failed proposal gives no information.
Only a box passing all tests enters a comparison.

For clarity we give the error budget of the integer implementation.
The entries of $x,U,V$ are in units $2^{-122}$. Check ends,
gaps, signs, all three degree sums, the bounds on these columns
and the slopes of $U$ by integer comparison. For $j<i$ put $G_0=2^{122}(x_j-x_i)$,
so $2^{87}<G_0\le2^{123}$. Normalize $D=2^sG_0$ to
$[2^{127},2^{128})$, $4\le s\le40$. With
$H(a,b)=\lfloor ab/2^{128}\rfloor$ choose $0<w<2^{127}$ passing
$|H(D,w)-2^{125}|<2^{26}$. Thus $Dw=2^{253}(1+\eta)$,
$|\eta|<2^{-98}$, and
\[
 C(a)=\lfloor H(a,w)/2^{40-s}\rfloor
     =\lfloor 2^{85}(a/G_0)(1+\eta)\rfloor .
\]
For differences of $U,V$ in integer units take $2^{-85}C(a)$.
Require modulus below $512$. The error is below
$2^{-85}+513\cdot2^{-98}<2^{-84}$. For $R_{ij}$ take
$a=H(2^{122}U_j,2^{122}V_i)-H(2^{122}U_i,2^{122}V_j)$.
The determinant error in $2^{-116}a$ is below $2^{-116}$
by subtracting the two fractional parts. Use $2^{-79}C(a)$
of modulus below six. The total error is at most
$2^{-79}+7\cdot2^{-98}+2^{-116+35}<2^{-78}$.
Thus allow two units of $2^{-79}$ per entry, four per difference,
rounding the gap down before the slope test. Since $\sum m_i<2^{16}$,
allow $2^{-68}$ in off-diagonal difference sums for $JU,JV$ and
$2^{-62}$ in off-diagonal sums for $Ba,Bb$. Form the diagonals,
both generator residuals and the two adjacent slope tests with
these errors included.

For the products in \eqref{eq:logres} normalize positive mantissas
to $[1/2,1)$ in units $2^{-128}$. Each multiplication by the
high product $H$ loses relatively less than $2^{-126}$ since
the raw product is at least $2^{254}$. Its logarithmic error is
below $2^{-125}$. Count powers with full multiplicity, so the
expanded product uses fewer than $2^{16}$ multiplications.
An allowance $2^{-107}$ covers the resulting error below
$2^{-109}$. Include the quadratic term and $l$ by ball arithmetic.

These tests use only floors and exact operations on bounded
integers. For instance with $B=2^{64}$ and unsigned words
$a=pB+x,b=qB+y$, put $M=xq+\lfloor xy/B\rfloor$,
$N=yp+(M\bmod B)$. Both are below $B^2$ and
$H=pq+\lfloor M/B\rfloor+\lfloor N/B\rfloor$.
For each negative input subtract the other unsigned word modulo
$2^{128}$ from the high half. Interpreting the result as signed
gives the required floor by expansion. The coordinate differences
are below $2^{126}$ and determinant differences below
$72\cdot2^{116}$. Before testing, quotient shifts are nonnegative
and $w<2^{127}$. Afterwards the sums are bounded by
$512\cdot2^{85+16}$ and $6\cdot2^{79+16}$ respectively.
Product exponents have modulus below $128(1+\sum m_i)<2^{24}$.
This accounts also for signed range in the accumulated terms.

\section{Excluding the extra odd degree}\label{sec:cert}

\begin{theorem}[Finite comparisons]\label{th:finite}
For $m\ge4$ no family \eqref{eq:pencil} at height
$\alpha\ge\beta$ has degree $m+2$ at every interior parameter.
For $1\le m\le4096$ the winning $m$-leaf tree is unique.
For every $m\ge4096$ every winner contains the same specified
$3990$ splits.
\end{theorem}

We first prove the assertion on odd orders. The lists $S,H,E,X$
used in the computations are specified in Appendix~\ref{sec:input}.
They are orders of insertion for upper bounds. Only where we make
a separate comparison may we conclude that a prefix wins.

\step{The first ten even thresholds}\label{st:trials}
For each leaf count enumerate trees by increasing left leaf
count, then by the left and right subtree recursively in that
order. Number each list from zero. In Section~\ref{st:smallbox}
record $F=\lfloor10^{14}D\rfloor$ at the center. The true scaled
value lies between $F-100$ and $F+101$. The results below give
the index $i$ of the smallest entry and the number of trees
strictly above the preceding winning height when needed. The
next entry exceeds the minimum by more than $201$ in every
nonsingleton list. The last column will be used immediately.
\begin{center}
\small
\begin{tabular}{@{}rrrcrr@{}}
\toprule
Leaves $M$ & Trees & $i$ & Minimum $F$ & Above & $10^4$ times length bound\\
\midrule
2&1&0&38196601125010& &\\
3&2&0&29072464056307& &\\
4&5&2&23416236406324& &\\
5&14&5&20140446767592&4&9732\\
6&42&21&18599140981543&5&9409\\
7&132&61&17106079114746&10&9444\\
8&429&188&16280126580557&7&9607\\
9&1430&701&15656110329476&12&9681\\
10&4862&2291&15155479237576&14&9267\\
\bottomrule
\end{tabular}
\end{center}
This checks $6917$ trees, proves the claim in Figure~\ref{fig:polygon}
and gives $\dn{20}>0.98087$. The one-leaf case was explicit.
For $M=5,\ldots,10$ every entry differs from the preceding minimum
by more than $201$, so the strict comparison also identifies all
trees to be tested at $m=M-1$.

For the angle bound of Section~\ref{sec:angles} we only need
trial values. At $10,15,22$ leaves the first $9,14,21$ splits
of $S$ give respectively
\[
          \lfloor10^{14}D\rfloor
          =15155479237576,\quad13325403120059,\quad12362577158944
\]
at the rational centers. Use the same test, inserting the
splits of $S$ in order in place of undoing ear removals.
These bounds require no assertion of optimality.

\step{Odd orders nine through nineteen}
For each of these $52$ trees use $X=L$ in \eqref{eq:sweep}
except for the following $(M,i)$, where we use $K$,
\[
 (5,5),(5,8),(5,6),(7,74),(7,63),(7,62),
 (8,193),(8,190),(9,780),(10,2296).
\]
Number runs $0,\ldots,M$ in decreasing $t$ order. For sign
$\epsilon$, if the requested run is the last in increasing
$\epsilon t$, use one. For any other run $q$ choose $k=q$
if $j_q>1$ and $k=q+\epsilon$ otherwise. For $+$ separate
the first copy of $k$ in the numbered order and read the first
of $q$. For $-$ separate the last and read the last. This is
precisely the designated gap rule of Section~\ref{sec:separation}.
Evaluate the axis by Section~\ref{st:axisbox}, using the ear
limit if deletion recovers the preceding winner.

Add the individual bounds in both directions, except for the
pairs in this table. For them use \eqref{eq:paired}, fixing the
original coordinate $t_q=v/1000$ at the indicated values.
\begin{center}
\small
\begin{tabular}{@{}rrrrcl@{}}
\toprule
$M$ & $i$ & $q$ & Second run & $\epsilon$ & $v$ in order\\
\midrule
5&5&0&3&$-$&$960,920,\ldots,440$ in steps of $-40$\\
7&61&7&2&$+$&$-640,-440$\\
9&617&4&9&$+$&$-70$\\
10&2305&1&3&$+$&$855,890,920$\\
10&2305&5&10&$+$&$-85,5,100$\\
10&2305&3&5&$-$&$601,548$\\
\bottomrule
\end{tabular}
\end{center}
For instance, at $(7,61)$ the upper bounds for runs $7,2$ are
$-0.349,0.999$, and the two samples give second coordinates
below $0.775,0.664$. The maximum of
$-0.640+0.999,-0.440+0.775,-0.349+0.664$ is $0.359$.
The lower bounds $-1,0.413$ give a total of at most $0.946$. In all, $143$ ordinary
axes, $51$ deletion limits and $25$ edge samples give the last
column above, rounding the largest sum of centers up. An allowance
of $10^{-32}$ covers all position errors since each is below
$10^{-40}$ and fewer than $100$ terms occur. Thus
$U_X^++U_X^-\le0.9732+10^{-32}<47/48$, a contradiction.

\step{Odd orders 21 through 85}
For $10\le m\le42$ use list $S$ of length $194$. Write
$\mathcal P_i$ for its first $i$ splits. Its first nine give
the winning index $2291$ above. Inductively let $\beta$ be
the height of $\mathcal P_{m-1}$, with
$G_0=\log(\beta/\sqrt3)$. Enclose every prefix score $g$ by
Section~\ref{st:logbox} and round out to the $10^{-18}$ grid,
using zero for the empty prefix. Charge each split the upper
endpoint minus the preceding lower endpoint. For any unlisted
split on $[a,b]$, with notation \eqref{eq:W}, use
\[
 \pi(\beta+1/\beta)\,W
 \begin{cases}
 \min\{8,\tfrac12((a-R)^{-1}+(1-b-R)^{-1})\},&a>0,\ b<1,\\
 8,&\text{otherwise}.
 \end{cases}
\]
Round the factor $\pi(\beta+1/\beta)$ and then the result up
to that grid. Every tree reaching $\beta$ must have total charge
at least $G_0$. Indeed use \eqref{eq:charges} on its listed
part first. Add unlisted splits in parent-first order only until
the first crossing, using \eqref{eq:localprice} and
$dg/d\sigma=\pi(\alpha+1/\alpha)\le\pi(\beta+1/\beta)$ up
to the cutoff, including just the needed part of the final gain.

Subtract the smallest of the first $m-1$ charges, say $p$,
from every charge. At each node let $I$ bound the best adjusted
sum using only listed splits, and $O$ the best sum using at least
one outside. If the node is listed with adjusted charge $a_0$,
combine its two children by
\begin{equation}\label{eq:outside}
 I=\max(0,a_0+I_1+I_2),\qquad
 O=a_0+\max(I_1+O_2,O_1+I_2,O_1+O_2).
\end{equation}
An unlisted node has $I=0$ and
$O=a_0+\max(I_1,O_1)+\max(I_2,O_2)$.
These follow by requiring the parent for either child. Stop on
an unlisted branch when the global charge with multiplier eight
drops below $p$. Use this upper charge rounded up minus $p$
for $O$, since all later adjusted charges can be taken nonpositive.
At the root $O<G_0-mp$ throughout, with minimum slack at least
$1625872671424$ grid units using the lower endpoint of $G_0$.

Sort the listed charges in decreasing order and select indices
in increasing order in that list. If the next $k$ largest available
charges cannot meet the residual target with $k$ slots left,
discard the branch. At $k=0$ check the sum and all parent
conditions. This retains $15\,816$ sets. Enclose each by
\eqref{eq:logres}. At each $m$ the prefix of length $m$
strictly beats every other survivor and each height separates
from $\beta$. This both proves the next even comparison and
gives the next exact cutoff.

For the $7077$ trees above $\beta$ use \eqref{eq:ear}. As long
as the two largest directional bounds sum to at least $\theta(A)$,
replace a maximizing bound by its direct axis enclosure when
available, trying $+$ first, and repeat. Only a successful
contraction may replace a pruning bound. The check uses $40\,035$
distinct prunings counted separately by size and $146$ additional
axes. The largest upper ratio to $\theta(A)$ rounded up to four
places is $0.9993$, attained in the size-$16$ comparison.
Thus \eqref{eq:sector} excludes the whole range.

\step{A finite list for all remaining odd orders}\label{st:universe}
For $m\ge43$, every terminal split of a candidate must gain more
than $\lambda_m=1/(260(m+2))$ in log height by \eqref{eq:gap},
since its deletion leaves height at most $\beta$. We first show
that the candidate belongs to a fixed finite list.

Use list $H$ with $N=2389$ splits. Enclose its prefixes by
Section~\ref{st:two-columns}. The two tests needed here give
\begin{equation}\label{eq:ceiling}
 \sigma(\mathcal P_{42})>0.4462694,\qquad
 \sigma(\mathcal P_N)+4\sum_{I\text{ a leaf of }\mathcal P_N}|I|^2
        <0.4520367<\pi^{-1}\arctan(34/5).
\end{equation}
The sum of squares drops by $2W$ at a split. Telescope
Lemma~\ref{lem:price} along a common refinement with any other tree.
This bounds every height by $6.8$ and thus $dg/d\sigma<22$.
Applying the same lemma to a smallest-$W$ terminal split gives
\[
           \frac1{260(m+2)}<\frac{44\pi^2}{m^2},
                          \qquad m<120000.
\]

For each possible split $v$ bound the gain in $\sigma$ after
which the value is at least $0.446$. Use $p_v=8W$ for $qr<50$.
Otherwise take the smaller of $8W$ and \eqref{eq:sharpprice}
or \eqref{eq:sharpend} as appropriate. In the interior calculation
use 128-bit complex balls on the rectangle of half-widths $R$
about $o$ for $P_*'$, checking the square-root branch and each
division. To evaluate $(R^2-C_0)/W$ use
\[
 \frac{1/4-(\pi\theta(1-\theta))^2(1/6+\cot^2(\pi\theta)/4)}
      {\theta(1-\theta)} .
\]
Round the multiplier of $W$ up in units of $10^{-6}$. Then a
necessary condition for $v$ to be terminal is
$22\cdot260(m+2)p_v>1$. Define $b_v$ initially by
\[
 b_v=\left\lfloor(22\cdot260 p_v)^{-1}\right\rfloor-1 .
\]
Traverse the tree from $[0,1]$, stopping whenever
$qr(q+r)^2\ge8\cdot22\cdot260\cdot120001$. This discards only
vertices with $b_v>119999$ and their descendants. On return
replace $b_v$ by the minimum of itself and the two returned
values, using infinity for a stopped child. Every selected split
has a selected terminal descendant, counting itself. Thus
$U_j=\{v:b_v\le j\}$ contains every possible split when $m=j$.
The integer comparison gives
\begin{equation}\label{eq:universe}
 U_{2400}=\mathcal P_N,\qquad
              \min_{2400\le m\le119999}(m-|U_m|)=11 .
\end{equation}
Here equality of sets is checked on the fractions, by the given
recursion. Since the sets increase, we need only $43\le m\le2389$
and all relevant splits are in $H$.

\step{Which splits must be present?}\label{st:budget}
Use charges $w_j$ as before for the prefixes of $H$, now with
outward grid $10^{-16}$. Let $G_0$ be the lower endpoint for
$g(\mathcal P_{m-1})$. We need
\[
       \sum_{j\in S}w_j-G_0\ \ge\ \log(A/\beta)>\lambda_m .
\]
Include $0,1$ as permanent vertices of charge zero in all sets.
Suppose $L_0\subseteq S\subseteq U_0$, all closed under ancestry.
Start with just the endpoints and the full list as these bounds.
Order the optional charges decreasingly as $a_1,\ldots,a_l$.
Put $k=m+2-|L_0|$, discarding $k\notin[0,l]$. Compute
\[
 \tau=\sum_{j\in L_0}w_j+\sum_{i=1}^k a_i-G_0,\qquad
 s=\tau-10^{-16}\lfloor10^{16}\lambda_m\rfloor .
\]
Discard $s<0$. Here $\tau$ bounds $\log(A/\beta)$, while $s$
bounds the loss of charge from the best unrestricted $k$ choices.
For $k=0,l$ the set is determined. Otherwise apply the following
two rules simultaneously.
\begin{enumerate}[label=(\roman*)]
\item Require each optional vertex of charge above $a_{k+1}+s$
and all its ancestors. Omitting it would cost more than $s$.
\item Forbid any vertex $v$ for which
$\sum_{i\in\operatorname{anc}(v)\setminus L_0}(a_k-w_i)_+>s$,
including $v$ in its ancestry. Each selected entry below $a_k$
displaces a charge at least $a_k$.
\end{enumerate}
Discard inconsistent sets and impossible sizes. This leaves $704$
sizes. We will bound the angle test on whole ranges of choices.

\step{Position bounds for a range of trees}\label{st:envelope}
Fix sign $\epsilon$ and use $x=\epsilon t$. Say that a vertex is
ahead of another when its $x$ is larger. In partition order this
means a smaller fraction for $+$, a larger one for $-$. For any
vertex $v$ present, its largest signed position at balance is
bounded by its position on
\begin{equation}\label{eq:extreme}
 L_0\cup\operatorname{anc}(v)\cup
              \{u\in U_0:u\text{ is ahead of }v\}.
\end{equation}
In fact adding a split ahead increases its position weakly, while
adding one behind decreases it weakly. This is \eqref{eq:velocity}
read backwards on a one-cut path, using the surviving sectors at
an incident vertex. The first split fixes both endpoints. The
set in \eqref{eq:extreme} is closed, since an ancestor behind
$v$ of a split ahead must be an ancestor of $v$ by nesting of
the parent intervals. Remove the unneeded vertices in reverse
order, then add the missing ones ahead. This proves the bound.
Reverse direction to obtain the lower bound. Denote these two
bounds by $b_i,a_i$ respectively for each position, reusing the
letter $a$ locally.

Fix a possible ear $E$ with parents $B,D$ in the order
$x_B<x_E<x_D$. Require $E\in U_0$ and no proper descendant
in $L_0$. Bound by $Z$ the pruned position of $D$ using
\eqref{eq:extreme} there with $E$ removed. Use lower bounds
$l_i$ for the three original positions, initially $a_i$.
When the ear is required and its descendants forbidden, minimizing
at $B$ minimizes all three at once because no other vertex lies
between $B,D$. Set $h=Z-l_D$.

Along the cut to height $\beta$, put $T=\alpha^2>25$,
$C_0=\epsilon c$, and let $k$ be the signed cut turn. For $x>k$
equation~\eqref{eq:velocity} gives the velocity in $-\log\alpha$,
\[
 V(x)=\frac{1-x^2}{x-k}H_0(x),\qquad
 H_0(x)=\frac{T+k(T+C_0x)/(C_0-x)}{1+T}.
\]
Here $|C_0|>6$ by \eqref{eq:radial}, so
$0.7<H_0\le6/5$ using $(T+|C_0|)/(|C_0|-1)\le(T+6)/5$.
Also $|H_0'|\le(T+C_0^2)/((1+T)(|C_0|-1)^2)<0.1$.
The negative logarithmic derivative of the first factor is
at least $1/(1-x)\ge1/2$. Thus $V$ decreases, and every mark
at or ahead of $D$ moves by at most $h$. For these marks let
$e_i=\min(1,b_i+h)$, $r_i=\max(0,a_i,-e_i)$ and put
\[
 p_i=\begin{cases}
 0 &\text{at a fixed endpoint},\\
 \min\{h,6\tau(1-r_i^2)/(5(a_i-Z))\}&a_i>Z,\\
 h&\text{otherwise}.
 \end{cases}
\]
Indeed integrate $V$ over at most $\tau$, using $k\le Z$ and
$x\in[a_i,e_i]$. Other surviving occurrences move the opposite
way and have charge zero.

Write $i_X$ for the vertex of color $X$ in $B,E,D$ and $j_X(v)$
for that vertex in the triangle of split $v$. An upper bound for
$\beta$ times the signed angle change is
\begin{equation}\label{eq:env}
 (m+2)\tau+\min_{X=K,L}
     \left(Z-l_{i_X}+\sum_{v\in S\setminus\{0,1,E\}}p_{j_X(v)}\right).
\end{equation}
The deleted triangle contributes one occurrence of each color,
ending at the pruned $D$. The rest are exactly the surviving
incidences and fixed end corrections. The derivative of
$\beta\arctan(x/\beta)$ is at most one, and changing the scale
from $A$ to $\beta$ at a fixed position costs at most $\tau$
by differentiation in log height. The two color changes agree.

\step{Completing the angle comparison}
Group surviving sizes with successive upper cutoffs
$50,65,92,130,180,250,400,600,779,2399$. Intersect their lower
sets, unite their upper sets, use the largest $m$ and largest
$\tau$ separately and check $\tau<1/500$. For every possible ear
and both signs, first include all nonnegative terms allowed by
$U_0$ in \eqref{eq:env}, excluding the ear and its descendants.
If this is below $12/25$, accept for the whole group.

Otherwise separate sizes. Require the ear with its ancestors,
forbid its proper descendants, reapply Section~\ref{st:budget}
and recompute $l_B,l_E,l_D,Z$ in this smaller range. The other
group position bounds remain valid. If needed, sharpen the sum
as follows. Sort the remaining optional charges again. For
$0<k<l$ round the midpoint $p$ of $a_k,a_{k+1}$ down to the
charge grid. The loss from the best $k$ options is exactly
\[
 \sum_{\text{omitted from first }k}(w_i-p)+
 \sum_{\text{added beyond }k}(p-w_i).
\]
It remains at most $s$ because restriction can only decrease
the best sum. Count all position charges from required vertices
and the first $k$ choices. Allow additional charges at costs
$p-w_i$ up to total $s$, permitting fractions of items. Take
free ones first, then decreasing position charge per unit cost,
which is optimal by exchanging equal costs. If necessary branch
on the optional fraction nearest $D$, requiring it and its
ancestors or forbidding it and its descendants. Repeat on both
smaller ranges. Empty ranges are discarded. Every nonempty final
range must pass the strict test.

Round position bounds out to $10^{-11}$ and all displacement,
scale and fractional upper bounds up to that grid. The following
totals give the number of sizes, position boxes and successful
directional comparisons, with their largest bound in grid units.
\begin{center}
\small
\begin{tabular}{@{}crrrr@{}}
\toprule
Surviving range & Sizes & Boxes & Tests & Largest bound\\
\midrule
43--50&8&1275&844&47993831739\\
51--65&15&2079&1413&47985581581\\
66--92&27&3942&3177&47968623173\\
93--130&38&3900&2966&47993666077\\
131--180&50&923&883&47956957739\\
181--250&70&392&531&45754844167\\
251--400&150&534&736&34958352024\\
401--600&200&697&918&22316229733\\
601--779&139&744&908&15573384353\\
780--1005&7&748&846&10378438259\\
\bottomrule
\end{tabular}
\end{center}
All $13\,222$ bounds are below $12/25$, whereas
$\beta\theta(A)>(1-\tau)(1-1/(3A^2))>24/25$.
Lemma~\ref{lem:prune} now gives \eqref{eq:sector} throughout
the remaining range. This completes the first assertion of
Theorem~\ref{th:finite}. Every maximizing family must have an
interior cancellation. Section~\ref{sec:odd} therefore gives
the plateau and all equality cases. With Appendix~\ref{sec:small}
this proves Theorems~\ref{th:order} and~\ref{th:tree}.

\section{Uniqueness through order 8192}\label{sec:evencomp}

Here $k=m-1$ counts splits at order $2m$. The preceding section
handles $k\le42$. We compare each larger size independently.
A prefix is a convenient lower bound, but requiring winners to be
nested would discard admissible competitors.

\step{Outside charges}
Use the following inputs, indexing splits $v_j$ from zero.
Here $b$ is the number of initial entries used for the exact
comparison, and the last column specifies the unit for integer
bounds on $g$.
\begin{center}
\begin{tabular}{@{}clrrrc@{}}
\toprule
$k$ & Initial list & $J$ & $|U_J|$ & $b$ & Unit\\
\midrule
43--2047 & $E$ & 7000 & 4039 & 2600 & $10^{-16}$\\
2048--4095 & $X$ & 28000 & 8054 & 4581 & $10^{-18}$\\
\bottomrule
\end{tabular}
\end{center}
Compute $U_J$ by Section~\ref{st:universe}. Check that it contains
the initial list. Append all remaining members by increasing
$b_v$, then increasing denominator and then increasing fraction.
At every insertion check that the fraction is the current mediant.
Write $P_j$ for the first $j$ splits of the completed list.
Use Section~\ref{st:two-columns} on all nonempty prefixes and
all later comparisons, with the sharper height test for the
second row. With outward integer bounds $[l_j,u_j]$ on $g(P_j)$
put $l_0=u_0=0$, $w_j=u_{j+1}-l_j$ and, for unit $h$,
\[
 p=\max\left(\left\lceil\frac1{260(J+2)h}\right\rceil,
                       \max_{b\le j<|U_J|}w_j\right).
\]
The resulting $p$ is $5750397268$ and $151622826634$ in the two
rows respectively.

To justify $p$, begin with the competitor's intersection with
$P_b$, add the other listed splits in list order and then add
unlisted ones in parent-first order. Each later listed gain is
bounded by $w_j$ by \eqref{eq:super}. For an available unlisted
split first enlarge its base by union with $P_{|U_J|}$. It remains
available and its gain can only increase. Each full list has
balance above $0.446$, checked already at its prefix of length
$42$. Thus the high-balance bound $p_v$ applies on this larger
base. Since $v\notin U_J$, its gain in $g$ is at most
$22p_v\le1/(260(J+2))$. This proves the outside bound without
any assumption on the original competitor's balance.

\step{Conditional bounds on the initial entries}
For each $j<b$ choose some earlier nonancestors to watch. For
each subset of these missing from a selection, remove the subset
and its descendants from $P_j$ to get a base $Q$. Replace $w_j$
in that case by the upper endpoint for $g(Q\cup\{v_j\})$ minus
the lower for $g(Q)$. It is an upper bound since the actual
earlier choices are contained in $Q$. All ancestors required for
$v_j$ remain in $Q$.

Join each $j$ to the indices it watches. In each connected
component $V$ enumerate all subsets respecting ancestry inside
$V$ and keep their conditional sums by count. Let $D_V(i)$ be
the largest sum for $i$ entries. Starting at $B(0)=0$, with
impossible counts valued at $-\infty$, combine the components by
\begin{equation}\label{eq:knap}
 B_{\rm new}(j)=\max_{0\le i\le j}(B(j-i)+D_V(i)).
\end{equation}
Ignoring ancestry between components can only raise the bound.
Any tree using a later split has upper bound
\begin{equation}\label{eq:outside-even}
                 \max_{0\le i<k}(B(i)+(k-i)p).
\end{equation}
For a required sum $C_k$ backtrack the rows of \eqref{eq:knap}.
At residual count $j$ and residual target $t$, take every
component entry of size $i$ and sum $z$ for which the preceding
row satisfies $B(j-i)\ge t-z$. Recurse with $(j-i,t-z)$,
checking global ancestry at completion. Thus the backtrack
retains every eligible set, including any tie.

\step{Reproducing the comparisons}
The following choices specify the size of this computation.
Watch earlier nonancestors $i$ with $w_i<w_j$ and
$(i+j)|v_i-v_j|\le24$. In the first row also require
$w_j\ge5500000000$, and in the second require $i\ge1860$.
Use $P_k$ as a trial. Also try a legal set reaching $B(k)$
when one exists. For definiteness process components by increasing
least index, backtrack in reverse, and try larger component counts
first, then smaller sums and smaller masks $\sum_{j\in V'}2^j$
first within a count. Use the first legal choice.
Set $C_k$ to the largest witnessed lower bound so far minus the
window in the table below.

For the second row perform two more rounds. At the end of
each of rounds one and two, take each trial $T_k$ of that round
with $(B(k)-C_k)k^3\ge125\cdot10^{16}$. For $i<k$ omitted
and $j>i$ selected, put $d_{ij}=(i+j)|v_i-v_j|$. Among
unwatched pairs with $d_{ij}<105$ and either $d_{ij}>24$
or $w_i\ge w_j$, take the first two in increasing order of
$(d_{ij},i,j)$, or all if fewer. Legality ensures that $i$
is a nonancestor. Add the union of these choices to the
watched pairs and recompute the rows. Try a new $T_k$ only
if $(B(k)-C_k)k^3\ge10^{17}$, using the new $B$ and the
previous $C_k$. Keep the prefix as fallback and update $C_k$
only upwards. There are $308,407,417$ watched pairs in turn.
The final numbers of watched pairs, nonempty omission cases
and largest component sizes are $(275,394,10)$ for the first
row and $(417,535,6)$ for the second.

Check that \eqref{eq:outside-even} is strictly below $C_k$ and
backtrack at $C_k$ without truncation. Compare actual intervals
on the retained trees. The largest lower endpoint must exceed
both $C_k$ and all other upper endpoints by more than the indicated
margin in grid units.
\begin{center}
\begin{tabular}{@{}crrrr@{}}
\toprule
$k$ & Window & Required margin & Least margin & Order at minimum\\
\midrule
43--1023 & 500000 & 400000 & 468236 & 1224\\
1024--2047 & 50000 & 7000 & 7023 & 3152\\
2048--4095 & 500000 & 26800 & 26840 & 6876\\
\bottomrule
\end{tabular}
\end{center}
For example, in the last row the smallest difference between
$C_k$ and \eqref{eq:outside-even} is $12\,408\,192\,508$ at
$k=4095$. Thus no tree using a later split can enter the
comparison. The first list retains $2455$ trees, at most $43$ per size.
The second retains $2346$, at most nine per size. All tests pass.
Nesting already fails between orders $162$ and $164$. Comparing
the two winners deletes $13/15$ and adds $5/14$ and $5/13$.
At order $6876$ the runner-up also clears the cutoff and every
remaining upper bound. Section~\ref{st:priceexample} uses this
pair to explain a difficulty in prescribing the number of leaves.
At the last order, substituting the winning enclosure into
$\delta=(1+e^{-2g}/3)^{-1/2}$ gives
\[
             0.987219900487231370<\dn{8192}<0.987219900487231371 .
\]
Finally, scan the fractions of each winner. At all $4096$ sizes
every split $v<1/2$ has $1-v$ among the selected splits.

\step{A common part at every larger order}\label{st:forced}
In the second list the checks give
\[
 \min_{0\le i<3990}(l_{i+1}-u_i)>166000000000,\qquad
       \max\{p,\max_{4095\le j<4581}w_j\}<165000000000.
\]
For $k\ge4095$ and an omitted member of $P_{3990}$, remove the
last selected split, ordering any unlisted ones after the list
in parent-first order. It is terminal. If listed, its index is
at least $4095$, and \eqref{eq:super} bounds the cost of removal
by its prefix gain. Otherwise the outside bound applies. Insert
the first missing split. All earlier splits are present, so it
gains at least its prefix increment. This strictly improves the
tree. Thus $P_{3990}$ is mandatory, which finishes
Theorem~\ref{th:finite}.\hfill$\square$

\tocgroup{III.\quad The cost of a degree bound}{%
Theorem~\ref{th:rate} gives the loss at order $n$, the order needed for a given
accuracy and the gain from two more degrees. We first charge a price per leaf.
Most leaves give the leading term. The larger leaves at rational points give the correction.}
\section{The order law}\label{sec:rate}

For a tree $P$ write $n(P)$ for its number of leaves, and put
$\sigma_m=\max_{n(P)=m}\sigma(P)$. Replace $L_P$ by the lower
unit semicircle in the construction of Figure~\ref{fig:slit}.
Use the subscript $\infty$ for this domain and its balanced
quantities. As the mesh $\max_{I\in P}|I|$ tends to zero, the
exit probabilities at any fixed tip converge. Indeed couple the
motions by the same Brownian path. Every compact initial piece
before exit eventually avoids the new boundaries. At a regular
arc hit the path crosses to the other side immediately, and the
finitely many exceptional points have hitting probability zero.
Bracketing the tip gives convergence of balances. Repeated
refinement gives vanishing mesh, since the denominator sum grows
at every step. Thus
\[
                   \D=\sin(\pi\sigma_\infty),
\]
in agreement with \cite[Thm.~1.1]{JWY}. Conversely if the balance
loss tends to zero, both limiting-domain probabilities at the
moving tip bound the balance from above, forcing tip convergence.
If a leaf of fixed positive length persisted, along a subsequence
it would cover a fixed subinterval. Paths visiting a disk over
this subinterval and then exiting on the upper arc would give a
fixed positive loss. Thus the mesh also tends to zero.

\begin{theorem}[Order and accuracy]\label{th:rate}
Let $N(\epsilon)$ be the least order stabilizing $\D-\epsilon$.
For every $\eta>0$,
\begin{align}
 \D-\dn n
   &=\frac{\mathcal C}n+\frac{\mathcal D}{n^{4/3}}
                   +O_\eta(n^{-3/2+\eta}),\label{eq:direct}\\
 N(\epsilon)
   &=\frac{\mathcal C}{\epsilon}
      +\frac{\mathcal D}{\mathcal C^{1/3}\epsilon^{2/3}}
                   +O_\eta(\epsilon^{-1/2-\eta}),\label{eq:inverse}\\
 m^2(\dn{2m+2}-\dn{2m})
   &=\mathcal C/2+O_\eta(m^{-4/15+\eta}).\label{eq:spacing}
\end{align}
The constants defined below satisfy $\mathcal C>0$ and $\mathcal D<0$.
\end{theorem}

There are two different scales even in one optimal partition.
A typical leaf has length of order $m^{-1}$. The two leaves
meeting at a fixed rational point have length of order $m^{-2/3}$.
Their joint effect accounts for the fractional power. We will
first let a price choose the number of leaves. The final step of
the proof explains why imposing an exact count does not change
the two terms and why the stronger spacing estimate holds.

\step{The weight on the circle}
Map the balanced circular domain conformally to the lower
half-plane by $\phi$, with the three markings of
Section~\ref{sec:even}. Put
\[
 H=h_\infty,\qquad \phi(0)=-i\alpha_\infty,\qquad
 c_\infty=\phi(-H),\qquad t(x)=\phi(-e^{\pi i x}).
\]
Give the upper arc payoff $\lambda=(c_\infty+1)/(2c_\infty)$,
the banks $1-\lambda$ and the lower arc zero. This is the
combination stationary under a shift of the tip by
\eqref{eq:tipweight}. Let $U$ denote its harmonic extension.
On the lower arc, $p$ denotes the exit density from zero with
respect to $dx$ and $d$ the inward derivative of $U$ in
$\zeta=x+iy$. By the Poisson kernel, with $\alpha=\alpha_\infty$,
\[
 p=\frac{\alpha |t'|}{\pi(t^2+\alpha^2)},\qquad
 d=\frac{|t'|}{\pi}\left(\frac{\lambda}{1+t}
                         +\frac{1-\lambda}{1-t}\right).
\]
The relevant weight is
\begin{equation}\label{eq:weight}
 w(x)=\pi p(x)d(x)=\frac{\alpha}{\pi}
     \frac{(1-t(x)/c_\infty)t'(x)^2}
          {(1-t(x)^2)(t(x)^2+\alpha^2)} .
\end{equation}
It is positive and real analytic on the closed interval. Indeed
the lower side and the slit form a quadrant at zero, straightened
by $\zeta^2$. At one use $((\zeta-1)/(2-\zeta))^2$, since the
neighboring arc is on $[1,2]$. The straightened maps extend
conformally by reflection of the maps and their inverses.
Thus $|t'|$ vanishes to first order and $1-|t|$ to second order.

\step{The flat problem}
For a real interval $I$ let $K_I$ be the half-disk in $\HH$
with diameter $I$. For a finite union $K$ of such disks let
$V_K(z)$ be the expected height at first exit from $\HH\setminus K$
of Brownian motion from $z$, extended by $\Im z$ on $K$. Define
\[
 C(K)=\capH(K)=\lim_{Y\to\infty}Y V_K(iY).
\]
The normalization agrees with \cite{LLN}. We prove the properties
we use in Section~\ref{sec:response}. For two positive real
numbers $a,b$ start on an interval of length $1/(ab)$ and replace
$(a,b)$ at each split by $(a,a+b),(a+b,b)$. For a tree $P$ let
$K_P$ be the union over its leaves and set
\[
 E(w;a,b)=\min_P\{n(P)+wC(K_P)\},\quad E(a,b)=E(1;a,b).
\]
The minimum is finite and attained. A subtree on length
$\ell\le2/\sqrt w$ can be collapsed, since the entire disk costs
$w\ell^2/4\le1$ and at least one leaf charge is saved. Only finitely
many splits above that length are possible as denominators increase
by at least $\min(a,b)$. Scaling gives
$E(w;a,b)=E(a/w^{1/4},b/w^{1/4})$. Define the contribution of a
split by
\begin{equation}\label{eq:toll}
 J(a,b)=1+E(a,b)-E(a,a+b)-E(a+b,b).
\end{equation}
The constant for the flat problem and its weighted version are
\begin{equation}\label{eq:kappa}
       \kappa=\frac6{\pi^2}\int_0^\infty\!\!\int_0^\infty
                  J(a,b)\,da\,db,\qquad B=\kappa\int_0^1\sqrt w .
\end{equation}
Absolute convergence and positivity will follow from the estimates
below. The factor $6/\pi^2$ is the density of coprime pairs.

\step{The contribution of rational vertices}
For a smooth function $\psi$ define
\begin{equation}\label{eq:finite}
 \mathcal L(\psi)=\lim_{Y\to\infty}
 \left[\frac{\psi(0)+\psi(1)}2+
 \sum_{2\le q\le Y}q^{-4/3}
    \sum_{\substack{1\le a<q\\(a,q)=1}}\psi(a/q)
 -\frac9{\pi^2}Y^{2/3}\int_0^1\psi\right].
\end{equation}
Without the power the sum is $(3/\pi^2)Y^2\int\psi+O_\psi(Y\log(2Y))$.
Indeed insert $\sum_{d\mid(a,q)}\mu(d)$ for coprimality, use the
Riemann sum with denominator $q/d$ and
$\sum\mu(d)/d^2=6/\pi^2$. Partial summation proves convergence
in \eqref{eq:finite} with error $O_\psi(Y^{-1/3}\log(2Y))$.
Set
\[
 \gamma_1=\tfrac32(1/2)^{1/3},\qquad
 \gamma_2=\tfrac32(\pi^2/24)^{1/3},\qquad
 D_0=2\gamma_2\mathcal L(w^{1/3}).
\]
The constants in Theorem~\ref{th:rate} are
\begin{equation}\label{eq:constants}
  \mathcal C=\tfrac{\pi}{2}\cos(\pi\sigma_\infty)B^2,\qquad
  \mathcal D=\pi\cos(\pi\sigma_\infty)D_0 B^{4/3}.
\end{equation}

\step{Passing through a variable count}\label{st:prices}
Put $\Phi(s)=\tan^2(\pi s)$, $G_\infty=\Phi(\sigma_\infty)$,
$G_m=\Phi(\sigma_m)$ and, for $\mu>0$,
\[
 V(\mu)=\max_P\{G(P)-\mu n(P)\},\qquad
 R^4=\Phi'(\sigma_\infty)/\mu,\qquad
 D_\mu(j)=\frac{V(\mu)+\mu j-G_j}{\mu}.
\]
An \emph{active} tree attains this maximum. The nonnegative
number $D_\mu(j)$ is the excess cost of the best $j$-leaf tree
in units of one leaf. We shall obtain the expansion
\begin{equation}\label{eq:price}
 \Pi(R)=\min_P\{R^4(\sigma_\infty-\sigma(P))+n(P)\}
       =BR^2+D_0R^{4/3}+O_\eta(R^{1+\eta})
\end{equation}
and the same expansion for $(G_\infty-V(\mu))/\mu$.

The proof separates geometry from counting.
Sections~\ref{sec:response}--\ref{sec:localize} replace the physical
loss by a sum over pairs of coprime denominators. In
Sections~\ref{sec:sample}--\ref{sec:sum} we subtract two explicit
terms before averaging that sum. This is where the coefficient
$D_0$ appears. Section~\ref{sec:counts} estimates the leaf count
at a given price, and Section~\ref{sec:sign} proves $D_0<0$.
The remaining issue is to realize a prescribed count, solved
in Section~\ref{sec:repair}. Implied constants are uniform
for fixed positive weight bounds, with dependence on smooth
norms indicated when needed.

\section{From the slit to a row of half-disks}\label{sec:response}

It is convenient to charge a path once, even if it visits many
disks. In the smooth domain at tip $H$ let $F(K)$ be the expected
final payoff on paths visiting $K$ before exit, starting from
zero. Here and below a bottom disk is transported by
$\zeta\mapsto-e^{\pi i\zeta}$. By stopping,
\begin{equation}\label{eq:fixedloss}
 F(K_P)=\sigma_\infty-\lambda U_P(H)-(1-\lambda)B_P(H).
\end{equation}
We use $F(P)$ for this value. Positivity of the payoff implies
monotonicity and submodularity under union and intersection.
In split sets the function is decreasing and still submodular.
Indeed adding a split removes precisely the open region between
the parent and child arcs, disjoint for different splits. Thus
union and intersection of split sets interchange the two
operations on obstacles, up to boundary conventions.

\step{Cost of rebalancing}\label{st:rebal}
As $F(P)\to0$,
\begin{equation}\label{eq:quadratic}
 |h_P-H|\ll F(P),\qquad
             \sigma_\infty-\sigma(P)=F(P)+O(F(P)^2).
\end{equation}
Both target losses at $H$ are nonnegative. By the two-tip
comparison the balanced loss is their convex combination with
weights in $[1/3,2/3]$, so is comparable to $F(P)$. Hence the
mesh tends to zero.

Here are details justifying the order of the remainder. In a
fixed small disk opened at a tip $h$ near $H$, the upper
probability and one minus the bank probability extend by odd
reflection. They are bounded and their positive inward derivatives
at the center are bounded away from zero, uniformly for fine
rows. This follows from convergence on interior compact sets by
stopping, then on the reflected disk by harmonic compactness,
and the positive limiting derivatives in \eqref{eq:tipweight}.
The exit density from zero along the opened diameter is bounded
above and below near the center as well. Indeed the Green functions
converge by comparison on compact sets and uniqueness, or by
stopping the disk Green function and subtracting its expected
boundary value. The pole stays away from the tip. Reflection gives
derivative convergence there.

For tips separated by $v$, the exposed piece has exit mass
$\asymp\sqrt v$ in the longer-slit domain. At distance $t$
from the shorter slit its two new payoffs are comparable to
$\sqrt t$. Integrating against a density comparable to
$(v-t)^{-1/2}$ gives changes $\asymp v$. This proves the first
estimate. The linear coefficients in the respective opened
coordinates change by $O(v)$ for the same row. In fact the change
at any fixed positive distance from the tips is $O(v)$, by
stopping on the exposed piece, whose hitting probability is
$O(\sqrt v)$ by the half-plane Poisson kernel after opening.
Its new data are $O(\sqrt v)$. On a fixed opened semicircle
moving the arguments horizontally adds $O(v)$ by reflection.
The Poisson formula gives the coefficient estimate.

At a common tip, the difference of corresponding coefficients
for nested domains is bounded by a constant times the difference
of the probabilities at zero. The unsigned difference is positive
harmonic with zero data on the slit. In a fixed opened half-disk
the derivative at the center is bounded by a constant times
the value halfway out the normal radius, by the difference of
the two disk Poisson kernels under reflection. A fixed Harnack
chain connects this point to zero in the physical domain.
In particular at $H$ the discrepancy from the smooth coefficients
is $O(F(P))$. On the positive opened radius the reflected functions
are odd, so the relative error of their linear terms on the exposed
piece is $O(v)$. The weights of the convex combination in the first
paragraph are consequently $\lambda+O(F(P)),1-\lambda+O(F(P))$
by \eqref{eq:tipweight}. Multiplying by the target losses gives
the second estimate.

\step{Far fields and energy}\label{st:flat}
The flat potential $V_K$ is bounded and at most $y=\Im\zeta$
by stopping the nonnegative height process. It equals $y$ on
$K$ and zero on the remaining real boundary. For general
nonnegative bounded data supported on $K\subset\{|\zeta-x|\le l\}$
write $V$ for the analogous solution. At $\zeta=x+re^{i\theta}$,
$r\ge4l$, one has
\begin{equation}\label{eq:far}
 V(\zeta)=a\,\frac{y}{r^2}(1+O(l/r)).
\end{equation}
Indeed invert in the circle of radius $2l$ and reflect oddly.
The first sine term is $a\sin\theta/r$. At $2l$ the $j$th
coefficient is bounded by $j$ times the first by positivity
and $|\sin j\theta|\le j\sin\theta$. Summation proves the
estimate, with $a=C(K)$ for height data.
For a half-disk of radius $l$ the exterior potential is exactly
$l^2 y/|\zeta-x|^2$, by boundary values. Translation preserves
capacity and dilation by $s$ multiplies it by $s^2$. If the
complement is mapped to $\HH$ by a conformal map normalized to
$\zeta+c/\zeta+O(\zeta^{-2})$, subtract its imaginary part from
$y$ to obtain $V_K$, so $c=C(K)$.

We will use a single measure on paths for all the obstacles
in $|\zeta|<T$. Start Brownian motion with area density
$h(re^{i\theta})=\mathbf1_{T<r<2T}\sin\theta$ in $\HH$ and
kill on the real line. Integrate over terminal times $u>0$
with weight $h(B_u)\,du$, zero after killing. This finite
measure is reversible by symmetry of the killed heat kernel.
Its terminal weight integrated from a point $\zeta$ inside
radius $T$ is proportional to $y$. Indeed the time integral
of the kernel is proportional to the Green function, and
only the first sine survives in
\[
 \int_\HH h(z)\mathcal G_\HH(z,\zeta)\,dA(z)=\pi T y
             \qquad (|\zeta|<T).
\]
Here $\mathcal G$ has singularity $-\log|z-\zeta|$, so the
first sine coefficient at radius $r>T$ is $2y/r$.

Write $Y_K=y-V_K$, extended by zero on $K$. Stopping the
last identity on $K$ replaces $\mathcal G_\HH$ by the Green
function off $K$ and $y$ by $Y_K$. Thus the density of
first hits, integrated over starts alone, is
$(T/2)\partial_nY_K$ on open arcs, by the normal derivative
formula for harmonic measure. The normal points into the
domain and the finitely many vertices have zero mass.
For data $g$ on $K$ with potential $V$, integration over
starts gives
\begin{equation}\label{eq:hitflux}
 \frac1\pi\int_{\rm arcs} g\,\partial_nY_K\,|d\zeta|
   =\frac{2}{\pi T}\int_\HH h V\,dA=a
\end{equation}
by the first sine term about zero. Taking $g=y$ and using
the terminal weight after first hit, a common normalization
therefore makes the mass of paths hitting $K$ exactly $C(K)$.
This proves monotonicity and submodularity and allows us to
bound hits in either order.

For disks over disjoint intervals $0\le\partial_nY_K\le2$
by comparison with the single disk. We have
\begin{equation}\label{eq:fluxenergy}
 \pi C(K)=\int_{\rm arcs}y\,\partial_n Y_K\,|d\zeta|
               =\int_{\HH}|\nabla V_K|^2 .
\end{equation}
For the second equality integrate by parts outside the disks.
The outer boundary term tends to zero by the sine expansion.
The energy inside is their area, supplying the integral of
$y\,\partial_n y$ on their arcs.
One may first separate the disks by shrinking them, prove the
identities there and pass to the limit. The arc derivatives
converge away from vertices by reflection and are bounded by
two. For the energy, nested extensions have squared gradient
distance equal to the difference of their energies by integration
by parts outside the smaller set, giving convergence in energy.
Using the area and the union bound we get
\begin{equation}\label{eq:area}
             \frac18\sum_{I\in P}|I|^2\le C(K_P)
                         \le\frac14\sum_{I\in P}|I|^2 .
\end{equation}

\step{Comparing first hits}\label{st:positive}
Both changes of coordinates we need preserve the following
positive quantities to relative error $O(\epsilon)$,
\begin{equation}\label{eq:positivemap}
 C(A)-C(B)\ (B\subset A),\qquad
 C(A\cup D)+C(B\cup D)-C(A\cup B\cup D)-C(D).
\end{equation}
The second counts hits on both $A,B$ missing $D$. Allow empty
sets. Put all obstacles in $|\zeta-x|\le l$.
\begin{enumerate}[label=(\roman*)]
\item For $x=0$ apply $T(\zeta)=\zeta/(1-h\zeta)$ to every
obstacle, with $h$ real and $\epsilon=|h|l$ small.
\item On an interval of length $l$ containing $x$, at distance
$e$ from the nearer end of the physical row, set $\epsilon=l/e$
small. Use $F/w(x)$ in place of $C$ in original lengths. Thus
\begin{equation}\label{eq:positive}
 F(A)-F(B)=w(x)(1+O(l/e))\big(C(A)-C(B)\big)
                    \qquad (B\subset A)
\end{equation}
and likewise for the interaction.
\end{enumerate}

The proof compares the field entering an arc and the payoff
on leaving it. In the flat case both start as $y$. In (i)
pull back by $T$, so both start as $\Im T$. In (ii) start
with the two functions
\[
          G=\mathcal G(0,\cdot)/(2\pi p(x)),\qquad U/d(x)
\]
in the smooth domain. Each initial field $f$ equals
$y(1+O(\epsilon))$ within radius $Ml$ for any fixed large $M$.
For (ii) use odd reflection at scale $e$ and the corner charts
of Section~\ref{sec:rate}. The Green function is $O(e^2)$
there, $U$ is bounded and $p(x)\asymp e$, $d(x)\asymp1/e$.

Write $H_K g$ for extension by first hit of $K$, zero on a
miss. For identical nonnegative bounded data, the flat
extension $V$ is unchanged in (i) by conformal invariance.
In (ii) the extension $W$ satisfies
\begin{equation}\label{eq:WV}
                 W=(1+O(\epsilon^2))V\qquad (|\zeta-x|\le Ml).
\end{equation}
Indeed take concentric semicircles of radii $ce,ce/2$ inside
the chart. The outer maximum of $W$ is bounded by the inner
one. Starting on the inner one, the contribution before
reaching the outer is at most $V=O(a/e)$, and the probability
of reaching the outer is bounded away from one. Thus both
maxima are $O(a/e)$. The difference vanishes on $K$ and
the diameter, so half-disk escape bounds it by $O(ay/e^2)$
inside the smaller semicircle. On radius $Ml$ use
$V\gg ay/l^2$ by \eqref{eq:far}, then propagate the relative
estimate inside by comparison.

Consequently $f-H_K f=(1+O(\epsilon))Y_K$ first on radius
$Ml$, where $V_K\le y/M^2$, and then inside by the zero data.
This holds also for inward derivatives on open arcs. Denote
the incoming and outgoing fields after this subtraction by
$G_K,U_K$. For the first quantity of \eqref{eq:positivemap}
stop on $A$ and integrate $U_B$ against
$\partial_nG_A\,|d\zeta|/\pi$. This is \eqref{eq:hitflux}
in the plane, unchanged in form under pullback since normal
derivative times arclength is invariant. In (ii) the two
normalizations give precisely $F/w(x)$ by \eqref{eq:weight}.
For the second quantity stop on $K=A\cup B\cup D$. Use zero
on $D$ and on $A$ use
\[
           U_D-U_{B\cup D}=H_{B\cup D}U_D ,
\]
with $A,B$ interchanged on $B$. These prescriptions agree
on overlaps. All data and both factors in the integral are
now compared with relative error $O(\epsilon)$, as claimed.

In (i), if the ratios of two new starting
denominators to the old are $A_0,B_0$, all descendant positions
from the left endpoint of the original interval of length $l$
transform by
\begin{equation}\label{eq:columnmap}
             \xi\longmapsto
        \frac{\xi}{A_0^2(1+(B_0/A_0-1)\xi/l)}.
\end{equation}
This follows by applying the corresponding linear map to the
two homogeneous columns, hence to all their sums. A dilation
in addition to $T$ preserves the stated relative bounds when
$A_0,B_0=1+O(\epsilon)$.

\section{The size of an optimal leaf}\label{sec:mesh}

Recall the weight $W(q,r)$ and smaller fraction $\theta$ of
\eqref{eq:W}. A split of maximal leaf weight has gain comparable
to $W$, even if surrounded by much longer leaves. We need this
both for physical intervals and for the flat problem with
arbitrary real starting denominators.

\step{The influence of one disk}\label{st:shield}
Work at first in physical lengths. In a narrow lower collar put
$e=\min(x,1-x)$ and $\rho=e+y$. Write $\mathcal G$ for the
positive Green function of the smooth domain with pole zero
and $U$ for the weighted payoff, allowing the slit tip to vary
in a fixed small neighborhood of $H$. For the smooth chart
$Z=\phi(-e^{\pi i\zeta})$ at the chosen tip we have
\[
 \mathcal G\asymp|\Im Z|,\qquad
 U\gg|\Im Z|/\rho^2,\qquad U\ll y/\rho,\qquad
 |\Im Z|\ll y\rho .
\]
Also $|\Im Z|\asymp_{L}y\rho$ when $y\le Le$. These follow
from the half-plane Green formula and the two quadratic
coordinates of Section~\ref{sec:rate}. In particular the
distance to the nearer marked point is comparable to $\rho^2$.
Integrating the Poisson kernel on the adjacent ray for that
distance gives the lower bound for $U$. Use boundedness if
$e\le2y$, reflection at scale $e$ otherwise, for its upper bound.

For uniformity one may use only two fixed charts, at tips
bracketing the given neighborhood. In their common collar
the two values of $|\Im Z|$ are mutually comparable, by the
nonvanishing derivatives after straightening. The Green function
increases with the domain and the sum of the two target
probabilities decreases, by stopping. This sum is comparable
to the weighted payoff. Thus in the preceding estimates one
may throughout use $Z$ of the larger fixed domain, bounding
hitting probabilities from above there as well.

On a disk $K_I$ of small diameter $l$, midpoint $u$ and
$b=\min(u,1-u)$, the bounds are $\mathcal G\ll lb,\ U\ll l/b$.
Its image is within $O(lb)$ of $Z(u)$ since $l\le2b$.
Consequently its hit probability from zero is $O(lb)$ and
$F(K_I)\ll l^2$. If $T=\mathcal G$ or $U$, let $V_I^T$ be
the expectation of $T$ on first hitting the disk, zero on a
miss. Then
\begin{equation}\label{eq:shield}
                         V_I^T(\zeta)\ll
                    \frac{l^2}{|\zeta-u|^2}T(\zeta).
\end{equation}
In fact $|Z-Z(u)|\gg|\zeta-u|(\rho+b)$ by factoring the
difference of the two squares at a common corner, and by
compactness elsewhere. For $|\zeta-u|$ larger than a sufficiently
large multiple of $l$, the hit probability is
$O(lb|\Im Z|/|Z-Z(u)|^2)$ by comparison with the Poisson integral
of a real interval covering twice the image radius. Multiplying
proves \eqref{eq:shield}. At smaller distances use $V_I^T\le T$.
For a row the remaining function is bounded below by
$T-\sum V_I^T$ by stopping, also for the Green function by
cancellation of its pole. In the flat problem use $T=y$ for
both functions and the single-disk formula.

\step{A split with large gain}
For a physical row of vanishing mesh the gain at a fixed nearby
tip in either target probability is $O(W)$, even if only part of
the bottom is covered. Indeed the proof of Lemma~\ref{lem:price}
before taking the convex combination uses only the disk being
split and the two end barriers. The vertical slit has height
bounded below, so the same argument applies with absolute
constants. For a flat row the capacity drop is at most
$l^2(1-(1-\theta)^2)/4\le W$, by retaining the larger disk
and dropping the exterior obstacles by submodularity.

We prove the matching lower bound for a leaf of maximal $W$.
In the following distance sum alone, dilate all lengths by
$(\max W)^{-1/2}$ and divide denominators by the square root
of this factor. Thus $\max W=1$. A leaf with smaller denominator
$p$ has length $\le4^{1/3}p^{-2/3}$ since
\begin{equation}\label{eq:wl}
                 p^2 l^3/4\le W\le p^2l^3 .
\end{equation}
At the chosen leaf the smaller denominator $q$ satisfies $q\le1$
and $l\ge q^{-2/3}$. Vertices with denominators $p,r$ have
separation at least $1/(pr)$ if distinct. Indeed for initial
denominators $a,b$ take columns $(0,a),(1/a,b)$, position
equal to first entry divided by second, and add columns at
each insertion. All determinants are integers.

At height $Ll$ above the chosen midpoint the sum
$\sum_I |I|^2/|\zeta-\operatorname{mid}I|^2$ can be made
arbitrarily small by a fixed choice of $L$. For the leaves
with smaller denominator $P\le p<2P$ and $p<\nu q$, measure
first from the endpoint of denominator $q$ to their endpoints
of denominator $p$. These have separation $\ge1/(4P^2)$,
minimum distance $\ge1/(2Pq)$ and multiplicity at most two.
Summing inverse squared distances outwards on each side gives
$O(P^2q^2+P^4)$. The shifts to the two midpoints cost at most
a fixed factor since $(l+|I|)pq\ll\nu^{1/3}$ for small $\nu$.
Multiply by $O(P^{-4/3})$ and sum dyadically to get
$O(\nu^{2/3})$. All other lengths are $O_\nu(l)$. For $L$
large, integration of $((x-\Re\zeta)^2+L^2l^2)^{-1}$ over
their disjoint bases gives $O_\nu(1/L)$ after multiplying by
their maximum length. Choose $\nu$ first, then $L$.

Return to the original lengths. By \eqref{eq:shield} the
remaining functions at this point exceed half their original
values. At height $l$ above the midpoint they are therefore
$\gg l(e+l)$ and $\gg l/(e+l)$ respectively, with $e$ now
the distance of the leaf from the nearer end. Here we have
used Harnack's inequality over the middle of the leaf.
In the flat plane both lower bounds are $\gg l$ for $y-V_K$.

Restrict the old arc to horizontal coordinates $[.49,.51]$
in leaf units. Its exit mass from zero is $\gg l(e+l)$.
Indeed at each point use an exterior tangent disk of radius
$l/16$. On the concentric circle of half the radius Harnack
gives the same Green lower bound as at height $l$. Comparison
with a logarithm on the annulus gives the lower bound for its
normal derivative divided by $2\pi$, integrated over the arc.
In the flat plane the corresponding mass is $\gg l$
by \eqref{eq:hitflux} and the same comparison for $Y_K$.

After splitting, the weighted payoff on this old arc is
$\gg\theta l/(e+l)$, or $\gg\theta l$ in the flat case. In
leaf units take the larger child to be $[0,1-\theta]$.
The squared distance from an arc point to its center minus
its squared radius is $\theta x$. Thus the disk distance is
at least $\theta/5$. From that point move $1/16-\theta/100$
along the outward radius from the new center. A disk of radius
$1/16$ there misses both children, as the smaller child has
height at most $1/4$. Harnack chains to height one stay a
fixed distance from the arcs and the strip sides. The lower
bound at the new center therefore follows by monotonicity.
Harnack back to the arc point costs at most a factor $O(1/\theta)$.
Integrating over the old arc proves the lower bound $\gg W$
in both problems, and the two-tip comparison transfers it to
the balanced gain.

\step{Fixed counts and scaled lengths}\label{st:scales}
First $\sigma_\infty-\sigma_m\ll1/m$ by summing
Lemma~\ref{lem:price}. Among $m$-leaf trees a maximal leaf
weight is always $\gg m^{-2}$. Indeed there are more than $m$
coprime pairs with sum at most $A\sqrt m$ for an absolute large
$A$, by the count in \eqref{eq:finite}. At least one pair is
unsplit and $W\ge4/(q+r)^4$ decreases along descent. Applying
the lower gain estimate to an optimal tree gives
\begin{equation}\label{eq:size}
       \sigma_{m+1}-\sigma_m\asymp m^{-2},\qquad
                   \sigma_\infty-\sigma_m\asymp m^{-1}.
\end{equation}
It also gives $\max W\ll m^{-2}$ for every tree of deficit
$\sigma_m-\sigma(P)=o(m^{-2})$. Removing a terminal split from
such a tree costs $\gg m^{-2}$ by \eqref{eq:size}. Hence
\begin{equation}\label{eq:mesh}
 \{W>C/m^2\}\ \subseteq\ \{\text{splits of }P\}\
                    \subseteq\ \{W\ge c/m^2\}.
\end{equation}
In particular all mediants of denominator $\le c'\sqrt m$
occur and none of denominator $>C'm^{2/3}$ does, since
$W\le 2/(q+r)^3$ for integer pairs. The depth and the largest
denominator are both $\asymp m^{2/3}$, and the mesh is
$\asymp m^{-2/3}$. For the upper bounds use \eqref{eq:wl}
and the growth of the denominator sum along a branch. For
the reverse bounds follow the left edge, whose final pair is
$(1,r)$ with $r\asymp m^{2/3}$.

Henceforth, unless indicated, multiply physical lengths by
$R^2$, divide denominators by $R$, and write
\[
 F_R=R^4F,\qquad J_F=n+F_R,\qquad
 J_s=n+R^4(\sigma_\infty-\sigma),\qquad
 J_G=n+(G_\infty-G)/\mu .
\]
Evaluate $W$ on the scaled denominators. The preceding argument
gives, with fixed positive constants,
\begin{equation}\label{eq:bounded}
                   W\le C\ \text{on leaves},\qquad
                   W\ge c\ \text{on splits}.
\end{equation}
This holds for all minimizers of the three objectives, and of
$n+wC(K)$ in the flat plane with bounded positive $w$ bounded
away from zero. For $J_s,J_G$, comparison at size nearest $R^2$
and \eqref{eq:size} force $n\asymp R^2$ even at bounded excess.
Exact minimizers are best at their counts. For $J_F$ and the
flat problem, a further split can save at most one and removing
a terminal split costs at least one in loss. Apply the two gain
estimates. These arguments work also for a single cell with
no exterior disks, for $J_F$ and the flat problem, and when
the root split is prescribed, exempting that split from the
second bound. Indeed in the physical case a trial refinement
to mesh $\le R^{-1/2}$ in original lengths costs $o(R^4)$.
Even allowing a prescribed split, the number of splits is
$O(1+R)$ by counting pairs and the unscaled loss tends uniformly
to zero by the single-disk bound. A persisting disk of fixed
length would contradict this. All minima exist by the leaf charge.

\step{Comparing the three objectives}\label{st:transfer}
For any row satisfying the first bound of \eqref{eq:bounded}
the sum of squared scaled lengths is $O(R^2)$. The leaves with
both denominators above one cost at most their total length.
For smaller denominator in $[z,2z)$, $1/R\le z\le1$, there are
$O(R^2z^2)$ endpoints of multiplicity at most two, each costing
$O(z^{-4/3})$ by \eqref{eq:wl}. Sum over dyadic $z$.
Thus $F(P)=O(R^{-2})$ by the single-disk bound, and
\eqref{eq:quadratic} and Taylor's formula give
\begin{equation}\label{eq:objective}
                           J_G=J_s+O(1)=J_F+O(1).
\end{equation}
The same holds for the unrestricted minima. For nested split
sets $P\subseteq Q$ with $h=n(Q)-n(P)$, each of $J_s,J_G$
satisfies the stronger estimate
\begin{equation}\label{eq:rowchange}
             J(Q)-J(P)=J_F(Q)-J_F(P)+O(h/R^2).
\end{equation}

Indeed at any fixed nearby tip the two probability gains are
$O(h/R^4)$ by inserting splits in order of ancestry and using
the upper weight bound. The change in either gain between two
such tips at distance $v$ is $O(vh/R^4)$. To verify this last
estimate, stop on the exposed segment at the longer slit as in
Section~\ref{st:rebal}. Its two exit measures have mass
$O(\sqrt v)$ and are ordered by domain inclusion. The excess
mass is $O(\sqrt v\,h/R^4)$. To see this, outside a fixed small
disk around the tip the probability of exiting on the segment
in the larger domain is $O(\sqrt v)$ times its weighted payoff.
On the circle use the opened half-plane Poisson kernel and a
uniformly positive payoff by convergence and reflection at the
banks. On the rest of the boundary the former probability
vanishes. Stop at the changed arcs in the smaller domain and
use the fixed-tip gain bound. This proves the mass assertion.
On the segment the short-slit data (upper probability and one
minus the bank probability) are $O(\sqrt v)$ and differ by
$O(\sqrt v\,h/R^4)$ by the positive harmonic comparison of
Section~\ref{st:rebal}. Multiplying the bounds proves the
estimate on the change in gains.

Both tips are within $O(R^{-2})$ of $H$. Moving from $H$ to
the tip of $P$ therefore changes the gains by $O(h/R^6)$.
Rebalancing $Q$ combines them with weights
$\lambda+O(R^{-2})$ and $1-\lambda+O(R^{-2})$, by the opened
expansions. Thus $\sigma(Q)-\sigma(P)=F(P)-F(Q)+O(h/R^6)$.
Taylor's formula proves \eqref{eq:rowchange} also for $J_G$.

\section{Two disks at a rational vertex}\label{sec:contact}

Consider a cell with endpoint denominators $a,b$ and write
$z=a+b$. Throughout this section use the scaled units of
Section~\ref{st:scales}. For $E$ let $E^\times$ denote the
minimum with the root split prescribed. Two nonnegative
differences determine $J$,
\begin{equation}\label{eq:joining}
 \begin{aligned}
 D^\times&=E(a,z)+E(z,b)-E^\times(a,b),\\
 P^\times&=E^\times(a,b)-E(a,b),&
                         J&=1-D^\times-P^\times .
 \end{aligned}
\end{equation}
Indeed joining the separate minimizers only saves capacity,
and $P^\times\le1$ since splitting adds a leaf and decreases
loss. The same notation with a subscript $\Omega$ will refer
to minimizing $J_F$ on a physical cell in isolation, including
the two child minima in isolation. In either problem the
saving $D^\times$ is bounded above by the interaction of the
two child rows at a joint minimizer.

\step{Which interactions matter?}\label{st:inter}
For disjoint bases of lengths $l_i,l_j$ at midpoint distance
$d_{ij}$, the cost of hits on both disks is
\begin{equation}\label{eq:pair}
                          O(l_i^2 l_j^2/d_{ij}^2).
\end{equation}
If one length is at least half the distance, use the smaller
single cost. Otherwise stop in either order, applying
\eqref{eq:shield} or the single-disk formula at the first hit.
This argument and the path representation of
Section~\ref{st:flat} permit union bounds for whole rows.

Suppose \eqref{eq:bounded} holds on leaves and measure from
a vertex of denominator $z\le1$. Omit the one or two incident
leaves. The sum $M(d)$ of squared lengths of all other leaves
at midpoint distances in $[d,2d)$ satisfies
\begin{equation}\label{eq:mass}
 M(d)\ll
 \begin{cases}
 z^2d^3,&d\le1/z,\\
 d+(zd)^{4/3},&d\ge1/z .
 \end{cases}
\end{equation}
Indeed their smaller denominators $p$ are at least $1/(4zd)$
by separation and all these bases lie within distance $4d$.
Use $l\le p^{-2}$ and total length $O(d)$ in the first range.
In the second, $p\ge1$ costs $O(d)$, and for $P\le p<2P\le2$
there are $O(1+dP^2)$ endpoints of bounded multiplicity, each
costing $O(P^{-4/3})$. Sum from $P\asymp1/(zd)$ to one.

For small $z$, an incident length is $O(z^{-2/3})$ by the
leaf bound, which forces the opposite denominator to exceed
$z$. Its interaction with all nonincident leaves is
$O(z^{-1/3})$ since $\sum_d M(d)/d^2\ll z$ on dyadic scales.
This includes its own side, where the midpoint separation is
at least half the distance from the vertex to the other midpoint.

For nonincident pairs across the vertex restrict to its birth
cell. One child has length $\le2/z^2$. Sum \eqref{eq:pair}
by the larger distance $d$ to the vertex. The cumulative masses
through $2d$ satisfy the same bounds as in \eqref{eq:mass}.
The cost per dyadic scale is $O(z^4d^4)$ through $1/z$,
$O(1)$ up to $2/z^2$, and
$O(z^{-2}(d+(zd)^{4/3})/d^2)$ thereafter using the shorter
side. Thus the entire interaction across the two children
except the incident pair is
\begin{equation}\label{eq:other}
                    O(z^{-1/3}+\log(2/z))=O(z^{-1/3}).
\end{equation}
On compact positive $z$ ranges all interactions across the
vertex together cost $O(1)$, by the same argument. Even when
an outer denominator tends to zero, an incident leaf cannot
reach it by the leaf bound. For large $z$ the entire shorter
child costs $O(z^{-4})$. This proves in both models
\begin{equation}\label{eq:BD}
             0\le D^\times\ll B_1(z),\qquad
                     B_1(z)=\min(z^{-4/3},z^{-4}).
\end{equation}

\step{Optimizing the two lengths}\label{st:joined}
For small $z$ the root must split. On each side, the opposite
denominator advances by additions of $z$. Its last value is
$\asymp z^{-1/3}$ by \eqref{eq:bounded} at the incident leaf
and its parent. Indeed it is bounded away from zero first,
so its predecessor is comparable. Thus the two final lengths
$A,B'$ are $\asymp z^{-2/3}$. Stop each progression when it
first reaches $\nu z^{-1/3}$ for a sufficiently small fixed
$\nu>0$, before any optimal end. Beyond the stop all side
intervals have length $O_\nu(z^{2/3})$ and must remain leaves
by \eqref{eq:bounded}. Their squared lengths sum to $O_\nu(1)$
since there are $O(z^{-4/3})$ of them. At a stop with opposite
denominator $r_0$ the further count to leave length $A$ is
exactly
\begin{equation}\label{eq:tailcount}
                         \frac1{z^2 A}-\frac{r_0}z .
\end{equation}

Write $Q(A,B')$ for the capacity of the two incident disks.
With constant weight $w_0$, up to an additive $O(z^{-1/3})$
and common terms independent of the tails, the two objectives
are therefore
\begin{equation}\label{eq:twocost}
 \frac1{z^2 A}+\frac1{z^2 B'}+w_0
 \begin{cases}
   (A^2+(B')^2)/4 &\text{separately},\\
   Q(A,B') &\text{jointly}.
 \end{cases}
\end{equation}
For a physical cell use $w_0=w(x)$ at its mediant $x$. Its
integer denominator is $c=Rz$, so its distance to either
global end is at least $1/c$. The incident single and pair
costs differ from the weighted flat ones by
$O(z^{-4/3}c z^{-2/3}/R^2)=O(1/c)$ by \eqref{eq:positive}.
The rest follows from \eqref{eq:other}. To compare minima in
both directions keep the outer rows of either minimizer and
retest just its two tails with trial lengths for the other
problem. All leaf upper bounds persist for trial lengths
$\asymp z^{-2/3}$, so the common terms cancel. In particular
the exterior choices need not agree.

Submodularity applied to the pair and its reflection gives
$2Q(A,B')\ge Q(A,A)+Q(B',B')$, and \eqref{eq:two-disks}
gives $Q(A,A)=\pi^2 A^2/24$. Thus equal lengths minimize both
continuous problems. Per side the answer is
\[
 \min_{A>0}\left\{\frac1{z^2 A}+\frac{w_0\chi}2 A^2\right\}
   =\tfrac32(w_0\chi)^{1/3}z^{-4/3},\qquad
              A=(w_0\chi)^{-1/3}z^{-2/3},
\]
where $\chi=1/2$ or $\pi^2/24$. Rounding \eqref{eq:tailcount}
changes each length by $O(z^{2/3})$ and costs $O(1)$, by
comparison with equal pairs of the larger and smaller lengths.
Writing $d_* =2(\gamma_1-\gamma_2)$, we have proved uniformly
in the ratio $a/b$ that
\begin{equation}\label{eq:smallJ}
             J=1-d_* w_0^{1/3}z^{-4/3}+O(z^{-1/3})
\end{equation}
for the corresponding weighted or physical problem.

\step{The two global ends}\label{st:corner}
At $v=0,1$ a single incident disk of scaled diameter $A$,
$a=A/R^2\to0$, has physical cost
\begin{equation}\label{eq:corner}
               F_R(K_A)=\left(\pi^2 w(v)/48+O(a)\right) A^2.
\end{equation}
Here is the difference between a corner and a flat end. At
zero let $g_0=1-\lambda$ and write $f(\zeta)=t(0)-b\zeta^2+
O(\zeta^4)$ for the smooth chart, $t(0)=1$, $b>0$.
In the quadrant, $U$ equals
$U_0=g_0\arg(\zeta^2)/\pi$ up to $O(\Im(\zeta^2))$ by reflection.
This is a relative $O(a^2)$ error on the disk arc. For data
$U_0$ on that arc and zero on the sides the infinite quadrant
solution is
\[
 \frac{g_0}\pi\left(\arg(\zeta^2)-\arg\mathcal F(\zeta/a)\right),
 \qquad
                 \mathcal F(u)=\frac{\pi^2}{2(1-\cos(\pi/u))}.
\]
Indeed $1/u$ maps the exterior in the quadrant onto
$0<\Re(1/u)<1$, $\Im(1/u)<0$, and $\mathcal F$ takes this
half-strip to $\HH$, with positive real values on the disk.

Put $\xi=(1-f)/b$. The kernel $\mathcal K=\Im(-1/\xi)$
is $\Im(\zeta^2)/|\zeta|^4+O(\Im(\zeta^2))$ near zero.
At the original pole it equals $b\alpha_\infty/(1+\alpha_\infty^2)$.
The actual solution with data $U_0$ is bounded by $Ca^2\mathcal K$,
by comparison on $|\zeta|=a\cos\theta$, since
$\sin(2\theta)/\cos^2\theta=2\tan\theta\ge2\theta$.
The infinite solution is also $O(a^2)$ on any fixed small circle.
Their difference inside half that circle is
$O(a^2\Im(\zeta^2))$ by comparison with quadrant escape.

On $|\zeta|=\sqrt a$ the expansion
$\mathcal F(u)=u^2+\pi^2/12+O(u^{-2})$ gives for the infinite
solution $(g_0\pi a^2/12)\mathcal K(1+O(a))$. The logarithm
of $\mathcal F(u)/u^2$ has a convergent series in $u^{-2}$
with real coefficients, so the relative error holds up to
the sides by $|\sin(jt)|\le j|\sin t|$. Compare outside this
circle and use $w(0)=4g_0 b\alpha_\infty/(\pi(1+\alpha_\infty^2))$
from \eqref{eq:weight}. At one the coordinate
$(1-\bar\zeta)/(2-\bar\zeta)$ changes the diameter to $a/(1+a)$,
and the adjacent payoff is $\lambda$. This proves \eqref{eq:corner}.

\section{An integrable difference of minima}\label{sec:integral}

To sum $J$ one must also control cells where just one
denominator is small. Put
\begin{equation}\label{eq:clip}
 P(a,b)=\min\left(1,\frac1{2\min(a,b)\max(a,b)^3}\right),
 \quad s=\log z,\quad t=a/z,\quad K(s,t)=J(a,b)-P(a,b).
\end{equation}
Here $t$ is a ratio, distinct from the boundary map $t(x)$.
We claim
\begin{equation}\label{eq:K}
           |K(s,t)|\ll B_1(z),\qquad
           K(s,t)=-d_*z^{-4/3}+O(z^{-1/3})\quad(z\to0).
\end{equation}
Only large $z$ remains by \eqref{eq:joining},
\eqref{eq:BD} and \eqref{eq:smallJ}. Let $a\le b$ by reflection,
and $J_0=1/(2abz^2)$, the decrease in the sum of single-disk
capacities. If $J_0>1$ the root must split. If $J_0\le1$
both separate child minima are single leaves. In fact the
right child has length $O(z^{-2})$. In the left child the
incident disk alone loses on its first split
\[
 \frac1{4a^2}\left(\frac1{z^2}-\frac1{(z+a)^2}\right)
                  =J_0\frac{b(2z+a)}{2(z+a)^2}<1
\]
and subsequent decreases are smaller. Its cost bounds that of
the whole row from below. Comparing also with the unsplit
root gives for large $z$
\begin{equation}\label{eq:clipping}
                 J=\min(1-D^\times,J_0).
\end{equation}
Since $1/(2ab^3)-J_0=(z+b)/(2b^3z^2)$, this proves the claim.

Both $K$ and $P$ are absolutely integrable in $da\,db$.
For $K$ use $da\,db=z\,dz\,dt$ and for $P$ put $b=au$,
$u\ge1$ on one half. Integrating $a\min(1,1/(2a^4u^3))$
over $a>0$ gives $1/\sqrt{2u^3}$. In particular all
integrals in \eqref{eq:kappa} are ordinary convergent integrals.

\step{Computing the leading constant}\label{st:I}
For $\rho>0$ put
\[
 \T_\rho=\{0<a,b\le\rho,\ a+b>\rho\},\qquad
 I_\rho=\frac6{\pi^2}\int_{\T_\rho} E(a,b)\,da\,db .
\]
Telescope $E-1$ down the tree by \eqref{eq:toll}. The remaining
leaf terms tend to zero since $0\le E-1\le l^2/4$ and the mesh
tends to zero. All descendant pairs of $\T_\rho$, including
the starting pairs, tile $a+b>\rho$ up to null sets by linear
maps of determinant one. Indeed subtract the smaller entry
from the larger until both are $\le\rho$. The new sum is the
previous maximum. Irrational ratios terminate this procedure
since successive Euclidean remainders tend to zero, and rational
ratios form a null set. Thus absolute integrability justifies
summation under the integral and yields
\begin{equation}\label{eq:I}
 I_\rho-\kappa=\frac6{\pi^2}\int_{a+b\le\rho}(1-J(a,b))\,da\,db
                                     =O(\rho^{2/3}).
\end{equation}
This decreases to zero as $\rho\downarrow0$, since $J\le1$.
We can bracket $\kappa$ by solving two simpler problems
exactly. Replace capacity by $c\sum_I |I|^2$ for
$c=1/8,1/4$, the bounds in \eqref{eq:area}. A split adds
one leaf and saves $2cW$. These savings decrease down any
branch, so the minimum takes all splits with $2cW>1$.
Its analogue of $J$ is therefore $\min(1,2cW)$, whether or
not the root splits. The same tiling gives the limiting
integral for each comparison. By the area calculation of
Lemma~\ref{lem:price},
\[
 \frac6{\pi^2}\iint\min(1,2cW)\,da\,db
      =\frac6{\pi^2}\int_0^1\frac\pi2\sqrt{2c/t}\,dt
      =\frac6\pi\sqrt{2c}.
\]
The comparison applies to the minima in $I_\rho$, hence
\[
                      3/\pi\le\kappa\le3\sqrt2/\pi .
\]

\step{A computable error bound}
To evaluate $\kappa$ by finite trees we have, for $0<\rho\le1$,
\begin{equation}\label{eq:60}
   0\le I_\rho-\kappa\le
         \rho^{2/7}\big(4+\tfrac32\log(1+\rho^{-8/7})\big).
\end{equation}
Use the measure $6\,da\,db/\pi^2$ throughout. Start on
$\T_\delta$ for arbitrarily small $\delta$ and refine every
cell by splitting whenever $W\ge u^{-2}$, $u=\rho^{2/7}$.
This includes every split with $a+b\le\rho$, as $W\ge4/\rho^4$.
The integrated number of splits is at most
$6(\pi u/2)/\pi^2\le u$ by the tiling and the area calculation
of Lemma~\ref{lem:price}. The integrated total length is one.
For leaves of length greater than $L$, the integrated sum
of squared lengths is at most $12/(u^2L)$. Indeed for
$p<r$ the leaf inequalities imply
$r>(u^2/(4p))^{1/3}$ and $p<2/(u L^{3/2})$. At fixed $p$
the last $r$ ranges over a strip of width at most $p$, since
the parent $(p,r-p)$ passed the split test. All starting cells
have split for small $\delta$. Including both orders and dropping
the density factor gives the bound
\[
 2(4/u^2)^{2/3}\int_0^{2/(uL^{3/2})}p^{-1/3}\,dp
                          =12/(u^2 L).
\]
This tail bound survives every further refinement.

Add these splits to the minimizing rows on $\T_\delta$.
This costs at most $u$ in integrated count and can only
decrease capacity. Use the resulting subtrees as trials on
the blocks $\T_\rho$. In estimating the sum of block capacities,
pay separately for disks longer than $L$ at cost $3/(u^2L)$.
Count only hits on the remaining disks, which have diameter
at most $L$. A path hitting $k>0$ distinct blocks is
overcounted $k-1$ times. Charge each block except the last
in order of first visit for a hit followed by one in another
block.

For a disk of diameter $l\le L$ in a block of length $b$
let $d$ be the distance of any point of its base to the nearer
block end. The fraction of its hit mass followed by a hit
in another block is at most $3L/(L+d)$. This is automatic if
$d<2L$. Otherwise from the first hit at height $y$ one must
travel horizontally at least $d/2$ before hitting the line,
of probability at most $8y/(\pi d)$ by the two quadrant
bounds. At the next hit the remaining weight is proportional
to height, at most $L/2$ in place of $y$, by
Section~\ref{st:flat}. This proves the fraction bound.

Multiply by $l^2/4\le Ll/4$ and average over the base.
Integrating in $d$ costs at most
$\tfrac32 L^2\log(1+b/(2L))$ per block. Their integrated
count is $3\rho^2/\pi^2\le\rho^2$ and their integrated
length is one, by $\int_{\T_\rho} da\,db/(ab)=\pi^2/6$.
By concavity of the logarithm, adding zero lengths to bring
the mass to $\rho^2$,
\[
 I_\rho\le I_\delta+u+\frac{3}{u^2 L}
       +\tfrac32\rho^2L^2\log(1+1/(2\rho^2 L)).
\]
Take $L=\rho^{-6/7}$ and let $\delta\downarrow0$
to obtain \eqref{eq:60}.

\section{Replacing the physical cells by a Farey sum}\label{sec:localize}

For coprime $q,r\ge1$ denote the mediant of the unique interval
with these ordered denominators by $x=x_{q,r}$. Put $c=q+r$.
For a positive smooth weight $w$ define
\begin{equation}\label{eq:S}
 \mathcal S_w(R)=\sum_{(q,r)=1}
      J\left(\frac{q}{Rw(x)^{1/4}},\frac{r}{Rw(x)^{1/4}}\right).
\end{equation}
Both the physical minimum $\Pi$ and a general flat minimum
will be represented by this sum. For the latter take
\[
 E(a/R,b/R),\qquad D(x)=a(1-x)+bx,\qquad w(x)=D(x)^{-4},
\]
with $a,b$ in a compact positive interval. Indeed by column
addition the denominator corresponding to a reduced $k/q$
is $qD(k/q)/R$.

Throughout use $h=R^{-8/15}$, $R'=Re^{hv}$ and
\[
           \langle f\rangle=\int f(R')\varphi(v)\,dv
\]
with a fixed smooth compactly supported density. For values
take an even probability density, allowing also its dilation
by two. For differences take $\int\varphi=0$ and denote the
average by $\Delta$. Let $M$ denote either minimum and put
$\psi=w^{1/3}$, $a_0=(\psi(0)+\psi(1))/2$. We claim
\begin{align}
 \langle M-\mathcal S_w\rangle
  &=-\mathbf1_{\rm physical}\,d_*a_0 R^{4/3}
           +O(R\log^3(2R)) &&\text{for values},\label{eq:physical}\\
 |\Delta(M-\mathcal S_w)|&\ll R^{14/15}
                                  &&\text{for differences}.\label{eq:physsign}
\end{align}

Telescope the cell minima minus one as in Section~\ref{st:I}.
This gives $M(R')=\sum_I J_\Omega(I)+O(1)$, using $\Omega$
also for the variable-denominator problem. Indeed the physical
minimum differs from $\min J_F$ by $O(1)$ by \eqref{eq:objective},
and for either model $0\le E_\Omega(I)-1\ll (R')^4|I|^2$
by the unsplit trial, with $|I|=1/(qr)$.
For both sums the absolute
tail beyond $c>R^4$ is $O(1)$ by
$R^4\sum_{r>R^4/2}r^{-2}\sum_q q^{-2}\ll1$ and symmetry.
For $c\le Q=\lfloor R^{1/3}\rfloor$, \eqref{eq:smallJ}
gives total error $O(R^{1/3}Q^{5/3})=O(R^{8/9})$.
In the flat comparison the sum of the two actual
denominators is exactly $cD(x)/R'$, the value in the model.

\step{Comparing isolated cells}\label{st:models}
For $c>Q$ compare with the flat models at weights
$(1\pm\delta)w(x)$, denoted by $+,-$. Choose $\delta$ so
that all drops under refinement lie between the two model
drops and all two-side interactions agree relatively to
$O(\delta)$. For the flat problem take $\delta=C_1/(qr)$
by \eqref{eq:columnmap} and the relative changes of $D$.
In the physical problem suppose both endpoints interior.
Take $q\le r$ by reflection, $k/q$ the corresponding endpoint,
$j=\min(k,q-k)$ and $l=1/(qr)$. The interval lies at distance
$e\ge j/q-l$ from either end. By \eqref{eq:positive} we may
use $\delta=C_1 l/e\ll1/(cj)$.

Let $Z=c/R$. We claim
\begin{align}
 D^\times_+-O(\delta B_1(Z))&\le D^\times_\Omega
             \le D^\times_-+O(\delta B_1(Z)),\label{eq:compareD}\\
 P^\times_+&\le P^\times_\Omega\le P^\times_- .
                                                        \label{eq:compareP}
\end{align}
For the second assertion, the cost of forcing the first split
is the positive part of the smallest count increase minus the
corresponding drop, minimized over forced trees. For the first,
write $f$ for the sum of separate objectives, $g$ for the
joined forced objective and $A=f-g$ for their interaction,
decreasing under refinement. Use indices $1,2$ for two models
in increasing order of drops. Take $S$ minimizing $f_1$,
$T$ minimizing $g_2$. By submodularity,
\[
 f_2(S\cup T)-f_2(T)\le f_1(S\cup T)-f_1(T)
                                      \le f_1(S)-f_1(S\cap T).
\]
Also $A_1(S\cap T)\ge A_1(T)\ge A_2(T)-O(\delta B_1(Z))$
by the interaction estimate at $T$ in Section~\ref{st:inter}.
Substitute $f=g+A$ at $T$ and $S\cap T$ and test the other
two minima with $S\cup T,S\cap T$. This gives
$D^\times_2\le D^\times_1+O(\delta B_1(Z))$, as required.

In the two flat models the arguments in log scale
$s=\log(c/R')-\frac14\log w(x)$ differ from the central one
by $O(\delta)$, at fixed $t=q/c$. Moving the averaging kernel
through this distance in $D^\times$ costs at most
\begin{equation}\label{eq:move}
   O\left(\delta(B_1(Z)+h^{-1}A_1(Z))\right),\qquad
                        A_1(Z)=\min(Z^{-1/3},Z^{-4}).
\end{equation}
Indeed for small $Z$ differentiate the pure power in
\eqref{eq:smallJ} and use the $L^1$ derivative norm $O(h^{-1})$
of the kernel on the remainder. Elsewhere use \eqref{eq:BD}.
The shift for $P^\times$ costs $O(\delta/h)$ since it lies in
$[0,1]$. A signed test can be written as a difference of
nonnegative smooth tests by adding a fixed smooth majorant,
so the two-sided inequalities suffice for both averages.

On $Y\le c<2Y$ the sum of $\delta$ is $O(\log^2(2Y))$.
This is immediate for $1/(qr)$. In the physical problem at each $q\le Y$ and $k$ the other denominator lies
in one residue class modulo $q$ for each orientation, giving
$O(Y/q)$ choices. Sum $O(1/(Yj))$ first over $k$, then $q$.
The total discrepancy on these cells is consequently
\[
 \ll\log^3(2R)\big((R/Q)^{4/3}+h^{-1}(R/Q)^{1/3}+h^{-1}\big)
                              \ll R^{8/9}\log^3(2R).
\]

\step{One run at each end}
Only the physical problem remains. On either outside run use denominators $(1,j)$ in the chosen
orientation. For the ordinary average let $J_1=\lfloor\nu R\rfloor$
with small fixed $\nu>0$, and for the signed one use
$J_1=\lfloor R^{9/10}\rfloor$. Through $c\le J_1$,
\eqref{eq:smallJ} costs $O(R^{1/3}J_1^{2/3})$, respectively
$O(R)$ and $O(R^{14/15})$ on these runs.

For $j\ge J_1$ replace $w(x)$ by $w(v_0)$ at the global end
$v_0$. The relative change is $O(1/j)$. Thus \eqref{eq:move}
and the $P^\times$ estimate apply directly to the two flat
weights and cost in total through $c\le R^4$
\[
 O\left(\log(2R)\big((R/J_1)^{4/3}
              +h^{-1}(1+(R/J_1)^{1/3})\big)\right).
\]
With this replacement both the flat and physical tails
telescope. In each problem, displaying integer denominators,
the sum is
\begin{equation}\label{eq:endrun}
 E(1,J_1)-1-\sum_{j\ge J_1}\big(E(j+1,j)-1\big)
\end{equation}
with the appropriate minimum and orientation. The side sum
is $O(R^4J_1^{-3})$ by taking single leaves.

For the ordinary average this is $O(R)$. The final opposite
denominator $k$ in the first cell is $\asymp R^{4/3}$ by
\eqref{eq:bounded}. Its progression costs $k-J_1$ steps. The
incident disk has scaled length $(R')^2/k$. Retain only its
cost for the lower bound and leave all side intervals unsplit
for the upper bound. By \eqref{eq:corner} and the flat disk
formula the two answers to within $O(R)$ are the minima over
$k>0$ of
\[
              k+\frac{\chi w(v_0)(R')^4}{2k^2},
 \qquad \chi=\pi^2/24\ \text{or}\ 1/2
\]
respectively for physical and flat domains. Rounding the
continuous minimizer costs $O(1)$. The difference is
$-(\gamma_1-\gamma_2)\psi(v_0)(R')^{4/3}$, and even averaging
changes the power by $O(h^2 R^{4/3})$.

For the signed average every $E-1$ in \eqref{eq:endrun} is
a minimum of affine functions of $(R')^4$ with nonnegative
intercepts and slopes. Its variation is $O(h)$ times its
value at $R$. Extending the branch to $\lceil R^{4/3}\rceil$
costs $O(R^{4/3}+R^4J_1^{-3})=O(R^{4/3})$ in either model.
Thus the signed tails cost $O(hR^{4/3})$. This completes \eqref{eq:physical} and \eqref{eq:physsign}.

\section{Sampling a fraction and its inverse}\label{sec:sample}

For a mediant $a/c$ the left denominator is the inverse
$\bar a$ modulo $c$. Thus the two ratios $a/c,\bar a/c$
are sampled together. The estimate below lets us average a
test with square-integrable first derivatives even after its
first argument has been translated by a function of $a/c$.
Write $e(y)=\exp(2\pi i y)$ and $\sum^*$ for a sum over
reduced residues, using representatives in $(0,c)$.

\begin{lemma}\label{lem:sampling}
Let $p$ be smooth real on $[0,1]$, $\chi$ smooth supported
in $[1/2,2]$, and $2\le X\le R^5$. Use period one in $t$
and a fixed sufficiently long period in $s$ enclosing the
arguments below. For a Lipschitz function $f$ on this torus
symmetric under $t\mapsto1-t$, with supremum and Lipschitz
constant bounded by a fixed power of $R$,
\begin{align}
 &\sum_{c\ge2}\chi(c/X)\sum_a^*
               f(\log(c/X)-p(a/c),\bar a/c)\notag\\
 &\quad=\frac6{\pi^2}\int_0^\infty y\chi(y/X)
               \int_0^1\!\!\int_0^1 f(\log(y/X)-p(x),t)
                       \,dt\,dx\,dy
       +O_\eta(XR^\eta\|f\|_{H^1}+R^{-10}),\label{eq:sample}
\end{align}
where $\|f\|_{H^1}^2=\int(|f|^2+|f_s|^2+|f_t|^2)$.
The constants are uniform on compact smooth families of the
fixed functions.
\end{lemma}

\step{The spectral estimate}\label{st:spectral}
We give the reduction from the level-one Kuznetsov formula
and spectral large sieve. For $S(m,n;c)=\sum_a^*
e((ma+n\bar a)/c)$, sequences supported on $|m|\asymp M$,
$|n|\asymp N$, $MN\ll X^2$, and $T=1+|\tau|$ polynomial in $R$,
we need
\begin{equation}\label{eq:bilinear}
 \left|\sum_c\chi(c/X)(c/X)^{i\tau}
             \sum_{m,n}u_m v_n S(m,n;c)\right|
 \ll_\eta X R^\eta
       \sqrt{\frac{(T+M)(T+N)}{T}}\,\|u\|_2\|v\|_2.
\end{equation}
For clarity, the standard spectral theorem we use in the
normalization of \cite[Lemma 4.3, (4.3)--(4.4)]{BRS} has the
following form. For positive $m,n$ and smooth compactly supported
$V$ on $(0,\infty)$,
\[
 \sum_{c\ge1}\frac{S(m,\pm n;c)}c V(4\pi\sqrt{mn}/c)
 =\int \epsilon_\pm(\nu)\rho_\nu(m)\rho_\nu(n)
       \left(\int_0^\infty V(y)
       \frac{\mathcal B_{2\nu}(y)-\mathcal B_{-2\nu}(y)}
            {\sin(\pi\nu)}\,\frac{dy}y\right)d\omega(\nu),
\]
where $\mathcal B$ is the Bessel function $J$ for $+$ and
$I$ for $-$. Here $\nu$ ranges over $i\R$ and, for $+$, also the positive
half-integers $k-1/2$, with multiplicities and the continuous
spectrum understood. We put all signs, including parity for
opposite signs, into a factor $|\epsilon_\pm(\nu)|\le1$.
With this convention the positive measure and real coefficients
satisfy
\[
 \int_{U-1\le|\nu|\le U}
       \left|\sum_{j\le D}b_j\rho_\nu(j)\right|^2\,d\omega(\nu)
                 \ll_\eta(U+D)^{1+\eta}\|b\|_2^2
                       \qquad(U,D\ge1).
\]

Split the signs, put $Z=4\pi\sqrt{|mn|}/X$ and
$V(y)=\chi(Z/y)(Z/y)^{1+i\tau}$. Multiply by $X$ to recover
the required modulus weight. In the inner integral put $u=Z/y$.
For $\nu=it,\ |t|\ge1$, the Bessel series separates the $j$th
term into multipliers $(|m|/M)^{j\pm it},(|n|/N)^{j\pm it}$
and a coefficient. Taking dyadic supports $[M,2M),[N,2N)$
in absolute value, the coefficient including the factor $2^{2j}$
from these multipliers is bounded, for any fixed $A$, by
\[
 \frac{C_A^{j+1}(1+j)^A}{(j!)^2}
 (1+|t|)^{-1/2}(1+|\tau\mp2t|)^{-A}.
\]
Indeed $Z\ll1$, the series denominator contains
$j!\Gamma(j+1\pm2it)$, and
$|\Gamma(j+1\pm2it)|\ge j!|\Gamma(1\pm2it)|$.
Stirling's formula cancels the hyperbolic sine. Integration
by parts in $\log u$ gives the last factor. On a unit interval
centered at $t_0$, expand the remaining multiplier
$\exp(\pm i(t-t_0)\log(|m|/M))$ in its Taylor series, and
likewise for $n$. This gives fixed sequences on the spectral
interval with summable norm factors since the logarithms
are bounded by $\log 2$.

For $|t|\le1$ write the numerator difference divided by $t$
as an integral of the order derivative along the segment
between the orders. The remaining factor $t/\sinh(\pi t)$
is bounded. Differentiation costs at most
$O(1+\log R+\log(j+2))$ by the gamma recurrence and the size
of $\log Z$. The index logarithms separate as above and
integration by parts gives rapid decay in $|\tau|$. For
$\nu=k-1/2$ the kernel is $2(-1)^{k+1}J_{2k-1}$, giving
real powers $j+k-1/2$ and rapid decay in $k,|\tau|$ by the
denominator $j!\Gamma(j+2k)$ and the same integrations.

On each unit interval Cauchy--Schwarz and the displayed sieve
bound the two sums by $((U+M)(U+N))^{(1+\eta)/2}$ times the
norms. Summation of the absolutely convergent expansions and
the interval bounds, concentrated at $|t|\asymp T$ for large
$T$, gives \eqref{eq:bilinear}, decreasing $\eta$ initially.
With one frequency zero the same estimate holds with length
one for that block. Indeed the Ramanujan sum formula from
M\"obius inversion gives
$\sum_{c\asymp X}|S(m,0;c)|\ll X\sum_{d\mid m}1$ for $m\ne0$.
Use Cauchy--Schwarz and the divisor bound
$\sum_{d\mid m}1\ll_\eta |m|^\eta$, obtained prime by prime.

\step{Frequencies up to the modulus}
We may take $\chi\ge0$ by subtraction with slightly enlarged
support. Let $\nu_1$ be the positive sampling measure in
\eqref{eq:sample}, symmetrized by averaging the translations
$p(a/c),p(1-a/c)$ with the same inverse coordinate. Pairing
$a,c-a$ preserves its action on the tests of the lemma.
Let $\nu_0$ denote the integral measure, with density $O(X^2)$.
Each has mass $O(X^2)$.

For a block $f_0=\sum_{\tau,n}v_n(\tau)e^{i\tau s}e(nt)$
with dyadic $1+|\tau|\asymp T$, $1+|n|\asymp N$, $T,N\ll X$,
separating zero frequencies, we show
\begin{equation}\label{eq:frequency}
                 |(\nu_1-\nu_0)(f_0)|
                \ll_\eta XR^\eta(T+N)\|f_0\|_2 .
\end{equation}
This bound no longer needs symmetry. At fixed $\tau$ expand
$A(x)=(e^{-i\tau p(x)}+e^{-i\tau p(1-x)})/2$ in modes $e(mx)$.
For $|m|>CT$ the coefficients are $O(T/m^2)$. Integrate
once by parts with phase $-2\pi m x-\tau p(x)$ and its
reflection. Replacing the reciprocal phase derivative by
$-1/(2\pi m)$ at the ends gives zero by periodicity. The
corrections and the differentiated reciprocal are $O(T/m^2)$.

Truncate at $C'X$ with $C'$ large. The tail $B$ has
$\|B\|_2+X^{-1}\|B'\|_2\ll T X^{-3/2}$. The fractions
$a/c$ here are $\gg X^{-2}$ apart, as are the inverses.
On either set
\[
        \sum |b(x)|^2\ll X^2\|b\|_2^2+\|b\|_2\|b'\|_2
\]
by averaging on disjoint intervals of length $\asymp X^{-2}$
and integrating $(|b|^2)'$. Apply this to $B$ and to
$\sum_n v_n(\tau)e(nt)$. Cauchy--Schwarz bounds the tail
at fixed $\tau$ by
$(T/\sqrt X)X\|v(\tau)\|_2\ll X\sqrt T\|v(\tau)\|_2$.
The integral in $x$ is unchanged.

For the retained modes with $(m,n)\ne(0,0)$ use
\eqref{eq:bilinear}. On each dyadic $m$ block the coefficient
norm is $O(\min(1,T/M))$ by Parseval on $A,A'$, absorbing
$\sqrt{(T+M)/T}$. Summing gives
$O_\eta(X R^\eta\sqrt{T+N}\|v(\tau)\|_2)$.
Cauchy--Schwarz over $\tau$ proves \eqref{eq:frequency}
for these modes.

For $m=n=0$ put $b(s)=\int_0^1\int_0^1 f_0(s-p(x),t)\,dt\,dx$.
Translation and Parseval give $\|b\|_2+\|b'\|_2\ll T\|f_0\|_2$,
so $\chi(y/X)b(\log(y/X))$ has total variation
$O(T\|f_0\|_2)$ by the fundamental theorem of calculus.
Use the totient estimate of \eqref{eq:finite} and partial
summation. This proves \eqref{eq:frequency}.

\step{Translating a frequency square}
For a square of side $O(X)$ centered at zero,
\eqref{eq:frequency} and $\|\nu_0\|_2\ll X^2$ show by duality
that the Fourier coefficients of $\nu_1$ there have squared
sum $O_\eta(X^4R^\eta)$. Positivity gives the same bound on
every translate. Indeed in period units put
\[
 F_k(x)=\frac1k\left(\frac{\sin(\pi kx)}{\sin(\pi x)}\right)^2,
               \qquad K(x,y)=F_k(x)F_k(y)
\]
with $k=\lceil4X\rceil$. Its coefficients
$(1-|m|/k)_+(1-|n|/k)_+$ dominate $1/2$ on the centered
square of side $X$. For any integer vector $b$,
\[
 \sum_\ell\widehat K(\ell)|\widehat\nu_1(b+\ell)|^2
 =\iint e(b\cdot(u-v))K(u-v)\,d\nu_1(u)\,d\nu_1(v)
 \le\sum_\ell\widehat K(\ell)|\widehat\nu_1(\ell)|^2
\]
since $K\ge0$. Covering the frequencies of a block with
$H=\max(T,N)>X$ by $O((H/X)^2)$ such squares proves
\eqref{eq:frequency} by Cauchy--Schwarz.

Finally convolve $f$ in both variables with $F_k$ for $k$
a sufficiently large fixed power of $R$. Its first absolute
moment is $O(\log(2k)/k)$ by
$F_k(x)\ll\min(k,1/(k\|x\|^2))$. The Lipschitz error
against both measures is therefore $O(R^{-10})$. Convolution
does not increase the $H^1$ norm, and
$(T+N)\|f_0\|_2\ll\|f\|_{H^1}$ on each of $O(\log^2 R)$
blocks by Parseval. Summation proves Lemma~\ref{lem:sampling}.
\hfill$\square$

\section{Variation of the regular part}\label{sec:variation}

There is a convenient subtraction for both ends of the
quadrant. Integrate the clipped term of \eqref{eq:clip}
along a branch, starting where the denominators are equal,
\begin{equation}\label{eq:profile}
 \mathcal U(z)=\frac1{\gamma_1}\int_1^\infty P(z,zu)\,du
   =\begin{cases}
        z^{-4/3}-1/\gamma_1,&2z^4\le1,\\
        (4\gamma_1 z^4)^{-1},&2z^4\ge1.
     \end{cases}
\end{equation}
The two pieces match to first order. The same function
removes the singularity at the mediant. Put
\[
          K_0[a,b]=J(a,b)-P(a,b)+d_*\mathcal U(a+b),
\]
also written $K_0(s,t)$ in the coordinates of \eqref{eq:clip}.
On every fixed-length log band $z\asymp Z$ we will show
\begin{equation}\label{eq:variation}
 \sup_s |K_0|+\int (|\partial_s K_0|+
                 t(1-t)|\partial_t K_0|)\,ds
                        \ll A_1(Z)=\min(Z^{-1/3},Z^{-4}).
\end{equation}
The radial estimate holds at every ratio $0<t<1$, the
angular one at almost every ratio. The size bound is
\eqref{eq:K}. We must also subtract the singularity from
the derivatives. In particular we must control changes of
the optimizing tree.

\step{One step at a long disk}\label{st:reversible}
We first locate the final opposite denominator in flat
minima to higher precision. At an endpoint of small
denominator $p$, assume the other initial denominator is
at most $\nu p^{-1/3}$ with sufficiently small fixed $\nu$.
We also consider a vertex just inserted at a prescribed
split, in which case both initial neighbors are below $p$.
Write $k_i$ for the last opposite denominator divided by $p$
on each available side, on a fixed translate of the integers.
Then
\begin{equation}\label{eq:flatstep}
       k_i=\chi^{1/3}p^{-4/3}+O(p^{-1/3}),\qquad
 \chi=\begin{cases}
      1/2&\text{at a free outer end},\\
      \pi^2/24&\text{at an interior split}.
       \end{cases}
\end{equation}

Use the reversible hit measure of Section~\ref{st:flat}.
Let the incident disk $[0,A]$ shrink to $[0,(1-\rho)A]$
with $A\asymp p^{-2/3}$, and let a disjoint nonincident disk
of length $l$ have midpoint distance $b$ from zero. In this
measure
\begin{equation}\label{eq:changed}
 \operatorname{mass}(\text{hit the old disk and the other disk,
                     miss the new disk})
                  \ll \rho A^2 l^2/b^2 .
\end{equation}
Indeed the single-disk formula, including the interior,
gives a useful pointwise bound. Write
$V_r/y=\min(1,(r/2)^2/|\xi-r/2|^2)$ for the disk over $[0,r]$.
Then
\begin{equation}\label{eq:shrink}
          0\le\frac{V_A-V_{(1-\rho)A}}{y}
                        \ll\frac{\rho A^2}{A^2+|\xi|^2}.
\end{equation}
For $\rho\ge1/2$ use $V_A$ alone. Otherwise differentiate in
$r$ where the ratio is below one, using
$|\xi-r/2|\gg A+|\xi|$ there.

By reversal it suffices to bound paths hitting the other disk
before the old one. At this first hit $\xi$, discard restrictions
on the past. The fraction of future weight hitting the old disk
and missing the new is the ratio in \eqref{eq:shrink}, since
the unrestricted terminal weight is proportional to $y$.
Here $|\xi|\gg b$. Indeed $l\le(4pb)^2$ for $b\le1/p$ by
separation, and $l\ll1+(pb)^{2/3}$ beyond by \eqref{eq:wl},
so $l=o(b)$ uniformly. Multiply by the hit mass $l^2/4$
to get \eqref{eq:changed}.

The sum over the other disks is $O(\rho p^{-1/3})$ by
\eqref{eq:mass}. In one step $\rho\asymp p^{4/3}$ and the new
side leaf costs $O(p^{4/3})$. The capacity change thus agrees
to $O(p)$ with the change for the incident disk or pair alone.
For a pair the error event also requires missing the opposite
incident disk, which we may drop. A backward step uses the
same argument starting with the longer disk.

Put $N=p^{-4/3}$ and $u_i=k_i/N$. The cost depending on
these ends, to within $O(p^{-1/3})$ and a common additive
constant, is $N\mathcal H(\boldsymbol u)$ where
\[
 \mathcal H(\boldsymbol u)=
 \begin{cases}
      u+1/(4u^2),&\text{one side},\\
      u_1+u_2+Q(1/u_1,1/u_2),&\text{two sides}.
 \end{cases}
\]
This follows from the two stops in Section~\ref{st:joined}
or just one stop at an endpoint. Its unique minimum is at
$u_i=\chi^{1/3}$, with positive definite Hessian by the
reflected-pair lower bound there and smoothness in
\eqref{eq:two-disks}. Retesting with rounded positions shows
uniform convergence to this point, since the $u_i$ lie in a
fixed compact positive range. Both unit moves are possible and
cost $\pm\partial_i\mathcal H+O(N^{-1}+p)$ by the preceding
comparison. Nonnegativity and the Hessian bound give
\eqref{eq:flatstep}.

\step{The counts that do not cancel}\label{st:offbranch}
For a prescribed first split let $S$ minimize the separate
objective and $T$ the joint one, with $T\subseteq S$ in split
sets. Such a choice is possible by the union and intersection
test in Section~\ref{st:models} for identical models. Write
$C_s,C_j$ for the separate and joint capacities, and
\[
 N=n(S)-n(T),\quad A=C_s(T)-C_j(T),\quad L=C_s(T)-C_s(S).
\]
Then $D^\times=N+A-L$, $0\le D^\times\le A\ll B_1(Z)$,
$0\le L\le N+A$. On a fixed log band the minima are locally
Lipschitz by the finite cutoff and \eqref{eq:columnmap}. At
differentiability points we can differentiate any active value
since it touches the minimum from above, using a common full
measure set for the finitely many trees on compact rectangles.
At fixed $t$ the radial derivative is
\begin{equation}\label{eq:derD}
                         D^\times_s=4(N-D^\times),
\end{equation}
since capacities scale by $e^{-4s}$. Thus
$\int(N+|D^\times_s|)\,ds\ll B_1(Z)$. Increasing $t$ by $d$
at fixed $z$ acts about the inserted vertex by $T(\xi)$ of
\eqref{eq:positivemap} with $h=z^2d$, as seen on the endpoints
$-1/(az),1/(bz)$. Therefore
$t(1-t)|D^\times_t|\ll A+L\ll B_1(Z)+N$.

This proves \eqref{eq:variation} away from small $Z$ for
the forced saving. On compact positive scales, if the unsplit
root can be optimal then $J_0\le1$, keeping $t$ away from
zero and one. There \eqref{eq:columnmap} suffices for the
full estimate. For large $Z$ use \eqref{eq:clipping}.
Subtract $\min(1,J_0)$ first. The difference is
$-\big(D^\times-(1-J_0)_+\big)_+$, so its derivatives are
controlled by those of $D^\times$ except possibly where
$1-O(Z^{-4})\le J_0\le1$. In this strip the radial and weighted
angular derivatives of $J_0$ are bounded and the radial width
is $O(Z^{-4})$ since $\partial_s J_0=-4J_0$. The difference
from clipping $1/(2ab^3)$ instead, for $a\le b$, is treated
the same way since their unclipped difference and both of its
derivatives are $O(Z^{-4})$ by the formula after
\eqref{eq:clipping}.

For small $Z$ write $N=N_0+N_1$, with $N_0$ counting the
additional splits in $S$ beyond the two common stops of
Section~\ref{st:joined}. Put $D_*=d_*z^{-4/3}$. By
\eqref{eq:flatstep}, $N_0=\frac23D_*+O(z^{-1/3})$.
Since $K_0=D_*-D^\times-d_*/\gamma_1$, \eqref{eq:derD} gives
\begin{equation}\label{eq:offbranch}
 (K_0)_s=-4N_1+O(z^{-1/3}),\qquad
 t(1-t)|(K_0)_t|\ll N_1+z^{-1/3}.
\end{equation}
For the second assertion the distortion on either stopped
part is just $O(|h|z^{-2/3})=O(z^{4/3}|d|)$, by the factor
$(1-h\xi)^{-1}$ on $|\xi|\ll z^{-2/3}$. In $A$ the incident-pair interaction
thus has angular derivative $O(1)$. Its excess interaction is
$O(z^{-1/3})$ by \eqref{eq:other} and obeys the full relative
bound of \eqref{eq:positivemap}. Indeed split that excess into hits
of the rest of the left side and the entire right side missing
the left incident disk, and hits of the left incident disk
and the rest of the right side missing the right incident disk.

For $L$, insert the $N_0$ tail splits in $T$ first, producing
$T'$. In $C_s(T)-C_s(T')$ each unchanged exterior cancels up
to interactions of size $O(z^{-1/3})$ by \eqref{eq:mass}
and the $O(1)$ cost of the short side disks. These interactions
have the full relative bound, and the tails alone have angular
derivative $O(1)$. Finally
$0\le C_s(T')-C_s(S)\le N_1+O(z^{-1/3})$. To see this put
the exterior of $S$ in $T$, keeping its tails. The joined
capacity falls by this same separate difference up to
$O(z^{-1/3})$, since the incident pair stays unchanged and
all other interactions with the tails or across the vertex
obey the preceding bound. The count rises by $N_1$, so use
optimality of $T$. This last separate difference obeys
\eqref{eq:positivemap} by nesting. This proves the second assertion
of \eqref{eq:offbranch}. The first, with $N_1\ge0$ and the
size bound for $K_0$, gives $\int N_1\,ds\ll Z^{-1/3}$.
Together these prove \eqref{eq:variation}.

\step{A bound for large changes of count}\label{st:cuts}
For each $D\ge1$ we claim the stronger estimate
\begin{equation}\label{eq:bands}
        \int (N_1-CD)_+\,ds\ll \log(2/Z)+Z^{-4/3}/D.
\end{equation}
The point is that only $O(D)$ extra splits can lie within
distance $D$ of the vertex, and the farther ones have much
less interaction with its two long disks. It suffices to
consider $Z^{-1}\le D\le Z^{-4/3}$. Below this range use
$\int N_1\,ds\ll Z^{-1/3}$ and above it use monotonicity.

We use the following elementary covering bound. For a positive
measure of mass $H$ on the line the points with some centered
interval of radius $r$ of mass $>Ar$ have total length at most
$6H/A$. Enlarge the intervals slightly, cover a compact subset
by finitely many and greedily take disjoint intervals in order
of decreasing length. Their triples cover the rest.

Keep the ratio $a/z$ fixed and let $z\asymp Z$ vary on one
log band, with $Z$ small. Take as a common tree all splits
with $W$ above the leaf bound in \eqref{eq:bounded} at the
largest $z$ on the band. The weight decreases down a branch
and scales as $z^{-4}$, so both optimizers $S,T$ refine
this tree. Its own leaves satisfy the upper bound with a
fixed enlargement. Work at the largest $z$ when measuring
distances. The other configurations are dilates.

On each side of the inserted vertex $v$ cut at a common
tree vertex at distance $\asymp D$.
Both children extend at least $z^{-2}$ from $v$. Write $N_{\rm in}$
and $N_{\rm out}$ for the parts of $N_1$ inside and outside
the cuts. We can place them so that
\begin{equation}\label{eq:twocuts}
 N_{\rm in}\ll D,\qquad
        \int N_{\rm out}\,ds\ll\log(2/Z)+Z^{-4/3}/D .
\end{equation}
To see the first bound, the nonincident common leaves out to
distance $O(D)$ have total squared length $O(D)$ by
\eqref{eq:mass}. In any such leaf of length $l$ the extra
splits in $S$ number $O(l^2)$, by collapsing the leaf and
using its single-disk cost. In a common incident leaf every
subsequent split retains $v$, since the opposite denominator
is $\gg Z^{-1/3}$ and the side intervals are too short to
split. Only the terminal counts already removed from $N_1$
can differ there.

For the second bound put mass $l^2$ at each common leaf
midpoint. In the band of distances $[D/2,3D]$ this gives
mass $O(D)$. On each side choose a point at a distance
in $[D,2D]$ with mass $O(r)$ within every radius $r\le D/4$
by the covering bound. The containing leaf has length
$O(1)$. Indeed any leaf meeting this range has length
$o(D)$ by \eqref{eq:mass} and the incident bound, and a
radius equal to its length captures its mass. Move to one
of its endpoints. The same $O(r)$ estimate holds there for
$1\le r\le D/8$, and below one the mass is $O(r^2)$ since
no leaf straddles the cut.

Consider the three blocks so obtained. Across either cut
the interaction out to distance $D/8$ is $O(\log(2D))$ by
\eqref{eq:pair}, summing by the larger distance to the cut.
The middle block has mass $O(D+Z^{-4/3})$, including the two
incident disks. Its remaining interaction with the outer
blocks costs at most
\[
 C(D+Z^{-4/3})\sum_{d\gg D}
               \frac{d+(Zd)^{4/3}}{d^2}\ll1+Z^{-4/3}/D
\]
over dyadic $d$ measured from $v$. Between the two outer
blocks use the nonincident pair estimate in the proof of \eqref{eq:other},
which costs $O(\log(2/Z))$. All these bounds persist under
refinement, since a hit on a refined block implies a hit on
the original one.

Keep the common tree and minimize independently on the three
blocks, allowing all further splits. Denote the sum of the
minima by $E_c$ and the total count by $n_c$. For each block
take the largest minimizing split set. On deleting exterior
obstacles every gain from refinement increases weakly. Thus
each block optimizer contains the restriction of $T$, and
each outer one also contains the restriction of $S$. Indeed
test the union in isolation and the intersection in the
original problem, using submodularity as in
Section~\ref{st:models}. In particular
\[
 0\le N_{\rm out}\le n_c-n(T),\qquad
 0\le B_c=E_c-E^\times\ll\log(2/Z)+Z^{-4/3}/D ,
\]
the upper bound following by testing $T$ in the three
separate problems. Since the cuts are fixed on the band,
$B_c'=4(n_c-n(T)-B_c)$ almost everywhere. Integration gives
\eqref{eq:twocuts}, hence \eqref{eq:bands}.

\section{Cancellation along a branch}\label{sec:runs}

Fix the smaller denominator $p$ and group the other
denominators along a single branch. For an integer $L\ge1$,
$0\le t\le1$, $s$ in a bounded interval and $Z>0$ put
\begin{equation}\label{eq:run}
 \begin{aligned}
 p&=(Z/L)e^s,\quad r_j=p(j+t),\\
 f(s,t)&=\sum_{L\le j<2L}\big[J(p,r_j)+d_*\mathcal U(p+r_j)\big]
              -\int_L^{2L}P(p,pu)\,du .
 \end{aligned}
\end{equation}
This is the sum of $K_0[p,r_j]$ plus the quadrature error
for $P$. The latter and both its first derivatives are
$O(\min(1,L Z^{-4}))$. Indeed on the band $P$ is monotone,
and $P_s$ has at most one jump and is monotone thereafter,
both bounded by that quantity. For the offset derivative
sum $O(\min(1,L Z^{-4})/L)$ per term. When $Z$ is small
the error vanishes identically.
With $H=E-1$,
\begin{equation}\label{eq:runtel}
 \sum_{L\le j<2L}J(p,r_j)
     =H(p,r_L)-H(p,r_{2L})-\sum_{L\le j<2L} H(r_j,r_{j+1}).
\end{equation}
Both long cells on the right have the same leading contribution
to the count from their common endpoint. Cancellation of this
contribution is important when $L$ is large.

\step{Two bounds from one cancellation}
We shall use the argument twice. The first time we know only
that $E(a/R,b/R)\ll R^2$ for $a,b$ in a compact positive
interval and $R\ge1$. Indeed take an optimal physical tree
with $\lceil R^2\rceil$ leaves. Its squared lengths after
dilation by $R^2$ sum to $O(R^2)$ by Section~\ref{st:transfer}.
Changing the starting denominators by bounded factors preserves
the bound by column addition. This suffices to prove
\begin{equation}\label{eq:induct}
 E(a/R,b/R)=\frac{\kappa R^2}{ab}
            +C_f(a,b)R^{4/3}+O_\eta(R^{1+\eta}),
\end{equation}
where, for $D(x)=a(1-x)+bx$,
\[
 C_f(a,b)=2\gamma_2\mathcal L(D^{-4/3})+
                   (\gamma_1-\gamma_2)(a^{-4/3}+b^{-4/3}).
\]
The second time we can use \eqref{eq:induct} itself to
estimate the number of leaves. In what follows take $\alpha=2$
with the initial bound and $\alpha=3/2$ with \eqref{eq:induct}.

\step{Separating a cell from its exterior}\label{st:cellcount}
Consider a cell with both denominators comparable to $u\to0$.
We will use the following observation in both the flat and
the physical problem. Under \eqref{eq:bounded}, stop at its two
ends as in Section~\ref{st:joined}. The two terminal intervals
are disjoint, of length $O(u^{-2/3})$ in a cell of length
$\asymp u^{-2}$. The remaining leaves form the middle of the
cell. One can replace this middle independently, keeping
both terminal intervals and the exterior fixed.

The interaction of the middle with everything else costs
$O(u^{-1/3})$. The short leaves in the two tails cost $O(1)$
in all. Each incident disk interacts with the middle at cost
$O(u^{-1/3})$ by \eqref{eq:mass}. Across either endpoint
use \eqref{eq:other}, which requires only that one side have
length $O(u^{-2})$. No incident pair occurs since the middle
contains neither end. These bounds persist on interchanging
the middles of two rows.

In particular suppose the full row has excess $\delta$ for
count plus loss, and the loss of either middle alone agrees
with $w_0 C$ to within $\xi$, for $w_0\asymp1$. Compare with
an isolated minimizer of $n+w_0 C$ on the cell. In the full
row test its middle. The original middle costs at most
$\delta+2\xi+O(u^{-1/3})$ more in $n+w_0 C$. Now attach
the isolated minimizer's tails to the original middle.
The resulting isolated trial has
\begin{equation}\label{eq:middle}
  \text{excess } O(\delta+\xi+u^{-1/3}),\qquad
  \text{change from the original cell count } O(u^{-4/3}),
\end{equation}
by the same interaction bound and \eqref{eq:tailcount}.

\step{Counting inside a larger row}
Let $n(p,r)$ be any minimizing count. For a cell with $u\le u+p\le2u$
as $u\to0$ the count is
\begin{equation}\label{eq:insidecount}
              \frac{\kappa}{2u(u+p)}+O_\eta(u^{-\alpha-\eta}),
\end{equation}
both in isolation and as a side interval in a larger flat
minimum. For $\alpha=2$ the isolated estimate is just the trial
bound. For $\alpha=3/2$ vary the leaf price to $\lambda$.
The isolated minimum is
$\lambda E(\lambda^{1/4}u,\lambda^{1/4}(u+p))$.
In \eqref{eq:induct} the two powers are then proportional
to $\sqrt\lambda$ and $\lambda^{2/3}$. Take secants at
$1\pm\sqrt u/2$. The slope error from the leading term is
$O(u^{-3/2})$, that from the second term is $O(u^{-4/3})$,
and dividing the remainder by the step costs
$O_\eta(u^{-3/2-\eta})$. Both estimates still hold at excess
$O(u^{-1/3})$ since a trial bounds the two perturbed minima
by adding the price change times its actual count.

In a larger flat minimum take $w_0=1$, $\delta=\xi=0$
in \eqref{eq:middle}. The count change is within the error
in \eqref{eq:insidecount}.

For $p\le r\to0$ it follows that
\begin{equation}\label{eq:thincount}
 n(p,r)=2^{-1/3}p^{-4/3}+\frac{\kappa}{2pr}
                  +O_\eta(p^{-1}r^{1-\alpha-\eta}).
\end{equation}
Indeed the branch retaining $p$ takes
$2^{-1/3}p^{-4/3}-r/p+O(p^{-1/3})$ steps by
\eqref{eq:flatstep}. Replace the baseline of one leaf for
each interval $(u,u+p)$, $u=r+jp$ below a fixed small cutoff,
by \eqref{eq:insidecount}. The leading terms telescope since
$1/(u(u+p))=(1/u-1/(u+p))/p$, and the errors sum to the
displayed error by integral comparison. The removed baseline
and the extra splits above the cutoff cost $O(1/p)$, since
there is bounded further depth there by \eqref{eq:bounded}
and no subdivision once $u$ is sufficiently large. We will
also use
\begin{equation}\label{eq:thin}
       E(p,r)\ll 1+p^{-4/3}+1/(pr)\qquad(0<p\le r).
\end{equation}
For $p<1$ follow the same branch to the first value
$\ge p^{-1/3}$, using the comparable-cell trial of cost
$O(1+u^{-2})$ on the side intervals. Sum by the same integral
comparison. If already beyond this value, use a single disk.

\step{Two derivatives of the sum}\label{st:runsup}
On $Z\le1$ we have almost everywhere
\begin{equation}\label{eq:fsup}
          |f_s|+|f_t|\ll_\eta L Z^{-\alpha-\eta}.
\end{equation}
For small $Z$ differentiate \eqref{eq:runtel} using
$\partial_s E=4(n-E)$. The two $p^{-4/3}$ terms of
\eqref{eq:thincount} cancel, as do the area terms by
\[
         \frac1{pr_L}-\frac1{pr_{2L}}
                 =\sum_{L\le j<2L}\frac1{r_jr_{j+1}} .
\]
The end errors and sum of the side errors give the right side
of \eqref{eq:fsup}. The combination of the values $E$ costs
$O(L Z^{-4/3})$ by \eqref{eq:runtel} and \eqref{eq:K}, as do
the derivatives of the elementary terms removed from $J$.
This proves the radial estimate. By the first part of
\eqref{eq:offbranch} the sum of the nonnegative $N_1$ over
the run is $O(|f_s|+L Z^{-1/3})$. For a $t$ derivative in
\eqref{eq:run} the radial and weighted angular coefficients
in \eqref{eq:offbranch} are $O(1/L)$, since the angle there
is $1/(1+j+t)$. Thus $|f_t|\ll |f_s|/L+Z^{-1/3}$.
The coordinate maps have nonzero Jacobian, so the exceptional
sets remain null.

For $Z$ bounded below we have $|f_s|+|f_t|\ll L$. In
\eqref{eq:runtel} all side cells have bounded costs, and the
combination of $E$ values costs $O(L)$. The two end counts
differ by $O(L)$ as well. Indeed if $p$ is small and
$r_{2L}\le\nu p^{-1/3}$, both are $2^{-1/3}p^{-4/3}+O(L)$
by \eqref{eq:flatstep}, since $r_j/p=O(L)$ at both ends
and the extra subdivisions cost $O(1/p)=O(L)$. Otherwise
$pZ^3\gg1$ and the unsplit cost $1+O(p^{-2}Z^{-2})$ is
$O(L)$. This proves the radial estimate. For the other
derivative each active capacity changes relatively by
$O(|dt|/L)$ by \eqref{eq:columnmap}. The end cells cost
$O(L+p^{-4/3})$ by \eqref{eq:thin}, and $p^{-4/3}/L\ll L$.
The elementary subtractions have bounded derivatives per node.

For small $Z$ let $S=L^{-1}\sum N_1$ over the branch.
By \eqref{eq:fsup}, $S\ll_\eta Z^{-\alpha-\eta}$. By
convexity $S$ satisfies \eqref{eq:bands} with the same constants.
Indeed each ratio $1/(1+j+t)$ is fixed during $s$ integration,
$p+r_j\asymp Z$, and \eqref{eq:mass} and the cut bounds are
uniform in the ratio. Integrating in $D$ gives
\[
 \int S^2\,ds
 =2C\int_0^{\|S\|_\infty/C}\int(S-CD)_+\,ds\,dD
 \ll_\eta Z^{-\alpha-2\eta}.
\]
Indeed use $\int S\,ds\ll Z^{-1/3}$ below one, and
$Z^{-4/3}\ll Z^{-\alpha}$ in the logarithmic integral above
one. Both derivatives are $O(L(S+Z^{-1/3}))$ by
\eqref{eq:offbranch}, uniformly for almost every $t$.
For $Z\ge1$ simply multiply
the derivative bound by the integral estimate
\eqref{eq:variation}. Together with the size bound this gives
\begin{equation}\label{eq:runH}
 \|f\|_{H^1}\ll_\eta L
 \begin{cases}
      Z^{-\alpha/2-\eta},& Z\le1,\\
      Z^{-2},& Z\ge1 .
 \end{cases}
\end{equation}
We may multiply by fixed smooth cutoffs in $s$ and add the
reflection $t\mapsto1-t$ for periodicity. The bounds on
weak first derivatives give the indicated Lipschitz bounds
everywhere by continuity. On the polynomial ranges used below
all these bounds are polynomial in $R$.

\section{Summing the two singular terms}\label{sec:sum}

Let $\psi=w^{1/3}$, $a_0=(\psi(0)+\psi(1))/2$. We will prove
\begin{equation}\label{eq:ordinary}
 \langle\mathcal S_w\rangle
 =\kappa R^2\int_0^1\sqrt w+
     (2\gamma_2\mathcal L(\psi)+d_*a_0)R^{4/3}
                              +O_\eta(R^{1+\eta})
\end{equation}
for the even averages. The same decomposition will estimate
the signed average in Section~\ref{sec:counts}. All estimates
are uniform for compact positive smooth families of weights.
Replace the coprime pairs and locations by the measure
$6\,dq\,dr\,dx/\pi^2$ on the positive quadrant times $[0,1]$.
This integral is $\kappa(R')^2\int\sqrt w$ by dilation.
We compute the discrepancy, meaning the sum minus this integral.

\step{One function for the two corrections}
Set $p(x)=\tfrac14\log w(x)$ and $y=q/(R'e^{p(x)})$.
Sample $\mathcal U(y)$ from \eqref{eq:profile} at all reduced
$x=k/q$ including half weights at both endpoints for $q=1$.
Here the integral uses $6q\,dq\,dx/\pi^2$. The discrepancy is
\begin{equation}\label{eq:power}
           (R')^{4/3}\mathcal L(\psi)+O(R\log(2R)).
\end{equation}
For the signed average the error is $O(hR\log(2R))$.
Indeed the pure power $y^{-4/3}$ gives precisely the first
term by \eqref{eq:finite}, taking the same cutoff in $q$ for
the sum and integral. The remainder and its first two log
derivatives are $O(\min(1,y^{-4/3}))$, using one-sided second
derivatives at the join. On $q\asymp X$ the test and its
first derivatives in $x,\log q$ are thus
$O(\min(1,(R/X)^{4/3}))$, with an extra factor $h$ after
signed averaging by translation. At fixed integer $q$ replace
the residue sum by its mean times the totient, paying this
bound times the divisor count by M\"obius inversion of a
Riemann sum. Summing and using the totient estimate in
\eqref{eq:finite} by parts costs the same bound times
$O(X\log(2X))$ per band. The integral below one costs $O(1)$,
or $O(h)$, proving both estimates.

Write $J=(J+d_*\mathcal U)-d_*\mathcal U$, evaluating
$\mathcal U$ at the scaled mediant denominator $c=q+r$.
All reduced fractions except the two ends occur exactly once,
and $dq\,dr=c\,dc\,d(q/c)$. The discrepancy from the negative
term is therefore $-d_*(\mathcal L(\psi)-a_0)(R')^{4/3}$
up to the errors of \eqref{eq:power}.

For the remaining $J+d_*\mathcal U=P+K_0$ order by the
smaller denominator $q$, allowing either orientation.
Freeze the weight at its endpoint $k/q$. By the determinant
formula the displacement is $1/(q(q+r))$. For $P$ this
costs $O(\log^2(2R))$ by summing through $c\le R^4$ and
using the tail $O(R^4/(qr^3))$ beyond. For $K_0$ shift the
averaging kernel, of derivative norm $O(1/h)$ in $L^1$.
For either average the total cost is
\begin{equation}\label{eq:freeze}
        \ll h^{-1}\sum_{c\ge2}\frac{\log(2c)}c A_1(c/R)
                                     \ll h^{-1}R^{1/3}.
\end{equation}
The integral already uses an independent $x$.

For $q\ge2$ the two progressions for $r/q$ are $j+t$ and
$j+1-t$, $j\ge1$, with $t=\bar k/q$ by the determinant.
For $q=1$ take $j$ at each end, correcting for the double
occurrence of $(1,1)$ at cost $O(R^{1/3})$ by the size bound
on $K_0$. In each run use \eqref{eq:run} on successive
dyadic blocks $L\le j<2L$. The subtracted integrals sum to
$\gamma_1\mathcal U(y)$ per orientation. In the continuous
integral $dq\,dr=q\,dq\,dt$ in each such unit strip, with
the same two orientations. Thus restoring these terms uses
\eqref{eq:power} with multiplier $2\gamma_1$, including the
half weights at the two ends. The net coefficient is
\[
 2\gamma_1\mathcal L(\psi)-d_*(\mathcal L(\psi)-a_0)
                      =2\gamma_2\mathcal L(\psi)+d_*a_0 .
\]

\step{The regular sum}
It remains to estimate just the blocks $f$ in \eqref{eq:run}.
Use a smooth dyadic partition on $q\asymp X$, obtained by
differencing a decreasing cutoff, and set
\[
 Z=XL/R,\qquad s=\log(q/X)-p(k/q).
\]
The test is $f(s-hv,t)$ plus its reflection in $t$.
Insert a fixed smooth cutoff equal to one on the required
$s$ interval. For $X\ge2$ apply Lemma~\ref{lem:sampling}.
With $\alpha=2$ in \eqref{eq:runH} the discrepancy per block
up to arbitrarily small powers of $R$ is bounded by
\[
       XL\min(Z^{-1},Z^{-2})+R^{-10}\ll R .
\]
There are $O(\log^2 R)$ blocks through $XL\le R^4$.
Beyond this, $f\ll L Z^{-4}$ gives a negligible tail.
For the bounded initial piece, including the integral down
to $q=0$, use $f\ll L A_1(Z)$. Summing in $L$ costs
$O(R/q)$ at each $q$, integrable against $q\,dq$.
This proves \eqref{eq:ordinary} since even averaging changes
either main power by $O(R^2h^2)=O(R)$.

\step{Removing the average}\label{st:flatclose}
Combine \eqref{eq:ordinary} with \eqref{eq:physical}.
For $\Pi$ the endpoint term cancels. For the flat cell
$\int_0^1 D^{-2}=1/(ab)$ and $d_*a_0$ is exactly the
endpoint correction in \eqref{eq:induct}.
Write either minimum as a function $M(u)$ of $u=R^4$.
It is a concave minimum of affine functions with nonnegative
slopes and intercepts, of size $O(R^2)$ by \eqref{eq:size}
or the flat trial. Active slopes on $[u/2,2u]$ are
$O(R^{-2})$. Replacing $ue^{4hv}$ by $u(1+4hv)$ thus costs
$O(R^2h^2)$. For the resulting averages $B_h$ concavity
and the midpoint inequality give
\[
                        B_h\le M(u)\le2B_h-B_{2h}.
\]
This proves \eqref{eq:price} and \eqref{eq:induct}, allowing
$\alpha=3/2$ in Section~\ref{sec:runs} from now on.

\section{Counting leaves at a given price}\label{sec:counts}

Knowing the price to two terms does not directly give a
corresponding estimate for its slope. We use the signed
average $\Delta$ of Section~\ref{sec:localize} with
$h=R^{-8/15}$. We will prove, for the three physical minima
and for the flat minimum with comparable initial denominators,
\begin{equation}\label{eq:signed}
 \left|\Delta\big(M((R')^4)-A(R')^2\big)\right|
                                      \ll_\eta R^{14/15+\eta},
\end{equation}
where the notation means integration in $v$ with $R'=Re^{hv}$,
and
\[
 A=B\quad\text{for }\min J_s,\min J_G,\min J_F,\qquad
 A=\kappa/(ab)\quad\text{for }E(a/R',b/R').
\]
This is a bound on a difference of values. It makes no
smoothness assumption at a price where the count jumps.

\step{Variation of the derivatives on a run}\label{st:translation}
For $f$ in \eqref{eq:run}, on any fixed log interval enlarged
to contain the translations, we have for almost all $t$
\begin{equation}\label{eq:bv}
   \operatorname{Var}_s f_s+\operatorname{Var}_s f_t
                \ll L(1+Z^{-2})+(L/Z)^{4/3}.
\end{equation}
Take one-sided values at jumps. In each cell of
\eqref{eq:runtel} the active split sets decrease with $s$.
Indeed multiply the objective by $e^{4s}$, leaving fixed
capacities and price $e^{4s}$ per leaf. For prices
$\lambda<\lambda'$ and minimizers $P,Q$, assign the union
to the lower and the intersection to the higher price.
Submodularity and the strict saving
$(\lambda'-\lambda)\#(Q\setminus P)$ force $Q\subseteq P$.
The common finite cutoff leaves finitely many intervals of
constant choice for fixed $t$.

For an active tree $T$ with capacity $C_T(t)$ at $s=0$,
the two derivatives are $-4e^{-4s}C_T$ and
$e^{-4s}\partial_t C_T$. Equation~\eqref{eq:columnmap}
and the positive comparison \eqref{eq:positivemap} give
\[
 |\partial_t C_T|\ll C_T/L,\qquad
 |\partial_t(C_T-C_{T'})|\ll (C_T-C_{T'})/L\quad(T\subseteq T'),
\]
since the initial relative denominator derivatives are
$O(1/L)$. Inside the intervals the summed variation is
bounded by a constant times the maximum active capacity
at scale zero. At changes of tree use the second inequality.
The capacity differences telescope by nesting, giving the
same bound for all jumps. By \eqref{eq:thin} the maximum
capacities for the side cells sum to $O(L(1+Z^{-2}))$ and
those at the two ends to $O(L(1+Z^{-2})+(L/Z)^{4/3})$.
The elementary terms have derivative variation
$O(1+Z^{-4/3})$ per summand by \eqref{eq:profile}. For
the integral in \eqref{eq:run} use variation $O(1)$ at
each $u$, since there is only one clipping point.
This proves \eqref{eq:bv}.

Let $\Delta_h f=\int f(s-hv,t)\varphi(v)\,dv$ with
$\int\varphi=0$. An $s$ translation by $hv$ changes a function
in $L^1(ds)$ by at most $h|v|$ times its total variation,
by integrating the variation measure over the shift. Thus
both derivatives of $\Delta_h f$ have $L^1$ norm bounded by
$O(h)$ times \eqref{eq:bv}. Use \eqref{eq:fsup} with
$\alpha=3/2$ for their supremum bounds. For the undifferentiated
function use mean zero and the radial derivative bound
directly. Multiplication and square roots give
\begin{equation}\label{eq:diffH}
 \|\Delta_h f\|_{H^1}\ll_\eta L\sqrt h
 \begin{cases}
 Z^{-\eta}(Z^{-7/4}+L^{1/6}Z^{-17/12}),& Z\le1,\\
 1+L^{1/6}Z^{-2/3},& Z\ge1.
 \end{cases}
\end{equation}
The unchanged bound \eqref{eq:runH} with $\alpha=3/2$ is also
available by integration. Both estimates allow multiplication
of the result by a fixed smooth cutoff and addition of the
reflected test.

\step{The signed arithmetic error}
The two explicit corrections in Section~\ref{sec:sum} cost
$O(hR^{4/3})$ since $\Delta((R')^{4/3})=O(hR^{4/3})$ and
the arithmetic error in \eqref{eq:power} is $O(hR\log(2R))$. The error in
\eqref{eq:freeze} is $O(R^{13/15})$. In the dyadic blocks of
Section~\ref{sec:sum}, the cost of the continuous replacement
is controlled by $X\|\Delta_h f\|_{H^1}$ up to arbitrarily
small powers of $R$. Put $Z=XL/R$. Here is how the
exponent $8/15$ arises. The bound for $Z\le1$ without
differencing is $RZ^{1/4}$, while the first differenced
term is $R\sqrt h\,Z^{-3/4}$. They agree at $Z=\sqrt h$,
where $Rh^{1/8}=R^2h^2=R^{14/15}$. Throughout we suppress
arbitrarily small powers of $R$.
\begin{itemize}
\item For $Z\le\sqrt h$ or $Z\ge R^{1/15}$,
\eqref{eq:runH} gives respectively $RZ^{1/4}$ or $R/Z$.
\item For $\sqrt h\le Z\le1$, the two terms of
\eqref{eq:diffH} give
\[
       R\sqrt h\big(Z^{-3/4}+L^{1/6} Z^{-5/12}\big).
\]
If $L\le h^{-1}Z^{1/2}$ the second term is at most
$Rh^{1/3}Z^{-1/3}\le Rh^{1/6}$. Otherwise use cancellation
of the kernel and \eqref{eq:fsup} directly on the sum
and the integral. They cost
$X^2hLZ^{-3/2}=R^2h Z^{1/2}/L\le R^2h^2$.
\item For $1\le Z\le R^{1/15}$ use $L\le RZ$ in
\eqref{eq:diffH}, getting
$R\sqrt h(Z+R^{1/6}Z^{1/2})\ll R^{14/15}$.
\end{itemize}
For the bounded initial denominators and the continuous
integral down to $X=0$, use either the size bound or $h$
times the supremum of $|f_s|$ on an enlarged interval.
With $X=1$ for the two discrete runs at the ends, this gives
per block
\[
 \ll_\eta RX
 \begin{cases}
      \min(Z^{2/3},h Z^{-1/2-\eta}),&Z\le1,\\
      \min(Z^{-3},hZ),&Z\ge1 .
 \end{cases}
\]
The estimates extend to the offsets zero and one by continuity.
The equal pair is counted once, at cost $O(R^{1/3})$.
Splitting where the two powers agree gives a dyadic sum
$O(RX\sqrt h)$ for sufficiently small $\eta$ and the sum
towards $X=0$ is geometric. Thus all errors are
$O_\eta(R^{14/15+\eta})$, including the same absolute tail as
before. Combining with \eqref{eq:physsign} and \eqref{eq:objective}
proves \eqref{eq:signed}.

\step{Two exterior secants}\label{st:secants}
Write $x=R^4$ and $M(x)=\min_P(n(P)+xL_P)$ for any of the
four minima, with $L_P$ independent of $x$. If the excess
of a row is $E_0=n(P)+xL_P-M(x)$, then
\begin{equation}\label{eq:active}
                |n(P)-A R^2/2|\ll_\eta
                         R^{22/15+\eta}+R^{8/15}E_0 .
\end{equation}
Indeed set $y_v=x e^{4hv}$. Compare the trial at $y_{\pm v}$
and use concavity on the adjacent intervals. For $1\le v\le2$,
\[
 \frac{M(y_{2v})-M(y_v)}{y_{2v}-y_v}-\frac{E_0}{y_v-x}
 \le L_P\le
 \frac{M(y_{-v})-M(y_{-2v})}{y_{-v}-y_{-2v}}
                                +\frac{E_0}{x-y_{-v}} .
\]
Multiply through by the respective secant denominators and
integrate against a smooth probability density supported in
$[1,2]$. Both numerators are signed averages of mass zero,
so \eqref{eq:signed} permits replacing $M(y)$ by $A\sqrt y$
at cost $O_\eta(R^{14/15+\eta})$. Each averaged denominator
is $\asymp xh$ and the new secants are
$A/(2\sqrt x)+O(h/\sqrt x)$. Hence
\[
      |xL_P-A R^2/2|\ll_\eta R^2h+(R^{14/15+\eta}+E_0)/h .
\]
Subtract from $M(x)+E_0$ using $M(x)=A R^2+O(R^{4/3})$.
In particular let $r\to0$ with $r/2\le p\le r$ and
$w_0\asymp1$. For a flat cell of weight $w_0$ take
$R=w_0^{1/4}/r$, $a=p/r$, $b=1$ to obtain
\begin{equation}\label{eq:flatcount}
     n(P)=\frac{\kappa\sqrt{w_0}}{2pr}
            +O_\eta(r^{-22/15-\eta}+r^{-8/15}E_0).
\end{equation}

Call $\mu$ a supporting price for $m$ if it minimizes
$V(\mu)+\mu m$. For $m>1$ such a price exists since large
prices select one leaf and optimal counts diverge as
$\mu\downarrow0$ by \eqref{eq:size}. Only finitely many
counts are active locally. The extreme active counts bracket
$m$ by the one-sided slopes of this convex function, and
supporting prices tend to zero as $m$ grows. Applying
\eqref{eq:active} to both extremes yields
\begin{equation}\label{eq:support}
 \mu=\Lambda m^{-2}(1+O_\eta(m^{-4/15+\eta})),\qquad
                 \Lambda=\Phi'(\sigma_\infty) B^2/4 .
\end{equation}

\section{Why the second coefficient is negative}\label{sec:sign}

The finite part in \eqref{eq:finite} need not have a definite
sign for a general positive weight. We prove the required sign
for the specific conformal density. Write
$\alpha=\alpha_\infty$, $c=c_\infty$ and
$V_0=(\alpha w/\pi)^{1/3}$. With $b(x)=\{x\}-1/2$ put
$K_b(x)=\sum_{j\ge1}j^{-4/3}b(jx)$. Then
\begin{equation}\label{eq:saw}
 \zeta(4/3)\mathcal L(V_0)=
        \zeta(1/3)\int_0^1 V_0+\int_0^1 K_b V_0'.
\end{equation}
Indeed the sum at $0,1/j,\ldots,1$ with half weights at
the ends is $j\int V_0+\int b(jx)V_0'$ by parts. Multiply
by $j^{-s}$ and sum for $\Re s>2$, grouping on the left by
reduced denominator. The resulting Dirichlet series for the
reduced fractions, after division by $\zeta(s)$, extends to
$\Re s>1$ apart from the pole at two. Explicitly, subtract
$(3/\pi^2)Y^2\int V_0$ in its summatory function and integrate
the remainder against $sY^{-s-1}\,dY$ from one to infinity,
adding back $(3/\pi^2)s/(s-2)\int V_0$. The totient error
ensures convergence, and partial summation at $s=4/3$ gives
exactly \eqref{eq:finite}.

The nonzero Fourier coefficients of $b$ are $-1/(2\pi i k)$.
Thus $\int b(mx)b(nx)=(m,n)^2/(12mn)$, and extracting the
greatest common divisor in the double sum gives
\[
 \|K_b\|_2^2=\frac{\zeta(8/3)\zeta(7/3)^2}{12\zeta(14/3)}
               <0.455^2,\qquad \zeta(1/3)<-0.97 .
\]
For each scalar check use
$\sum_{j=1}^{10} j^{-s}+10^{1-s}/(s-1)-10^{-s}/2$
with remainder in $[0,s10^{-s-1}/8]$ by the trapezoid
error integrated on the tail, after subtracting the divergent
integral for $0<s<1$. We will prove the uniform bound
\begin{equation}\label{eq:bias}
                  |(\log w)'|<21/4\qquad(0\le x\le1),
\end{equation}
which will also control the bias of the integer choice at
every fixed vertex. To see why this suffices put $m_0=\int V_0$.
The cosine expansion on $[0,1]$ gives
$\|V_0-m_0\|_2\le\|V_0'\|_2/\pi$. Hence
\[
 \|V_0'\|_2\le \tfrac74\|V_0\|_2
 \le\tfrac74\sqrt{m_0^2+\|V_0'\|_2^2/\pi^2},
 \qquad \|V_0'\|_2<2.11m_0 .
\]
Thus \eqref{eq:saw} is negative by Cauchy--Schwarz, since
$2.11\cdot0.455<0.97$. This gives $D_0<0$.

\step{A rectangle in the smooth domain}
By \eqref{eq:ceiling} we have $\sigma_\infty>0.446$.
The upper bank has at most half the bank mass by the same
reflection as in \eqref{eq:radial}. Thus $\alpha>5.7$ and
$c\ge1+\sqrt{1+\alpha^2}>6.7$. More importantly, the comparison
domain of Section~\ref{st:comparison} already has bank mass
below $0.445$ at tip $3/25$. It contains the circular domain
at that tip, so $H<3/25$ and $l=-\log H/\pi>0.67$.

Put $q=\arccos(t)/\pi$ using the chart $t$ of \eqref{eq:weight}.
It maps the domain into $0<\Re q<1,\ \Im q>0$ and increases
from zero to one on the bottom, across which it reflects.
Equation~\eqref{eq:weight} gives
\begin{equation}\label{eq:qder}
 V_0(x)=q'(x)^{2/3}A(q(x)),\qquad
 A(y)=\left(\frac{1-\cos(\pi y)/c}
                 {1+\cos^2(\pi y)/\alpha^2}\right)^{1/3}.
\end{equation}
In $0<u<1,\ |v|<H_0=1.33$ use
$\zeta=\sqrt2\tanh(a(u+iv))$, $a=\operatorname{arsinh}1$.
Let $Q(u,v)=\Re q(\zeta)$ extended evenly across $v=0$.
This is harmonic between zero and one. Indeed for $v>0$
the image is above the line and outside the disk on $[1,2]$
by $|(\sqrt2+\zeta)/(\sqrt2-\zeta)|=e^{2au}$, with that
circle at $u=1$. Also
$\Re\zeta=\sqrt2\sinh(2au)/(\cosh(2au)+\cos(2av))$
lies between zero and two since $2aH_0<3\pi/4$.
The right boundary has data one. The left boundary data
vanish at least to $|v|=v_0$ with
$C=\cosh(\pi v_0)=5/2$. Indeed $v_0<1/2$ and
$\sqrt2\tan(a/2)<0.67$. The inequality $C>2$ will fix
the sign of the second derivative kernel.

Extend the even left data $g(v)$ by zero outside the
rectangle. Subtract the infinite-strip solution obtained
by exponentiating to a half-plane. The residual top and
bottom data agree and have absolute value at most one,
so separation of variables gives
\[
 Q(u,0)=u+\int_{v_0}^\infty
       g(v)\frac{\sin(\pi u)}{\cosh(\pi v)-\cos(\pi u)}\,dv
       +\sum_{n\ge1} b_n\frac{\sin(n\pi u)}{\cosh(n\pi H_0)},
                \qquad |b_n|\le4/\pi .
\]

\step{The logarithmic derivative}\label{st:signcheck}
Write $S=\sqrt{C^2-1}$,
$t=\cos(\pi u)$, $s=\sin(\pi u)$, $b=\cosh(\pi v)$.
The kernel in the integral and its first two $u$ derivatives are
\[
 \frac{s}{b-t},\qquad \frac{\pi(bt-1)}{(b-t)^2},\qquad
              -\frac{\pi^2s(b^2+bt-2)}{(b-t)^3}.
\]
The last is nonpositive. Write $D=Q_u(u,0)$ and denote the
integral by $J$. With $g=1$ throughout the two derivatives
of $J$ would be $S/(C-t)-1$ and $-\pi S s/(C-t)^2$, by
integrating the negative $v$ derivative of $\sinh(\pi v)/(b-t)$.
Since $0\le g\le1$ and $J'$ decreases,
\[
 -\frac{\pi S s}{(C-t)^2}\le J''\le0,\qquad
 \begin{cases}
 S/C-1\le J'\le S/(C-1)-1,&t\ge0,\\
 S/(C-t)-1\le J'\le0,&t\le0 .
 \end{cases}
\]
The series contributes less than $0.128$ and $0.435s$ to
the absolute first and second derivatives. Sum
$8n r^n$ and $8\pi n^3r^n$ with
$r=0.015325>e^{-\pi H_0}$, using $|\sin(n\pi u)|\le ns$.

Along the middle line $x=\sqrt2\tanh(au)$ put
\[
 d=\frac{du}{dx}=\frac{\cosh^2(au)}{\sqrt2 a},\quad
 m=\frac{d'(x)}d=\frac{\sinh(2au)}{\sqrt2},\quad
 B(y)=3\frac{A'(y)}{A(y)} .
\]
We have $-0.1<B<0.572$ since
\[
 B(y)=\pi\sin(\pi y)
 \left(\frac1{c-\cos(\pi y)}
       +\frac{2\cos(\pi y)}{\alpha^2+\cos^2(\pi y)}\right)
 \le\pi\left(\frac1{\sqrt{c^2-1}}+\frac1{\alpha^2}\right).
\]
By \eqref{eq:qder}, $q'=dD$ and
\[
               (\log w)'=2m+2d Q_{uu}/D+dD B(q).
\]
For $u\le1/2$ we have $0.788<D<1.66$, $d<0.97$ and
$0\le m\le1/\sqrt2$. Also $-2.04<Q_{uu}\le0.435$ by
maximizing $s/(C-t)^2$ at $t=(\sqrt{C^2+8}-C)/2$.
Substitution gives \eqref{eq:bias} on this half.

For $u\ge1/2$ we have $d<1.61$ and
$S/(C-t)-0.128<D<1.128$. The lower bound exceeds both
$0.526$ and $0.8S/(C-t)$ since $C-t\le C+1$. Consequently
\[
 \frac{Q_{uu}}D\ge
 -\frac1{0.8}\left(\frac\pi{C-t}+\frac{0.435(C-t)}S\right)>-2.18
\]
by checking both ends of the convex expression in parentheses.
Since $2m/d=4a\tanh(au)>1.45$ this gives the lower bound
in \eqref{eq:bias}. For the upper bound put $v=1-u$.
Convexity gives $2m\le4-5v$ from the endpoint values.
The function $0.87s/D+0.572D$ is convex in $D$.
Using its values at $0.526,1.128$ therefore gives
\[
 (\log w)'<4-5v+\max\{2.67\sin(\pi v)+0.49,\,
                         1.25\sin(\pi v)+1.04\}<21/4.
\]
For the first term use the tangent to $\sin(\pi v)$ at
$v=3/10$, for the second use $\sin(\pi v)\le\pi v$.
This completes the proof.

\clearpage
\addtocontents{toc}{\protect\quantities\protect\clearpage\protect\noindent
  {\protect\Large\protect\bfseries Contents \protect\enspace
   \protect\large\protect\mdseries (continued)}\protect\par}
\tocgroup{IV.\quad Returning to an exact leaf count}{%
A change of price can add several leaves at once. We compute the cost of moving
the two neighbors of a rational vertex. A second difference bounds the cost of
filling the gaps. Section~\ref{sec:repair} finishes the proof of Theorem~\ref{th:rate}.}
\section{Moving the last two neighbors}\label{sec:terminal}

The price calculation leaves one question open. If the cost per
leaf varies continuously, can we obtain every prescribed count?

\step{A missed count at order 6876}\label{st:priceexample}
Start with the first $3434$ splits of list $X$ and adjoin $96/193$
and $59/108$. Call the result $I$. The two best trees in
Section~\ref{sec:evencomp} at this order add $a=119/179$
or $b=73/128$. Check legality by successive mediants and apply
the sharper interval test of Section~\ref{st:two-columns}.
Each row gives $l$ with $l\le10^{18}g\le l+1$.
\begin{center}
\begin{tabular}{@{}lrr@{}}
\toprule
Split set & Leaves & $l$\\
\midrule
$I$                    &3437&1274266639519018284\\
$P=I\cup\{a\}$         &3438&1274266872971867586\\
$Q=I\cup\{b\}$         &3438&1274266872971840745\\
$U=I\cup\{a,b\}$       &3439&1274267106425993859\\
\bottomrule
\end{tabular}
\end{center}
Although $P$ wins at $3438$, we have
$\Delta=g(I)+g(U)-2g(P)\ge1276969\cdot10^{-18}$.
Since $G=3e^{2g}$, the arithmetic--geometric mean inequality gives
\[
 \tfrac12(G(I)+G(U))-G(P)\ge G(P)(e^\Delta-1)
                 \ge G(P)\Delta>4.8\cdot10^{-11}.
\]
For the last inequality keep terms through degree $18$ in the
exponential for $G(P)$ at its lower endpoint. The same strict
advantage holds after subtracting any linear price, because the
two neighboring counts average to $3438$. No price selects $P$.

For a general missing count we will join two active trees at a cut
and correct the small remaining error by changing disjoint branches.
To estimate the cost of one change we need a continuous coordinate
in which a single split advances by one.

\step{Where the last neighbor lies}
Use the scaled mesh bounds \eqref{eq:bounded}. For a reduced
$v=a/q$ with $p=q/R$ sufficiently small, put
\begin{equation}\label{eq:N}
 \beta=p/w(v)^{1/4},\quad A_0=(\pi^2/24)^{1/3},\quad
 N=A_0\beta^{-4/3},\quad L=1/(p^2N),\quad f_0=A_0 w^{1/3}.
\end{equation}
There are two incident leaves at an interior $v$, and one at
a global end. On each available side let $k$ be the last
neighbor denominator divided by $q$, so the scaled length is
$L/u$ with $u=k/N$. The allowed $k$ lie on a fixed translate
of the integers, advancing by one at each split retaining $v$.
All $u$ lie in a fixed compact positive interval by
\eqref{eq:bounded}. On each side stop at the first
$k_0\ge\nu N$, with $\nu>0$ sufficiently small that the
stops precede all positions of interest, including $u=1$.
As in Section~\ref{st:joined} all subsequent side intervals
are leaves. Stops at distinct vertices with sufficiently small
scaled denominators $p,p'$ are disjoint since their combined
length is $O_\nu(p^{-2/3}+(p')^{-2/3})<1/(pp')$.

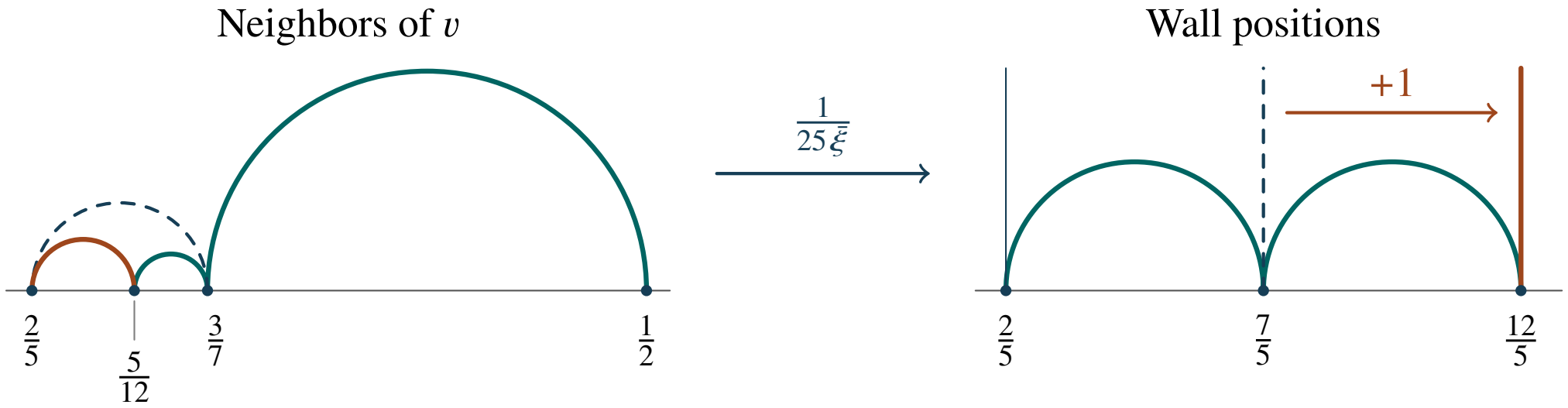
\begin{figure}[ht]
\centering
\begin{tikzpicture}[font=\small,line cap=round]
\draw[black!65,thin] (-.22,0)--(5.45,0);
\draw[sea,very thick] (5.25,0) arc(0:180:1.875)
   (1.50,0) arc(0:180:.3125);
\draw[ink,dashed,thick] (1.5,0) arc(0:180:.75);
\draw[rust,very thick] (.875,0) arc(0:180:.4375);
\foreach \x in {0,.875,1.5,5.25}{\fill[ink] (\x,0) circle(1.35pt);}
\node[below=2pt] at (0,0) {$\frac25$};
\node[below=2pt] at (1.57,0) {$\frac37$};
\node[below=2pt] at (5.25,0) {$\frac12$};
\draw[thin,black!50] (.875,-.09)--(.875,-.42);
\node[below] at (.875,-.38) {$\frac5{12}$};
\node[above] at (2.62,1.96) {Neighbors of $v$};
\draw[ink,thick,->] (5.85,1)--(7.67,1) node[midway,above] {$\frac1{25\bar\xi}$};
\begin{scope}[xshift=8.32cm]
\draw[black!65,thin] (-.26,0)--(4.75,0);
\draw[sea,very thick] (4.4,0) arc(0:180:1.1) arc(0:180:1.1);
\draw[ink,thin] (0,0)--(0,1.9);
\draw[ink,thick,dashed] (2.2,0)--(2.2,1.9);
\draw[rust,very thick] (4.4,0)--(4.4,1.9);
\draw[->,rust,thick] (2.4,1.52)--(4.2,1.52)
     node[midway,above] {$+1$};
\foreach \x/\qtext in {0/2,2.2/7,4.4/12}{%
  \fill[ink] (\x,0) circle(1.35pt);
  \node[below=2pt] at (\x,0) {$\frac{\qtext}5$};}
\node[above] at (2.2,1.96) {Wall positions};
\end{scope}
\end{tikzpicture}
\caption{The inversion reverses the order on the right of $v=2/5$.
Inserting $5/12$ replaces the dashed incident arc by the shorter
solid arc at $v$. In the strip the same move adds one unit semicircle
and shifts the wall one unit to the right.}
\label{fig:wall}
\end{figure}

\step{An interpolation in a strip}\label{st:strip}
In the original logarithmic coordinate put $\xi=\zeta-v$
on the right or $\xi=v-\bar\zeta$ on the left and
\[
                              z=\frac1{q^2\bar\xi}.
\]
The interval between successive neighbors of denominators
$r,r+q$ becomes $[j,j+1]$, $j=r/q$. All subtrees become
ordinary mediant trees on this unit interval, since a
descendant column with coefficients $i,l$ has position the
average of $j,j+1$ with weights $i,l$. Indeed both initial
columns have determinant of absolute value one with the
column at $v$. Circles orthogonal to the real line remain
such circles. The stopped and last incident arcs become
vertical lines $x=k_0,k$. We call the latter the wall.
For instance, the successive right neighbors $1/2,3/7,5/12$ of
$2/5$ give $k=2/5,7/5,12/5$ (Figure~\ref{fig:wall}).

Between the two sections the bottom consists of consecutive
unit semicircles. The entire periodic domain over such
semicircles maps conformally onto $\HH$ preserving the
vertical lines through grid points. For a grid translated to
the integers, exponentiate by $e^{2\pi i z}$, fill the center
of the resulting punctured Jordan domain and map to the disk
fixing zero with positive derivative. The boundary is a positive
radial graph. Conjugation symmetry preserves the positive real
radius. Lift by a logarithm with the imaginary axis fixed as
a set. The translation law and bijectivity follow from winding
number one. Thus on all permitted grid positions the domain
between the sections straightens to an ordinary half-strip,
with a height change independent of $k$ on integer sections.

Choose a fixed box of $\boldsymbol u$ with positive margins
around the required positions and a second fixed section on
each side at $k_0+j$ with integer $j\asymp N$, staying
$\asymp N$ short of every possible wall in the box. Let $g$
be the weighted payoff at the first sections, in straightened
heights. Stopping at the second sections or exit gives
\[
                         g=f+S T g .
\]
Here $f$ counts exits before reaching these sections, $S$
is the operator of hitting them with norm at most one, and
$T$ is the direct sum of the half-strip return operators from
the data on the first sections to the second. Only $T$ depends
on the moving walls. For width $l=k-k_0$ its kernel at
heights $y,t>0$ is $P_l(y-t)-P_l(y+t)$ with
\[
 P_l(u)=\frac{\sin(\pi j/l)}
                 {2l(\cosh(\pi u/l)-\cos(\pi j/l))}.
\]
This follows by odd reflection and exponentiation of a strip.
For real $l$ its norm on bounded functions is at most
$1-j/l$ by linear comparison. Uniformly in a fixed complex
neighborhood of the normalized widths $l/N$ the kernel is
holomorphic with bound $C N^{-1}e^{-c|u|/N}$. Indeed on
bounded $|u|/N$ its denominator after removing $2l$ stays
away from zero, and beyond this range the hyperbolic cosine
dominates. Cauchy's estimate on a smaller neighborhood gives
the same bound for one derivative in $l/N$. Thus $T$ is
holomorphic in operator norm and still has norm $\le1-c'$
after shrinking the neighborhood. Consequently
$g=(1-ST)^{-1}f$ is holomorphic also when two walls move
independently.

Let $b=L/R^2$, $e=\min(v,1-v)$. On the first sections $f$
is $O(b/(e+b))$ by the smooth upper bound in
Section~\ref{st:shield}, hence so is the continued $g$.
The operator of reaching a second section from the original
pole has norm $O(b(e+b))$ by the single-disk estimate,
as its diameter is comparable to $b$. The payoff at the
pole is a fixed term plus this operator applied to $Tg$.
After multiplication by $R^4$ the part depending on the
walls is thus $O(R^4 b^2)=O(N)$ in the complex neighborhood.

\step{Accuracy of the interpolation}\label{st:precision}
Extending counts affinely, we have for a constant $c_0$ depending
on the exterior
\begin{equation}\label{eq:analytic}
 \frac{J_F}{N}=c_0+\mathcal H(\boldsymbol u)+E(\boldsymbol u),
 \quad
 \mathcal H(\boldsymbol u)=\sum_i u_i+
 \begin{cases}
 (24/\pi^2)\,Q(1/u_-,1/u_+),&0<v<1,\\
 1/(2u^2),&v=0,1 .
 \end{cases}
\end{equation}
On a slightly smaller real box,
\begin{equation}\label{eq:cauchy}
              \|\nabla^j E\|\ll p\log^j(2/p),\qquad j=0,1,2 .
\end{equation}
Indeed match at a grid point. At every other grid point
the unnormalized error is $O(p^{-1/3})$ by
\eqref{eq:mass}, discarding the interactions of the incident
disks with the exterior and the short side disks of bounded
total cost. The isolated terms use \eqref{eq:positive} or
\eqref{eq:corner} exactly as in Section~\ref{st:joined}.
Division by $N$ gives $O(p)$. The error is holomorphic and
bounded by a constant on a fixed complex neighborhood, by
the interpolation and \eqref{eq:two-disks}. Bounded first
derivatives and grid spacing $1/N$ extend $O(p)$ to the real
box with a small margin removed.

For each coordinate use a fixed complex disk centered on the
real interval. On each half-disk the subharmonic function
$\log|E|$ is bounded above by $\log(Cp)$ on the diameter
and $\log C'$ on the remainder. Harmonic measure of the arc
in the central half is $O(|\Im u|)$ by reflection. Hence
$|E|\ll p$ on the circle of radius $c/\log(2/p)$. Cauchy's
formula proves the first derivative estimate. Apply the same
argument to each first derivative, bounded on a smaller
complex neighborhood by Cauchy's estimate, to obtain all
second derivatives.

The unique minimum of $\mathcal H$ is at $\mathbf1$ by
the reflected-pair inequality of Section~\ref{st:joined}. Its Hessian there is $3$ at
a global end, and at an interior vertex is
\begin{equation}\label{eq:matrix}
          A=\begin{pmatrix} a_1&-b_1\\-b_1&a_1\end{pmatrix},
       \qquad a_1-b_1=3,\qquad a_1+b_1=3\pi^2/8 .
\end{equation}
On the equal line the inverse square gives the first
eigenvalue. For coordinates $1\pm t$ the capacity term is
$1+\tfrac32\tan^2(\pi t/2)$ by \eqref{eq:two-disks}, giving
the second. In particular throughout any box $k_i=N+o(N)$
the Hessian in the $k_i$ of the interpolated $J_F$ is
$(A+o(1))/N$, uniformly for the given mesh bounds.

Suppose $J_G$ is within $\epsilon\le1$ of minimum.
By \eqref{eq:objective} the excess for $J_F$ is bounded.
Testing at the rounded equal point in \eqref{eq:analytic}
gives $\boldsymbol u=\mathbf1+o(1)$ uniformly. Vary each
coordinate by $\pm h/N$ with
$h=\max(1,\lceil\sqrt{N\epsilon}\rceil)$. These moves are
permitted and by \eqref{eq:rowchange} change $J_F$ by at
least $-\epsilon-O(h/R^2)$. Taylor's formula gives
\[
 |\partial_i(\mathcal H+E)|
   \ll \epsilon/h+R^{-2}+h/N\ll N^{-1}+\sqrt{\epsilon/N}.
\]
Use \eqref{eq:cauchy} and the positive lower Hessian bound
on the segment to $\mathbf1$. For each incident leaf $I$
we have proved
\begin{equation}\label{eq:precise}
 |k-N|\ll Np\log(2/p)+\sqrt{N\epsilon},\qquad
 \left| R^2|I|-\left(\frac{24}{\pi^2w(v)}\right)^{1/3}
              p^{-2/3}\right|\ll p^{1/3}\log(2/p)+\sqrt\epsilon .
\end{equation}
Here $|I|$ is the physical length. The same proof works for
$J_s$. With any fixed bounded excess the bounds hold with
constants depending on that bound.

\section{Comparing successive side intervals}\label{sec:translate}

A branch retaining $v=a/q$ cuts off whole side trees.
In the coordinate of Section~\ref{st:strip}, let $P_j$ denote
the split set in $[j,j+1]$ oriented in increasing $x$, where
$j=r/q$ and $r$ is the opposite integer denominator. We need
to compare these sets even on different rows.

\begin{lemma}\label{lem:interlace}
Suppose $P,Q$ satisfy \eqref{eq:bounded} and have excess
at most $\epsilon\le1$ for $J_G$ at the same price. Put
$p=q/R$, $K=t/p$ with $0<t\le C_0$. For large $K$ and
sufficiently small $\epsilon$,
\begin{equation}\label{eq:interlace}
       \sum_{K\le j\le2K}\#(Q_{j+1}\setminus P_j)
                                         \ll K\epsilon .
\end{equation}
Thus for active rows the split set in each side cell contains the next split set
of either row once $j$ is sufficiently large. On any consecutive
run of common side cells with $p\le t\le pj\le2t\le2C_0$
their total split difference, counting both directions, is
$O(t^{-2})$ for active rows.
\end{lemma}

For fixed multiples of $K$ the required cells are present
when $K$ is large. Indeed the progression starts at a ratio
at most one and ends at $k\asymp p^{-4/3}$ while $K\ll1/p$.
For $pj$ above a fixed large constant a side tree is always
a leaf by \eqref{eq:bounded}. We prove the preliminary estimates for any fixed upper
bound on the excess. Smallness is needed only for the last
absorption.

\step{Mass of a change}\label{st:lost}
For nested rows $P\subset Q$ with the mesh bounds, index the
leaves of $P$ split in $Q$ by $i$. Write $x_i,l_i$ for scaled
midpoint and length, $n_i$ for the number of inserted splits
there, and $E_i$ for the event of hitting the old disk but
none in its subdivision. Give paths mass $R^4$ times the
final weighted payoff times their probability in the smooth
domain. Then
\begin{equation}\label{eq:lost}
          n_i\ll l_i^2,\qquad
          \operatorname{mass}(E_i\cap E_j)
                 \ll\frac{n_i n_j}{|x_i-x_j|^2}\quad(i\ne j).
\end{equation}
Here $W\asymp1$ on each changed leaf. If its length is
bounded, both denominators are bounded above and below, and
the further depth is bounded. If it is long with smaller
denominator $b$, then $l_i\asymp b^{-2/3}$ and all further
splits retain that endpoint. There are $O(b^{-4/3})$ steps,
and the incident disk is shortened by a fraction
$\rho_i\ll n_i/l_i^2$, by \eqref{eq:tailcount}. Use $\rho_i=1$
for bounded lengths.

Here are the extra factors in the two-hit estimate. Write
$a_i=l_i/R^2$ and let $e_i$ be the distance of the base to
the nearer global end in physical units. An old disk has hit
probability $O(a_i(e_i+a_i))$. From its arc, moving distance
$a_i/2$ without exiting or hitting the shortened disk has
probability $O(\rho_i)$. Indeed the distance to that disk is
$O(\rho_i a_i)$, so for small $\rho_i$ use an internally
tangent full disk of radius $a_i/16$ and the logarithmic
escape probability in the annulus to twice this radius.
A path reaching below the real line has already exited.
After this move the remaining payoff is $O(a_i/(e_i+a_i))$
by Section~\ref{st:shield}. This also bounds the payoff at
first hit subject to missing the shorter disk, with the
additional factor $\rho_i$. For a changed interior leaf a move by a fixed fraction of $a_i$
is necessary to reach a nonzero label. Indeed its smaller
denominator $b$ in scaled units is bounded above. The corresponding
endpoint is at least $1/(Rb)$ from either global end, while
$a_i\ll R^{-2}b^{-2/3}=o(1/(Rb))$.
At an end write $s$ for horizontal distance from the retained
endpoint in units of $a_i$. The squared distance to the new
center minus its squared radius on the old arc is $\rho_i s$
in these units. Use the annulus at scale $s a_i$, since a
move of at least $s a_i/2$ is needed. For a Green function
in place of the payoff the corresponding bound is
$O(\rho_i a_i(e_i+a_i))$ because the pole lies outside the
collar and a move of fixed fraction of $a_i$ is necessary.

For two bounded disks use \eqref{eq:pair}. If two long disks
share the smaller endpoint, their lengths are comparable.
A path from one arc to the other must move by at least
$s a_i/2$. Use the same scale-$s a_i$ estimate on the first
and the restricted payoff on the second. Summing both orders
costs $O(\rho_i\rho_j l_i^2)$ as required. Otherwise, when
one is sufficiently long the separation $D=|x_i-x_j|$ exceeds
any fixed required multiple of both lengths by separation
of the smaller endpoints, whose denominators are bounded
above. After escape from the first disk the probability of
hitting the second times its restricted payoff bound is
$O(\rho_j(l_j/D)^2)$ times the local smooth payoff, by the
proof of \eqref{eq:shield}. At escape just beyond $x=1$
the same argument uses the entire straightened quadrant and
$|\zeta-1|$ in place of $e+y$. Multiplying the estimates and
adding the two orders gives $O(\rho_i l_i^2\rho_j l_j^2/D^2)$.
This proves \eqref{eq:lost}.

We record a corresponding field estimate. For either the
weighted payoff or the Green function denote its smooth value
by $U_0$ and its value on a row by $U_P$. At a point of scaled
distance $D_i$ from a changed midpoint, with $D_i$ a sufficiently
large multiple of $l_i$, the relative change due to stopping
on this arc is at most
\begin{equation}\label{eq:onechange}
                      C\rho_i l_i^2/D_i^2\ll n_i/D_i^2 .
\end{equation}
This is the same proof, using the smooth bound on the finer
field after the old hit multiplied by the escape factor.
For multiple changes add the bounds. For arbitrary $P,Q$
use their intersection and union, which preserve the two
mesh bounds. If the rows each have excess at most $\epsilon$,
the new rows have excess at most $2\epsilon$ by submodularity
of $J_G$.

\step{Fields above the unit cells}\label{st:above}
In a band $x\asymp K$, $0<y\le x/4$ in the inverted coordinate
$z=x+iy$, the smooth fields have the following leading forms,
with relative errors $o(1)$ also after applying $K\partial_x$
to the relative errors,
\begin{equation}\label{eq:tops}
 \frac{a_v y}{q^2(x^2+y^2)}\quad(0<v<1),\qquad
 \frac{2g_0}{\pi}\arctan(y/x),\quad
 \frac{c_v xy}{(x^2+y^2)^2}\quad(v=0,1).
\end{equation}
Here $a_v$ is the smooth inward derivative at an interior
vertex. At an end use the middle expression for a payoff
of adjacent value $g_0>0$ and the last with $c_v>0$ for
the Green function or a probability with zero data on both
sides. Indeed $|\xi|\asymp1/(q^2 K)$ before inversion.
At an interior vertex reflect on a disk of radius comparable
to $1/q$. The positive half-disk Poisson kernel, after
factoring out height, gives relative error $O(q|\xi|)$ and
derivative in $\xi$ of size $O(q)$ for the relative error.
At the ends use the squared charts of Section~\ref{sec:rate}
and subtract the angular interpolation of the data. Thus
$U_0\asymp A y$ in each case for a common scale $A$ on
the band, and $\partial_x U_0\le-cU_0/K$.
The inverted strip up to these heights contains no other
boundary since $|\xi|\ll1/(q^2 K)$, and at a global end
it is inside the quadrant.

Take $Y=K/(C_1\log K)$ with $C_1$ a fixed large constant.
On neighborhoods of radius $Y/4$ about the line $y=Y$ in
the band, the relative loss of either field on any row is
\begin{equation}\label{eq:above}
                  O\big(\log^2 K\,(p+p^{2/3}t^2)\big).
\end{equation}
Indeed in scaled physical lengths distances to midpoints at
distance $d$ from $v$ are $\gg (d+1/(pt))/\log K$. Use
\eqref{eq:shield} and sum \eqref{eq:mass}, including the
incident disks separately with squared lengths $O(p^{-4/3})$.
More explicitly, on dyadic scales with $d\le1/p$ the
nonincident mass divided by $d^2$ sums to $O(p)$.
For $d\ge1/p$ the corresponding series sums
$O(d^{-1}+p^{4/3}d^{-2/3})$, again $O(p)$. At the incident
disks use the lower distance bound $1/(pt\log K)$.
The displayed bound is $o(1/\log K)$ since $p\le C_0/K$.
The interior gradient estimate for the difference on those
disks therefore gives $\partial_x U_P\le-c' U_P/K$ on
the horizontal line.

Consider two rows with bounded excess. For an integer shift
$1\le T\le K/8$ we will use
\begin{equation}\label{eq:topshift}
 U_P(x+iY)\ge(1+c T/K)U_Q(x+T+iY)
                       \qquad(2K/3\le x\le8K/3).
\end{equation}
First we prove it for $T\gg K^{1/3}$. At the same point on
the line compare the intersection and union of the rows.
For nonincident changes use \eqref{eq:onechange} with
$n_i\ll l_i^2$, costing $O(p\log^2 K)$ as above. Incident
changes number $O(p^{-2/3})$ by \eqref{eq:precise} for
bounded excess, so cost $O(p^{4/3}t^2\log^2 K)$.
Both bounds are $o(T/K)$ in this range, because
$p\ll K^{-1}$ and $T/K\gg K^{-2/3}$. Integrating the
negative derivative proves \eqref{eq:topshift}. We extend
it to $T=1$ below.

\step{From a horizontal line down to the arcs}\label{st:barrier}
The following comparison is independent of the shape of the
bottom. This matters at a point arbitrarily close to a cusp.

\begin{lemma}\label{lem:wall}
In $0<x<L$, $h(x)<y<Y$, with $h$ continuous and $0\le h<Y$,
let $V\ge0$ be harmonic and at least $B>0$ on top. Let $W$
be bounded above and subharmonic, nonpositive on top and
bottom and at most $B$ on the sides, in the boundary limit
sense. If $d=\min(x,L-x)\ge 8Y$, then
\[
                    W(z)\le C e^{-c d/Y} V(z).
\]
\end{lemma}
\begin{proof}
Map the quadrilateral conformally to $(0,M)\times(0,1)$,
preserving the sides, and write $(a,t)$ for the image of
$z$. The vertical through $z$ becomes a crosscut $\Gamma$
joining bottom to top. To its left the absolute derivative
$\rho$ of the inverse has $\int\rho^2\le xY$ by area.
Extend $\rho$ by zero to the right.

For $0<r<1$ walk from $(0,r)$ horizontally to $\Gamma$.
If $\Gamma$ extends past $a+1$, turn at $(a+r,r)$ when
necessary and walk vertically to $\Gamma$, possible by
connectedness. In either case the length is at most $a+2$
and the $\rho$-length at least $x$. Cauchy--Schwarz along
the paths and integration in $r$ give
$x^2\le 2(a+2)xY$, since each of the two families sweeps
the rectangle at most once. The same holds on the right,
so $\min(a,M-a)\ge d/(4Y)$.

In the rectangle the linear function $Bt$ is bounded by
$V$ plus the two side contributions with boundary data $B$.
These also majorize $W$. From the left the half-strip bound is
\[
 \frac{4B}{\pi}\sum_{n\ {\rm odd},\,n>0}
        e^{-n\pi a}\frac{\sin(n\pi t)}n\ll Bt e^{-\pi a},
\]
and likewise from the right. At distances at least two the
two bounds sum to less than $Bt/2$, proving the claim.
\end{proof}

Suppose $P^+$ refines $P$ and $Q^-$ coarsens $Q$, both under
the mesh bounds with fixed constants. Translate $Q^-$ back
by $T$. Assume that between $2K/3$ and $8K/3$ below height $Y$
its domain lies inside that of $P^+$. Wherever
\eqref{eq:topshift} holds, we then have
\begin{equation}\label{eq:downshift}
 U_{P^+}(z)\ge(1+c' T/K)U_{Q^-}(z+T)
     \quad(K\le x\le2K+1,\ 0<y\le Y)
\end{equation}
on the translated domain, including the comparison of inward
derivatives at common open arcs.

Indeed apply Lemma~\ref{lem:wall} on the translated domain
in \eqref{eq:topshift} with $V=U_{Q^-}(z+T)$ and
$W=(1+cT/K)V-U_{P^+}(z)$. A split replaces a disk by two subdisks, enlarging the domain.
Thus $U_{P^+}\ge U_P$ and $U_{Q^-}\le U_Q$, giving the top
inequality. On the bottom $V=0$. By \eqref{eq:above}
and the smooth bound, $V\gg AY$ on top and $W\ll AY$ from
above on the sides, so a fixed rescaling of $W$ suffices.
For large $C_1$ the relative error is $O(K^{-4})$.
Divide by distance on common arcs to compare derivatives.

\step{Testing a subset of missing splits}\label{st:shift}
For $K/2\le j\le3K$ compare $P_j$ with $Q_{j+T}$ translated
back. Index by $i$ the leaves of $P$ split in the translated
row. Use $x_i,l_i,n_i$ as before, counting all splits inside
such a leaf in the second row. For an arbitrary subset $S$
of these indices in cells $K\le j\le2K$ we have whenever
\eqref{eq:topshift} holds
\begin{equation}\label{eq:subtest}
 \frac{T}{K}\sum_{i\in S}n_i\ll
           \epsilon+\sum_{i\in S,\ l\notin S}
                         \frac{n_i n_l}{|x_i-x_l|^2}.
\end{equation}
Here the complementary indices range only over the comparison
band. Write $E$ for them. Adding indices to $P$ inserts each
whole missing subtree. Subtracting them from $Q$ restores the
unsplit leaves at the translated positions. These operations
are legal because the indicated intervals are nodes in the
two trees. Column addition shows the mesh bounds persist,
since corresponding initial denominators have bounded ratios.

Compare the two refinements
\[
               P+E\longrightarrow P+E+S,\qquad
               Q-S\longrightarrow Q .
\]
Before and after, the first domain contains the translated
second one on the band. On tested cells the old arcs agree
where changed and elsewhere the first row uses the union of
the splits. Apply \eqref{eq:downshift} to the old Green functions
and then to the new payoffs. Integrating the latter against
the old exit densities on the changed arcs gives
\[
 F_R(P+E)-F_R(P+E+S)\ge
 (1+c'T/K)^2\big(F_R(Q-S)-F_R(Q)\big).
\]
Indeed the density is the inward Green derivative divided by
$2\pi$, times arclength, invariant in the common chart.
The first drop exceeds $F_R(P)-F_R(P+S)$ by at most a
constant times the pair sum by \eqref{eq:lost}, since every
extra path must lose hits of both kinds. With $a=\sum_{i\in S}n_i$
the two price tests and \eqref{eq:rowchange} give
\[
 F_R(P)-F_R(P+S)\le a+\epsilon+O(a/R^2),\qquad
 F_R(Q-S)-F_R(Q)\ge a-\epsilon-O(a/R^2).
\]
As $K\le C_0 R$, the transfer terms can be absorbed. This
proves \eqref{eq:subtest}.

\step{The cost of crossing a cut}\label{st:longshift}
Give each $x_i$ mass $n_i\ge1$, and suppose the mass within
every radius $r$ of a cut is at most $Dr$. If $H$ is the
total mass, then
\begin{equation}\label{eq:crosscut}
 \sum_{i\ {\rm left},\,l\ {\rm right}}
       \frac{n_i n_l}{|x_i-x_l|^2}\ll D^2\log(2+H),\qquad
 \sup_{i\ {\rm left}}\sum_{l\ {\rm right}}
       \frac{n_l}{|x_i-x_l|^2}\ll D^2 .
\end{equation}
No point is closer than $1/D$. Group pairs by the larger
distance to the cut, in dyadic ranges $[r,2r)$. Each range
costs $O(\min(Dr,H)^2/r^2)$ for the first sum and
$O(D/r)$ for the second.

The count in a side interval is $O(t^{-2})$ under
\eqref{eq:bounded}. At denominator scale $b\ge c t$ below
a fixed small constant there are $O(1+t^{-2}b^2)$ vertices
by separation and $O(b^{-4/3})$ splits on either incident
progression by the split bound. Sum dyadically, including
the bounded trees left when both denominators exceed this
small constant. We also record that in any interval of
length $d$ the sum of squared lengths of leaves contained
there with smaller denominator $\ge b_0$ is
\begin{equation}\label{eq:intervalmass}
                             O(d+b_0^{-4/3}).
\end{equation}
For denominators $\ge1$ use total length, otherwise sum
$O((1+d b^2)b^{-4/3})$ by the same argument and \eqref{eq:wl}.

\step{From long shifts to one step}\label{st:cutsmall}
Write $d_j(T;P,Q)=\#(Q_{j+T}\setminus P_j)$ and let
\[
 H=\sum_{K/2\le j\le3K}d_j(T;P,Q),\qquad z=t^2H/K .
\]
By the count per cell $z\ll1$. We improve this estimate
twice. On each side of the middle band $[5K/4,7K/4]$ there
is room in $[K,2K]$ for cuts in a range of scaled physical
length $\gg K/t^2$. For $H>0$ the covering bound in
Section~\ref{st:cuts} gives a cut on each side with $D=Cz$
in \eqref{eq:crosscut}. Test all indices between the cuts
in \eqref{eq:subtest}. If $z_0$ denotes the normalized mass
on the middle band, the first bound gives
\begin{equation}\label{eq:longshift}
 Tz_0\ll t^2(\epsilon+z^2\log(2+H))
             \ll\epsilon+z^2\log(2K),
\end{equation}
since $t^2\log(2+K/t^2)\ll\log(2K)$.

For $K^{1/3}\ll T=o(K)$ this first gives
$z_0\ll\log(2K)/T$. We can cover any fixed band $j\asymp K$
by boundedly many such middle bands, changing $K,t=pK$ by
fixed factors and keeping $T$ fixed. This only enlarges the fixed upper bound on $t$.
Thus the same bound holds for $z$. A second use of \eqref{eq:longshift} gives
$z\ll\epsilon/T+T^{-3}\log^3(2K)$.

Choose $T=\lceil K^{1/3}+\sqrt{K\epsilon}\rceil$. For
$s=0,1$ we have
\[
 d_j(s;P,Q)\le d_{j+s-T}(T;P,Q)+\#P_{j+s-T}-\#P_j
                       +d_{j+s-T}(T-s;P,P).
\]
Indeed the last three terms count $P_{j+s-T}\setminus P_j$.
Both shifts $T,T-s$ satisfy the preceding bounds, and the
signed counts telescope up to $O(Tt^{-2})$ at the ends. Hence
\begin{equation}\label{eq:shortmass}
 \frac{t^2}{K}\sum_{K/2\le j\le3K}d_j(s;P,Q)
       \ll T/K+\epsilon/T+T^{-3}\log^3(2K)
       \ll K^{-2/3}+\sqrt{\epsilon/K}.
\end{equation}

We deduce the useful bound, with $d_i$ now the distance from
the original scaled midpoint to the base vertex $v$,
\begin{equation}\label{eq:exterior}
           \sum_{i\ {\rm nonincident}}n_i/d_i^2\ll p^{3/2}
\end{equation}
for changes between nested rows of bounded excess. Use
\eqref{eq:shortmass} with $s=0$, giving $O(\sqrt K\,t^{-2})$
changes on the band.
At distances $\gg p^{-2}$ use $n_i\ll l_i^2$ and
\eqref{eq:mass} to get $O(p^2)$. Closer to $v$ both initial
side cells at its birth have length at least $p^{-2}$,
with one such cell at an end. All nonincident changes there
are inside common side intervals. Those with bounded $j$ are
already covered by the preceding distance bound, and those
with $pj>C_0$ cannot split for large enough $C_0$. On each
remaining dyadic band multiply the count bound by $O((pt)^2)$,
giving $O(p^{3/2}\sqrt t)$. Sum up to $t=C_0$.

We can now use \eqref{eq:topshift} even for $T=1$. In the
same-point comparison of the two rows, \eqref{eq:exterior}
applied to the intersection and union improves the nonincident
error to $O(p^{3/2}\log^2 K)=o(1/K)$, and the incident error
already has this property. Thus \eqref{eq:subtest} holds at
one step.

Repeat the cut test at $T=1$, using the second bound of
\eqref{eq:crosscut}. If $a$ is the mass between the cuts,
\[
          a/K\ll\epsilon+z^2 a,\qquad
                  Kz^2\ll K^{-1/3}+\epsilon
\]
by \eqref{eq:shortmass} with $s=1$. For large $K$ and small
$\epsilon$ absorb the last term. This proves
\eqref{eq:interlace} on the middle band, hence on the full
band by the same covering.

For active rows, apply the inclusions to all four ordered
pairs from $P,Q$. The intersection at one position contains
the union at the next. Subtracting their sizes and summing
bounds the total symmetric difference by the first union size
$O(t^{-2})$. For bounded $K$ use the count per cell directly.
This proves Lemma~\ref{lem:interlace}.\hfill$\square$

\step{Changing the exterior of a terminal trial}\label{st:exterior}
Take two rows with bounded excess in $J_G$ at a common price
and the mesh bounds. At a vertex of sufficiently small $p$
keep their respective exteriors to the common stops of
Section~\ref{sec:terminal}. For the same terminal positions
on both, the cost of any one step differs between these
exteriors by
\begin{equation}\label{eq:exteriorstep}
                           O(p^{3/2}+R^{-2})
\end{equation}
uniformly throughout the box of Section~\ref{st:precision}.
Indeed bound the difference for $F_R$ by that between the
intersection and union exteriors by monotonicity of the gain.
A changed hit in the moving disk must meet a changed hit in
the exterior. Each such exterior leaf has smaller denominator
bounded above, so its distance $d_i$ from $v$ is $\gg1/p$
by separation, much greater than the moved length
$O(p^{-2/3})$. The comparison of the two midpoints is valid
also for long leaves by the argument of \eqref{eq:lost}.
Sum \eqref{eq:lost} for the one step against the other
changes using \eqref{eq:exterior}. The latter estimate is
applied to the original intersection and union, whose
nonincident changes are exactly the exterior changes.
The hybrid rows only need the mesh bounds. Finally use
\eqref{eq:rowchange} at both ends.

\section{Joining two active trees at a cut}\label{sec:splice}

By \eqref{eq:super}, any two active trees at a price are
nested in split sets. For incomparable ones the union and
intersection would strictly improve their combined score.
Moreover every active tree at a higher price is contained
in every active tree at a lower price, by assigning the union to the lower
price as in Section~\ref{st:translation}.

\step{At most one step on a long branch}\label{st:onejump}
At a common price suppose two rows satisfy the mesh bounds
and have excess at most $\epsilon\le1$. At a vertex of
small scaled denominator $p$ let $h$ be the largest absolute
difference of their terminal positions. Then
\begin{equation}\label{eq:jump}
                        h\ge2\quad\Longrightarrow\quad
                        h^2\ll N\epsilon .
\end{equation}
Pass to the intersection and union. Their positions are the
coordinatewise minima and maxima, and their combined excess
is at most $2\epsilon$. Write these positions as $k$ and
$k+\boldsymbol h$, $h_i=h$. Transfer $r=\lfloor h/2\rfloor$
steps in coordinate $i$ from the larger to the smaller.
By \eqref{eq:precise} all positions in the intervening box
are $N+o(N)$. Compare both moves in the same exterior by
\eqref{eq:exteriorstep} and transfer to $J_F$ using
\eqref{eq:rowchange}. The error is $o(r/N)$ since $R\ge1/p$.
Integrating the Hessian in Section~\ref{st:precision} on the
parallelogram spanned by $r e_i$ and $\boldsymbol h-r e_i$
gives combined cost change
\[
      -\frac rN\big(a_1(h-r)-b_1 h_j+o(h)\big)
                                              \le -c h^2/N
\]
at an interior vertex, since $a_1/2>b_1$ and $h_j\le h$.
At a global end use $a_1=3,b_1=0$. Both trial costs are
at least the minimum, proving \eqref{eq:jump}. In particular
for two active rows the change inside any one old leaf
consists of boundedly many splits. At small $p$ only a
single step is possible and otherwise the remaining depth
is bounded.

\step{A local count}\label{st:localcount}
Suppose a physical cell of scaled denominators $p,r\in[t,2t]$
is present in two active trees, with $R^{-15/31}\ll t\le1$.
Their counts inside it differ by
\begin{equation}\label{eq:cell}
                               O_\eta(t^{-22/15-\eta}).
\end{equation}
For small $t$ both endpoints are interior and the ratio
of physical length to distance from the ends is $O(1/(Rt))$
by their integer denominators. In this cell all rows used
below have sum of squared scaled lengths $O(t^{-2})$ by
\eqref{eq:intervalmass}. Thus for the weight $w_0$ at any
point of the cell,
\[
                        F_R=w_0 C+O(1/(Rt^3))
\]
by \eqref{eq:positive}, also for just the middle. An active
tree is within $O(1)$ of the $J_F$ minimum. Hence
\eqref{eq:middle} gives an isolated trial of excess
$O(t^{-1/3}+1/(Rt^3))=O(t^{-14/15})$. Apply
\eqref{eq:flatcount} and restore the $O(t^{-4/3})$
changed steps. The two estimates have the
same main term. This proves \eqref{eq:cell}, with bounded
$t^{-1}$ immediate from the depth bound. The proof permits
fixed changes in the comparability constants, by rescaling
the compact interval in \eqref{eq:active}.

For active $P\subset Q$ put mass $n_i$ at the scaled midpoint
$x_i$ of each changed leaf as in \eqref{eq:lost}, and call
the resulting measure $\nu$. Then
\begin{equation}\label{eq:window}
       \nu(I)\ll_\eta X^{15/19+\eta}
       \qquad(|I|=X,\ R^{1/2}\le X\le R^{30/31}).
\end{equation}
Take the Farey partition at cutoff $RU$ with
$U=\lfloor R X^{-1/2}\rfloor/R$, splitting every node whose
integer denominator sum is at most the cutoff. Both trees
contain it by the leaf bound. Each cell has scaled denominators
$p\le r$ in some orientation, $U/2<r\le U$, and length
at least $U^{-2}\ge X$, so the window meets boundedly many.
If $p\ge r/2$, bound the full cell difference by
\eqref{eq:cell}, costing $O_\eta(X^{11/15+\eta})$.
Nesting permits this even for a partial cell.

Otherwise follow the branch retaining $p$ to the last common
side interval. Its successive side cells have denominators
$u,u+p$, $u=r+jp$. For the two possible partial intervals
at the ends of the window use \eqref{eq:cell} again or
bounded depth. For whole side intervals with $u<t_0=X^{-15/38}$
sum \eqref{eq:cell} against their lengths $\asymp u^{-2}$.
This costs $O_\eta(X t_0^{8/15-\eta})$. For
$t_0\le u\le C_0$ use Lemma~\ref{lem:interlace} on each
dyadic band, costing $O(t_0^{-2})$ in total. Larger side
interval denominators admit no splits, and the last incident
leaf costs at most one step by \eqref{eq:jump}. These bounds
give \eqref{eq:window}.

\step{Placing the cut}\label{st:splicecost}
Fix a supporting price for $m$ and take $P\subseteq Q$ of
extreme active counts. Let $S_y$ make just those changes of
$P$ into $Q$ whose midpoints are $\le y$, and $S_y'$ just
the others. For any admissible $X$ in \eqref{eq:window} and
any $\rho>0$, some such prefix satisfies
\begin{equation}\label{eq:splice}
 \begin{aligned}
   |n(S_y)-m|&\ll_\rho X^{15/19+\rho},\\
   J_G(S_y)-\min J_G&\ll_\rho X^{-8/19+2\rho}\log m
                                               +m^{-4/15+\rho}.
 \end{aligned}
\end{equation}
If an extreme count equals $m$, use that tree. Otherwise put
$y_0$ at the crossing midpoint. Apply the covering estimate
of Section~\ref{st:cuts} to the mass restricted to
$[y_0-2X,y_0+2X]$. By \eqref{eq:window} we can choose
$|y-y_0|\le X/2$ with
\[
               \nu([y-d,y+d])\ll_\rho d X^{-4/19+\rho}
                                           \qquad(d>0).
\]
For $d\ge X$ cover by intervals of length $X$. The count
bound follows by including the crossing jump.

The two new counts sum to the two old ones. The sum of
fixed-tip losses increases by at most
$\sum_{x_i\le y<x_j}\operatorname{mass}(E_i\cap E_j)$.
Indeed paths hitting a final disk of $Q$ contribute equally.
Off this event the difference of the two sums of indicators
is one exactly when hits are lost on both sides of the cut.
By \eqref{eq:lost} and the first bound of \eqref{eq:crosscut}
this costs $O_\rho(X^{-8/19+2\rho}\log m)$ in all.
By \eqref{eq:rowchange} replacing the two
cost differences by $J_G$ differences costs
$O((n(Q)-n(P))/R^2)=O_\rho(m^{-4/15+\rho})$
by \eqref{eq:active}. Since $S_y'$ cannot improve the minimum,
this proves \eqref{eq:splice}.

\section{Imposing the leaf count}\label{sec:repair}

A cut need not give exactly $m$ leaves. We now pay for the
remaining leaves by a second difference. This avoids having
to predict which particular splits are cheap.

\step{The cost of moving in either direction}\label{st:moves}
Suppose a tree satisfying \eqref{eq:bounded} has excess
$\delta_0\le1$ in $J_G$, at price $\mu\asymp m^{-2}$.
Take all reduced vertices $v=a/q$ with $Q\le q\le2Q$,
where $1\ll Q\ll\sqrt m$ and $Q/\sqrt m\to0$. There are
$M\asymp Q^2$ of them by M\"obius inversion, and all occur
by the leaf bound. On the right of $v$ let $c_v^+,c_v^-$
be the changes in $J_G$ from advancing or retreating the
last neighbor by one step. By \eqref{eq:precise} both
positions lie past the stop of Section~\ref{sec:terminal}.
Each move changes just one split, and the stops are disjoint.

For $T=(\sqrt m/Q)^{4/3}$ we have $N\asymp T$ at each
vertex. The first derivative cancels between the two moves.
Integrate the second derivative in Section~\ref{st:precision}
against the triangular kernel $(1-|x|)_+$ and use
\eqref{eq:rowchange} on each step. This gives
\[
                c_v^++c_v^-\ll T^{-1}+R^{-2}\ll T^{-1}.
\]
For either sign, submodularity bounds the cost of any set
of moves by the sum of their individual costs. This applies
also to deletions since reversing inclusion preserves
submodularity. Making all $M$ moves cannot save more than
the excess. Thus
\[
       -\delta_0\le \sum_v c_v^\pm
             \le O(M/T)-\sum_v c_v^\mp\le O(M/T)+\delta_0 .
\]
The $h$ cheapest moves of the chosen sign therefore add or
remove any $0\le h\le M$ leaves at cost at most
\begin{equation}\label{eq:budget}
                        C h/T+h\delta_0/M .
\end{equation}

\step{Balancing the two costs}
Choose $M$ of order $m^u$. A cut of width
$X=m^{19u/15}$ in \eqref{eq:splice} costs $m^{-8u/15}$
up to small powers and leaves at most $m^u$ steps up to the same small powers.
The term $m^u/T$ in \eqref{eq:budget} has the same order
when $8u/15=2/3-5u/3$. Put
\begin{equation}\label{eq:trials}
     u=10/33,\qquad s_0=\tfrac23(1-u)=46/99,\qquad
     \gamma=s_0-u=16/99 .
\end{equation}
For a supporting price $\mu$ at $m$ and $h=|v|\le m/2$ we claim
\begin{equation}\label{eq:repair}
 \begin{aligned}
 D_\mu(m)&\ll_\eta m^{-\gamma+\eta},\\
 |G_{m+v}-G_m-\mu v|&\ll_\eta\mu h\big(m^{-s_0+\eta}+(h/m)^{2/3}\big).
 \end{aligned}
\end{equation}
Take $Q=C_1m^{u/2}$ with $C_1$ fixed large enough for $M\ge2m^u$.
Then $T\asymp m^{s_0}$. In \eqref{eq:splice} take $X=m^{38/99-\eps}$,
admissible by \eqref{eq:support}. For $\eps$ small compared to $\eta$
and $\rho$ small compared to $\eps$, the resulting tree is within
$m^u$ leaves of $m$, has excess $O_\eta(m^{-\gamma+\eta})$ and
inherits the mesh bounds from the two active trees. Apply
\eqref{eq:budget} to reach $m$, proving the first claim.

By \eqref{eq:size} and \eqref{eq:support},
$|G_{m+v}-G_m|\ll h/m^2\asymp\mu h$. Thus a sequence on which
the ratio in the second estimate tends to infinity must have
$h=o(m)$.

Start at whichever of $m,m+v$ has smaller $D_\mu$.
A winner at that count satisfies \eqref{eq:mesh} and has excess
$\delta_0\le D_\mu(m)$. Now take $Q=C_1\sqrt{m^u+h}=o(\sqrt m)$,
so $M\asymp m^u+h$ and $M\ge h$. Moving to the other count by
\eqref{eq:budget} bounds $|D_\mu(m+v)-D_\mu(m)|$ by
$O(h/T+h\delta_0/M)$. Since $T^{-1}\asymp((m^u+h)/m)^{2/3}$
and $\delta_0/M\ll_\eta m^{-s_0+\eta}$, this proves \eqref{eq:repair}.
For all $m+v\ge1$ we also have $D_\mu(m)-D_\mu(m+v)\ll_\eta h m^{-s_0+\eta}$
by nonnegativity when $h>m^u$.

\step{Recovering the order law}
To finish Theorem~\ref{th:rate}, take a supporting price,
so $R^2\sim 2m/B$.
By \eqref{eq:price}, \eqref{eq:objective} and \eqref{eq:repair}, with $v=2m/(BR^2)$,
\[
 \frac{G_\infty-G_m}{\Phi'(\sigma_\infty)}
   =\frac{B^2}{4m}\big(1-(v-1)^2\big)
     +D_0\left(\frac{B}{2m}\right)^{4/3}v^{4/3}
     +O_\eta(m^{-3/2+\eta}).
\]
Testing $v=1$ gives a lower bound with the same error, since
$D_\mu(m)\ge0$ for every price. For the upper bound the linear
variation $O(m^{-4/3}|v-1|)$ is absorbed by the negative square
at cost $O(m^{-5/3})$. Return first to $\sigma$ and then to
$\delta=\sin(\pi\sigma)$. The quadratic errors are $O(m^{-2})$.
Taking $n=2m$ gives \eqref{eq:direct} with \eqref{eq:constants},
and replacing $2m$ by $2m+1$ changes only the error.

At $n=N(\epsilon)$ the loss is below $\epsilon$ and at $n-1$
it is at least $\epsilon$. Substitution on both sides gives
$n\sim\mathcal C/\epsilon$, then \eqref{eq:inverse} by one
Taylor expansion. Finally \eqref{eq:repair} with $v=1$ and
\eqref{eq:support} give
$m^2(G_{m+1}-G_m)=\Lambda+O_\eta(m^{-4/15+\eta})$.
Changing variables gives \eqref{eq:spacing}.\hfill$\square$

\step{Where the leaves accumulate}\label{st:distribution}
The same constant $B$ determines how a large tree distributes
its leaves. Suppose $P_m$ has $m$ leaves and
$\sigma_m-\sigma(P_m)=o(m^{-1})$. If $x_I$ is the left
endpoint of leaf $I$, then for every continuous $f$,
\begin{equation}\label{eq:density}
        \frac1m\sum_{I\in P_m} f(x_I)\ \longrightarrow\
        \frac{\int_0^1 f(x)\sqrt{w(x)}\,dx}{\int_0^1\sqrt w}.
\end{equation}
To see this, take a subsequential weak limit $\nu$ of the
empirical probability measures and put $R^2=2m/B$. We have
$R^4 F(P_m)=m+o(m)$ by \eqref{eq:quadratic} and the order
law. Give each leaf a positive continuous cost $a(x_I)$.
We claim
\[
              1+\int a\,d\nu\ \ge\
                         \frac{2\kappa}B\int_0^1\sqrt{aw}.
\]

First work with finitely many separated interior Farey cells
$J$, all with length divided by distance to the ends at most
$\epsilon$. They occur in the tree eventually since its
mesh tends to zero. Let $K_J$ be the union of the leaf disks
there. Then $\sum_J F(K_J)\le(1+o(1))F(P_m)$. Indeed, after
a first hit at height $y$ in one cell, reaching another
requires leaving a fixed half-disk before hitting the real
axis, with probability $O(y)$. At the second hit the smooth
payoff is $O(\operatorname{mesh}(P_m))$ by reflection on an
interior arc, whereas at the first it is $\gg y$. Stopping
at the two hits bounds the overcount by $o(F(P_m))$ for
this fixed family.

In original lengths, \eqref{eq:positive} gives
$F(K_J)\ge w_J C(K_J)$ with $w_J=(1-O(\epsilon))\min_J w$.
Put $a_J=\min_J a$. For endpoint denominators $q,r$ the
cost in this cell alone is bounded below by
\[
 a_J n_J+R^4 w_J C(K_J)
 \ \ge\ a_J E(q/T,r/T)
 \ =\ \kappa R^2 |J|\sqrt{a_J w_J}+o(R^2),
 \qquad T=R(w_J/a_J)^{1/4},
\]
where $n_J$ counts the leaves in $J$. We used scaling and
\eqref{eq:induct} at fixed $q,r$. Sum and divide by $m$.
Take finer families covering all but a vanishing length,
then let $\epsilon$ decrease to zero. Such families follow
by partitioning a compact interior interval into small
Farey cells and refining once more to discard arbitrarily
short end pieces of each cell. This proves the claim.

Equality holds at $a=1$ by \eqref{eq:kappa}. Taking
$a=1+t f$ for both signs of small $t$ and differentiating
at zero determines $\int f\,d\nu$, proving \eqref{eq:density}.

\step{The longest intervals}
Put $b=B^2/4$. Every reduced vertex $v=a/q$ with
$q=o(\sqrt m)$ occurs in every winning tree for large $m$
by \eqref{eq:mesh}. For every leaf $I$ incident to it,
\begin{equation}\label{eq:scale}
 |I|=\left(\frac{24b}{\pi^2w(v)}\right)^{1/3}
                   (mq)^{-2/3}(1+o(1)).
\end{equation}
This follows from \eqref{eq:precise} with
$\epsilon=D_\mu(m)$ and $R^2\sim m/\sqrt b$. In particular
the two sides of any fixed interior fraction have asymptotically
equal lengths. For a leaf with smaller denominator $q$,
$W\asymp q^2|I|^3$ in the original units, so only bounded
$q$ can give the longest leaf by \eqref{eq:mesh}. Hence
\[
       \lim_{m\to\infty}m^{2/3}\max_{I\in P}|I|
       =\max_{a/q\in[0,1]}\left(\frac{24b}{\pi^2 q^2 w(a/q)}
                                                   \right)^{1/3},
\]
where $P$ may be any maximizing tree at count $m$ and the
maximum on the right is over reduced fractions.

\tocgroup{V.\quad How much freedom remains in the tree?}{%
A more precise calculation locates the last neighbors on their integer grids.
Reflection orders the splits. Theorem~\ref{th:shape} locates all possible
disagreements. Theorem~\ref{th:grid} counts the sizes where a price
certifies a unique winner and those it skips. Section~\ref{st:polytime} gives
a polynomial time approximation at every size.}
\section{Capacity per period}\label{sec:periodic}

How does a long row of side trees affect the cost of moving
a wall by one unit? In the inverted coordinate every side
interval has length one. First repeat a single tree and
compute its capacity per period. The two moments in
\eqref{eq:moments} will give the two corrections to the
preferred wall position in \eqref{eq:theta}.

To use the periodic model on the actual row we need two
facts. The slopes of the harmonic functions vary slowly
from cell to cell (Section~\ref{sec:fields}). When averaged
against those slopes, the contributions of the different
trees can be replaced by the periodic minimum at the local
price (Section~\ref{sec:periodaverage}). Section~\ref{sec:phase}
then compares neighboring integer positions.

\step{Flux on a unit interval}\label{st:flux}
On a translated unit grid place a finite row of ordinary
trees $P_j$ and put $Y_P=y-V_P$ above the arcs, extended by
zero inside the disks. The same definition by stopping works
for a repeated row. Define
\[
 e_j(P)=\frac1\pi\int_{\text{arcs in }[j,j+1]}
                       y\,\partial_nY_P(z)\,|dz|,
\]
with normal pointing into the upper domain and value zero for
an empty cell. By \eqref{eq:fluxenergy} $C(K_P)=\sum_j e_j(P)$ for a
finite row. The same derivative bound of two gives
$e_j(P)\ll\sum l^2$ over diameters in that cell also for
a repeated row. The distributional Laplacian of the zero
extension is $\partial_n Y_P$ times arclength on the arcs.
In Green's formula with test $y$ remove the real vertices
by smooth cutoffs at radii $\delta,2\delta$. After two
derivatives the error is $O(\delta^2)$ per vertex since
$0\le Y_P\le y$.

For a tree $A$ repeated periodically let $c(A)$ be the flux
in one cell. The horizontal mean of $Y_P$ above height one
is $y-b$ since the difference from $y$ is bounded and the
mean affine. The same Green identity on one period gives
$b=\pi c(A)$. Write $c_*$ for $c(A)$ of the unsplit cell.
The periodic coordinate in Section~\ref{st:strip} for this
row satisfies
\begin{equation}\label{eq:periodmap}
           g(z)=z-i\pi c_*+O(e^{-2\pi y})\qquad(y\ge1).
\end{equation}
Indeed $\Im g=Y_P$ by bounded comparison. The periodic
difference $g-z$ has a removable singularity in the exponential
coordinate at infinity with purely imaginary limit by reflection.
It is bounded down to the graph by continuity on a period.
The inverse map has the corresponding properties. Furthermore
\[
                  c(A)=\lim_{l\to\infty} C(K_{A^l})/l
\]
where $A^l$ means $l$ consecutive copies. Inside a fixed cell
the height tends to the periodic value as both ends recede
by stopping. Reflection gives convergence of derivatives
on open arcs, and domination by two gives convergence of
the flux. Average over cells to obtain the formula. Hence
$c(A)$ is decreasing and submodular in the split set.

\step{A periodic minimizer}
For each $u>0$ choose the least minimizing split set for
\begin{equation}\label{eq:periodic}
          f(u)=\min_A\{n(A)+u^{-4}c(A)\},\qquad
          c(u)=c(A),\quad n(u)=n(A)
\end{equation}
at that choice. The argument distinguishes $c(u)$ from
$c(A)$. There are finitely many candidates on compact positive
intervals by the count and the unsplit trial. Intersection
preserves minimizers, and the price comparison by union and
intersection makes the chosen sets decrease with $u$.
Thus $c(u)$ increases weakly to $c_*$ and equals it for large
$u$. The function $f$ is locally Lipschitz with
$f'(u)=-4u^{-5}c(u)$ except at the finitely many local changes.

For $u\asymp t$, $0<t\le C_0$, assign denominators $t,t$
to every unit interval, so lengths in the unit grid equal
$t^2$ times lengths used in \eqref{eq:bounded}. The periodic
minimizers satisfy both bounds there. Indeed the drop for a
terminal split in one copy is at most $t^4 W$ in isolation.
Remove that split in every copy and pass to the limit. For
a leaf of maximal weight, splitting it in any one copy of a
finite repeated row saves at least $c t^4 W$ by
Section~\ref{sec:mesh}. The separation property still holds
on the whole grid by the determinant bound for ordinary
rationals after scaling by $t^{-2}$. By submodularity the
saving from splitting in every copy is at least the sum of
the individual savings. Pass to the limit and use optimality.

Consequently in unit lengths for any such cells satisfying
the two bounds we have
\begin{equation}\label{eq:unit}
 n(P_j)\ll t^{-2},\qquad \sum_{l\ {\rm in}\ j} l^2\ll t^2,\qquad
                 \max_{l\ {\rm in}\ j}l\ll t^{4/3}.
\end{equation}
Both end lengths are $\asymp t^{4/3}$. These are the count
and mass bounds in Section~\ref{st:longshift}, with
\eqref{eq:wl} and the last incident step. For bounded $t^{-1}$
use bounded depth. Thus $c(u)\ll u^2$ at zero, and the two
numbers
\begin{equation}\label{eq:moments}
               I_2=\int_0^\infty\frac{c(u)}{u^2}\,du,\qquad
               I_0=\int_0^\infty(c_*-c(u))\,du
\end{equation}
are finite and strictly positive. Positivity of flux for
each finite periodic tree follows from the positive inward
derivative on its open arcs.

\step{The effect of a split in a different cell}\label{st:uniterror}
For a single split in $i$ between rows satisfying the mesh
bounds in these units,
\begin{equation}\label{eq:cellflux}
        0\le\Delta e_j\ll t^4/(i-j)^2\quad(j\ne i).
\end{equation}
For $|i-j|\ge2$ there is an extra factor $t^2$.

To see this, let the old diameter be $l$ with center $a$
and smaller child fraction $\theta$, so $\theta l^2\ll t^4$.
Retain just the larger child. By stopping and
\eqref{eq:shrink}, the height increase divided by $y$ is
bounded by $C\theta l^2/(|z-a|^2+l^2)$, since the single-disk
drop majorizes it on the old boundary. For a target arc in $j$ of diameter $l'$ with center $b$, put
$d=|b-a|$. Even for adjacent cells,
$d-l'/2\gg d$ since $a$ is at least a constant times
$t^{4/3}$ from the common grid line and $l'\ll t^{4/3}$.
At height $y$ on the target the horizontal distance to either
end of its base is at least $y^2/l'$. A ball of radius
$c y^2/l'$ about this point therefore meets no other arc.
There the increase is $O(yt^4/d^2)$ and is zero on the arc.
Reflection and the interior gradient estimate bound its
normal derivative by $O(l't^4/(yd^2))$. Integrating against
$y$ costs $O(t^4(l')^2/d^2)$. Sum \eqref{eq:unit}
for nonadjacent cells. In adjacent cells
$\sum(l')^2/d^2\ll1$ by summing lengths in dyadic distance
bands with $l'\ll t^{4/3}$ and $d\gg t^{4/3}$. This proves
\eqref{eq:cellflux}. Replacing an entire cell by another
or by the empty cell costs $O(t^4/(i-j)^2)$ for $|i-j|\ge2$
by the same calculation with the full disk bounds summed in
both cells. For adjacent cells use $O(t^2)$ by the flux bound.

On $O(K)$ consecutive cells, divided into boundedly many
blocks of nested split sets, this implies
\begin{equation}\label{eq:fluxsum}
                \sum_j |e_j(P)-c(P_j)|\ll t^2\log(2K).
\end{equation}
Indeed compare to the periodic repetition of each $P_j$.
In its block change other cells by the nested steps in
\eqref{eq:cellflux}. At separation $h$, the absolute count
differences sum to $O(ht^{-2})$ by telescoping. Across a
block end at most $O(\min(h,K))$ pairs occur. Use the
whole-cell bound and pass to the limit. Finally if
$|b_i-b_j|\le B|i-j|/K$, a single split in $i$ satisfies
\begin{equation}\label{eq:weightedflux}
 \left|\Delta\sum_j b_j e_j-b_i\Delta C\right|
                      \ll B t^4\log(2K)/K
\end{equation}
by subtracting the common weight and applying
\eqref{eq:cellflux} away from $i$.

\section{The fields at the two walls}\label{sec:fields}

Fix an interior vertex $v=a/q$, with $p=q/R\to0$ and
$\beta,N$ as in \eqref{eq:N}. We will compute the two costs
of moving a terminal position by one step. A single strip
kernel serves two purposes. Near the vertex it gives the
correction to the smooth field. At the walls its first three
coefficients give the flux. We keep the origin fixed even
when the walls are not centered.

\step{A signed coordinate}\label{st:wing}
Use $z=x+iy=1/(q^2(\bar\zeta-v))$ on both sides. The left
branch now has negative $x$. Both unit grids lie on a common
translate of $\mathbb Z$ since the two initial opposite
denominators sum to $q$. Outside $|z|=r_0$ for sufficiently
large fixed $r_0$, the chart is the upper half-plane above
the graph between the walls $-k_-,k_+$. Indeed the initial
neighbors have ratios at most one and the distance to either
global end before inversion is at least $1/q$ at $v$. Beyond
$C_0/p$ in absolute horizontal position all cells are unsplit
for sufficiently large $C_0$ by the split bound.

Let $U$ denote either the weighted payoff or the Green
function with pole zero, both at the fixed tip. Normalize
each here by multiplying by $q^2/a_U(v)$, where $a_U(v)$ is
its unnormalized smooth inward derivative in the logarithmic
coordinate. The smooth counterpart for $z=re^{i\theta}$ has
expansion
\begin{equation}\label{eq:smoothmode}
 U_0(z)=\frac{\sin\theta}{r}+
      \sigma_U\frac{\sin(2\theta)}{r^2}
        +O(\sin\theta/r^3),\qquad
          \sigma_U=\frac{a_U'(v)}{2q^2 a_U(v)}=O(1).
\end{equation}
This is the reflected expansion used in \eqref{eq:tops}, now
retaining the mixed term
$a_U'(v)(\Re\zeta-v)\Im\zeta$. Put
\[
 H_1=(k_-+k_+)/2,\qquad d=(k_+-k_-)/2,\qquad
           \omega=\pi/(2H_1),\qquad B_0=\pi^2/(24N^2).
\]
We assume the mesh bounds and
$|H_1-N|+|d|\ll Np\log(2/p)$, as holds by \eqref{eq:precise}
for rows of excess $O(R^{-2})$ in $J_G$ and their bounded
terminal trials.

\step{Comparison with an empty strip}\label{st:restore}
In $|\Re z-d|<H_1$, $y>0$, use the kernel
\[
       P(z,s)=\Im\frac{-\omega\cos(\omega(s-d))}
                   {\sin(\omega(z-d))-\sin(\omega(s-d))}
\]
for real $s$ near zero. Subtracting the pole gives
$W(z)=\Im(-1/z)-P(z,0)$. It agrees with $\Im(-1/z)$ on
the walls and vanishes on the real axis. By scaling and
reflection it is $O(H_1^{-2})$ for $y\le1$. At
$|z|=K\le C_1/p$ for any fixed $C_1$,
\[
 W(z)=\omega^2y/6+O((K+|d|)^2y/H_1^4)
     =B_0y+O(K^{-2}).
\]
Indeed the order $\omega^2$ term of the regular quotient is
$(z-3d)/6$, and the remaining terms are analytic with real
coefficients. For the last estimate use $H_1\asymp p^{-4/3}$
and the bounds on the two positions.

We first control the data at the inner edge, extending $U$
by zero below the graph. We claim
\begin{equation}\label{eq:inner}
 \int_{\substack{r_0<|z|<2r_0\\ y>0}}|U_0-U|\,dx\,dy\ll p^2.
\end{equation}
In scaled physical lengths the distance to $v$ is
$D=1/(p^2|z|)\asymp p^{-2}$. Disks of length $l$ with
midpoint distance $b$ outside $[D/8,8D]$ cost
$O(\sum l^2/(D+b)^2)=O(p^2)$ by \eqref{eq:shield} and
dyadic summation of \eqref{eq:mass}, including the two
incident disks of squared lengths $O(p^{-4/3})$.
The comparable squared lengths sum to $O(p^{-2})$.
Distances here are multiplied by factors comparable to $p^2$
under inversion. A disk with midpoint image $x_l$ therefore
costs at most $Cy p^4 l^2/|z-x_l|^2$ by \eqref{eq:shield}
and \eqref{eq:smoothmode}. Since $y/|z-x_l|^2$ has bounded
integral on this patch, summation gives \eqref{eq:inner}.

For $4r_0\le K=|z|\le C_1/p$ we obtain
\begin{equation}\label{eq:outerfield}
                  U(z)=y/|z|^2-B_0y+O(K^{-2}).
\end{equation}
Indeed compare $U_0-U-W$ with its absolute boundary data
outside a semicircle of radius in $[r_0,2r_0]$ on which the
$L^1$ norm is $O(p^2)$ by \eqref{eq:inner}. This part
contributes $O(p^2)$ by the disk Poisson kernel after
inversion, extending the data by zero on missing arcs.
On the walls the difference is $O(H_1^{-2})$ by
\eqref{eq:smoothmode}. On the graph $W$ has the same bound
and $U_0\ll K^{-2}$ except on cells $|i|<K/2$.
There $U_0\ll y/i^2$. Majorize these last data by the
single-disk potentials with weights $C/i^2$. Their sum at $z$
is at most
\[
       \frac{Cy}{K^2}\sum_{r_0/2\le |i|<K/2}
                \frac{1}{i^2}\sum_{l\ {\rm in}\ i}l^2
                         \ll \frac{y p^2}K\ll p^2 .
\]
Here lengths are in the unit grid and \eqref{eq:unit} applies
with $t=p|i|$ since both initial denominators are comparable
to $t$. This proves \eqref{eq:outerfield} by the maximum
principle and \eqref{eq:smoothmode}.

In the periodic coordinate $w_1=g(z)$ of \eqref{eq:periodmap}
the two grid walls remain straight at the same positions.
We allow bounded continuous movements of either wall in this
coordinate, changing the domain only on the periodic tails.
The estimates for $U$ persist by bracketing between the two
grid roundings.

\step{Three terms at a wall}
In $C_2/p<|w_1|<H_1-|d|$, with $C_2$ sufficiently large,
reflection gives an odd harmonic Laurent expansion. Write
$A_j$ for the coefficient of $\Im(-w_1^{-j})$. On two
concentric semicircles of radii $C_3/p,2C_3/p$, $C_3>C_2$
fixed, \eqref{eq:outerfield} and bounded displacement give
$U=\Im(-1/w_1)-B_0\Im w_1+O(p^2)$. Take sine coefficients
at both radii and eliminate the positive powers to get
\begin{equation}\label{eq:roughmodes}
 A_1=1+O(p),\qquad |A_j|\le C^j p^{2-j}\quad(j\ge2).
\end{equation}

The coefficient $P_j(w_1)$ of $s^{j-1}$ in $P(w_1,s)$
has just one negative term $\Im(-w_1^{-j})$ and vanishes on
the strip boundary away from zero. Hence, beyond a sufficiently
large multiple of $1/p$,
\begin{equation}\label{eq:modes}
                       U=\sum_{j\ge1} A_j P_j(w_1).
\end{equation}
For $|w_1|\le cH_1$ the analytic kernel after subtracting
$-1/(w_1-s)$ is regular of size $O(1/H_1)$ for $|s|\le2cH_1$.
For $|w_1|\ge cH_1$ use $|s|\le c'H_1$ with $c'$ sufficiently
small. The kernel is $O(e^{-\omega\Im w_1}/H_1)$ by scaling.
Cauchy's estimates and \eqref{eq:roughmodes} give convergence
also for the wall derivatives. The difference has only positive
Laurent powers and thus extends harmonically across the omitted
half-disk. Its zero boundary values and decay imply it vanishes.

On $w_1=d\pm H_1+iy$ put $s_y=\operatorname{sech}(\omega y)$,
$D_y=\omega^2\sinh(\omega y)s_y^2$. With $t=\omega(s-d)$,
\[
        \frac{\partial_nP(w_1,s)}{D_y}
        =\frac{\cos t}{(1\mp s_y\sin t)^2}
        =1\pm2s_y t+(3s_y^2-\tfrac12)t^2+O(t^3).
\]
Taking the first three coefficients in $s$ now gives
\begin{equation}\label{eq:wallgrad}
 \frac{\partial_n U}{D_y}
     = A_1\ \pm 2s_y\omega (A_2-d)
            +(3s_y^2-\tfrac12)\omega^2 A_3+O(p^2\log^2(2/p)).
\end{equation}
In fact $\omega d=O(p\log(2/p))$, so in the constant
coefficient we keep just the linear correction and replace
$d A_1$ there by $d$. The remaining shift errors are
$O(|\omega d|(\omega|A_2|+\omega^2|A_3|))$.
The generating function is bounded for $|s|\le cH_1$,
so the tail costs $O(p^{-2}/H_1^3)=O(p^2)$
by \eqref{eq:roughmodes}.

Write $\mathcal D_w$ for the scaled fixed-tip loss with these
walls. If $L_\pm(y)$ denotes the product of the two normalized
inward derivatives at the indicated wall, then
\begin{equation}\label{eq:wallmove}
                  \partial_{k_\pm}\mathcal D_w
       =-\frac{w(v)}{\pi p^4}\int_0^\infty L_\pm(y)\,dy.
\end{equation}
Indeed for an outward displacement stop on the old vertical,
integrating the new payoff there against the old Green derivative
divided by $2\pi$. Divide by the displacement and take its
limit. For the opposite movement reverse the comparison.
The product of the two unnormalized smooth slopes is $2w(v)$
by \eqref{eq:weight}, and $R^4/q^4=p^{-4}$. This gives the
factor displayed. To justify passage to the limit, for fixed
width the kernels in \eqref{eq:modes} bound the wall derivatives
and nearby boundary quotients by $C_{H_1}e^{-\omega y/2}$.
In nested domains the fields differ by $O_{H_1}(|\Delta k|)$
by comparison on the new cuts, canceling the Green pole.
Bracket nonnested changes between nested ones and take sine
coefficients on the two common circles by reflection. Thus the
coefficients vary continuously and the derivative formula follows
by domination.

\section{Averaging the side trees}\label{sec:periodaverage}

On either side take $x$ increasing away from the central gap
in the inverted coordinate. For $j\asymp K$ sufficiently large,
$t=pK\le C_0$, set
\begin{equation}\label{eq:wingprice}
 a_j=j^{-2}-B_0,\qquad
 u(x)=\frac{\beta x}{\sqrt{1-B_0x^2}},\qquad
 \lambda(x)=u(x)^{-4},\qquad \lambda_j=\beta^{-4}a_j^2 .
\end{equation}
These quantities are defined also on fixed enlargements of
the band since $B_0K^2\ll p^{2/3}$. We have $u\asymp t$,
$-\lambda'\asymp t^{-4}/K$ and
$|\lambda^{(r)}|\ll_r t^{-4}/K^r$.

\step{A whole cell, including its boundary}\label{st:whole}
Let $\mathcal R$ be a finite flat run with the actual unit
trees in a band containing a fixed positive fraction of
$K$ positions on either side of $j$. For either normalized
field of Section~\ref{sec:fields} we have in cell $j$, up
to height one,
\begin{equation}\label{eq:cellfield}
 U(z)=a_j Y_{\mathcal R}(z)(1+O(L_K/K)),\qquad
                         L_K=\log^6(2K).
\end{equation}
The same relative comparison holds for inward derivatives
on open arcs. This estimate needs the mesh bounds and the
wall locations just proved. The trees in this run may be
changed subject to the same bounds, since all their initial
denominators are comparable to $t$.

To prove it take a rectangle of half-width and height $cK$
above the common graph centered on this cell. Write
\[
 L(z)=y/|z|^2-B_0 y-a_j y,\qquad
 D(z)=U(z)-a_j Y_{\mathcal R}(z)-L(z).
\]
By \eqref{eq:outerfield} and $0\le y-Y_{\mathcal R}\le1$
we have $|D|\ll a_j$ and
$|L|\ll a_j y(|x-j|+y)/K$. On the graph $D=-L$.
Take $h_0=\log^2 K$, $l_0=\log^4 K$. From $y=h_0$,
$|x-j|\le2l_0$, the probability of reaching the sides or top
is $O(h_0/K)$ by the half-disk estimate. The expected
horizontal displacement to exit is $O(h_0\log K)$ by
integrating the same tail bound $O(h_0/r)$ for $r\ge h_0$.
Since the graph height is at most one, stopping gives
$|D|\ll a_j(h_0\log K+l_0)/K$ there. Add back $L$ and use
$Y_{\mathcal R}\asymp h_0$ to obtain the relative estimate
on this horizontal segment.

Apply Lemma~\ref{lem:wall} on this segment and the graph
below it to both signs of $U-a_jY_{\mathcal R}$, subtracting
the top relative error times $V=a_j Y_{\mathcal R}$.
Indeed $V\asymp a_jh_0$ on top and both fields are
$O(a_j h_0)$ on the sides. The relative error from the ends
in the central cell is $O(\exp(-c l_0/h_0))$.
This proves \eqref{eq:cellfield}, also for derivatives by
division by distance.

For a single split or its reversal in this cell between rows
satisfying the bounds we therefore have
\begin{equation}\label{eq:localstep}
       \Delta J_G=\Delta n+\lambda_j\Delta C(K_{\mathcal R})
                                        +O(L_K/K).
\end{equation}
Indeed the flat drop in capacity is $1/\pi$ times the
integral on the old arc of the old height derivative times
the new height, by the limit at infinity in
Section~\ref{sec:mesh}. The physical drop uses the old
Green derivative divided by $2\pi$ and the new payoff.
The product of unnormalized smooth slopes is $2w(v)$.
Thus \eqref{eq:cellfield} gives the factor
$(R/q)^4 w(v)a_j^2=\lambda_j$ up to the indicated relative
error. The flat drop is $O(t^4)$ by the split bound in
unit lengths. Use \eqref{eq:rowchange} and $R^{-2}\ll1/K$.

\step{Averaging by translating the run}\label{st:weak}
Suppose the actual row has excess $O(R^{-2})$ in $J_G$.
For a smooth test $g$ supported on $[K,2K]$ with
$|g^{(r)}|\ll K^{-r}$ for $0\le r\le2$, we claim
\begin{equation}\label{eq:weak}
              \sum_j g(j)e_j
                 =\int g(x)c(u(x))\,dx+O(t^2 L_K).
\end{equation}
Use the actual cells on $[K/4,4K]$ for the fluxes $e_j$.
Denote their trees by $A_j$, their counts by $n_j$, and
their single-tree periodic capacities by $c_j=c(A_j)$.
By Lemma~\ref{lem:interlace}, $A_{j-1}\supseteq A_j$
since $K/R^2\ll1/R$. The argument applies on every fixed
comparable enlargement with a larger surrounding run.

First, for $b_j=O(1)$ with $|b_i-b_j|\ll|i-j|/K$ a single
change as in \eqref{eq:localstep} gives
\begin{equation}\label{eq:weakstep}
 b_j\Delta J_G=
              \Delta\sum_i b_i(n_i+\lambda_i e_i)+O(L_K/K)
\end{equation}
by \eqref{eq:weightedflux} with Lipschitz scale $O(t^{-4})$.
Write $\ell_j=n_j+\lambda_j c_j$ and $F(x)=f(u(x))$ for
\eqref{eq:periodic}. Then
\begin{equation}\label{eq:weakvalue}
         0\le\sum_{K/2\le j\le3K}(\ell_j-F(j))\ll t^{-2}L_K .
\end{equation}
Replace each cell in this band by its periodic minimizer at
$u(j)$, passing through the union of split sets. The two
mesh bounds persist by monotonicity of $W$ and comparability
of the starting denominators. Use \eqref{eq:weakstep} with
weights one on the $O(Kt^{-2})$ steps. The old and new
runs each consist of boundedly many nested blocks by the
monotonicity of the two sequences. Replacing all fluxes by
periodic capacities thus costs $O(t^{-2}\log(2K))$ in both
sums by \eqref{eq:fluxsum}. The original excess gives the
upper bound and each summand is nonnegative.

Next choose a nonnegative smooth $b$ with the same bounds
as $g$. In the band $[K/2,3K]$ replace $A_j$ by $A_{j-1}$.
These are insertions totaling $O(t^{-2})$ by telescoping.
Process cells in decreasing order of $b(j)$. For almost every
$h>0$ the cells with $b(j)>h$ form a prefix of this processing
order. Its cost change is at least $-O(R^{-2})$. Integrate this inequality in
$h$ to obtain the same lower bound for the sum of the actual
cost changes weighted by $b(j)$. Since \eqref{eq:weakstep}
telescopes with these fixed weights, the new fluxes
$\tilde e_j$ satisfy
\[
 \sum_j b(j)\big(n_{j-1}-n_j+\lambda_j(\tilde e_j-e_j)\big)
                                  \ge -O(t^{-2}L_K/K).
\]
On the support of $b$, $\tilde e_j=e_{j-1}+O(t^2/K^2)$.
Indeed compare with the old entire run translated by one.
On each exterior portion only $O(t^{-2})$ splits differ
by nesting and telescoping, all at distances $\gg K$.
Use \eqref{eq:cellflux} per split and the whole-cell bound
at the two far ends.

Sum by parts. The resulting coefficients of $n_j,e_j$ are
the forward differences of $b,b\lambda$. Replacing $A_j$
by $A_{j+1}$ instead gives the inequality with the opposite
differences, this time by deletions. Replace both differences
by signed first derivatives at total cost $O(t^{-2}/K)$
using \eqref{eq:unit}. We now have an absolute bound, valid
for signed $b$ too by subtracting a smooth majorant on an
enlarged band. At this stage the coefficient of $e_j$ is
$O(t^{-4}/K)$, so we may replace $e_j$ by $c_j$ using
\eqref{eq:fluxsum}. This proves
\[
           \left|\sum_j\big(b'(j)\ell_j+
                       b(j)\lambda'(j)c_j\big)\right|
                                        \ll t^{-2} L_K/K .
\]
Use \eqref{eq:weakvalue} to replace $\ell_j$ by $F(j)$.
The absolutely continuous function $F$ has derivative
$\lambda'(x)c(u(x))$ almost everywhere by finite minimization.
Thus the integral of $b'F+b\lambda' c(u)$ vanishes. Its
sum differs by $O(t^{-2}/K)$ by total variation, since
$F,c(u)$ are monotone of sizes $O(t^{-2}),O(t^2)$.
Subtract and put $b(x)=g(x)t^{-4}/(K\lambda'(x))$, which
satisfies all the derivative bounds. We get
$\left|\sum_j g(j)(c_j-c(u(j)))\right|\ll t^2 L_K$.
Apply \eqref{eq:fluxsum} again and pass to the integral
by total variation to conclude \eqref{eq:weak}.

\section{The integer choice at a vertex}\label{sec:phase}

We can now give a two-dimensional quadratic test for the
positions of the last two neighbors. Use $A$ from
\eqref{eq:matrix}, $A_0,N,\beta$ from \eqref{eq:N}, and set
\begin{align}
 a_*&=\tfrac43 A_0^{3/4}I_2,\qquad
 b_*=\tfrac{3\pi^2}{20}A_0^{-3/4}I_0,\qquad
 \Theta(x)=x-a_*x^{1/4}+b_*x^{-1/4},\label{eq:theta}\\
 \sigma_v&=\frac{(\log w)'(v)}{4q^2},\qquad
 r_v=\Theta(N)\mathbf1+(-\sigma_v,\sigma_v)^t .
                                                        \label{eq:r}
\end{align}
Both constants are positive by \eqref{eq:moments}. For a row
under the mesh bounds with excess $O(R^{-2})$ for $J_G$, and
$k=(k_-,k_+)^t$, we claim
\begin{equation}\label{eq:lattice}
 N\big(J_G(k+h)-J_G(k)\big)=
    h^t A(k-r_v)+\tfrac12 h^t A h+O(N^{-1/2}\log^7(2N))
\end{equation}
for every bounded integer vector $h$, changing only the ends
in their original exterior. Thus $k-r_v=O(1)$, and the chosen
point minimizes $\frac12(k-r_v)^t A(k-r_v)$ on the translated
integer grids up to the displayed error. Indeed both signs
of the two unit vectors give $A(k-r_v)=O(1)$ by near optimality
and $N/R^2\ll N^{-1/2}$. The nearest point in this positive
definite metric is then an available bounded trial.

\step{Three sine coefficients}
Write $L_*=\log^7(2/p)$. For either normalized field, with
both walls allowed bounded movements in the periodic chart,
we prove
\begin{equation}\label{eq:three}
 \begin{aligned}
 A_1&=1-2\beta I_2-3 B_0 I_0/\beta+O(p^2L_*),\\
 A_2&=\sigma_U+O(pL_*),\\
 A_3&=2I_0/\beta+O(p^{-1/3}L_*).
 \end{aligned}
\end{equation}
The local field bounds hold for these movements by the
bracketing in Section~\ref{st:restore}. The actual side
cells on $|x|\ll1/p$ are unchanged, so \eqref{eq:weak}
continues to refer to the original priced row.

In the original inverted coordinate, extending by zero below
the graph, put for $j=1,2,3$
\[
 S_j(r)=\frac2\pi\int_0^\pi U(re^{i\theta})\sin(j\theta)\,d\theta,
 \qquad
 D_j(r)=\frac{r^j}2\left(S_j(r)-\frac rj S'_j(r)\right).
\]
The latter selects the negative coefficient in a harmonic
half-annulus with zero real data. More generally,
\begin{equation}\label{eq:projection}
 D_j(r)-D_j(r_1)
    =-\frac1{\pi j}\int_{r_1<|z|<r}
                  \Im(z^j)\,\partial_n U(z)\,|dz|
\end{equation}
where the integral is along the graph. Indeed $D_j'$ is
$-r^{j+1}/(2j)$ times $S_j''+S_j'/r-j^2 S_j/r^2$.
Use the distributional Laplacian as in Section~\ref{st:flux},
valid with the same cutoffs since $\Im(z^j)$ vanishes on the
real line and $U\ll y$ near the graph. We need the formula
only after smoothing in the two radii.

Average $r_1$ with a fixed smooth probability density on
$[r_0,2r_0]$. By \eqref{eq:inner} and integration by parts
in the radial derivative this gives
$D_j^{\rm sm}+O(p^2)$, where the three smooth coefficients
are $1,\sigma_U,O(1)$ by \eqref{eq:smoothmode}. Independently
average $r$ by giving $T=\beta r$ a smooth probability
density on $[C_0,2C_0]$ for a sufficiently large fixed $C_0$
so that the surrounding cells are unsplit and $c(u)$ is
constant there. Denote this latter average by $\mathbb E$.

On the two sides use $x>0$ for the absolute horizontal
coordinate. Then
\begin{equation}\label{eq:wingintegral}
 \mathbb E D_j
 = D_j^{\rm sm}-
 (1+(-1)^{j-1})\mathbb E\int_0^r
       x^{j-1}(x^{-2}-B_0)c(u(x))\,dx
                    +O(p^{3-j}L_*).
\end{equation}
Indeed the averaged radial indicator in \eqref{eq:projection}
is smooth with derivatives $O_a(K^{-a})$ on $|x|\asymp K$.
On a cell starting at absolute position $i$ in this band,
$\Im(z^j)/j=(\pm i)^{j-1}y+O(K^{j-2}y)$, with a negative
base on the left. Evaluate the cutoff at $i$ with weight
error $O(1/K)$. By \eqref{eq:cellfield} the flux against
$y/\pi$ is $(i^{-2}-B_0)e_i(1+O(L_K/K))$ in a surrounding
run. The total absolute error on this band is
$O(K^{j-3}(pK)^2 L_K)$ by \eqref{eq:unit}. Apply
\eqref{eq:weak} with the resulting smooth weight divided by
$K^{j-3}$, costing the same amount. A smooth dyadic partition
and summation up to $K\ll1/p$ gives the error displayed.
Removing the inner cutoff from the integral costs $O(p^2)$
since $c(u)\ll u^2$.

\step{The correction for the periodic coordinate}
Let $\widetilde U$ denote the field in $w_1=g(z)$ on the
outer averaging band, $A_j$ its negative coefficients about
zero in that coordinate, and $b=\pi c_*$. By
\eqref{eq:outerfield} and bounded displacement,
\[
             \widetilde U(w_1)=
                \Im(-1/w_1)-B_0\Im w_1+O(p^2)
\]
also below the line by reflection. On a slightly smaller
band the derivative of the error is $O(p^3)$ by interior
estimates and the whole field has second derivatives
$O(p^3)$. Thus at $z=re^{i\theta}$,
\begin{equation}\label{eq:coordinates}
       U(z)=\widetilde U(z)-b\cos(2\theta)/r^2+b B_0
                                  +O(p^3+p^2e^{-c y}).
\end{equation}
Use \eqref{eq:periodmap} and Taylor expansion for $y\ge1$.
For $y\le1$ all terms are $O(p^2)$ by the smooth upper
bound and reflection. The angular integral of the error
is $O(p^3)$ since $\int_0^\pi e^{-cr\sin\theta}d\theta\ll1/r$.
It contributes $O(p^{3-j})$ in $\mathbb E D_j$ after
integrating by parts. Both explicit corrections have zero
second sine coefficient. For odd $j$ the integrals of
$\sin(j\theta)\cos(2\theta)$ and $\sin(j\theta)$ on
$[0,\pi]$ are $2j/(j^2-4)$ and $2/j$. Hence
\begin{align*}
 \mathbb E D_1&=A_1+2c_*\,\mathbb E(1/r+B_0r)+O(p^2),\\
 \mathbb E D_2&=A_2+O(p),\\
 \mathbb E D_3&=A_3-2c_*\mathbb E r+
                        (2c_*/3)B_0\mathbb E r^3+O(1).
\end{align*}

Put $\delta=B_0/\beta^2\asymp p^{2/3}$. By
\eqref{eq:wingintegral}, $A_2=\sigma_U+O(pL_*)$ and
$1-A_1$ equals $2\beta$ times the average of
\[
 \int_0^T(t^{-2}-\delta)c\big(t/\sqrt{1-\delta t^2}\big)\,dt
                                  +c_*(T^{-1}+\delta T)
\]
up to $O(p^2 L_*)$. Substitute $u=t/\sqrt{1-\delta t^2}$.
The integral becomes
\[
     \int_0^{T/\sqrt{1-\delta T^2}}
              c(u)u^{-2}(1+\delta u^2)^{-3/2}\,du .
\]
The full expression at zero is $I_2$ and its derivative there
is $-\tfrac32\int_0^T c(u)\,du+\tfrac12c_*T+c_*T=\tfrac32 I_0$.
The error is $O(\delta^2)$ by differentiating just the smooth
weight, with the moving end in the constant range of $c$.
Now $\beta\delta^2\ll p^{7/3}$. For $j=3$ the integral in
\eqref{eq:wingintegral} is $\beta^{-1}\int_0^T c(t)\,dt+
O(\delta/\beta)$ by the same substitution, and
$B_0r^3=O(p^{-1/3})$ on the band. Thus
$A_3=2I_0/\beta+O(p^{-1/3}L_*)$. This proves \eqref{eq:three}.

\step{From the flux to the integer test}
The measure $D_y^2\,dy$ from \eqref{eq:wallgrad} has mass
$\omega^3/3$ and the means of $s_y,s_y^2$ are $3\pi/16,2/5$,
respectively, by the substitution $\tanh(\omega y)$. Multiply
\eqref{eq:wallgrad} for the two fields and average after
dividing by the common $D_y^2$. The sum of their $\sigma_U$
is $2\sigma_v$ by differentiating the product of the slopes.
With $\omega_0=\pi/(2N)$, the result is
\[
 1-4\beta I_2+\tfrac95\omega_0^2 I_0/\beta
       \ \pm\ \tfrac{3\pi}4\omega_0(\sigma_v-d)+O(p^2L_*).
\]
Indeed the two third modes give
$4(6/5-1/2)\omega^2 I_0/\beta$ and the two first modes
contribute $-6B_0 I_0/\beta$. All products of corrections and the error
in replacing $\omega$ by $\omega_0$ in them are
$O(p^2\log^2(2/p))$ since both $|H_1/N-1|$ and $|d|/N$
are $O(p\log(2/p))$.

Equation~\eqref{eq:wallmove} multiplies this expression by
$-w(v)\omega^3/(3\pi p^4)=-(N/H_1)^3$. Add one for the
leaf charge and expand about $H_1=N$. Since $Np^2\asymp N^{-1/2}$
we obtain
\[
 N\partial_{k_\pm}(\mathcal D_w+k_-+k_+)
     =3(H_1-\Theta(N))\ \pm\ (3\pi^2/8)(d-\sigma_v)
                          +O(N^{-1/2}L_*).
\]
Here $\Theta(N)-N=(N/3)(-4\beta I_2+
\tfrac95\omega_0^2 I_0/\beta)$ by \eqref{eq:theta}.
The two affine terms form $A(k-r_v)$. Integrate along the
segment to $k+h$ and transfer the resulting grid difference
by \eqref{eq:rowchange} in boundedly many nested steps, at
additional cost $O(N/R^2)$. This proves \eqref{eq:lattice}.

\section{Reflection about the midpoint}\label{sec:mirror}

\begin{theorem}[Allocation of incident splits]\label{th:mirror}
At every even order, if a maximizing tree has a split at
$v<1/2$, then it has a split at $1-v$. This assertion uses
finite computations. For all sufficiently large counts every
maximizing tree satisfies the following rule at every interior
vertex. List the splits retaining the vertex in order of the
opposite denominator, putting the right side first at a tie.
The ones made form an initial segment of this list.
\end{theorem}

For example, after $1/2$ the three-leaf optimum inserts $2/3$.
More generally the multiset of the distances of the selected
mediants from $1/2$ determines a maximizing tree. A distance
occurring just once selects the right member, and a repeated
distance selects both.

Identify the halves by reflection and put the union of the
two split sets on the right and their intersection on the left.
Call the result $P^+$. It preserves ancestry and size. The
corresponding physical reflection is $z\mapsto-\bar z$. There
is one asymmetry to account for. The slit on the left reflects
onto a radius on the right where the payoff is unknown.
We first bound the weight to give the banks during a change
of tip, then prove a strict inequality on this radius.

\step{A uniform range of tips}\label{st:tipspan}
Let $R_0$ denote the first $512$ splits of list $E$.
Check from the lists in Appendix~\ref{sec:input} that this
set is sorted and belongs to the first $3990$ entries of
$X$. Thus $P\supseteq R_0$ for every winner above the range
of Section~\ref{sec:evencomp}, and then $P^+\supseteq R_0$.
Write $\mathcal I$ for the interval spanned by all balancing
parameters of finite refinements of $R_0$, including their
values. We show that for every such refinement $S$ and
$h\in\mathcal I$ the marked tip satisfies
\begin{equation}\label{eq:tipspan}
       5\le c_S(h)<9.9,\qquad 9.58<c_{R_0}(h)<9.67 .
\end{equation}
Consequently the ratio of the absolute change in upper
probability to that in bank probability between any two
different such parameters is less than $0.817$, by
\eqref{eq:tipweight}.

Use Section~\ref{st:two-columns} on $R_0$ and on $D$, the
whole first list completed to $U_{7000}$ in
Section~\ref{sec:evencomp}. We give the bounds needed for
this computation, where $s=\sigma(R_0)$.
\[
        0.448828<s<0.448829,\qquad 0.446<\sigma(D)<0.449055 .
\]
Starting at the leaves of $D$, split while
$qr(q+r)^2<60000^2$. Sum the bounds $p_v$ of
Section~\ref{st:universe} on the $52426$ new splits,
and $4/(qr)^2$ on the leaves that remain. The two sums
are respectively below $0.0000928$ and $0.0001265$.
By common refinement and the telescope in \eqref{eq:ceiling},
\begin{equation}\label{eq:shortgap}
         0\le \sigma(S)-s<\epsilon,\qquad\epsilon=0.00045 .
\end{equation}

Use the upper half-plane by conjugation, and write $Z=x+iy$
for the preimage of zero. At $h_{R_0}$ take the position
intervals of $R_0$ and write $t_i,j_i$ for the finite real
marks and their multiplicities. Set $d_i=j_i,-j_i,0$ at
zeros, poles and one-points, respectively. With $f$ the
rational map, $c$ its radial turn and $v=f(c)$, the following
tests give
\begin{equation}\label{eq:refturn}
 \begin{aligned}
 9.62&< c=\sum_i (1+d_i)t_i-\sum_{f(t_i)=1}j_i t_i<9.63,\\
 0&<v=\prod_i\left(\frac{c-t_i}{|i\alpha_{R_0}-t_i|}\right)^{d_i}
                                                <1/4 .
 \end{aligned}
\end{equation}
Indeed $f'/f=\sum_i d_i/(t-t_i)$ equals
$-(t-c)\prod_{f(t_i)=1}(t-t_i)^{j_i-1}/
\prod_{f(t_i)\ne1}(t-t_i)$ by the critical count and the
simple zero at infinity. Compare terms of order $t^{-2}$
and use $f(i\alpha_{R_0})=1$. The value $v=v(h)$ is the
same for every tree at fixed $h$ by the two central triangles.

\step{Varying the probabilities}
For a common tip, inclusions have the form
\eqref{eq:inclusion} and preserve the marked turn. Comparison
with the two-leaf tree gives $c_S\ge5$. Therefore for every
$h$, writing $A_S,B_S$ for the upper and bank probabilities
at zero, \eqref{eq:tipweight} gives
\[
 \sigma(S)=\theta A_S(h)+(1-\theta)B_S(h),\qquad
                                      1/2\le\theta\le3/5.
\]
Here and below use the mean value theorem with total variation
of the two probabilities as parameter. At $h_{R_0}$ both are
at least $s$, hence $|A_S(h_{R_0})-\sigma(S)|\le\sigma(S)-s$.
The change in $A_{R_0}$ between two tips is at most that in
$A_S$. Indeed stop on the part of the longer slit to be
removed. Both its exit measure and the new upper payoff there
increase under refinement. At every $h_S$ and hence throughout
$\mathcal I$ by monotonicity,
\[
                |A_{R_0}-s|\le\epsilon,\qquad
                |B_{R_0}-s|\le 2\epsilon .
\]
As $A_S,B_S$ dominate these respective probabilities,
\[
         A_S+B_S\le2s+3\epsilon,\qquad
         A_{R_0}+B_{R_0}\ge2s-\epsilon .
\]
For the first, if $B_S>A_S$, then $B_S-A_S\le5\epsilon$,
and otherwise the mean is at most $\sigma(S)$. For the second
the changes have opposite signs with absolute ratio between
$2/3$ and one.

All four probabilities are in $(0.447,0.451)$ by the same
bounds. On this interval $\cot(\pi t)$ is between $0.15$ and
$0.17$, with derivative of modulus below $3.25$. Since
$\cot(\pi A_S)=(1+x)/y,\ \cot(\pi B_S)=(1-x)/y$, we get
$5.8<y<6.67$ and in $R_0$,
$|x|\le3.25\cdot3\epsilon/0.30<0.016$.

\step{Following the turn}
In $R_0$ use $x$ as parameter. It is strictly monotone
by the two cotangent formulas. The inverse velocity at a
fixed value of $f$ is
\begin{equation}\label{eq:invvel}
    V(t)=b_0\frac{t^2-1}{t-c},\qquad
    b_0=\frac{(c-x)^2+y^2}{(c-x)(1-x^2)+(c+x)y^2}.
\end{equation}
Indeed the only free turn is $c$, the ends stay fixed, and
$\Re V(Z)=1$. The smooth parametrization follows by the
dimension and inverse function argument of Section~\ref{st:open}
without extra cuts. A tangent with zero real velocity at $Z$
would have multiplier zero in this formula. Differentiating
$f'(c)=0$ using $f_x=-V f'$ gives
\[
       c'=b_0(2c+(c^2-1)D_1),\qquad D_1=f'''(c)/(2f''(c)).
\]

For $9\le c\le10$ we have $0<b_0<1/2$. By \eqref{eq:turnbound}
we have $0.169<-D_1\le1/4$ and $|2c+(c^2-1)D_1|<5$.
Starting at \eqref{eq:refturn} and using $|x|<0.016$ proves
the narrower interval in \eqref{eq:tipspan} by continuation.
Also $|f_2''(5)|/v=1/24$ and $f_2''(5)=f''(c)\Phi'(5)^2$.
Using $\Phi'(5)\ge(c+1)/6$ gives
\[
        |(\log v)'|=b_0(c^2-1)|f''(c)|/v\le 3b_0/2 .
\]
Thus $v<e^{0.012}/4<0.26$ throughout.

Finally use \eqref{eq:inclusion} from $R_0$ to $S$. Its
measure has mass at most $y_S/y_{R_0}-1$ by imaginary parts.
The cotangent formulas and the sum bounds give
\[
 y_S/y_{R_0}-1
 =\frac{y_S}2\sum_{J=A,B}
  \big(\cot(\pi J_{R_0})-\cot(\pi J_S)\big)
            \le(6.67/2)\,3.25\cdot4\epsilon<0.020 .
\]
Consequently $c_S\le c_{R_0}+(c_{R_0}+1)\cdot0.020<9.9$,
as claimed.

\step{The reflected radius}\label{st:refbank}
Fix $h\in\mathcal I$ and pay one on $C$, $\lambda$ on the
banks, zero elsewhere. We claim that the payoff on $[h,1)$
is strictly greater than $\lambda$ for every
$0\le\lambda\le0.817$ in any refinement of $R_0$.
It suffices to take $R_0$ and $\lambda=0.817$. Indeed the
two probabilities increase under refinement, and their
weighted sum minus $\lambda$ decreases with $\lambda$.

Within the two central triangles reflection swaps the zero
and pole and fixes the one-point. Thus the value transforms
by $z\mapsto 1/\bar z$ by uniqueness with three markings.
The reflected radius is on the seam where $f(t)=e^s$ with
$s\ge-\log v(h)>5/4$. In upper half-plane coordinates the
payoff minus $\lambda$ is
\begin{equation}\label{eq:seam}
                \frac{\arg(t+1)-\lambda\arg(t-1)}{\pi},
                 \qquad 0<\arg<\pi .
\end{equation}

First consider $5/4\le s\le20$ at $h_{R_0}$. We give a
finite test that also specifies the branch of the inverse.
With the marks of \eqref{eq:refturn} put $Z=i\alpha_{R_0}$,
\[
      F(t)=\sum_i d_i(\log(t-t_i)-\log(Z-t_i)).
\]
Then $e^F=f$ and $F(Z)=0$. On the seam $F(t)=s$ by
continuity. At each $s_j=j/32$, $0\le j\le640$, propose
a center $z$ by Newton iteration for $F(z)=s_j$, starting
at $Z$ for $j=0$ and at the preceding center thereafter.
Eight steps or a residual below $10^{-11}$ in double
precision suffice for the proposals. Check the inequalities
below with outward $128$-bit real and complex balls. Use
$H_1=\Im z>0$, $D=|F'(z)|>0$, $\tau=10^{-6}$ and radius
$a$ rounded up from $1/(20D)$. The tests are
\begin{align*}
 &a/H_1<1/4,\qquad 1/20\le aD<0.051,\qquad
       |F(z)-s_j|<\min(10^{-4},\tau H_1 D/2),\\
 &\sum_{k=1}^5 a^k\left|\sum_i d_i/(z-t_i)^{k+1}\right|
       +\frac{\sum_i |d_i|}{H_1}\frac{(a/H_1)^6}{1-a/H_1}<D/4 .
\end{align*}
The last line bounds the variation of $F'$ on the disk
by geometric series. Also require the first disk to contain
$Z$, and each subsequent disk of radius $\tau H_1$ about
its center to lie in the preceding full disk. All $641$
tests pass. For $40\le j\le640$ the $601$ values of
\eqref{eq:seam} at the proposed centers exceed $0.0013$.

Indeed for $s_j\le s\le s_j+1/32$ the map
$t\mapsto t-(F(t)-s)/F'(z)$ contracts the full disk into
itself, since its step at the center is at most
$(10^{-4}+1/32)/D<3a/4$. At $s_j$ the solution lies
within $\tau H_1$ of $z$. Thus uniqueness in the overlaps
keeps us on the correct branch. The error in \eqref{eq:seam}
at a node is at most $(1+\lambda)\tau/(\pi(1-\tau))<10^{-6}$.
In the logarithm of the value the central triangles include
$\Re s>0,\ |\Im s|<\pi$. The payoff is harmonic between
zero and one in each unit disk centered on our interval.
Its real second derivative is bounded by four by the
second Fourier coefficient in the Poisson formula. Linear
interpolation therefore costs at most $4/(8\cdot32^2)$,
leaving a lower bound $0.0008$.

To move the tip, first bound the distance of the seam from
$c$. In the one-leaf chart the map is $8v(z-1)/(z+1)^2$
with turn $3$. At value $e^s$ put $\rho=ve^{-s}<0.075$.
The preimage is $z=-1+4\rho+4i\sqrt{\rho(1-\rho)}$,
with $|z+1|=4\sqrt\rho$ and $|z-1|=2$. In
\eqref{eq:inclusion} from that chart to $R_0$ the mass is
at most $(c-3)/2$ by evaluation at $3$. For real $u$,
$|z^2-1|/|z-u|\le2/\sqrt{1-\rho}<2.1$. Hence
\[
              \Re t\le-0.70+2.1(9.67-3)/2<6.31,\qquad
              |t-c|>3 .
\]
By \eqref{eq:invvel} the derivative of \eqref{eq:seam}
in $x$ is
\[
 \frac{b_0}{\pi}\Im\frac{(1-\lambda)t-(1+\lambda)}{t-c}
 =\frac{b_0}{\pi}\Im\frac{(1-\lambda)c-(1+\lambda)}{t-c}.
\]
The last numerator has modulus below $0.064$. With
$b_0<1/2$ and $|x|<0.016$ the total change is below
$0.00006$, leaving strict positivity.

For $s\ge20$ use the multiplicity at $-1$, which
\eqref{eq:rule} gives as $98$ for $R_0$. Consecutive
sectors at the pole glue along the two exterior real rays
in the value plane. Taking the first twelve sectors from
the side on $C$, the part $|f|>1$ in logarithmic coordinates
contains $s>0,\ 0<\theta<12\pi$. Our seam is at $\theta=\pi$.
The side $\theta=0$ pays one. Thus $1-\theta/(12\pi)$
minus the harmonic measure of $s=0$ is a lower bound.
At $\theta=\pi$ that measure is at most
\[
 \frac4\pi\sum_{\substack{n\ge1\\n\ {\rm odd}}}
     \frac{\sin(n\pi/12)}n e^{-ns/12}
 \le\frac4\pi\sin(\pi/12)\frac{e^{-s/12}}{1-e^{-s/6}}<0.07 .
\]
The series extends the constant end data by sine expansion.
This proves the claim since $11/12-0.07>0.817$.

\step{Folding the two halves}\label{st:fold}
Take $P\supseteq R_0$ at its balanced tip $h$. Use for
$\lambda$ the absolute upper change divided by the absolute
bank change in rebalancing $P^+$, zero for identical tips.
Fold the left half onto the right. Write $u,v$ for the two
old payoffs and $U,V$ for the new ones, right side first,
with zero extensions through the lower arcs. The domain
of $U$ is the union and that of $V$ is the intersection,
since each new split enlarges the domain over its parent
interval and the graph comparison proceeds recursively.
On the reflected slit $v=V=\lambda$ and $U>\lambda$.

Let $a,b$ be the suprema of $(\max(u,v)-U)_+$ and
$(u+v-U-V)_+$, respectively. On the axis $u=v,\ U=V$.
In the old domains $u-U$ and $v-U$ have nonpositive
boundary data off the axis. Hence $a\le b/2$. The second
difference extends evenly and harmonically across the axis
on the common part, by adding each function to its reflection.
Its boundary data are at most $a$. At the bottom one old
payoff and $V$ vanish, and on the slit the difference is
$u-U$. Outside the common part the same bound is immediate.
Thus $b\le a$ and both vanish. Finitely many exceptional
boundary points may be discarded for bounded functions by
adding arbitrarily small positive logarithmic barriers.

If the tree changes, the right domain gains an open piece,
so $U-u>0$ inside the old right half by the strong maximum
principle. In particular the limit of $U+V-u-v$ on the
open reflected slit is positive. This nonnegative harmonic
sum on the connected common part therefore cannot vanish
at the origin. The choice of $\lambda$ gives
\[
 (1+\lambda)\sigma(P^+)=A_{P^+}(h)+\lambda B_{P^+}(h)
                       >(1+\lambda)\sigma(P).
\]
This contradicts maximality. Together with the individual
checks in Section~\ref{sec:evencomp}, it proves the first
assertion of Theorem~\ref{th:mirror}.

\section{Ordering the two branches at a vertex}\label{sec:allocation}

For an interior vertex $v=a/q$ let $l,r$ be the current
neighbor denominators on the left and right. The two lists
of opposite denominators start at its parents, each below
$q$, and advance by $q$ on each split retaining $v$. The
first unused terms are $l,r$. Thus the required order is
equivalent to
\begin{equation}\label{eq:incident}
       |r-l|<q\quad(q>2),\qquad
                     r-l\in\{0,2\}\quad(q=2).
\end{equation}
Indeed $al\equiv1,\ ar\equiv-1\bmod q$, so equality of
terms from the two lists is possible only for $q=2$.

\step{A fixed vertex}
First keep $q$ bounded. We use the uniform bound
\eqref{eq:bias} from the sign proof to control $\sigma_v$.

Let $P$ win at size $m$ and let $P_0$ be active at a
supporting price. Denote the pairs by $k,k^0$ and put
$E=m^{-s_0+\eta}$ with $\eta$ sufficiently small. In the
exterior of $P_0$ take the interpolation $J_F$ of
Section~\ref{st:precision}. At $k^0$ its gradient is $O(1/N)$
by the one-step tests. At $k$ it is $O(1/N+E)$. Indeed the
four one-step changes in $P$ cost at least $-O(E)$ by
\eqref{eq:repair}. Passing to the active exterior costs
$O(p^{3/2}+R^{-2})=o(1/N)$ by \eqref{eq:exteriorstep} and
then \eqref{eq:rowchange} applies. The one-step Taylor
errors are $O(1/N)$ since both positions are $N+o(N)$
by \eqref{eq:precise}.

By the lower Hessian bound, $|k-k^0|\ll1+NE$. Throughout
the intervening box, enlarged by two steps,
\[
 N\nabla^2 J_F=A+O(p\log^2(2/p)+E).
\]
This follows from \eqref{eq:analytic}--\eqref{eq:cauchy}
and $k^0=N\mathbf1+O(Np\log(2/p))$. For either
$h=\pm(-1,1)^t$ compare the change at $k$ with the change
at $k^0$, integrating the Hessian on the parallelogram as
in Section~\ref{st:onejump}. After multiplication by $N$ the
error is $o(1)$, since $N\asymp m^{2/3}$, $p\asymp m^{-1/2}$
and $(1+NE)(p\log^2(2/p)+E)=o(1)$. Returning the exteriors
and using \eqref{eq:lattice} at $k^0$ now gives
\[
  0\le N(J_G(P+h)-J_G(P))
    =h^t A(k-r_v)+\tfrac12 h^tAh+o(1).
\]
The inequality holds because these trials preserve the count.
The two signs yield $|(r-l)/(2q)-\sigma_v|\le1/2+o(1)$.
For $q\ge3$ we have $|\sigma_v|<1/(2q)$ by \eqref{eq:bias},
so integrality and the congruences give \eqref{eq:incident}.
For $q=2$ we have $|\sigma_v|<21/64$ and the nonnegative sign
of $r-l$ by Section~\ref{st:fold}. This proves the fixed
vertex case.

\step{The reflection for a changing vertex}\label{st:circle}
For unbounded $q$, the gap of one unit in the integer
denominators can be smaller than the error in the preceding
test. We instead compare the domains by reflection. Suppose
there is a violation along a sequence of winners with
$q\to\infty$. Some neighbor on one side, of denominator
$l_0$, has its incident interval unsplit, while a neighbor
on the other side of denominator $r_0>l_0$ has its incident
interval split. Take the former on the left, reversing
coordinates if needed. Put
\[
     j=r_0-l_0,\qquad c=qj,\qquad A_*=aj+1,\qquad
                   B_*=(A_*^2-1)/c .
\]
Here $B_*$ is integral since $aj\equiv-2\bmod q$, and
$1<A_*<c$ since $(q-a)j\equiv2\bmod q$. The reflection
\begin{equation}\label{eq:circle}
 \mathcal R\zeta=\frac{A_*\bar\zeta-B_*}{c\bar\zeta-A_*},
   \qquad c\mathcal R\zeta-A_*=\frac1{\overline{c\zeta-A_*}}
\end{equation}
fixes $v=(A_*-1)/c$ and interchanges the two neighbors.
Indeed its integral matrix has determinant $-1$, so it
preserves adjacency and sends a denominator $d$ at $x$
to $d|cx-A_*|$, in particular $l_0$ to $l_0+j$.
Under reversal the conjugate circle has numerator $c-A_*$
and the same $c$. Thus in the original coordinates we have
a circle of this type with $0<A_*<c,\ c\to\infty$ and a
selected interior split whose exterior partner is absent.

In the next section we rule this out. We will use the same
local comparison for circles at either end and circles in
the interior. We give its proof first.

\step{A comparison with the pole outside}\label{st:greenfold}
In a conformal or anticonformal coordinate take a rectangle
away from the pole, symmetric in a vertical axis. The domain
lies above a continuous graph with zero data. There may
also be a second graph with zero data above the domain.
Assume the graphs stay separated and come from finitely
many circular arcs in a smooth chart. Call the remaining
edges $\Gamma$. Sort the domain by reflection, taking union
on one side, called the preferred side, and intersection
on the other. Suppose the graphs do not change near $\Gamma$
and that the following two functions are at least as large
on the preferred side of $\Gamma$ as at the reflected point.
\begin{enumerate}[label=(\roman*)]
\item the old positive harmonic payoff,
\item the positive Green function of the new domain with
      the original pole.
\end{enumerate}
Use zero extensions. Suppose the second inequality is strict
along an open piece, and make the cuts transverse to the
graphs away from arc endpoints. If the preferred side gains
an open piece, the new payoff at the pole is strictly larger.

To see this, first solve in the sorted rectangle with the
old values on $\Gamma$. Write $u,v,U,V$ as in
Section~\ref{st:fold} with preferred side first. The same two
maximum principles give
\[
                     U\ge\max(u,v),\qquad U+V\ge u+v .
\]
Indeed $u-U,v-U$ have nonpositive data on the free edges by
(i), and the second difference has zero data there. Either
graph gives the same bound as the bottom in the folding
argument. Moreover $U-u>0$ on the old preferred half by
connectedness and the gain across an old arc.

Glue this local solution to the old payoff outside. On each
artificial edge write $d$ for the derivative of the local
solution minus the old payoff in the direction into the
rectangle, zero off the old domain. Its two values satisfy
$d_L\ge0,\ d_L+d_R\ge0$ by the preceding inequalities and
equality of traces, and $d_L>0$ on open preferred edges
in the domain by the boundary point lemma. If only one point
is in the domain it is the preferred one by (i). The glued
function has distributional Laplacian $d$ times arclength
along $\Gamma$. Thus the actual change at the pole is
\[
       \frac1{2\pi}\int_\Gamma\mathcal G_{\rm new}(z)d(z)\,|dz|,
\]
by Green's formula with logarithmic normalization. Normal
derivative times arclength is invariant in the chart.
At an edge corner or transverse cut end, the local difference
has homogeneous data on both adjacent sides. Comparison with
a slightly larger sector gives $O(r^\beta)$ decay for some
$\beta>0$, and reflection on the open sides gives derivative
$O(r^{\beta-1})$. Hence the integral converges and there are
no endpoint terms. It stays away from cusps. Pairing gives
$(\mathcal G_L-\mathcal G_R)d_L+\mathcal G_R(d_L+d_R)$,
nonnegative and strictly positive on an open part. This
proves the comparison.

\section{Reflection in small circles}\label{sec:smallcircles}

We now consider \eqref{eq:circle} as $c\to\infty$. Keep the
old balanced tip. In each comparison with a new tree take
payoff one on the upper arc and $\lambda$ on the banks,
where $\lambda$ is the ratio of the absolute change of upper
probability to that of bank probability when rebalancing
that tree. Take $\lambda=1$ at equal tips. All trees used
have at least two leaves, so $2/3\le\lambda\le1$ by
\eqref{eq:tipweight} and the two-leaf inclusion. A strict
gain at the old tip gives a strict gain in balance. In
particular \eqref{eq:shield} applies uniformly to this
payoff and to the Green function.

\step{Which triangles to move}\label{st:paired}
Write $p=A_*/c$, $u=(A_*-1)/c$, $v=(A_*+1)/c$.
For each Farey interval $I$ contained in $[0,u]$ or $[v,1]$
place the union of the two split indicators at $I$, their
intersection at $\mathcal R I$. The denominators on $I$
transform with one fixed sign, so the reflection commutes
with addition of primitive columns. In particular the two
mediants correspond. All other indicators are unchanged.

Here is why the result is a tree. Consider the triangles of
the Farey tessellation with root $O=(0,1,\infty)$. Across
each free edge attach the next triangle. Below $[0,1]$ this
is the binary tree of Section~\ref{sec:even}, and the other
two branches are its images by permutations of the root
vertices. The construction fills the upper half-plane
since the maximum length of a base at depth $k$ below
$[0,1]$ is at most $1/(k+1)$. The two possible third
vertices on an edge are obtained by addition and subtraction
of the primitive columns. Thus $\mathcal R$ acts on the
tree of triangles, exchanging $O$ and the triangle $O'$
of $p$, whose other vertices are
$B_*/A_*,(A_*-B_*)/(c-A_*)$.

The path between these triangles reverses. Its occupied
initial segment, including $O$, is already sorted towards
the exterior. Indeed any open triangle meeting the axis
is fixed, by overlap of interiors. The same holds for an
open edge crossing it. The fixed triangles separate the
two sides, or the axis is an edge separating two exchanged
components. Off the path the parent direction is the same
towards either root, so union and intersection preserve
ancestry even at the attachments, since the path is sorted.
Omit the two branches outside $[0,1]$ at $O$ and their
images beyond $O'$. If any of the latter is occupied the
whole path is present. These are exactly the indicated
pairings. An exterior triangle below $[0,1]$ off the path
cannot have base spanning $p$, and cannot straddle the
axis unless fixed. Its base is therefore in $[0,u]$ or
$[v,1]$. Conversely those bases give exterior half-disks.
This proves legality and preservation of count. In the
paired region the domains are the union on the exterior
and the intersection on the interior, including across
the open seams by ancestry.

If $p$ is absent or terminal, the interior domain reflects
into $O$ and its binary branch. In the chart of $O$ the
reflected interior has zero boundary data where it reaches
the two vertical sides. Their preimages are exposed edges
of $O'$ in the terminal case, and in the absent case the
reflection stops at or before the base of $O$. Use the
folding proof of Section~\ref{st:fold}, keeping the entire
exterior including the pole and extending the reflected
interior functions by zero outside this chart. In the
notation of that proof, $u$ is the old exterior payoff,
$v$ the reflected old interior payoff, and $U,V$ the two
new ones. On the axis, $u=v$ and $U=V$. Thus
$\max(u,v)-U\le b/2$ there, and on the other boundaries
$u-U,v-U$ are nonpositive by inclusion and the zero data
just proved. This gives $a\le b/2$. The sum $u+v-U-V$
again extends evenly across the axis. At the chart edges
it reduces to $u-U$, and on the remaining edges of the
intersection at most one old function survives. Hence
$b\le a$, so $U\ge u$. The old exterior connects to the pole, its
lower graph being the higher of the old graph and the
axis circle. If a split moves, the strong maximum principle
gives strict gain at the pole. Hence we need only consider $p$ with
a selected descendant.

\step{An estimate down to the graph}\label{st:down}
We give a common argument for ordering the fields on the
free edges. In this section take $R=\sqrt m$ and work in
the original denominator units. By \eqref{eq:mesh},
$W\gg R^{-4}$ for a split and $W\ll R^{-4}$ for an absent
split, by descent from a leaf. The leaf diameters are
$O(R^{-4/3})$.
The sorted tree has the same bounds. Added splits have
weight at least that of the interior partner. A newly
exposed leaf is a deleted split whose exterior partner was
absent, so its weight is at most the upper bound.

In the charts used below the local length multiplier is
comparable to $c$, and $c R^{-4/3}$ is bounded by a negative
power of $R$. Write $U$ for either field in Section~\ref{st:greenfold}
and $U_0$ for its smooth counterpart at the same tip. On
compact bands in the chart, at height $y\gg cR^{-4/3}$,
\begin{equation}\label{eq:neargraph}
         0\le U_0-U\ll(cR^{-4/3}/y)U_0 .
\end{equation}
Indeed the original height is comparable to $y/c$.
Use \eqref{eq:shield}, bounding one factor of the diameter
by the maximum and integrating inverse squared distance over
disjoint bases. At fixed positive heights this gives convergence
of first derivatives too, after the same normalization as for
the fields, by the interior gradient estimate.

Here is the consequence for a free edge meeting the bottom.
Suppose in a fixed neighborhood of that end the preferred
domain contains the reflected one and, after common scaling,
the two smooth fields satisfy
\[
           U_0\ge(1+\eta)U_0^{\rm ref},\qquad
                        U_0^{\rm ref}\asymp y
\]
for some fixed $\eta>0$. Then the actual fields are ordered
on the edge down to the graphs. Above $Y=1/\log R$ this follows
from \eqref{eq:neargraph}. Below $Y$ apply Lemma~\ref{lem:wall}
on a fixed-width band in the smaller domain to $V=U^{\rm ref}$
and $W=(1+\eta/2)V-U$. Indeed $V\gg Y$ on top, $W\ll Y$
on the sides and $W\le0$ on top and bottom. Rescale $W$
by a fixed factor. Its relative upper bound tends to zero
on a narrower band, proving the assertion with zero extensions.

\step{Circles away from the two ends}
First let $A_*,c-A_*>1$. Both squares are one modulo $c$,
so $d=\min(A_*,c-A_*)\ge\sqrt{c+1}$. The parents of $p$
have denominators $A_*,c-A_*$. Since $p$ is present,
\[
 c^{7/2}\ll A_*(c-A_*)c^2\ll R^4,\qquad c\ll R^{8/7}.
\]
Use $z=c\zeta-A_*$, in which the reflection is $1/\bar z$.
For any exterior split added, the two endpoint moduli
$t_1,t_2$ are at least one. If the denominators are $q,r$,
the interior split has weight
\[
  W(t_1q,t_2r)\le W(q,r)/\max(t_1,t_2).
\]
As the latter exterior split was absent both moduli are
bounded by an absolute $K_0$. Thus all changes, including
the triangles over these intervals, are confined to
$K_0^{-1}\le|z|\le K_0$. For a fixed $K>4K_0+10$ the
annulus $1/(3K)\le|z|\le3K$ in the upper half-plane is
in the paired chart for large $R$. The two ends are at
distance at least $d$, the unpaired disk over the parents
of $p$ has base $[-1/A_*,1/(c-A_*)]$, and the root edge
lies above the annulus. In $K/2<|z|<2K$ the exterior domain
therefore contains the reflected interior for both rows,
since no sorting occurs there.

Let $A>0$ be the smooth inward derivative at $p$ divided
by $c$. In the annulus $U_0=(1+o(1))A y$ uniformly, by
the positive harmonic expansion in a half-disk of radius
comparable to $d$ in these coordinates. Explicitly the
odd Poisson kernel in the half-disk, divided by $y$, is
its value at the center after division, times $1+O_K(1/d)$.
Reflection divides height by $|z|^2$, so in a neighborhood
of $|z|=K$ the smooth ratio tends uniformly to $|z|^2$.
The comparison of Section~\ref{st:down} applies at both
ends of this semicircle and \eqref{eq:neargraph} on its
interior. Thus the fields are ordered along the cut, strictly
on an open part.

Take the rectangle $|\Re\log z|<\log K$,
$0<\Im\log z<\pi$. The two free edges are the circular
cuts just compared and their partners. The two graphs near
angles zero and $\pi$ have zero data. For instance an arc
over $0<l<r$ satisfies
$\cos\arg z=(|z|^2+lr)/(|z|(l+r))$ and so gives a graph
in $\log|z|$. The two graphs stay separated by the diameter
bound. Vary $K$ slightly for transverse cuts. By
Section~\ref{st:greenfold}, taking the exterior as preferred,
a moved split contradicts optimality.

\step{Circles at an end}
Suppose $A_*=1$ or $c-A_*=1$. Measure $\xi$ from the
corresponding end, using $\xi=\zeta$ or $1-\bar\zeta$,
respectively. In $z=1/(c\bar\xi)$ reflection is
$z\mapsto1-\bar z$ and the preferred side is the left.
The side trees from the end vertex occupy the intervals
$[j/c,(j+1)/c]$ with original denominators $j,j+1$,
by Section~\ref{st:strip}. No interval incident to this
end is exterior. Thus any violation has a reflected split
in a cell at or beyond the middle, including possibly one
bisected by the axis. Its two denominators are $\gg c$,
so $c\ll R$ by the split bound. The end chain reaches
denominator $\asymp R^{4/3}$ by \eqref{eq:mesh}, and
therefore all cells in the paired range $1\le j<c$ occur.

Choose a small fixed $s>0$. Near $x=s$ and $x=1-s$, within
$s/8$ of the respective lines, the reflected right domain
lies in the left one. In fact endpoint denominators in
paired cells on the left are at most $C s$ times those on
the right. This remains true for all descendants by column
addition. Thus any selected right split forces its left
partner by the mesh bounds. The same argument holds further
left, so every change lies between the cuts with a margin.
Sort the cells there by union and intersection, preserving
the root status of any bisected cell and sorting its two
children. The domain has the required graph in
$s\le x\le1-s,\ 0<y\le\kappa$ for fixed $0<\kappa<s/16$,
by the corner coordinates of Section~\ref{sec:rate}.

The end expansions in \eqref{eq:tops} apply after the rescaling
by $c$. Up to positive constants the two leading fields are
\[
              \arctan(y/x),\qquad xy/(x^2+y^2)^2 .
\]
The relative errors tend uniformly to zero, also after a
horizontal derivative on the top by reflection in the squared
corner charts. The two leading fields strictly decrease in $x$
on the top, so \eqref{eq:neargraph} orders both actual fields
there. Near the cut $x=s$ the ratios to the reflected
expressions at $1-x$ are bounded below by
$(1-x)/(2x)$ and $((1-x)/x)^3/2$ respectively, since
$y/x<1/8$. Both exceed two for small fixed $s$. Thus
Section~\ref{st:down} orders the fields on the vertical
cuts as well. Perturb $s$ slightly for transversality.
Section~\ref{st:greenfold} again contradicts optimality.

This excludes every sequence of violations with $q\to\infty$.
The fixed-vertex argument then proves \eqref{eq:incident}
simultaneously at all vertices for sufficiently large counts,
completing Theorem~\ref{th:mirror}.\hfill$\square$

\section{Which splits can still be in doubt?}\label{sec:shape}

There is a single asymptotic test for an individual split.
Its inputs are the location $x$ of the mediant and the
denominators $q,r$ of the two parents. Retaining the ratio
of the denominators is essential, even in the limit.

\begin{theorem}\label{th:shape}
There is a positive continuous function $\mathcal S$ on
$[0,1]$, symmetric about $1/2$, with
\[
 \mathcal S(0)=\frac{\pi^2}{24},\qquad
 \mathcal S(1/3)=\frac{9\log(4/3)}{\pi^2},\qquad
 \mathcal S(1/2)=\frac{4\log2}{\pi^2}.
\]
Put $t=q/(q+r)$ and
\[
           D(q,r)=\frac{qr(q+r)^2}{w(x)\mathcal S(t)}.
\]
Fix $\epsilon>0$. For all sufficiently large $m$, every
$m$-leaf tree with $G_m-G(P)\le m^{-3}$ takes all splits
with $D(q,r)<(1-\epsilon)(2m/B)^2$ and omits all those with
$D(q,r)>(1+\epsilon)(2m/B)^2$. The total number of possible
splits on which these trees disagree is $o(m)$.
\end{theorem}

\step{A common scale for comparing two trees}\label{st:common}
Take trees satisfying \eqref{eq:bounded} with excess $o(1)$
in $J_G$ as $R\to\infty$. Mark a possible edge, whether or
not reached. For now suppose
\[
             (q,r)/(R w(x)^{1/4})\ \longrightarrow\ u(a,b)
                         \qquad(a,b,u>0).
\]
Measure distances from its first endpoint towards its second
in units $H^{-2}$, and divide denominators by $H$, where
$H=u R w(x)^{1/4}$. Reflection is allowed. In the unimodular
basis of the two endpoint columns, a primitive integer pair
$(i,j)$ has limiting denominator and position
\begin{equation}\label{eq:aligned}
                 d=ia+jb>0,\qquad y=\frac{j}{a d}.
\end{equation}
These formulas are exact with $a,b$ replaced by $q/H,r/H$,
by taking determinants. The marked edge is $[0,1/(ab)]$.

There are only finitely many possible leaf labels in any
bounded window, uniformly along the sequence. Indeed, if a
leaf has length $l$, midpoint $y$ and smaller denominator $p$
in these units, then $l\ll p^{-2/3}$ by \eqref{eq:wl}. Its
endpoint of denominator $p$ is either the origin or at
distance $\gg1/p$ from it. Thus
\begin{equation}\label{eq:alignedtail}
              l\ll(1+|y|+l)^{2/3},\qquad l\ll(1+|y|)^{2/3}.
\end{equation}
Leaves meeting a bounded window have bounded endpoints and
denominators bounded below. An endpoint of denominator
$D\to\infty$ would have been created with a parent of
denominator $p\ll D^{-3}$ by the split bound. That parent
would be at distance $1/(pD)$ from the endpoint but
$\gg1/p$ from the origin, an impossibility. Equation~\eqref{eq:aligned}
now bounds $j$ and then $i$.

Both global ends escape every bounded window since the first
endpoint has integer denominator $\asymp R$. Passing to a
diagonal subsequence gives a locally finite row on the real
line, with eventual agreement of labels on each bounded patch.
Distinct labels stay distinct by their determinants. Edges
from two such limits on the same grid cannot cross. Indeed
any fixed finite set of the labels with positive limiting
denominator transfers to the ordinary Farey grid far enough
along either sequence, preserving all determinant-one edges.
Thus if a leaf of one row is refined by the other, the
subdivision is an ordinary finite tree.

\step{The price seen in a bounded window}
Let $\Delta$ be the decrease in flat capacity from coarse to
fine for a prescribed finite change of $h$ splits, keeping all
other leaves fixed. Compute differences first with just the
exterior leaves of midpoint $|y|\le L$, then let $L$ tend
to infinity. By \eqref{eq:pair} the error, in flat or scaled
physical units, is bounded by a constant for the changed
patch times
\[
                  \sum_{|y|>L}\frac{l^2}{|y|^2}\ll L^{-1/3}.
\]
Indeed the only saving affected is on paths hitting both a
changed old disk and a distant disk. At distances $\asymp D$
the lengths sum to $O(D)$ and are $O(D^{2/3})$ individually
by \eqref{eq:alignedtail}. This proves existence of the limit
and uniformity before passage to the limit.

In a fixed window all changed leaves and their labels agree
eventually. Thus every proposed deletion is present and
each proposed insertion has the required parents on the
original row. These finitely many labels have positive
limiting denominators, so the change preserves the mesh
bounds with enlarged constants. By \eqref{eq:rowchange} the transfer error to
$J_F$ is $O(h/R^2)$. For fixed $L$ the block has physical
length $O_L(H^{-2})$ and distance $\gg R^{-1}$ from the
ends. Equation~\eqref{eq:positive} and continuity under
length changes give the flat saving multiplied by
$R^4w(x)/H^4=u^{-4}$. The total error is
$o_L(1)+O(L^{-1/3})$, with the second bound uniform in
$R$. Let $R$ tend to infinity first and then $L$. As the
original excess tends to zero, we obtain
\begin{equation}\label{eq:windowtrial}
     \Delta\le u^4 h\quad\text{for an insertion into the row},
 \qquad
     \Delta\ge u^4 h\quad\text{for a deletion from it}.
\end{equation}

\step{Ordering the limits}\label{st:ordlimits}
We claim that any limit $A$ at $u_A$ refines any limit $B'$
at $u_B>u_A$ on the same grid. Index by $i\in D$ those
leaves of $A$ which are split in $B'$. Let $y_i,l_i,h_i$
be their midpoints, lengths and numbers of added splits.

The $l_i$ are bounded. Otherwise their smaller denominators
$p$ tend to zero on a subsequence. The incident leaves in
$A,B'$ at that endpoint have lengths satisfying
\[
 l_A p^{2/3}=(24/\pi^2)^{1/3}u_A^{4/3}+o(1),\qquad
 l_{B'} p^{2/3}=(24/\pi^2)^{1/3}u_B^{4/3}+o(1).
\]
Indeed use \eqref{eq:precise} on original rows chosen far
enough along each sequence to recover the finite labels and
lengths to relative error $o(1)$ and to place the endpoint
within $o(1)$ of the marked mediant. Changing scales
multiplies the length times the two-thirds power of the
denominator by $(H/R)^{4/3}$, canceling the weight. This
contradicts $l_{B'}<l_A$. Also $l_i\gg1$ by the split bound
on $B'$ and $W\le l_i^2/4$. Thus the $y_i$ are separated.
Both parent denominators stay in a compact positive interval
by their product and the split bound, so $h_i\ll1$ by
denominator addition.

For finite $S\subset D$ add these subdivisions to $A$,
or delete them from $B'$. With $h=\sum_{i\in S}h_i$,
\begin{equation}\label{eq:alignedcuts}
 (u_B^4-u_A^4)h
     \le \Delta_{B'}(S)-\Delta_A(S)
     \ll\sum_{i\in S,\ j\in D\setminus S}|y_i-y_j|^{-2}.
\end{equation}
The first inequality is \eqref{eq:windowtrial}. For the
second coarsen $B'$ on $D\setminus S$. This can decrease
the saving only by hits on both groups, bounded by
\eqref{eq:pair} and the tail estimate. The resulting exterior
obstacles contain those of $A$, so the new saving is at
most that in $A$ by stopping.

If $D$ is infinite take $N$ consecutive points in their
order on the line. By separation the $k$th point interacts
with the complement at cost $O(1/k+1/(N+1-k))$, by summing
inverse squares in either direction. Hence \eqref{eq:alignedcuts}
would give $(u_B^4-u_A^4)N\ll\log(2N)$ for every $N$.
Thus $D$ is finite. Taking $S=D$ now gives $D=\varnothing$.

\step{The boundary between the two decisions}
Set $\lambda=qr(q+r)^2/(R^4 w(x))$. Take the sets of
limiting pairs $(t,\lambda)$ for selected and for absent
splits of active trees, with $0<\lambda<\infty$. Both sets
are closed in this strip by diagonal selection. They cover
it, since we can choose coprime pairs with prime sum tending
to infinity at any limiting ratio, then choose $R$ for the
desired ordinate. The mesh bounds exclude selection above a
fixed constant and omission below a fixed positive constant,
using the covering leaf for any absent descendant.

At an interior ratio the limiting denominator pair of
Section~\ref{st:common} is
\[
      \big(\lambda/(t(1-t))\big)^{1/4}(t,1-t).
\]
By Section~\ref{st:ordlimits} no absent limit can lie below
a selected one at the same ratio. The two closed sets on
each vertical line therefore meet at exactly one ordinate
$\mathcal S(t)$. Comparing also with limits from trees of
excess $o(1)$ gives the same rule for them. Reversing one
coordinate orientation gives symmetry.

If $t\to0$, we have $p=q/R\to0$ and $r/R\asymp p^{-1/3}$.
The first endpoint $v$ is present. Its last right neighbor
denominator $r_*$ satisfies
$qr_*^3/(R^4 w(v))\to\pi^2/24$ by \eqref{eq:precise}.
The marked split is taken exactly when $r<r_*$ along the
progression of neighbors. Since $w(v)/w(x)\to1$, this
determines $\mathcal S(0)$ and similarly $\mathcal S(1)$.
The common graph is closed with ordinates in a compact
positive interval, hence continuous. Uniformity follows
by passing to a convergent subsequence of any proposed
violations. At a supporting price, \eqref{eq:support}
gives $R^4\sim(2m/B)^2$, and \eqref{eq:repair} gives excess
$o(1)$ even after adding $m^{-3}/\mu$. The mesh bounds
follow from \eqref{eq:mesh}. This proves the two split tests.

\step{Counting the possible disagreements}
The number of pairs with $D(q,r)\le R^4$, divided by $R^2$,
tends to
\begin{equation}\label{eq:shapecount}
       \frac3{\pi^2}\int_0^1\sqrt{w(x)}\,dx
                        \int_0^1\sqrt{\frac{\mathcal S(t)}{t(1-t)}}\,dt .
\end{equation}
Indeed for $q\le\eta R$ one has $r\ll R^{4/3}q^{-1/3}$,
giving $O(\eta^{2/3}R^2)$ pairs, and similarly for $r$.
On compact positive ranges put $c=q+r$, $x=a/c$, so that
$t=\bar a/c$. Apply Lemma~\ref{lem:sampling} with
$p=\tfrac14\log w$ on a finite partition by smooth dyadic
cutoffs in $c$. At scale $X$ the condition is
\[
 \log(c/X)-p(x)\le\log(R/X)+
                 \tfrac14\log\frac{\mathcal S(t)}{t(1-t)} .
\]
We may first restrict $t$ away from both ends symmetrically
and $c/R$ to a fixed compact interval. Smooth upper and
lower approximations give the limiting integral, since the
boundary has measure zero by slicing in $c/R$. The excluded
tails tend to zero by the preceding count. Integrating
$(6/\pi^2)s\,ds\,dx\,dt$ up to
$s^4=w(x)\mathcal S(t)/(t(1-t))$, $s=c/R$, gives
\eqref{eq:shapecount}. Apply it on both sides of the split
tests and let $\epsilon\downarrow0$. The intervening band
has $o(m)$ possible splits if narrowed sufficiently slowly.
Since $m-1$ are selected, we also obtain
\[
              \kappa=\frac6{\pi^2}
                      \int_0^1\sqrt{\frac{\mathcal S(t)}{t(1-t)}}\,dt .
\]

\step{Two values from periodic trees}
Let $a,b$ now be coprime positive integers. The grid of
\eqref{eq:aligned} is the ordinary Farey grid translated
to put the first endpoint at zero, by unimodularity. No
integer lies strictly inside an edge before translation.
The marked split changes status at a unique parameter
$u(a,b)$ in \eqref{eq:periodic}. Indeed the split is present
for small $u$ by the leaf bound and absent for large $u$.
The minimizing split sets are nested across prices, and
local finiteness allows both decisions at the change.

The repetition of a minimizer satisfies \eqref{eq:windowtrial}.
To see this, allow a period of $k$ unit cells. Its capacity
per period is again the limit per block by Section~\ref{st:flux},
so the cost is submodular and invariant under cyclic shifts.
A least minimizer exists by the count bound and closure
under intersection. It is fixed by cyclic shifts, hence
has period one. So repeating a one-cell minimum is optimal
at every period. Repeat a proposed finite change in
disjoint blocks of a long finite row. For insertions
submodularity makes the total capacity saving at least the
sum of the individual savings on the original row. For
deletions it makes the total capacity increase at most the
sum of the individual increases. The leaf charges add
exactly. In either case the combined cost change is bounded
above by the sum of individual changes. Their mean per
block tends to the single-change cost on the whole line
by the tail estimate above. A violation of
\eqref{eq:windowtrial} would improve the periodic minimum.

The ordering argument applies also to these periodic rows,
since denominators on the grid are bounded below and no
long-leaf comparison is needed. Compare a physical limit
with a periodic row at any price strictly between its
parameter and $u(a,b)$. We obtain
\[
             \mathcal S(a/(a+b))=ab(a+b)^2 u(a,b)^4 .
\]

Let $P_1,P_2,P_4$ result from zero, one and two rounds of
splitting all leaves. For any of these symmetric rows the
straightening map $g$ of Section~\ref{st:strip} preserves
the integer verticals by symmetry, and
$g(z)=z-i\pi c(P)+o(1)$ at the top as in \eqref{eq:periodmap}.
Thus $t=\cos(\pi g(z))$ maps a cell to the lower half-plane.
Map the initial triangle $(0,1,\infty)$ to the upper
half-plane with values $(1,\infty,0)$. Continue through
each attached triangle by reflection as in
Section~\ref{sec:even}. At the top the value is
$K e^{\pi i z}(1+o(1))$ for the same $K>0$ in all three
cases, by reflection at the two verticals and a simple zero
in the exponential coordinate.

In the $t$ coordinate reflection gives a rational function
$B_P$ with multiplicities equal to the numbers of incident
triangles inside the cell. Its zero at infinity is simple
with leading coefficient
$\lim_{t\to\infty}t B_P(t)=(K/2)e^{-\pi^2 c(P)}$.
The first two functions are $2/(t+1)$ and $4t/(t+1)^2$,
by their endpoint values and the middle zero in the second.
Since $c(P_2)=c(P_1)/2$ by scaling and repetition, $K=16$.
For $P_4$ the interior marks are $A,0,-A$, with values
$\infty,0,1$ and multiplicities $1,3,1$. The endpoints
have multiplicity three. Thus
\[
      B_{P_4}(t)=1-\frac{(t-1)^3(t+A)}{(t+1)^3(t-A)} .
\]
The numerator after subtraction is
$(6-2A)t^3+(2-6A)t$. Its triple zero gives $A=1/3$,
so the leading coefficient at infinity is $16/3$. Thus
\[
      \pi^2(c(P_1),c(P_2),c(P_4))
                     =(\log4,\log2,\log(3/2)).
\]
At leaf price $u^4=\log(2)/\pi^2$ the first two trees tie
and positive capacity excludes all larger ones. At
$u^4=\xi=\log(4/3)/(2\pi^2)$ the last two tie below $P_1$.
A least minimizer is symmetric by reflection and intersection,
so if nontrivial has even size. Sizes two and four give
only the displayed symmetric trees. Size $n\ge6$ is excluded
by \eqref{eq:area} on long repetitions, since
$1/(8n)+(n-2)\xi>\log(2)/\pi^2$. The left side increases
there and at six one can use $\pi^2>9$, $\log(4/3)>0.28$
and $\log2<0.70$. These are the asserted two interior
values, completing Theorem~\ref{th:shape}.\hfill$\square$

\section{Which sizes does a price select?}\label{sec:grid}

A price can certify uniqueness even when its minimum is
known only approximately. The same method also shows why
one cannot obtain all sizes by varying the price.

\begin{theorem}\label{th:grid}
For all sufficiently large $M$, a deterministic algorithm
using polynomially many bit operations in $M$ produces a
list of unique winning trees at counts in $[M,2M]$. In
every subinterval of length $H\ge M^{7/8}$ the list contains
$\gg_\eta H M^{-1/4-\eta}$ distinct counts for every $\eta>0$,
each with gap $\gg M^{-4}$ in squared height. Also, at
$\gg M$ counts in $[M,2M]$ one has
\begin{equation}\label{eq:skipped}
          \inf_{\mu>0}\big(V(\mu)+\mu m\big)-G_m\gg m^{-4}.
\end{equation}
\end{theorem}

\step{A gap at a priced optimum}\label{st:pricegap}
For $0<\mu\le1$ write $H_\mu(P)=G(P)-\mu n(P)$.
If $V(\mu)-H_\mu(P)\le\epsilon_\mu=\mu^2/1024$, then $P$
beats every other tree of its size by more than $\epsilon_\mu$
in $G$. Indeed for incomparable $P,Q$ write $I=P\cap Q$,
$U=P\cup Q$. Since $G=3e^{2g}$, \eqref{eq:super} gives
$G(U)G(I)\ge G(P)G(Q)$. Thus for $\nu\le\mu$,
\begin{equation}\label{eq:strictgain}
 H_\mu(I)+H_\nu(U)-H_\mu(P)-H_\nu(Q)
      \ge\frac{(G(P)-G(I))(G(Q)-G(I))}{G(I)} .
\end{equation}
The price contribution is $(\mu-\nu)(n(P)-n(I))\ge0$.
If $Q$ of the same size were within $\epsilon_\mu$ of $P$
or better, take $\nu=\mu$. The left side is at most
$3\epsilon_\mu$. Both numerator factors are at least
$\mu-2\epsilon_\mu\ge\mu/2$ by testing against $I$.
This is impossible since $G(I)<47$ by \eqref{eq:ceiling}.

More generally for prices in any fixed positive multiple
range of $M^{-2}$, all trees within $c_0M^{-4}$ of the
corresponding maxima form a single chain under inclusion
for sufficiently small $c_0>0$. Otherwise the two factors
are $\ge\mu-c_0 M^{-4},\nu-c_0 M^{-4}$ and the left side
is $\le2c_0 M^{-4}$. Each tree in this chain wins at its
size by the preceding test.

\step{Computing the list}\label{st:oracle}
For rational $\mu,\epsilon\in(0,1]$ we can return a tree
and certified bounds enclosing both its priced value and
$V(\mu)$ in an interval of width $\epsilon$, in polynomial
time in $1/\mu,1/\epsilon$ and the input bit length.
We use only evaluations of individual trees to prescribed
precision, proved in Section~\ref{sec:evaluate} independently
of this search.

Restrict possible splits to intervals of length $>\mu/256$.
Collapsing any smaller or equal interval loses at most four
times its squared length in balance by Lemma~\ref{lem:price}
and telescoping. Since $\Phi'(\sigma)<4096$ in the full
range \eqref{eq:ceiling}, the loss in $G$ is at most $\mu/4$,
whereas a nontrivial collapse saves at least $\mu$. This
finite ancestor-closed set has $d\le(256/\mu)^2$ elements
by the denominator products and is generated by direct
recursion.

For any subset $S$ let $I(S)$ be its largest ancestor-closed
subset and minimize
\[
                      f(S)=\mu(1+\#S)-G(I(S)).
\]
Removing excess selections can only improve it. This function
is submodular by \eqref{eq:super}, since $I$ preserves
intersections, $I(S\cup T)\supseteq I(S)\cup I(T)$, and
$-G$ decreases. For clarity we give the approximate
minimization argument. At $x\in[0,1]^d$ order coordinates
decreasingly, with prefixes $S_0,\ldots,S_d$ and put
$a_i=f(S_i)-f(S_{i-1})$ in that order. The affine function
\[
               f(\varnothing)+a\cdot x
\]
is a convex combination of the prefix values, with weights
$1-x_1,x_1-x_2,\ldots,x_d$. At this $x$ it is the maximum
over all permutations, since exchanging adjacent inverted
coordinates increases the form weakly by submodularity.
Its maximum over permutations as a function of $x$ is
therefore convex, with minimum $\min_S f(S)$ by testing
vertices of the cube. The current $a$ is a subgradient.

Use prefix evaluations within $\delta=\epsilon/(100(d+1))$
on a common dyadic grid. The approximate vector $\tilde a$
has norm $\le L=50d$ and each entry differs from $a$ by
at most $2\delta$. Start at zero, take
$t=\epsilon/(10L^2)$ and iterate $x\gets\operatorname{proj}
(x-t\tilde a)$ by clipping to the cube. For a minimizing
vertex $x_*$, squaring the distance to $x_*$ before clipping
and telescoping over $K$ iterations bounds the mean excess
of the convex function by
\[
       d/(2tK)+t L^2/2+2d\delta .
\]
Take $K=\lceil 10d/(t\epsilon)\rceil$. The least evaluated
prefix value differs from the true minimum by less than
$\epsilon/4$ including evaluation error, and removing excess
selections preserves this guarantee with an additional
$\delta$ at most. Negate and allow $\epsilon/2$ on either
side for the requested certificate. All iterates have
a common denominator dividing that of $t$ times the fixed
evaluation denominator. This proves the bit bound.

Take every multiple of $M^{-10}$ in $[M^{-3},M^{-1}]$
in decreasing order, with $\epsilon=2^{-40}M^{-14}$.
The returned counts are nondecreasing. Adding the two
approximate optimum inequalities at consecutive prices gives
$M^{-10}(n(P_i)-n(P_{i+1}))\le2\epsilon$. Retain counts
in $[M,2M]$, keeping repetitions for now. By \eqref{eq:active}
each returned count is asymptotic to $\sqrt{\Lambda/\mu}$
uniformly as $M\to\infty$, since its excess in $J_G$ is
$\le\epsilon/\mu$. Thus all retained prices are
$\asymp M^{-2}$. The gap test certifies uniqueness and
the stated margin, and all retained rows are nested.
We give the count below.

\step{A polynomial time approximation at every size}\label{st:polytime}
For any prescribed $m$ we can compute a tree with $m$ leaves
and an interval enclosing both its threshold and $\dn{2m}$ of
width
\[
                   O_\eta(m^{-2-16/99+\eta})
\]
in polynomial bit time in $m$. Here and below $\eta>0$ is arbitrary. The algorithm needs no numerical
values of $w$ or of the constants in the order law.

Run the preceding grid with $M=m$, retaining the two rows
bracketing the count, even if outside $[M,2M]$. A direct hit
suffices by the gap test. Otherwise consecutive prices give
trees $P,Q$ with $n(P)<m<n(Q)$. Such a crossing exists for
large $m$ by the endpoint estimates for the counts. The prices
have ratio tending to one, so $n(P)\sim n(Q)\sim m$ and both
prices are $\asymp m^{-2}$. At the higher price $\mu$ the
shortfall of $Q$ is at most
$2\epsilon+m^{-10}(n(Q)-n(P))$, by testing $P$ at the
lower price. Thus $P\subset Q$ by \eqref{eq:strictgain},
both satisfy \eqref{eq:mesh} at their counts, and both have
excess $O(m^{-7})$ in $J_G$ at $\mu$.

Here is why \eqref{eq:splice} still applies. With this excess
the right side of \eqref{eq:interlace} is $o(1)$ since
$K\ll R$, so the same inclusions hold by integrality.
In \eqref{eq:jump} we have $N\ll R^{4/3}$, so the one-step
conclusion also holds. The local count \eqref{eq:cell} used
only bounded excess in $J_F$, supplied by \eqref{eq:objective}.
Consequently the window estimate is unchanged. At the cut
one simply adds the two original excesses. Between $P$ and $Q$ the mesh bounds persist, so
\eqref{eq:budget} applies directly to the prefix with small
excess. As in Section~\ref{sec:repair} this gives an
$m$-leaf tree of excess $O_\eta(m^{-\gamma+\eta})$,
$\gamma=16/99$.

Try all prefixes of the changed leaves in midpoint order,
performing the full change in each included leaf. If the count
is short by $h$, rank all single insertions by cost in $J_G$.
If it is high by $h$, rank all terminal deletions. Skip a
prefix with fewer than $h$ moves. Make the cheapest $h$
together. They are disjoint, so the cost is at most their
individual sum by submodularity. Evaluating the changes in
$J_G$ to error $m^{-3}$ adds at most $2hm^{-3}$ to the bound on the
good prefix. Keep the best resulting tree to the same accuracy
by Section~\ref{sec:evaluate}. All lists have polynomial length.

Its lower bound on $G$, together with the computed upper
bound on $V(\mu)$ plus $\mu m$, gives a certified interval of
width $O_\eta(\mu m^{-\gamma+\eta})$. Convert by
$\delta=\sqrt{G/(1+G)}$, rounding outwards to error $m^{-4}$.
If a bracket or a feasible trial is missing at small sizes,
any tree and $[0,1]$ suffice for the stated asymptotic bound.

\step{Gaps in the full chain}\label{st:skipped}
Before counting distinct entries, consider every tree
within $c_0 M^{-4}$ of a maximum at some price in
$[\Lambda/(3M)^2,4\Lambda/M^2]$. This is a finite chain.
Take exact optimizers at $\mu_i=\Lambda/(\rho_i M)^2$ with
$\rho_1=6/5,\ \rho_2=9/5$, and follow the chain in inclusion
order between them. Their sizes are asymptotic to $\rho_i M$.
Every intermediate count with defect smaller than $c_0M^{-4}$
in \eqref{eq:skipped} occurs in this portion, since a
supporting price lies in the enlarged range by \eqref{eq:support}.

Fix $\delta_0>0$ sufficiently small and let $Q_0=\delta_0\sqrt M$.
Use the reduced vertices
\[
    v=a/q\in[0.001,0.999],\qquad Q_0\le q\le2Q_0,\qquad
                               0<\bar a/q\le1/40 .
\]
Inversion permutes reduced residues. Before restricting $v$
to the interior interval their count is
$(9/(40\pi^2)+o(1))Q_0^2$ by the inversion sum in
\eqref{eq:finite}. The two excluded ends cost at most
$(0.003+o(1))Q_0^2$. Thus $\gg Q_0^2$ vertices qualify,
and all occur throughout the chain by \eqref{eq:mesh}.

At each such vertex use \eqref{eq:lattice}, valid since
$p\asymp\delta_0$ is small and the $J_G$ excess is
$O(M^{-2})$. Testing both signs of each unit coordinate
gives $|(A(k-r_v))_i|\le a_1/2+o(1)$, where the error can be made arbitrarily small
by choosing $\delta_0$ small and then $M$ sufficiently large.
Subtract the two bounds using the difference eigenvalue.
Then
\[
      |k_--k_+|\le a_1/(a_1+b_1)+o(1)<0.95 ,
\]
where $-b_1$ denotes the off-diagonal entry in
\eqref{eq:matrix} and $\sigma_v=O(q^{-2})$. This difference
belongs to $2\bar a/q+\mathbb Z$, so is fixed throughout
the chain. Both coordinates advance by equal integers on
every transition.

At the two extreme rows \eqref{eq:precise} gives
$k_\pm=f_0(v)(R_i/q)^{4/3}+O(\delta_0^{-1/3}\log(2/\delta_0))$.
Since $R_2/R_1=\sqrt{\rho_2/\rho_1}>1$, each coordinate advances
by $\gg\delta_0^{-4/3}$. The opposite endpoint denominators
are $\gg\delta_0^{-1/3}\sqrt M>2Q_0$, so each split is counted
at most once. If a transition adds $h$ splits including any
such advances, then $h\ge2$, and $h-1\ge h/2$ counts are
missed. Summing gives $\gg Q_0^2\delta_0^{-4/3}\gg M$ missed
counts. This proves \eqref{eq:skipped}. These counts can
still have unique winners.

\section{Many different counts in a short interval}\label{sec:many}

It remains to count distinct entries in the computed list.
Several rational vertices can change at the same price step.
We will bound the second moment of their number, so that
simultaneous changes do not cost too many distinct sizes.

Put
\[
 Q=\lfloor M^{1/8}\rfloor,\quad T=(\sqrt M/Q)^{4/3},\quad
 n=\sqrt T\asymp Q^2,\qquad \tau=(R/Q)^{4/3}.
\]
In this section $n$ denotes a scale. For $\mu\asymp M^{-2}$
the grid trees have excess $O(M^{-12})$ in $J_G$, so their
counts by \eqref{eq:active} are
\[
              m=(B/2)Q^2\tau^{3/2}
                         +O_\eps(M^{11/15+\eps}).
\]
Requiring the leading term to lie in the middle half of the
given interval of length $H$ gives a range of $\tau\asymp T$
of length $\asymp TH/M$. Every grid tree there lies in the
given interval. Consecutive values of $\tau$ differ by
$O(TM^{-8})$. Since $H\ge M^{7/8}$, disjoint intervals of
length $L=cT^{3/4}=c n^{3/2}$ cover at least half this range
for small fixed $c>0$.

\step{Separating the slopes}
For $v=a/q$ with $Q\le q\le2Q$ put
\[
        \lambda_v=f_0(v)(Q/q)^{4/3},\qquad N=\lambda_v\tau .
\]
For every $\eps>0$ there are $\gg_\eps n^{1-\eps}$ such
vertices in a compact interior interval with slopes in a
compact positive interval, separated by $\gg1/n$.

Put $P=f_0^{-3/4}$, a constant times $w^{-1/4}$. The
formula for $(\log w)'$ in Section~\ref{st:signcheck} gives
values $0,4$ at $0,1$, since $Q_{uu}$ and $B(q)$ vanish
there. Thus $P'(0)=0$, $P'(1)=-P(1)$. Choose a small open
interior interval where $P''\ne0$.

Here is the planar count we need, related to the general
surface estimate of \cite{Huang}. Use the two arcs
\[
       \gamma(x)=(x,1)/P(x),\qquad
       \gamma^*(x)=(P'(x),P(x)-xP'(x)).
\]
They are dual. Their dot product is one and each is normal
to the derivative of the other. Both have nonzero curvature
and turn strictly about zero, by $P>0$ and $P''\ne0$.
Take a smooth nonnegative weight $b$ supported inside the
interval and one on a smaller interval. For either arc
$\Gamma$ give a lattice point $r\Gamma(x)$ weight $b(x)$.
Let $B_\Gamma(Y)$ count pairs with product weights,
both radii in $[Y,2Y]$ and difference at most $1/(\theta Y)$.
For sufficiently small fixed $\theta=\theta(\eps)>0$ we claim
\begin{equation}\label{eq:dualcount}
                         B_\Gamma(Y)\ll_\eps Y^{2+\eps}.
\end{equation}

Take a nonnegative smooth compactly supported majorant $\nu$
of $\mathbf1_{[1,2]}$ on the positive axis and put
$S(t)=\sum b(x)\nu(r/Y)e(tr)$ over the lattice points.
Integration against a triangle supported on
$|t|\le\theta Y/2$ gives
\[
         B_\Gamma(Y)\ll(\theta Y)^{-1}
                   \int_0^{\theta Y/2}|S(t)|^2\,dt ,
\]
since its normalized transform is a squared sinc.
By Poisson summation the term for $k\in\mathbb Z^2$ is
\[
 Y^2\iint e\big(Yu(t-k\cdot\Gamma(x))\big)
       b(x)\nu(u)u|\det(\Gamma,\Gamma')|\,du\,dx .
\]
The zero term is $O(Y^2(1+Yt)^{-4})$. Unless $|k|\asymp t$,
the other terms are $O(Y^2(1+Y(t+|k|))^{-4})$ by integration
by parts, since $\Gamma,\Gamma'$ are independent.

For $|k|\asymp t$ the angular stationary point has
$k=\pm s\Gamma^*(y)$, $s\asymp t$, where $(\gamma^*)^*=\gamma$.
Enlarge the interval slightly for the test, keeping it small
enough for uniqueness. The leading term at the positive sign
is bounded after integration in $u$ by
\[
          C Y^{3/2}t^{-1/2}b(y)(1+Y|t-s|)^{-3}.
\]
The negative sign has $t+s$ in place of $t-s$ and is negligible.
The uniform remainder is $O(Y^2(Yt)^{-3/2})$ per frequency.
Indeed near the critical point reduce the phase by a smooth
change of variable to a constant plus or minus $Yut z^2$,
using nonzero curvature. For amplitude $a$ the Gaussian
Fourier integral gives a constant times $(Yut)^{-1/2}$
times $a(0)+O((Yut)^{-1}\int \xi^2|\widehat a(\xi)|\,d\xi)$,
by expanding $e(\mp\xi^2/(4Yut))$ to order zero.
The leading amplitude thus contains $b(y)$ and is smooth
in $u$, giving the stated decay. Elsewhere integrate by
parts. The remainders sum to $O(\sqrt{Yt})$.

For $t\asymp U$ group $s$ in dyadic bands $[V,2V]$,
$V\asymp U$. The integral of the squared sum of leading
terms in each band is $\ll Y^2 B_{\Gamma^*}(V)/U$.
Indeed bin $t,s$ at width $1/Y$ and apply Cauchy--Schwarz
with the summable weights $(1+|i-j|)^{-3}$ on bin indices.
The sum of squared bin masses is at most $B_{\Gamma^*}(V)$
as $1/Y\le1/(\theta V)$. Consequently
\[
 B_\Gamma(Y)\le C_\theta Y^2+
       \frac C\theta\sum_{1\ll V\le C\theta Y}
                          \frac YV B_{\Gamma^*}(V).
\]
The constant $C$ is independent of $\theta$. Induct on scale
for both arcs together. After division by $Y^{2+\eps}$ the
sum of multipliers is $O_\eps(\theta^\eps)$, below $1/2$
for our choice of $\theta$. This proves \eqref{eq:dualcount}.

For $(a,q)=r\gamma(v)$ we have $r=qP(v)=Q\lambda_v^{-3/4}$.
Restrict $q$ to $[Q,3Q/2]$ and shrink the inner interval
so all radii lie in a single $[Y,2Y]$, $Y\asymp Q$.
There are $\asymp Q^2$ reduced vertices by M\"obius inversion.
Bin the slopes at width $c/Q^2$ with $c$ small. By
\eqref{eq:dualcount} the sum of squared populations is
$O_\eps(Q^{2+\eps})$, so $\gg_\eps Q^{2-\eps}$ bins are
occupied. Select one point from every other occupied bin.

\step{The times when a vertex changes}
In one interval of length $L$, each of these vertices
changes its terminal pair $\asymp L$ times. Indeed each
coordinate stays within $O(1)$ of $\Theta(\lambda_v\tau)$
by \eqref{eq:lattice}. Hence its total advance is $\asymp L$,
and consecutive advances are bounded nonnegative integers
by nesting and the grid step. Group the changes by
$h=k'-k\ne0$ and by $k_+-k_-$ in the starting pair.
There are boundedly many classes since the difference is
bounded on a fixed translate of the integers.

Test $h$ on the starting row and $-h$ on the next row.
Equation~\eqref{eq:lattice} and the small excess at each
price give
\[
    |h^t A(k+\tfrac12h-r_v)|\ll n^{-1}\log^7(2T),
\]
since the target moves by $O(TM^{-8})$. In each class
the starting pairs differ by integer multiples of
$\mathbf1$, strictly increasing between occurrences by
nesting. As $h^t A\mathbf1=3(h_-+h_+)\ge3$, each class
has a fixed shift $u$ with
\begin{equation}\label{eq:classes}
       |\Theta(\lambda_v\tau)-j-u|\ll n^{-1}\log^7(2T)
\end{equation}
for a strictly increasing integer $j$.

We prove the following counting bound. For slopes
$\lambda,\mu_1$ in any such separated set, let
\[
        F_{\lambda,\mu_1}(x)=
                   \Theta((\mu_1/\lambda)\Theta^{-1}(x)).
\]
The inverse is on the increasing tail. For an interval $I$
of length $\asymp L$ at $\tau\asymp T$, and arbitrary
shifts $u,v$ for each ordered pair, we claim
\begin{equation}\label{eq:coincide}
 \sum_{\lambda,\mu_1}
 \#\{j\in\mathbb Z:j+u\in\Theta(\lambda I),\
  \|F_{\lambda,\mu_1}(j+u)-v\|\le C n^{-1}\log^7(2T)\}
                             \ll_\eps n^{1+\eps}L ,
\end{equation}
where the norm here is distance to the nearest integer.

This suffices. At a simultaneous change move $\tau$ to
$\Theta^{-1}(j+u)/\lambda$ in \eqref{eq:classes}. Both
derivatives in time are bounded above and below by positive
constants, so the second class still satisfies the condition
in \eqref{eq:coincide}, enlarging $I$ by one on either side.
No $j$ repeats in a class. If $b_i$ counts vertices changing
at grid step $i$ inside the interval, the bounded number of
class pairs and \eqref{eq:coincide} give
\[
       \sum b_i\gg_\eps n^{1-\eps}L,\qquad
       \sum b_i^2\ll_\eps n^{1+\eps}L .
\]
Thus at least $\gg_\eps n^{1-3\eps}L$ steps increase the
size. Count only steps with both ends in the same subinterval.
All arrival sizes are different even across subintervals by
monotonicity. Summing gives $\gg_\eps n^{1-3\eps}TH/M$,
which proves the assertion of Theorem~\ref{th:grid} on
choosing $\eps$ small enough. These vertices and shifts
enter only the proof of the count.

\step{A weighted count of rational ratios}\label{st:ratios}
Let $X$ have spacing $\gg1/n$ in a fixed bounded interval.
For $1/n\le d\ll1$ and $0<\rho\ll1/n$ we have
\begin{equation}\label{eq:ratios}
 \sum_{\substack{x,y\in X\\|x-y|\le d}}
 \ \sum_{\substack{b\le n,\ a\ge1,\ (a,b)=1\\
                  |x-y-\log(a/b)|\le\rho}}\frac1b
 \ll_\eps n^\eps B(d,\rho),\quad
 B(d,\rho)=n\big(1+n^2d\rho+(nd)^{3/4}\rho^{1/4}\big).
\end{equation}

Regard $a/b$ as a label on an edge from $x$ to $y$.
Let $D E_D$ count these edges with $D\le\max(a,b)<2D$
in place of $b\le n$. This rule permits reversal with
reciprocal label. As $a\asymp b$, it suffices to sum $E_D$
over dyadic $D\le Cn$. By spacing of the points and of the
reduced labels,
\[
                  E_D\ll n^2d(D^{-1}+D\rho).
\]
Let $A$ be the supremum of $E_D/B$ in these bands and
the stated parameter ranges, with fixed upper cutoffs.
At the top half of the $\rho$ range the last bound suffices.
Otherwise count paths of length two. There are
$\gg D^2 E_D^2/n$ by squaring degrees.

For fixed ends the product label $a'/b'$ in lowest terms
satisfies the same conditions with $2d,2\rho$. Its numerator
and denominator before reduction are $ja',jb'$ for
$j\ll D^2/b'$. Each has $O_\eps(n^\eps)$ factorizations by
the divisor bound, and the first edge label determines the
middle vertex up to $O(1)$ choices by spacing. Sum $1/b'$
over the possible ends and products. For bands up to $Cn$
use $A B(2d,2\rho)\ll A B(d,\rho)$, capping $2d$ at the
diameter bound if necessary. For the rest up to $O(D^2)$
use the spacing bound. Canceling $D^2$ and absorbing logarithms
by starting with a smaller exponent gives
\[
      E_D^2\ll_\eps n^{1+\eps}
                \big(A B+n^2d(1/n+D^2\rho)\big).
\]
Combine the square root with the earlier bound, using
\[
 \min(n^2 d/D,n^{3/2}d^{1/2}D\sqrt\rho)
                   \le n(nd)^{3/4}\rho^{1/4}.
\]
Thus $A\ll_\eps n^{\eps/2}(1+\sqrt A)$, proving
\eqref{eq:ratios} upon summation with a smaller exponent.

\step{Counting simultaneous changes in blocks}
Write $\tau_0$ for the midpoint of $I$ and use
\[
 g(\lambda)=\lambda\Theta'(\lambda\tau_0),\qquad
 \xi=\frac{g(\mu_1)}{g(\lambda)},\qquad
 F=F_{\lambda,\mu_1}.
\]
The log slopes $\log g$ still have spacing $\gg1/n$, since
$g'=1+O(T^{-3/4})$. Work off the diagonal with
$|\xi-1|\asymp d$ in dyadic ranges $1/n\ll d\ll1$.
This is also the order of $|r-1|$ with $r=\mu_1/\lambda$.
For $z=\Theta^{-1}(x)\asymp T$,
\[
 F'(x)=r\frac{\Theta'(rz)}{\Theta'(z)}
    = r+\frac{a_*}4(r-r^{1/4})z^{-3/4}+O(d z^{-5/4}).
\]
Subtract the two derivatives before dividing. The error
has $z$ derivative $O(d z^{-9/4})$ by \eqref{eq:theta}.
Since $a_*>0$, on $\Theta(\lambda I)$ this yields
\[
      |F''|\asymp d n^{-7/2},\qquad |F'-\xi|\ll d n^{-2}
\]
by integration from the midpoint time over length $O(L)$.

Put $\delta=C n^{-1}\log^7(2T)$. The diagonal in
\eqref{eq:coincide} contributes $O(nL)$. For each remaining
pair choose by pigeonholing a reduced $a/k$ with $k\le n$,
$V=|\xi-a/k|\le2/(kn)$. Set
\[
    G(x)=F(x)-ax/k,\qquad s=\max(d,n^{-1/2}),\qquad
               \alpha=s/n^2,\quad Z=n^{1/4}\sqrt s\ge1 .
\]
On blocks of length $k$, $G$ varies by $O(1/n)$.
Thus at most $O(1+k\delta)$ indices $j$ per block qualify,
since $aj/k$ runs through a complete set modulo one.
If any qualifies, throughout this block
\[
          \operatorname{dist}(G(x),v-au/k+k^{-1}\mathbb Z)
                              \ll\delta .
\]

The inverse image of these bands has length $O(k\delta L+B_0)$,
where $B_0$ is the largest inverse length of one band.
Indeed on each of the at most two monotone branches of $G$
the density $|dx/dG|$ is monotone. Start at the end of highest
density and charge the first band to $B_0$. Each subsequent
band costs at most $O(k\delta)$ times the integral over the
preceding gap of length $\gg1/k$. If the gaps are shorter,
$k\delta\gg1$ already suffices.

On an interval of length $b$ the oscillation is
$\gg d n^{-7/2} b^2$ by the second derivative. Also
$|G'|\ge V/2$ if $V$ exceeds a sufficiently large multiple
of $\alpha$. Thus
\[
 B_0\ll\min(L,\sqrt{\delta n^{7/2}/d}),\qquad
 B_0\ll\delta/V\quad(V\gg\alpha).
\]
Since $L\asymp n^{3/2}$ and $L\alpha/Z\gg1/n$, the two
bounds give $B_0\ll_\eps n^\eps L/(Z(1+V/\alpha))$.
Counting whole blocks and at most two end pieces bounds the
number for this pair by
\[
 C_\eps n^\eps L\left(\frac1n+\frac1{kZ(1+V/\alpha)}\right).
\]
Sum the second term in bands $1+V/\alpha\asymp 2^j$. For
$X=\{\log g(\lambda)\}$ apply \eqref{eq:ratios} at distance
$O(s)$ and tolerance $O(2^j\alpha)$, since $\xi\asymp1$.
Here $B\ll n(1+2^j s^2+2^{j/4}n^{1/4}s)\ll n\,2^j Z$.
This cancels both factors beside $k$. Summing the logarithmically
many bands in $V,d$ proves \eqref{eq:coincide} and finishes
Theorem~\ref{th:grid}.\hfill$\square$

\tocgroup{VI.\quad Computing the answer}{%
Section~\ref{sec:evaluate} evaluates a given tree. To find all possible winners,
we record counts near a small number of cuts. Only the last two sections
need to distinguish an exact tie from two very close values.}
\section{Selecting an optimum exactly}\label{sec:algorithm}

The split test in Theorem~\ref{th:shape} leaves a narrow band
of choices. For an exact algorithm we need finite tests even
inside that band. There are two output tasks. One can specify a controller
as the unique solution of polynomial equations in a rational box.
To identify a first winning tree explicitly, we will also decide
whether two algebraic heights are equal. We use preorder strings, with $1$ for a split
and $0$ for a leaf, to break ties.

\begin{theorem}\label{th:bits}
In $\exp(O(\log^3(n+1)))$ bit operations one can construct a
square system of integer quadratics and a rational box containing
exactly one real zero of the system. This zero is simple. Its coordinates
include $\dn n$ and a relaxed maximizing triple with $x(1)=1$.
At even order they also include the bits of the first winning
tree and the number of winners. Printing this tree and deciding
uniqueness use $O(\log^3(n+1))$ additional nonadaptive
$\mathsf{PosSLP}$ queries. Unconditionally the latter tasks take
$2^{O(n)}$ bit operations and polynomial space.
\end{theorem}

Here $\mathsf{PosSLP}$ asks whether a division-free integer
circuit over $0,1,+,-,\times$ has positive output \cite{Allender}.
For odd $n\ge9$ use Theorem~\ref{th:tree} at the preceding
even order. At $1,3,5,7$ isolate each algebraic coordinate of
the normalized triple by a square-free polynomial on a rational
interval. Multiplication gates give a nonsingular quadratic
extension. It remains to treat $n=2m$.

\begin{theorem}[Search with a prescribed error]\label{th:search}
For rational $E\ge0$, $E=o(m^{-2})$, a list without repetitions
containing every $m$-leaf tree with $G_m-G(P)\le E$ can be
generated in polynomial space and time
\begin{equation}\label{eq:enumtime}
             \exp\!\big(O(\log^3(m+1)+(m^4 E)^{1/3})\big)
\end{equation}
up to a polynomial factor in the bit length of $E$.
At $E=0$, an interval of width $2^{-p}$ for $\dn{2m}$ and a
tree attaining at least its lower endpoint take
$\exp(O(\log^3(m+1)))\operatorname{poly}(m,p)$ bit operations
in polynomial space. For binary input, the interval alone
can also be computed in
$\operatorname{poly}(\log(m+1))\exp(O(p^3))$ bit operations.
\end{theorem}

We begin with an evaluator that works even for a deeply
unbalanced tree. We then bound and enumerate the candidates
in Theorem~\ref{th:search}. In the final step we turn a
comparison into integer arithmetic and encode the winning
choices in Theorem~\ref{th:bits}.

\section{Evaluating one tree to a prescribed precision}\label{sec:evaluate}

Given its $m$ leaves, we can enclose the balance, height,
squared height, threshold, all segment marks and the normalized
controller coefficients in intervals of width $2^{-p}$ in
bit time polynomial in $m,p$. We will bisect one real parameter.
The main issue is the cost of solving the Dirichlet problem
at one value of that parameter.

\step{Geometry and truncation}
Work on the cylinder of period two in the $\zeta=x+iy$
coordinate of Section~\ref{sec:even}. The base arcs on
$[-1,0]$ and the leaf intervals $[a,b]\subset[0,1]$ have
graphs $y=\sqrt{(x-a)(b-x)}$. The banks are at $x=0$ up to
height $H$, where $h=e^{-\pi H}$. The balance lies in
$2^{-16}<H<4$. At $H=4$ a path from zero avoiding the slit
in the physical disk must escape the disk of radius $1/8$
about the tip, cut along its negative radius, before reaching
the arcs. The probability is at most
$(4/\pi)\arctan\sqrt{8h}<1/4$ as in Section~\ref{sec:gain}.
At $H=2^{-16}$ the bank probability is at most $100(1-h)$.
Indeed a disk of small radius $r$ about a unit-circle point
can be met before unit-disk exit from zero with probability
at most $100r$. The Poisson integral of the arc of angular
radius $6r$ has value $6r/\pi$ at zero and at least $1/(4\pi)$
in this neighborhood for $r<1/100$, by integrating over
angles within $1-|z|$ of $\arg z$. Use $\sigma\ge1/3$.

We shall use the following local bound at the slit tip.
Starting outside radius $R_0=2^{-18}$ in the cylinder, the
probability of reaching radius $r<R_0/2$ about it before
exit is $\le10\sqrt{r/R_0}$. Take the supremum $S$ from
radius $R_0/2$. The chance of reaching $r$ before the cut
while staying within $R_0$ is at most
$(4/\pi)\arctan\sqrt{2r/R_0}$ by inversion and the square
root, extending the cut beyond the disk for this event.
The chance of first leaving through the outer circle is at
most $(4/\pi)\arctan(1/\sqrt2)<4/5$. These bounds follow
from the half-disk formula, maximal on the symmetry axis
at fixed radius. Other absorbing boundaries only decrease
the probabilities. Thus $S\le(4/\pi)\sqrt{2r/R_0}+(4/5)S$.

Take a dyadic $H$ in the indicated range. For any choice
of zero or one on each arc and each bank let $U$ be its
harmonic extension and $u_0$ its value at the physical
origin. For a requested width $2^{-p'}$ in this measure put
\[
 P=2^{20}(m+p'+\operatorname{bits}(H)+1),\quad
 B=2^{16}P,\quad K=512P,\quad Y=200K,\quad \zeta_*=iY/2 ,
\]
using the full fixed-point length for $H$. Cut off the
cylinder at $Y$. Since the physical disk of radius $e^{-5\pi}$
is inside, the Poisson expansion gives
\begin{equation}\label{eq:highpoint}
           |U-u_0|\le10 e^{-\pi(Y/2-5)}\qquad(y\ge Y/2).
\end{equation}
Remove a disk of radius $2^{-100P}$ at the tip. Where two
arcs of lengths $l,r$ meet at $v$, let $L=\min(l,r)$ and
remove $|x-v|\le L/B,\ y\le L/B$. At zero do this separately
on each side with $L$ the minimum of $H$ and the adjacent
base length.

From $\zeta_*$ the chance of entering any of these removed
ends before exit is below $2^{-10P}$. For the tip use the
local bound above. For a vertex use $w=-1/(\zeta-v)$.
Above height $4/L$ its channel is a strip of width at most
$2/L$, since the two arc lines are at $1/l,-1/r$, with
one line at zero at a bank. In the removed region
$|x-v|\le2y^2/L$ by the arc equation, so
$\Im w\ge B/(2L)$. At a first crossing of $B/(4L)$ the
probability of leaving the rectangle of half-height $B/(8L)$
through either horizontal edge before hitting a side is
at most $8e^{-B/16}$. In coordinates $X,Z$ centered on
the rectangle use the harmonic majorant
$\cos(LX)\cosh(LZ)/(\cos(1)\cosh(B/8))$. Sum over at most
$m+2$ channels. All base lengths are at least $2^{-2m}$
by denominator doubling. Every retained point consequently
has $y\ge2^{-2m-16}/(2B)$, since below this the nearer
endpoint of its base would be at distance at most $2y^2/l$
horizontally, inside a removed channel.

\step{A cover with polynomially many patches}\label{st:cover}
With periodic distance to the tip, put
\[
             d(\zeta)=\min(1,y,|\zeta-iH|),\qquad
                          J=2^{160}P .
\]
Around a retained point the disk of radius $R=2^{60}d/J$
sees at most one physical boundary on its side of the slit.
Here the artificial cuts are ignored, since the true function
continues across them.

Indeed any arc met has base length at least $y$. Two such
bases of lengths $l,r$ separated by a positive gap $a$
satisfy
\[
                         a(l+r+a)/(lr)\ge1 .
\]
Clearing denominators leaves the product of the positive
integer determinants of the two inner and two outer columns,
since each base has determinant one. This holds also for
the upper arc and periodic translates. Thus $a\ge\min(l,r)/3$,
incompatible with $a\le2R$. For adjacent arcs meeting at
$v$ we have $|x-v|\le R$ and $y^2/4\le2R\min(l,r)$ by
the arc equations. Since $R\le2^{60}y/J$, this puts the
point in a removed end. At zero the slit separates the
sides for $y<H-R$, and two such arcs at $y\ge H-R$ are
excluded by $H\ge2^{-16}$ and the same inequality.
If the disk meets the slit and an arc on the same side,
that arc ends at zero. Every other base on that side is at
least its length from zero by the denominator rule. Again
$y^2/4\le2Rl$ implies $y<\min(2^{-16},l)/B$, a removed end.
No disk contains the slit tip.

Subdivide the initial unit squares up to height $Y$ into
four equal children, visiting only squares with interior
meeting the open retained set. Stop when the side $s$ of a
square centered at $c$ satisfies $s\le d(c)/J$. Keep the
closed square as core, with open support of half-side $2s$
about $c$. Since $d$ is $1$-Lipschitz, the test and failure
at the parent give $Js/2\le d\le4Js$ throughout the support.
The sides of meeting supports differ by at most a factor
eight. At a retained point $d\ge2^{-100P}$ by the cutoffs.
Thus $s_{\min}\ge 2^{-100P}/(4J)=2^{-100P-162}/P\ge2^{-150P}$.
Closed cores cover the closure of the retained region.

A support crossing the slit is treated as two patches, one
for each side meeting the open region. On each patch $U$
agrees with a harmonic function of modulus at most two on
the full disk of radius $2^{50}s$ about $c$. Use the clearance
just proved from a retained point of the patch. Subtract
the constant boundary datum, reflect oddly across the line
or by circle inversion across the arc, and restore the
constant. The circle radius is at least half the local
height when met, so inversion of the small portion across
it moves points by at most five times the enlargement radius,
within the clearance margin. A disk reaching the straight
slit uses only its designated bank. The continuations on
patches with open overlap in the domain agree on the whole
intersection of their disks by uniqueness.

To count squares, at $a/2\le y\le2a$ the horizontal projection
of the original domain within one base has length $O(a)$
in at most two intervals. If the length $l$ exceeds $8a$,
only distances at most $8a^2/l$ from its ends are possible.
At scale $s$ with $Js<1/8$, the squares for which height
controls $d$ therefore occupy $O((m+1)J^2)$ positions,
using a bounded number of adjacent height ranges.
Those controlled by distance to the tip occupy $O(J^2)$
positions. Larger squares cost $O(YJ^2)$ overall by area.
There are at most $150P+1$ levels and rejected children
cost only a constant factor. For instance these estimates
give fewer than $2^{500}P^3$ patches.

All tests use rationals and quadratic roots of polynomial
bit length. To test an intersection of the open region
and one or two supports, divide the horizontal axis at the
endpoints, vertical tangencies and pairwise intersections
of the circles and lines in question, keeping coincident
pieces once. Between successive abscissas their vertical
order is fixed, so test at a separating dyadic abscissa.
Squaring or isolation of constant-degree roots gives these
comparisons and samples in polynomial bit time. The same
procedure finds the relevant boundary pieces in each support.

\step{One rational system}
On patch $i$ take the harmonic polynomial
\[
 Q_i=a_{i0}+\sum_{j=1}^K(a_{ij}\Re w^j+b_{ij}\Im w^j),
             \qquad w=(\zeta-c_i)/(8s_i).
\]
The unknowns are its real coefficients on each patch and a
common value $u_*$ for the top and $\zeta_*$. For comparison
take the true harmonic Taylor polynomials and $u_0$.
The extension to radius $2^{50}s_i$ and the Poisson series
bound their coefficients by four and their errors by
$2^{-42K}$ on $|\zeta-c_i|\le64s_i$.

Form linear equations by setting the following residuals to
zero. Each square means the full closed support square,
even over the part outside the domain.
\begin{itemize}
\item On the smaller square for two patches overlapping in
the open region take $Q_i-Q_j$, unwrapping the period locally.
\item On a square meeting the physical boundary of its patch
with datum $b$, let $\iota$ be reflection in that line or circle.
Take
\[
       Q_i(\zeta)+Q_i(\iota\zeta)-2b .
\]
For a circle of center $a$ and radius $r$ use
$\iota\zeta=a+r^2/(\bar\zeta-a)$ and multiply the residual by
$(|\zeta-a|^2/r^2)^K$.
\item On squares meeting the top take $Q_i-u_*$.
At $\zeta_*$ itself take the same residual on every patch
containing it. There is no test on the discarded ends.
\end{itemize}
The clearing factor cancels both $(\zeta-a)^j$ and
$(\bar\zeta-a)^j$ in the denominators. Thus all tests use
real polynomials in $x,y$ of total degree at most $3K$.
Use the tensor grid with $3K+1$ equidistant points per axis
including the endpoints. All entries are rational.
The comparison vector has residuals below $2^{-40K}$.
Indeed both continuations agree on the smaller square,
reflection gives the second identity for the true extension,
and \eqref{eq:highpoint} holds throughout each top square.
All reflected points lie within $64s_i$ and the clearing
factor lies between $1/2$ and $2$, since $s_i/r\ll1/J$.

With the equations denoted by $AX=b$, minimize
\[
                  \|AX-b\|_2^2+2^{-50K}\|X\|_2^2 .
\]
The rational normal equations are positive definite.
Their bit cost is polynomial by clearing denominators and
using minor bounds in fraction-free elimination. There are
fewer than $2^{2000}P^{8}$ rows and columns by the cover bound,
so comparison gives $\|X\|_2<2^P$ and residual norm $<2^{-24K}$.
On $[0,1]$ the absolute sum of the Lagrange basis at $d+1$
equidistant nodes is at most $(2e)^d$, since the denominators
have moduli $j!(d-j)!/d^d$ and each numerator has modulus at
most one. Interpolate twice. As $2(2e)^{6K}<2^{16K}$, all
original residuals are bounded by $\eta=2^{-8K}$ on the
full squares. In particular $Q_i$ fits the datum on each
physical piece, since reflection fixes it pointwise.

\step{Gluing by the maximum principle}
For each sign take the maximum over patches containing $\zeta$,
\[
 V_\pm(\zeta)=
 \max_i\left\{\pm Q_i(\zeta)-\eta\frac{|\zeta-c_i|^2}{s_i^2}\right\}
                       +2\eta\frac{y^2}{s_{\min}^2}.
\]
Each term with the correction has Laplacian
$4\eta(s_{\min}^{-2}-s_i^{-2})\ge0$.
A term cannot win near the edge of its support, since its
penalty approaches at least $4\eta$, a covering core pays
at most $\eta/2$, and the values differ by at most $\eta$.
Thus these are locally maxima of subharmonic functions,
also across patch edges. On either bank take the corresponding
one-sided limits. Throughout the region
\[
 |V_\pm|\le2^{2P},\qquad
 |V_\pm\mp Q_i|\le 2\eta(1+Y^2/s_{\min}^2)<2^{-7K}
\]
for any active patch, by the core comparison and $|w|<1/2$.

At $\zeta_*$ the harmonic measure of the top is at most
$1/2$ by comparison with $y/Y$. The discarded ends have
measure below $2^{-10P}$. Compare $V_\pm$ with $\pm U$,
using the boundary estimates and \eqref{eq:highpoint}.
For $E_*=|u_*-u_0|$ this gives
\[
 E_*\le 4\cdot 2^{-7K}+\tfrac12 E_*+(2^{2P}+1)2^{-10P}.
\]
Hence $E_*<2^{-p'-1}$. No lower bound on singular values of
the overlap equations is needed.

\step{Recovering the marks}
Bisect in $H$. At a dyadic midpoint use the preceding solver
with $p'=j$ to enclose the upper and bank probabilities to
width $\eta=2^{-j}$. Disjoint intervals
determine the direction by monotonicity. If they meet,
the gap is at most $2\eta$, so stop. Indeed in moving to
balance every outer arc probability changes in the same
direction, and their sum is one minus the bank probability.
Hence the change in any union of outer arcs is at most
the gap. One can also stop after $2j+40$ bisections.
A displacement $r$ in height affects an exit only on paths
reaching distance $r$ from the old longer slit tip. Our
local estimate $10\sqrt{2^{18}r}$ makes this error less
than $\eta$ in the last bracket. Thus absolute error
$3\eta$ suffices for all outer measures.

For a vertex $v$ take the measure $M_v$ of the upper arc
followed by the lower arcs from one down to $v$ in decreasing
vertex order. This is the measure of $(-\infty,t_v)$ from
$-i\alpha$, so
\[
     \alpha=\tan(\pi\sigma),\qquad
               t_v=\alpha\tan(\pi(M_v-1/2)).
\]
The angles stay away from poles by $1/3\le\sigma$,
$\alpha<6.8$ and $\sigma\le M_v\le1-\sigma$. Use exact
endpoints. Sine and cosine by their Taylor bounds and
$\pi/4=\arctan(1/2)+\arctan(1/3)$ give polynomial bit cost.
Form $R,S$ from the pole and real one-point lists and
$P=R-(t^2+\alpha^2)S$, with its top coefficient identically
zero. Equations~\eqref{eq:back} and \eqref{eq:factors}
give the triple, divided by
$x(1)=2(1+\delta)(1+\alpha^2)2^{d-2}$ with $d=m+1$.
A factor $(1-t_v)u+1+t_v$ has coefficient sum norm at
most three including small errors. A product of $d$ such
factors amplifies a maximum factor error by at most
$d3^{d-1}$ by telescoping. The change of polynomial
coordinate in \eqref{eq:back} has norm at most $2^d$ by
the binomial theorem. Thus $j=p+O(m+1)$ suffices for all
outputs, proving the stated evaluation bound.

\section{How two changes affect one another}\label{sec:interactions}

We turn from evaluating a tree to finding one. From now on
put $R=\sqrt m$, and take $x_i$ to be the midpoint of the
parent interval of split $i$ in the original $[0,1]$ units.
For disjoint lists write
\[
      H(X,Y)=\sum_{i\in X,\ j\in Y}|x_i-x_j|^{-2},\qquad
                                    f(P)=m^4 G(P).
\]
There are fixed positive rational $c<C$ and $\eta_0>0$
such that all $m$-leaf trees of deficit $\le\eta_0m^{-2}$
in $G$ lie between the two ideals of \eqref{eq:mesh} for
large $m$. Otherwise taking $c=\eta_0=1/j,\ C=j$ along
successive violations at increasing sizes would contradict
\eqref{eq:mesh} for deficits $o(m^{-2})$.

\begin{lemma}\label{lem:interaction}
For all trees between these two ideals, regardless of count,
there are fixed $c_0,C_0>0$ such that, with
$D=H(P\setminus Q,Q\setminus P)$,
\begin{equation}\label{eq:interaction}
 c_0 D\le f(P\cup Q)+f(P\cap Q)-f(P)-f(Q)\le C_0 D .
\end{equation}
\end{lemma}

Order each difference set parent first. Starting at the
intersection, insert any two prefixes of the two lists.
All such trees satisfy the mesh bounds and each differing
split has $W\asymp R^{-4}$. On the resulting grid it suffices
to estimate the mixed difference on a single square with
splits $i,j$. Put
\[
              d=|x_i-x_j|,\qquad e=\min(x_i,1-x_i).
\]
The base lengths are at most $2d$ by disjointness and are
$O(R^{-4/3})$. Partially attach these two triangles as in
Section~\ref{st:open}. The tips of the balancing slits tend
uniformly to $H$ of Section~\ref{sec:rate}, since at every
fixed tip the two probabilities are bracketed by those
of the end trees with vanishing mesh.

\step{Relating the two boundary coordinates}
Let $k,l\in(-1,1)$ be the positions of the two cut tips
on the segment. We prove
\begin{equation}\label{eq:cutpos}
          \frac{1-kl}{(k-l)^2}\gg d^{-2},\qquad
          \frac{1-kl}{(k-l)^2}\ll d^{-2}\quad(d\ge R^{-1}).
\end{equation}
The Poisson density on the segment from $-i\alpha$ is bounded
above and below by fixed positive constants. Segment lengths
are thus comparable to harmonic measures between the
corresponding prime ends. The arc between the two tips,
including cut banks, is within $O(d)$ of the first midpoint
in the logarithmic chart. In the smooth half-plane coordinate
of Section~\ref{st:shield}, it lies within $O(d(e+d))$
of a real point by the squared corner charts. The Poisson
bound on a hit gives $|k-l|\ll d(e+d)$. The bottom from
either tip to the end nearer $x_i$ lies within $O(e+d)$
of that end, so both $k,l$ are within $O((e+d)^2)$ of
one segment endpoint. Hence $1-kl\ll(e+d)^2$. For $d$
bounded below these upper bounds just use total mass.

For the reverse comparison take a horizontal interval of
length comparable to $b\gg1/R$ with distance comparable to
$a\ge b$ from the nearer end. Over its middle at height
$2\kappa b$ for small fixed $\kappa$, the smooth Green
function is $\gg ab$ by the same charts. This persists in
the partially opened domain. Indeed the closed row suffices
by inclusion and the relative loss in \eqref{eq:shield}
is $O(R^{-4/3}/b)=o(1)$ by integration over the bases.
The exit probability from the pole on the bottom over
this interval is therefore $\gg ab$. To see this, center
a disk of radius $\kappa b$ at the indicated point.
On its circumference the chance of such an exit is bounded
below by a positive constant by the rectangle comparison
with the flat base, since the actual bottom must be hit
no later. The Green function with pole at the disk center
is bounded above there by a constant, by comparison with
the physical unit disk whose boundary is at distance $O(b)$
from the center. Compare the two functions outside the disk
and use Green symmetry at the original pole.

When $d\ge1/R$ the bases have length $O(R^{-4/3})=o(d)$.
Use the middle third between the midpoints, clear of both
bases, with $b\asymp d,\ a\asymp e+d$.
It follows that $|k-l|\gg d(e+d)$, proving the upper bound
in \eqref{eq:cutpos}. For the lower bound, if $e\le10d$
use $1-kl\ge|k-l|$ and $|k-l|\ll d^2$. Otherwise $e\gg1/R$
because the endpoint of smaller integer denominator of the
first base has denominator $O(R)$, lies within $d$ of the
midpoint and cannot be a global end. Apply the lower mass
estimate at distance $e/2$ on both sides of the midpoint
with lengths $e/10$. These portions lie beyond both tips
in their respective directions. Thus $1\pm k,1\pm l\gg e^2$
and $1-kl\gg e^2$. Together with $|k-l|\ll de$ this proves
\eqref{eq:cutpos}.

\step{Integrating the mixed derivative}
Orient the two cut parameters $u,v$ towards attachment.
For $g=\log(\alpha/\sqrt3)$, \eqref{eq:mixed} gives
\begin{equation}\label{eq:cutkernel}
                  \frac{g_{uv}}{g_u g_v}\asymp
                           \frac{1-kl}{(k-l)^2}.
\end{equation}
Indeed this is the two-sided estimate proved just after
\eqref{eq:mixed}, since $|\partial_\xi g|=(1+\alpha^2)
\partial_\xi r$.

Each full side increment of $g$ is $\asymp R^{-4}$ with
the other attachment either open or closed. For the lower
bound, the proof in Section~\ref{sec:mesh} applies unchanged
to a leaf within a fixed factor of the largest $W$. In
its dilation $W$ is now between two fixed positive constants,
so the bounds for $q,l$ there change only by fixed factors.
The upper bound is Lemma~\ref{lem:price}. On each compact
inner rectangle, $g_u$ increases in $v$ and $g_v$ in $u$,
so the integral of $g_u g_v$ lies between the products of
the two lower and the two upper side increments. Exhausting
the open parameter square gives integral $\asymp R^{-8}$.
Use $G_{uv}=2G(g_{uv}+2g_u g_v)$ and
\eqref{eq:cutpos} to get the lower bound in
\eqref{eq:interaction} for this pair, and the upper bound
when $d\ge R^{-1}$.

For $d<R^{-1}$ apply \eqref{eq:rowchange} to the two
single-step gains with $\mu=\Phi'(\sigma_\infty)/R^4$.
For $F_R$ the mixed difference is bounded by the mass
of losing hits on both bases, $O((R^2d)^{-2})$ by
\eqref{eq:lost}. The transfer error $O(R^{-2})$ is no larger.
Multiplying back by $\mu m^4$ gives the required $O(d^{-2})$.
Summing the squares of the grid telescopes, proving
Lemma~\ref{lem:interaction}.\hfill$\square$

A useful consequence will be used throughout the search.
Suppose two regions admit independent changes of local split
sets from $A,B$ to $A',B'$, also allowing local unions and
intersections. Changing $B$ to $B'$ alters the gain of
$A\to A'$ in $f$ by at most
\begin{equation}\label{eq:externalcost}
                  C_0 H(A\triangle A',B\triangle B').
\end{equation}
Split each replacement at its intersection. Applying
\eqref{eq:interaction} on at most four nested rectangles
counts each pair exactly once.

\section{Counting trees near the maximum}\label{sec:countnear}

A tree at fixed count need not be determined by a price.
Instead we will find a short description shared by very
few competitors. At an exact maximum the description already
determines the tree. The key is to record counts more finely
near each cut, where the interaction in \eqref{eq:externalcost}
is largest.

\step{Counts near a boundary}\label{st:bands}
For $I=(a,a+L)$ and $j=1,2,\ldots$ put $r=L2^{-j-1}$.
Use the two bands
\[
         [a+r,a+2r),\qquad [a+L-2r,a+L-r).
\]
Each band $A$ has length $r_A=r$ and lies at distances
between $r$ and $2r$ from the nearer end. These bands
partition $I$. Use the same left-closed, right-open convention
on every subdivision, treating the ends of $I$ separately.
For a finite list $X$ inside $I$ and $Z$ outside $\overline I$
put
\[
 q_I(X)^2=\sum_A\frac{(\#X_A)^2}{r_A^2},\qquad
 p_I(Z)^2=\int_I\dist(y,\partial I)
                      \left(\sum_{z\in Z}|y-z|^{-2}\right)^2dy .
\]
These are estimates only. The algorithm uses integer counts.
For disjoint open intervals $I_i\subseteq I$,
\begin{equation}\label{eq:extnorm}
 H(X,Z)\ll q_I(X)p_I(Z),\qquad
                 \sum_i p_{I_i}(Z)^2\le p_I(Z)^2 .
\end{equation}
The exterior sum varies by at most a factor four on each
band, so the first inequality is Cauchy--Schwarz. The
second follows from the distance to the boundary.

For lists $X_i$ inside disjoint $I_i$,
\begin{equation}\label{eq:bandnorm}
       \sum_i p_{I_i}\left(\bigcup_{j\ne i} X_j\right)^2
                                      \ll\sum_i q_{I_i}(X_i)^2 .
\end{equation}
Indeed the symmetric matrix $M_{AB}=r_A r_B/\dist(A,B)^2$
for bands in different intervals, zero otherwise, has bounded
row sums. For $u\in A$ the two lengths are at most
$\dist(A,B)$, so
$\sum_B M_{AB}\le 9 r_A\int_{|v-u|\ge r_A}|u-v|^{-2}dv=18$.
Applied to the vector of band counts divided by lengths,
the product bounds $r_A$ times the supremum of the exterior
sum on $A$. The squared norm bound follows from the row
sums by Cauchy--Schwarz and symmetry. Truncate first if needed.

\begin{figure}[ht]
\centering
\begin{tikzpicture}[font=\small,x=12.6cm,y=1cm]
\foreach \s in {.25,.125,.0625,.03125,.015625,.0078125,.00390625}{
 \fill[sea!10] (\s,0) rectangle (2*\s,.35);
 \fill[sea!10] (1-2*\s,0) rectangle (1-\s,.35);
 \draw[sea] (\s,0) rectangle (2*\s,.35);
 \draw[sea] (1-2*\s,0) rectangle (1-\s,.35);}
\fill[ink!13] (.25,0) rectangle (.5,.35);
\draw[ink,thick] (.25,0) rectangle (.5,.35);
\foreach \x/\lbl in {0/0,.125/{1/8},.25/{1/4},.5/{1/2},.75/{3/4},.875/{7/8},1/1}{
 \node[above=1pt] at (\x,.35) {$\lbl$};}
\draw[thin,ink!65] (.25,0)--(.075,-.63) (.5,0)--(.925,-.63);
\foreach \idx in {0,...,3}{
 \draw[ink] (.075+.2125*\idx,-.63) rectangle (.2875+.2125*\idx,-1.16);}
\foreach \x/\xx in {.11/.24,.33/.423,.54/.566,.687/.64,.787/.86}{
 \fill[sea] (\x,-.895) circle[x radius=.005,y radius=.063];
 \draw[rust,thick] (\xx,-.895) circle[x radius=.005,y radius=.063];}
\end{tikzpicture}
\caption{Counting split midpoints, in coordinates relative to $I$.
The enlarged band has four bins. Two choices (solid and open dots)
agree on the counts $(1,1,2,1)$. A differing split therefore has
an opposite one at distance at most the bin width.}
\label{fig:bins}
\end{figure}
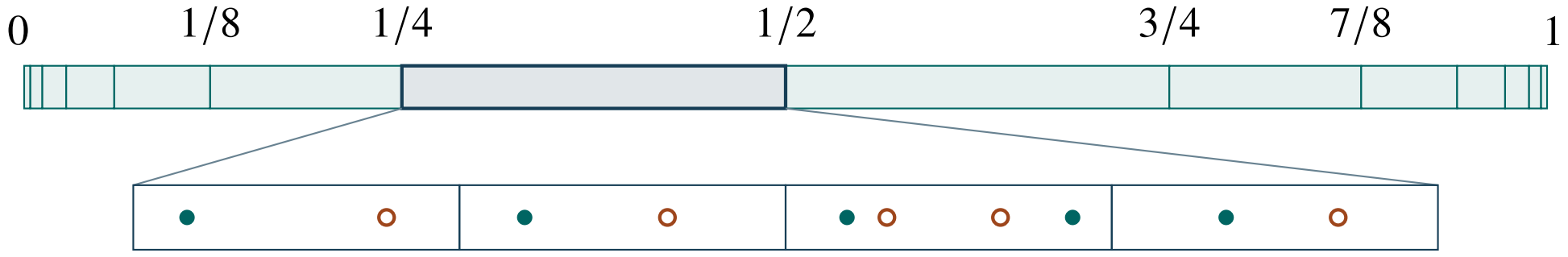

Divide each band into $b$ equal bins, where $b$ is a power
of two (Figure~\ref{fig:bins}). Given two local choices with the same count in
every bin, let $X_I$ be their symmetric difference and
$D_I$ the sum $H$ over their two opposite differences.
If $a_D$ points occur in each direction in bin $D$, then
$\sum_{A,D\subset A} b^2 a_D^2/r_A^2\le D_I$. Thus
\begin{equation}\label{eq:exactbins}
    q_I(X_I)\le2\sqrt{D_I/b},\qquad
    \sum_{I\ne J} H(X_I,X_J)\ll b^{-1}\sum_I D_I .
\end{equation}
Use Cauchy--Schwarz on the $b$ bins of each band for the
first inequality, and \eqref{eq:extnorm}--\eqref{eq:bandnorm}
for the second. The pairs of local choices may differ from
one interval to the next.

\step{Few disjoint intervals can admit a large exchange}\label{st:mark}
Let $\mathcal A$ be the $m$-leaf trees within $E$ of the
maximum in $G$, $U=m^4E$, $\ell=\log(2m)$. Take $m$ large
enough for the two mesh ideals of Section~\ref{sec:interactions}
to apply. We also allow additional required and forbidden
splits, taking the maximum among feasible trees between
the ideals in that case. All trials must obey these same
constraints. Use a fixed sufficiently large power of two $b_0$
as $b$. Choose a finite uniform grid, initially of step $m^{-2}$.

For $C\in\mathcal A$ mark an open grid interval $I$ when
there exists a feasible $m$-leaf choice $P$ differing only
on splits with whole parent in $\overline I$, with identical
counts by midpoint in each bin of $I$, and
\begin{equation}\label{eq:mark}
 \begin{gathered}
      D_I=H(C\setminus P,P\setminus C)>U/\ell,\\
     f(C\cup P)+f(C\cap P)-2f(C)\ge(c_0/2)D_I .
 \end{gathered}
\end{equation}
Here $P$ need not be near the maximum. Write
$h_I=\#(C\setminus P)=\#(P\setminus C)$.

For a disjoint family of marked intervals fix one witness
in each. Choose a largest subfamily $S$ admitting signs with
$\sum_{I\in S}\pm h_I=0$, possibly empty. Starting with
two copies of $C$, take the local union and intersection
in that order for $+$ and in the opposite order for $-$.
Both counts stay fixed. An ancestor whose parent interval extends outside $\overline I$
is unchanged by the witness for $I$. Changed parents from
different intervals have disjoint interiors, so none can be
an ancestor of another. Thus combining the local choices
preserves ancestry. Required splits stay present in every
intersection and forbidden splits stay absent in every union.
Compared with the separate gains in \eqref{eq:mark} the two
copies together lose at most
$2C_0\sum_{I<J,\ I,J\in S}H(X_I,X_J)$ by
\eqref{eq:externalcost}, with $X_I$ the witness differences.
By \eqref{eq:exactbins} a sufficiently large $b_0$ gives
\[
                 (c_0/4)\sum_{I\in S}D_I\le2U
\]
since the two original deficits total at most $2U$. Thus
$|S|=O(\ell)$, and $S$ is empty at $U=0$.

Among the remaining intervals all subset sums of $h_I$ are
distinct. A collision would give a new signed relation after
canceling common terms, enlarging $S$. The deletions are
disjoint, so the sums lie in $\{0,\ldots,m-1\}$. This leaves
at most $\log_2 m$ more intervals.

Hence $O(\ell)$ points meet all marked intervals, at most
$\log_2 m$ points if $U=0$. Choose the earliest right endpoint among
the remaining intervals and place a point in the middle of
the preceding grid step. Remove all intervals containing
the point. Every remaining interval starts at or beyond
the chosen right endpoint. The intervals used to choose
the points are therefore disjoint.

\step{What to record at a cut}\label{st:record}
Record the steps containing the chosen points, making these
steps and their intervening and end gaps separate cells.
Omit empty gaps. At each internal cut record whether it is
a vertex and, if not, the open Farey leaf containing it.
In each cell record the counts of split midpoints in all
$b_0$ bins of each band.

This takes $O(\ell^3)$ bits. There are $O(\ell)$ cells,
and all denominators and counts are polynomially bounded
in $m$ by \eqref{eq:mesh}. Thus the cuts take $O(\ell)$
bits each and only $O(\ell)$ bands per cell can be occupied,
since nonzero distances to cuts are at least inverse
polynomial. The number of choices per count is polynomial.

For two trees $C,P$ sharing a record every differing split
has parent contained in a single closed cell. Indeed a cut
strictly inside that parent forces the split if a common
vertex. If it is in a common open leaf, both trees make
the same decision on the parent by nesting of Farey
intervals. In particular cut midpoints cannot differ, and
no difference fits in a selected grid step since a differing
parent has length $\gg m^{-1}$ by \eqref{eq:W}. All remaining
differences lie in unmarked gaps. Write $D_I,X_I$ for the
opposite interaction and unsigned differences in cell $I$,
and $B_I=\sum_{J\ne I}H(X_I,X_J)$.

On any unmarked interval $I$, for a feasible replacement
$C'$ preserving the bin counts and with $D_I>U/\ell$,
\begin{equation}\label{eq:wrong}
                  f(C)-f(C')\ge (c_0/2)D_I .
\end{equation}
Indeed subtract \eqref{eq:interaction} from the failed
gain test in \eqref{eq:mark}. At $U=0$ the inequality
also holds for $D_I=0$ since the two choices then coincide.

Starting with $P$, restore the choices of $C$ in every gap
with $D_I>U/\ell$, one gap at a time. Each replacement
preserves ancestry and count. In the exterior of $C$ it
would gain at least $(c_0/2)D_I$ by \eqref{eq:wrong}.
At the time of replacement its exterior differs from that
of $C$ on a subset of the other $X_J$, so the gain is at
worst $C_0 B_I$ smaller by \eqref{eq:externalcost}. The
total gain cannot exceed the original deficit of $P$. Thus
\[
        \frac{c_0}2\sum_{D_I>U/\ell}D_I\le U+C_0\sum_I B_I .
\]
The remaining $O(\ell)$ gaps contribute only $O(U)$.
Absorb the cross terms by \eqref{eq:exactbins} to get
\begin{equation}\label{eq:smalltotal}
       H(C\setminus P,P\setminus C)\le\sum_I(D_I+B_I)\ll U .
\end{equation}
In particular each record determines at most one exact winner.

\step{How much freedom does a nonzero error allow?}\label{st:entropy}
For $U>0$ bisect $[0,1]$ repeatedly. At a level of $N=2^j$
equal intervals group trees by their record and all current
counts. Compare each to one reference in its group. If
$h_J$ points differ in each direction in interval $J$, every
opposite pair there costs at least $N^2$. Hence by
\eqref{eq:smalltotal}
\[
       N^2\sum_J h_J^2\ll U,\qquad
                         \sum_J h_J\ll\sqrt{U/N}.
\]
The latter bounds the sum of absolute differences in the
left-half counts from the reference.
Right-half counts follow by subtraction. With
$H_1=\lfloor C_4\sqrt{U/N}\rfloor$, at most
$\binom{2N+H_1}{H_1}$ vectors are possible by separating
positive and negative parts. Put $R_1=U^{1/3}$. By
$\binom ab\le(ea/b)^b$ the logarithm of this number is
$O(N(1+\log(R_1/N)))$ when $N\le R_1$, and
$O(R_1(R_1/N)^{1/2}(1+\log(N/R_1)))$ otherwise. Both
bounds sum to $O(R_1)$ over the geometric sequence. Once
$H_1=0$ every further count is forced.

The counts determine all points. A Farey parent
$[a/q,b/r]$ has midpoint $(ar+bq)/(2qr)$ in lowest terms
since $bq-ar=1$. Its reduced denominator determines the
length $1/(qr)$ and hence both endpoints. Thus all the
counts determine the tree, and we have proved
\begin{equation}\label{eq:family}
                   \log\#\mathcal A\ll\ell^3+(m^4 E)^{1/3}.
\end{equation}

\section{Finding the candidates in polynomial space}\label{sec:search}

The description in Section~\ref{st:record} refers to an
unknown maximizer. Guessing it leaves intervals on which
the score is still coupled to the exterior. We now give
a recursive test that tolerates this coupling. The estimates
use fixed sufficiently large constants in the asymptotic
bounds. Bounded sizes before the estimates apply can use
the full list of trees.

\step{The constrained problem}
Take the two mesh ideals of Section~\ref{sec:interactions}
with any further requirements or prohibitions on splits.
First we seek a list containing the maximizers in this class
with exactly $m$ leaves, allowing repetitions and extra
trees. Let $C_*$ be any such maximizer. Put
\[
       K=\lceil3\log_2(m+1)\rceil,\qquad
       k\asymp\log(m+1),\qquad \tau=2^{-k^2}.
\]
We choose $k$ a square integer at least $K+1$ and large
enough to bound the number of potentially occupied bands
per interval below.

Use Section~\ref{st:mark} at $U=0$ on the fine grid of
step $m^{-2}2^{-K}$. Record only the coarse steps of length
$m^{-2}$ containing the chosen points, along with cut data
and exact counts in the $b_0$ bins per band of every resulting
cell as in Section~\ref{st:record}. Enumerate all such records.
A gap has the form $(a/m^2,(a+s)/m^2)$ with $a,s$
integers. Every endpoint after $j\le K$ bisections is a
multiple of $m^{-2}2^{-j}$, hence belongs to the fine grid.
For the record of $C_*$ no such subinterval, including the
gap itself, contains a chosen point. Each is therefore
unmarked. In particular
\eqref{eq:wrong} holds against $C_*$ on every such interval
with its true exterior.

Every vertex at a cut is enforced by requiring its split,
and an open leaf by requiring its ancestors and forbidding
its split. Reject inconsistent guesses, propagating requirements
to ancestors and prohibitions to descendants. All free
parents now lie within single closed cells. The two ideals
are just further requirements and prohibitions. Once the
cut data have fixed the crossing parents, every ancestry
condition involving a free split is either settled or
internal to its cell. Thus one may freeze all other cells
while changing this one at fixed count. Counts of
midpoints at a cut are fixed by its data and subtracted
from the relevant constraints. In each cell keep a fixed
total and ranges on counts in dyadic subintervals, always
using the same endpoint convention. The bins are dyadic
since the resolutions are powers of two. At a bisection
a previously imposed interval either passes to one child
or contains the current interval, in which case its part
there is settled by the fixed total. To test feasibility,
enumerate the middle cut data and allocations of the
remaining total, passing the updated constraints to the
children independently. Check the global sum of $m-1$
splits in the first partition. Stop when no free split
remains. This occurs already in each selected coarse step,
and by depth $K$ in every gap, since allowed parents have
length $\gg m^{-1}$. All allowed splits can be generated
by recursion on $W$ in polynomial time by the denominator
bound. Cut and midpoint denominators are polynomially
bounded, justifying the choice of $k$. With polynomially
many guesses per level this test finds a first feasible
choice or detects emptiness in $\exp(O(k^2))$ time and
polynomial space.

\step{Refining the count information}\label{st:resol}
Why refine the bins? A change just outside one endpoint can
affect the child at that end almost as much as the parent.
We need the error from the other child to be summable over
$K$ levels. We shall use $B\asymp k$ bins per band, but
guessing all their exact counts would cost $O(k^3)$ bits
at each level. Successive approximations cost $O(k^2)$.

For a power of two $b$ and a positive dyadic $R_1$ use the
following records in an interval $I$. If $D$
is a bin in band $A$, store
\begin{equation}\label{eq:record}
       \lfloor n_D/s_A\rfloor,\qquad
                 s_A=\frac{r_A R_1}{b^2\sqrt k},
\end{equation}
where $n_D$ is the midpoint count. This gives rational
integer-range tests also when $s_A<1$. For choices with
the same record, symmetric difference $X$, opposite sum
$D_I$, the bound in \eqref{eq:exactbins} becomes
\begin{equation}\label{eq:approxbins}
                   q_I(X)\le2\sqrt{D_I/b}+R_1/b .
\end{equation}
Indeed in a bin with differences $u,v$ in the two directions,
the part $2\min(u,v)$ obeys the exact-count proof using
$\min(u,v)^2\le uv$. The remainders have sum at most
$b s_A$ on a band. Take the norm over at most $k$ bands.

Suppose a reference differs from the target by $X$ with
$q_I(X)\le C_1 R_1/b$. Then at resolution $2b$ the sum
of absolute differences of their recorded integers is at most
\[
    2bk+\frac{4b^2\sqrt k}{R_1}
          \sum_A\frac{\# X_A}{r_A}\le(2+4C_1)bk .
\]
Enumerate all signed vectors within this bound by weak
compositions of positive and negative parts. Their number
is $\exp(O_{C_1}(bk))$ by the binomial count. This gives
a list containing the target record, and each trial merely
adds count ranges. We will need a good reference only on
one branch of the enumeration.

\step{The recursive procedure}
In an interval $J$ of a gap keep the exterior fixed during
a call. Denote by $Z$ the exterior differences from $C_*$
and by $t=p_J(Z)$ their size in the norm of
Section~\ref{st:bands}. Along a correct branch all cut data
match $C_*$, so $Z$ is strictly outside the closed interval.
Write $f_Z(P)$ for the score with local choice $P$ in this
exterior. The procedure returns a feasible choice whenever
one exists. Its guarantee, conditional on the data allowing
the part of $C_*$ in $J$ with the same total, is
\begin{equation}\label{eq:indrec}
 f_Z((C_*)_J)-f_Z(P)\le\lambda_h t^2+\delta_h,\qquad
 \lambda_h=\frac{D_0h}{B^2}\le\frac1B,\quad
                         \delta_h=D_0^{h+1}\tau .
\end{equation}
Here $h\le K$ bisections remain, $D_0$ is a sufficiently
large fixed number and $B\asymp k$ a power of two with
a sufficiently large multiplier. The quantities $t$ and
$Z$ are not inputs.

If no split is free, return the sole choice. Otherwise
perform the following finite search.
\begin{enumerate}[label=(\roman*)]
\item Guess the middle cut data, both child totals, the exact
      $b_0$ bin counts on each child and a power of two
      $R_1$ from $\tau$ to $2^{k^2}$. Skip infeasible cases.
\item Start from any feasible pair. Call the procedure on
      one child with the other frozen, then on the other
      with the first frozen. Accept an update only when
      its estimated improvement is greater than $\tau/2$,
      using error at most $\tau/10$ for each difference
      by Section~\ref{sec:evaluate}. Repeat until an entire
      pass accepts neither update. Since each success gains
      at least $2\tau/5$ and $0<f<47m^4$, each loop uses
      at most $\exp(O(k^2))$ calls.
\item Starting at $b=b_0$, double the resolution up to $B$.
      Use the stopped pair as reference in each child for
      Section~\ref{st:resol}, keeping $R_1$ fixed. For every
      feasible pair of new records add the new constraints,
      run (ii) again and continue to the next doubling.
\item Evaluate each final score to error $\tau/4$ and
      return a pair of largest estimated score. Its true score
      is within $\tau/2$ of the best. If no final pair was
      produced return the first feasible choice.
\end{enumerate}

\step{Why the correct choices survive}
Assume \eqref{eq:indrec} with $h-1$ remaining. Follow
the true cut and count data and a trial with
\begin{equation}\label{eq:rtrial}
     t+\sqrt{B\delta_{h-1}}\le R_1
                             \le2(t+\sqrt{B\delta_{h-1}}).
\end{equation}
Indeed the exterior list has $O(m)$ points, all at distance
at least inverse polynomial from $J$. Hence $t$ is polynomially
bounded. Also $\sqrt{B\delta_{h-1}}$ lies between $\tau$ and
$2^{-k^2/2+O(k)}$. Rounding the left side up to a power of two
therefore stays in the search range for large $m$. Suppose both
children's current records admit the true choices. At the
stopped pair at resolution $b$, write $X_i$ for differences
from $C_*$ in child $i$, $D_i$ for its opposite sum,
$q_i=q_{J_i}(X_i)$, $q=(q_1^2+q_2^2)^{1/2}$ and $D=D_1+D_2$.
Let $t_i$ denote the exterior norm of child $i$, including
the differences in its sibling. Then
\begin{equation}\label{eq:childnorm}
       q\le2\sqrt{D/b}+2R_1/b,\qquad
                       (t_1^2+t_2^2)^{1/2}\le t+C_3 q .
\end{equation}
Use \eqref{eq:approxbins} for the first inequality, or the
exact initial counts. For the second, the part due to $Z$
has coefficient one by \eqref{eq:extnorm}. Use the triangle
inequality and \eqref{eq:bandnorm} for the rest.

At the failed pass, the gain of replacing child $i$ by the
true local choice is at most
$\lambda_{h-1} t_i^2+\delta_{h-1}+\tau$ by induction, since
the recursive proposal was rejected. In the true exterior
the gain is at least $aD_i$ by \eqref{eq:wrong}, $a=c_0/2$.
Changing the exterior costs at most $C_4 q_i t_i$ by
\eqref{eq:externalcost} and \eqref{eq:extnorm}. Thus
\[
       aD\le B^{-1}(t+C_3 q)^2+
           2(\delta_{h-1}+\tau)+C_4 q(t+C_3 q).
\]
Substitute \eqref{eq:rtrial} and \eqref{eq:childnorm}.
Terms of order $D/b$ can be absorbed for sufficiently large
fixed $b_0$. Terms bounded by $C_5 R_1\sqrt{D/b}$ cost at
most $aD/4+O(R_1^2/b)$. As $b\le B$, this gives
\[
                         D\ll R_1^2/b,\qquad q\ll R_1/b .
\]
The constants are independent of $D_0,B$ subject to
\eqref{eq:indrec}. This fixes a sufficient $C_1$ for the
enumeration and proves that the correct branch reaches $B$.

Making both true replacements together costs an additional
error at most $C_0 H(X_1,X_2)\ll q^2$ by
\eqref{eq:externalcost} and the band estimates. After
selection the score loss relative to the true local choice
in the given exterior is therefore at most
\begin{align*}
 &\lambda_{h-1}(t+C_3 q)^2+O(q^2)+2\delta_{h-1}+3\tau\\
 &\qquad\le\lambda_{h-1}t^2+O(R_1^2/B^2)+O(\delta_{h-1})\\
 &\qquad\le(\lambda_{h-1}+O(B^{-2}))t^2+O(\delta_{h-1}).
\end{align*}
Here $q\ll R_1/B$ on the correct final branch and
$\lambda_{h-1}\le1/B$. This closes the induction by choosing
$D_0$ large first, and then $B\ge D_0K$ large enough.

\step{Reconstructing a constrained maximum}
For each feasible initial record use the same improvement
loop on all gap cells, freezing all others during one call.
Follow the record of $C_*$. The selected coarse steps have
no differences. At the final failed pass use $t_i,q_i,D_i$
as before for all initial cells. Exact $b_0$ counts give
\[
       \sum_i t_i^2\ll\sum_i q_i^2
                             \le(4/b_0)\sum_i D_i .
\]
Sum the upper and lower bounds for replacing each gap by its
true choice. By Cauchy--Schwarz,
\[
      a\sum_iD_i\le O(1/b_0)\sum_i D_i+O(k)(\delta_K+\tau).
\]
Choose $b_0$ sufficiently large also here. The sum of $D_i$
is less than one for large $m$. A nonempty difference would
include both signs in a cell, contributing at least one since
the distance is at most one. Thus the output for this record
is $C_*$ itself.

The number of initial records is $\exp(O(k^3))$.
At any one recursive level the first guesses cost $O(k^2)$
bits and all successive choices along a doubling branch cost
$O(\sum_b bk)=O(Bk)=O(k^2)$ bits for the two children together.
Each score comparison needs $k^2+4\lceil\log_2 m\rceil+O(1)$
bits after the binary point in $G$ since $f=m^4G$. Its cost
is polynomial in $m$ by Section~\ref{sec:evaluate}.
Feasibility and improvement loops use at most $\exp(O(k^2))$
work and calls per level, apart from the cost of the calls
themselves. Depth $O(k)$ gives $\exp(O(k^3))$ bit operations.
Testing branches successively needs polynomial space. Each
initial record produces at most one output, and each
constrained maximizer occurs. Taking the maximum of the lower
and of the upper endpoints over these outputs encloses the
constrained maximum to arbitrary width $2^{-p}$ with just
a polynomial multiplier in $m,p$.

\step{Removing repetitions and allowing error}
If $E+4m^{-8}>\eta_0m^{-2}$ use the full list, a bounded-size
case along any sequence in the theorem. Otherwise every
required tree lies between the ideals. Compute a lower
endpoint $l$ for $G_m$ at width $m^{-8}$. In a fixed order
of the allowed splits enumerate membership decisions by
depth-first search. At each prefix impose the decisions
as requirements and prohibitions. Discard empty classes
and compute an upper endpoint $u$ for the constrained
maximum in $G$ at the same width. Continue if $u\ge l-E$.

Every required tree survives. Every successful prefix has
a completion with deficit at most $E+2m^{-8}$, even if
that completion were dropped by a later test. At a given
depth these completions are disjoint. Equation~\eqref{eq:family}
at this enlarged error bounds the number of successful
prefixes. Each has at most two children, there are
polynomially many levels and each test costs
$\exp(O(\log^3(m+1)))$ up to the polynomial cost of reading
and comparing $E$. Thus the traversal emits distinct trees
in the claimed time and space. The family estimate applies
uniformly under the small fixed cutoff, since after
\eqref{eq:mesh} its proof uses only the two ideals.

At $E=0$ use the evaluations of Section~\ref{sec:evaluate}
on the emitted trees, taking the largest lower endpoint
and the largest upper endpoint for $\delta$. The tree
giving the lower endpoint achieves at least that value.
For binary input, Lemma~\ref{lem:price} and the derivative
of $\sin(\pi\sigma)$ show that for $j\ge2$
\[
              0\le\D-\dn{2j}\le 2\pi^3/(j-1).
\]
When only the interval is requested, set $j=\min(m,2^{p+10})$
\emph{before} generating any trees. Run the entire search
with $j$ leaves to width $2^{-p-1}$. If $j<m$, then
$0\le\dn{2m}-\dn{2j}\le 2\pi^3/(j-1)<2^{-p-1}$, so add
$2^{-p-1}$ to the upper endpoint. The result has width at
most $2^{-p}$. Only the initial comparison uses the original
binary input, and $\log(j+1)=O(p+1)$. This costs
$\operatorname{poly}(\log(m+1))\exp(O(p^3))$ and proves
Theorem~\ref{th:search}.\hfill$\square$

\section{Deciding equality of two heights}\label{sec:compare}

Inverse polynomial accuracy sufficed to list the candidates.
To choose among them we need a test that terminates even at
equality. We use the same quadratic system for three purposes.
Its dimension controls separation, its Jacobian gives a fast
iteration, and its selected zero supplies the exact controller.
For one leaf use $\delta^2=3/4$ directly. Let $d=m+1\ge3$.

\step{A system of linear size}
Return to the segment identity
\[
     F=R-P-(t^2+G)S=0,\qquad
 P=p\prod_{a:K}(t-a)^{j_a},\quad
 R=\prod_{a:L}(t-a)^{j_a},\quad S=\prod_{a:H}(t-a)^{j_a}.
\]
Use the $d$ coefficients of $F$ below degree $d$. Besides
$p,G$ use as variables the coefficients below the leading
terms of the monic products $A_j$ of the distinct interior
factors of multiplicity $j$, separately for each color.
There are $d-2$ of these coefficients. Include the fixed
endpoint factors in their groups by linear substitution.

Adjoin ordinary polynomial products as quadratic equations
for the output coefficients. The following recursion keeps
their number linear in $h=\sum j\deg A_j$,
\[
 \prod_{j\ge1}A_j^j=
 \left(\prod_{j\ {\rm odd}} A_j\right)
 \left(\prod_{i\ge1}(A_{2i}A_{2i+1})^i\right)^2 .
\]
Multiply the odd groups in decreasing order. Each coefficient
slot of $A_j$ then contributes to at most $j$ output lengths,
so this costs at most $h$ variables. Pairing costs at most
$h/2$, the square and final product at most $2h$, and the
recursive call has weight at most $h/2$. Thus $7h$ variables
suffice. The resulting square system $f(z)=0$ has at most
$22d$ variables since the three degrees sum to $3d-3$.
Every equation has integer coefficient sum norm at most
$100d^4$ by convolution. Its selected zero $z_*$ is simple.
The product equations are triangular, each group has distinct
roots, and the original ordered system is nonsingular by
Section~\ref{sec:even}.

\step{Separate the difference directly}
For any two trees, with possibly equal heights, we claim
\begin{equation}\label{eq:bitsep}
       G_i=G_j\quad\text{or}\quad |G_i-G_j|\ge 2^{-b},
                           \qquad b=2^{128d}.
\end{equation}
Combine their systems in $N\le44d$ variables $X$.
Perturb equation $l$ to $f_l(X)+\epsilon X_l^3=0$.
The chosen solution continues for small $\epsilon$ by
simplicity. In the $D=3^N$ monomials of individual degrees
at most two form a matrix for multiplication by $G_i-G_j$.
For each row multiply the corresponding monomial and replace
any cube by $-w f_l(X)$, $w=1/\epsilon$, choosing the least
possible $l$. Each replacement lowers total degree, initially
at most $2N+1$. At a perturbed solution the column of
evaluated monomials is a nonzero eigenvector, so no uniqueness
of reduction is needed.

In the characteristic polynomial take the coefficient of the
highest occurring power of $w$. It is a nonzero integer
polynomial annihilating the original difference, by dividing
by that power and letting $\epsilon\to0$. Each matrix row
has coefficient sum at most $V=2(100d^4)^{2N+1}$ including
the powers of $w$. The determinant bounds the polynomial's
coefficient sum by $D!(1+V)^D\le 2^b$. Indeed $D<2^{70d}$
and $\log_2(D(1+V))<2^{58d}$ for $d\ge3$.
Remove any power of the argument. The remaining constant
has modulus at least one, which proves \eqref{eq:bitsep}
by bounding the other terms inside the unit disk.

\step{Why polynomial starting precision suffices}\label{st:condition}
We show $\|Df(z_*)^{-1}\|\le 2^{O(d^2)}$. We need only
the order of this estimate, since the starting box will be
checked by rational arithmetic.

Successive segment marks have separation at least
$\gamma=2^{-O(d)}$. Indeed in the triangle adjacent to any
exterior lower arc, the probability of exit on it from the
triangle center is at least $1/3$ by symmetry. Adjacent
triangles normalize to the pair with vertices $0,\infty,\pm1$.
Their centers $\pm1/2+i\sqrt3/2$ join with clearance
greater than $1/4$, so Harnack costs a constant per transition.
Return in at most $m-1$ transitions to the first lower center
and then up to height six over $[3/8,5/8]$, with bounded
further cost since the slit height is below four. The horizontal
mean there equals the value at infinite height, since it is
bounded and affine in height above the slit. Thus each arc
has probability $2^{-O(d)}$ or more. The Poisson density on
the segment is less than one.

First linearize in the positions and $p,G$ with residual
$e=\dot F$ of coefficient norm at most one. Put
\[
 W=\dot P R-P\dot R,\qquad B=(t^2-1)\prod_a(t-a)^{j_a-1}.
\]
At each root $a$ of $B$, modulo its full power in $B$,
\[
     W\equiv0\quad(K,L),\qquad W\equiv-Re\quad(H).
\]
The extra endpoint powers follow from fixed ends. For $H$
use $W=(R-P)\dot R-R(\dot R-\dot P)$. The unique remainder
$W_0$ modulo $B$ has norm $2^{O(d^2)}$. Indeed for each
$H$ mark of exponent $r>0$ in $B$ put $B_a=B/(t-a)^r$.
Sum $B_a$ times the Taylor polynomial of $-Re/B_a$ through
order $r-1$ at $a$. On $|t-a|=\gamma/2$ the denominator
has modulus at least $(\gamma/2)^{2d}$, so the claim follows
from Cauchy's estimate and the binomial theorem.

Since $\deg B=2d-1$, write $W=W_0+\lambda B$. Evaluation at
$i\alpha$ gives, with all polynomials evaluated there,
\[
    \dot G+\lambda B/(RS)=-e/S-W_0/(RS),\qquad
    \Im\frac{B}{RS}=\frac{2\alpha c(1+G)}{p(G+c^2)}.
\]
Indeed $P'R-PR'=-p(t-c)B/(t^2-1)$ by the critical count,
and at $i\alpha$ this equals $-2i\alpha RS$.
Comparing the next coefficients in the two polynomial
identities gives $p\le2d$ and $c\le4d$ (the sum of critical
points with multiplicity is twice the sum of finite zeros).
Also $p\ge 2^{-d}$ from $P(i\alpha)=R(i\alpha)$.
Thus $1<c$, $3<\alpha<6.8$ and $|R|,|S|\ge1$ bound
$\lambda,\dot G,W$ by $2^{O(d^2)}$.
Read $\dot p$ at the top degree of $W$. At an interior mark
read $\dot a$ in degree $j_a-1$ about $a$ in $W$ for $K,L$
and in $W+Re$ for $H$. Its multiplier has modulus at least
$2^{-d}\gamma^{2d}$ by the remaining factors and separation.
This proves the bound for the position variables.

Passing from root variations to group coefficients costs
$2^{O(d)}$ by differentiating products. Residuals in the
adjoined products propagate through $O(d)$ triangular steps,
each of norm $2^{O(d)}$ since all true monic products have
norm at most $2^d$. Subtract their propagated contribution
to $e$, solve for the original variables and propagate forward
once more. This proves the asserted inverse bound.

\step{A short integer comparison}\label{st:circuit}
Use Newton's method on both the point and the inverse.
Writing $J=Df$, define the polynomial map $\mathcal N$ by
\begin{equation}\label{eq:iteration}
     z'=z-Bf(z),\qquad B'=2B-BJ(z')B .
\end{equation}
It fixes $Z_*=(z_*,J(z_*)^{-1})$ with derivative zero.
Indeed the first variation of $z'$ vanishes and the two
outer variations of $BJ(z')B$ cancel those of $2B$.

Compute a dyadic $z_0$ within $\epsilon=2^{-l}$ of $z_*$
using Section~\ref{sec:evaluate}, obtaining $p$ from the next
coefficient of the identity and forming the monic products.
This costs polynomial time in $d,l$ by the telescoping bound
there. Take $B_0=J(z_0)^{-1}$ exactly, retrying at doubled
$l$ if singular. For $Z=(z,B)$ use the maximum of the vector
and induced row-sum norms. Compute an integer $H\ge1$ bounding
\[
 \|B_0\|,\quad \|D^2 f\|,\quad
 \|B_0\|\|D^2 f\|,\quad
 \sup_{\|Z-Z_0\|\le1}\|D^2\mathcal N(Z)\|,
                   \qquad Z_0=(z_0,B_0).
\]
Use absolute coefficient sums with each variable bounded
by $1+\|Z_0\|$, summing also over all derivative indices and
output entries. The degree is at most five, so this costs
polynomial time, with $H$ polynomial in $d,1+\|Z_0\|$.

Double $l$ until $8H^4\epsilon\le1$. This succeeds by
$l=O(d^2)$, since once $\epsilon$ is a sufficiently small
$2^{-O(d^2)}$ the inverse estimate and the geometric series
give $\|B_0\|\le2\|J(z_*)^{-1}\|$. Exact inversion costs
polynomial bit time by minor bounds. At acceptance,
$\|I-B_0J(z_*)\|\le H\epsilon$, so
$\|B_0-J(z_*)^{-1}\|\le 2H^2\epsilon$.
Thus $Z_*$ is within $1/(4H)$ of $Z_0$.
The box $\|z-z_0\|\le1/(2H)$ isolates the desired zero,
since $z\mapsto z-B_0 f(z)$ has derivative norm at most
$1/2$ there. Taylor's formula at $Z_*$ gives
$e'\le H e^2$ for error $e\le1/(4H)$, hence error at most
$2^{-2^j}$ after $j$ iterations.

Take $2^j\ge b+4$ minimally in \eqref{eq:bitsep}.
For $X$ the difference of the two resulting $G$ coordinates,
$|X-(G_i-G_j)|\le 2^{-b-3}$. Consequently
\begin{equation}\label{eq:strictbits}
  G_i>G_j\quad\Longleftrightarrow\quad X-2^{-b-1}>0 .
\end{equation}
The test is always strict in one direction or the other
relative to zero. Two negative tests, exchanging $i,j$,
mean equality. Clear the initial rational data to a common
denominator $q$. Each iteration changes the denominator
to $q^5$, by degree five, using the new denominator for the
next step. All unscaled values and partial sums are bounded
by a polynomial in $d,1+\|Z_0\|$. Thus $j=O(d)$ iterations
give polynomial-size integer circuits with at most
$5^j\operatorname{poly}(d)=2^{O(d)}$ bits per gate.
Powers of two use repeated squaring.

\section{Selecting a single algebraic solution}\label{sec:selector}

Sort the distinct candidates of Theorem~\ref{th:search} at
$E=0$ by preorder. Let $N$ be their number and put
$L=\lceil\log_2(N+1)\rceil$. For a table of strict comparison
bits $r_{ij}=\mathbf1_{\{G_i>G_j\}}$ define
\begin{equation}\label{eq:flags}
 w_i=\prod_{j\ne i}(1-r_{ji}),\qquad
 a_i=\prod_{j<i}r_{ij}\prod_{j>i}(1-r_{ji}).
\end{equation}
These indicate a winner and the first winner. A tie with an
earlier index disqualifies $i$ in the second product, while
a tie with a later one does not.

\step{Encoding the choices without sign queries}
Take a copy of $f(z)=0$ in its isolating box for each tree.
Generate $\rho=2^{-b-1}$ by $128d$ squarings starting at
$1/2$ and one halving. For every ordered pair impose
\[
   r_{ij}^2=r_{ij},\qquad
   y_{ij}=(2r_{ij}-1)(G_i-G_j-\rho),\qquad
                         0\le y_{ij}\le 100 .
\]
By \eqref{eq:bitsep} the last factor cannot vanish and
the unique allowed bit is exactly $r_{ij}$. The upper
bound follows from $\alpha<6.8$. In particular no endpoint
of a box needs exponentially many bits.

Use \eqref{eq:flags} to compute the number $\sum w_i$ of
winners. Sum the preorder bits and the coefficients of $P,R,S$
and $G$ with weights $a_i$. For the selected $G$ impose
$(1+G)\delta^2=G$ with an auxiliary square and
$1/2\le\delta\le3/2$. Adjoin \eqref{eq:back},
\eqref{eq:factors} and normalize by dividing the three
coefficient lists by $x(1)=2(1+\delta)(1+G)2^{d-2}>1$.
Use $1/(1-\delta^2)=1+G$.

Each operation adds one equation per variable, splitting
products into pairs. After the original blocks these are
triangular with nonzero diagonal derivatives, including
$2r_{ij}-1$ for a bit and $2\delta(1+G)$ for the positive
root after eliminating its square. For all unspecified
intervals use radius $(N+1)^2 2^{20d}$ about zero. Indeed the
flags are bits, the monic products have coefficient sum
at most $2^d$, $p\le2d$, and the substitution in
\eqref{eq:back} costs at most another $2^d$. Clearing rational
coefficients gives the integer system of Theorem~\ref{th:bits}.

\step{Printing the first index with few sign queries}
Let $X_{ij}$ be the nonzero integer in \eqref{eq:strictbits}
after clearing denominators, and $B_0=2^s$, $s=O(m)$, a
common bit-length bound for these integers.
Encode its sign by two integers. Starting with
$(P,Q)=(X_{ij},1)$ iterate
\begin{equation}\label{eq:rational}
 (P,Q)\gets\big(P^2+2^kQ^2,\ 2^{1+k/2}PQ\big),
                   \qquad k=B_0,B_0/2,\ldots,2 .
\end{equation}
The ratio $x=P/Q$ keeps its sign. If $1\le|x|\le2^k$,
then $2^{-1-k/2}(|x|+2^k/|x|)$ lies in $[1,2^{k/2}]$
by the arithmetic--geometric mean and the two endpoints.
We finish with $1\le|x|\le2$. One of $|P+Q|,|P-Q|$ is
therefore at least three times the other, the former larger
exactly when $X_{ij}>0$. For the even exponent $h=10L+12$,
\[
     \widetilde r_{ij}=
     \frac{(P+Q)^h}{(P+Q)^h+(P-Q)^h}
        \in[0,1],\qquad |\widetilde r_{ij}-r_{ij}|\le 3^{-h}.
\]
Substitute in \eqref{eq:flags}. Telescoping gives error
at most $N3^{-h}$ per product and $N^2 3^{-h}<1/16$
in any subset sum. For each of the $L$ index bits compare the sum of $a_i$
over indices having that bit with $1/2$. Compare
$\sum_i w_i$ with $3/2$ to decide uniqueness.

Carry numerators and positive denominators separately
and clear the latter in each query. Powers of two use
repeated squaring. Each of $O(m)$ stages in
\eqref{eq:rational} at most doubles the bit length and
adds $O(B_0)$. In later sums and products bit lengths
add up to constant overhead per operation. All signs are therefore given by $L+1$
nonadaptive $\mathsf{PosSLP}$ queries constructed in
$\exp(O(\log^3(m+1)))$ bit time.

\step{Printing a tree in polynomial space}
At order $n=2m$ stream the distinct candidates of
Theorem~\ref{th:search}. Start with the first and a count
of one. On a strict improvement in \eqref{eq:strictbits}
replace the stored tree and reset the count to one. At a
tie increment the count and keep the earlier preorder string.
The remaining question is how to evaluate the integer signs
in polynomial space.

For a circuit with value $|X|<2^b$ take $K=4(b+2)$ and let
$M_0=\operatorname{lcm}(1,\ldots,K)$. Every $\binom Kj$
divides $M_0$ since each prime power in the factorial valuation
contributes at most one. Hence
$K^K\ge M_0\ge2^K/(K+1)>4|X|$. For each prime through $K$
take its largest power $q\le K$. These powers have product
$M_0$. Enumerate them by trial division and compute
\[
                r_q=X(M_0/q)^{-1}\bmod q,\qquad 0\le r_q<q ,
\]
evaluating the circuit modulo $q$ and forming $M_0/q$
modulo $q$ by a second pass. All residues vanish exactly
when $X=0$. Otherwise the fractional part of $\sum_q r_q/q$
is $X/M_0$ for $X>0$, below $1/4$, and $1+X/M_0$ for
$X<0$, above $3/4$, by the Chinese remainder theorem.

Truncate each summand downward after
$4K\operatorname{bits}(K)$ binary places. The total error
is below $1/(2M_0)$, so it cannot cross an integer or change
the first fractional bit. Compute this bit by working back
from the last column with a carry at most $K$, recomputing
the residues. Bit $j$ of $r_q/q$ is the parity of
$\lfloor 2^j r_q/q\rfloor$, obtained by reducing $2^j r_q$
modulo $2q$ by repeated squaring. This takes polynomial time
in $K$ and circuit size and polynomial space in $\log K$
and circuit size. Applying it to each pairwise comparison,
keeping the first winner and the tie count, takes
$2^{O(n)}$ bit operations and polynomial space.
This completes Theorem~\ref{th:bits}.\hfill$\square$

\appendix
\tocgroup{Exceptional orders and references}{%
Appendix~\ref{sec:small} determines orders $1,3,5,7$.
Appendix~\ref{sec:input} specifies the four lists used in the interval computations.}
\section{The four exceptional odd orders}\label{sec:small}

The first thresholds are as follows. We take $x$ monic in
positive orientation.
\begin{center}
\small
\begin{tabular}{@{}ccl@{\qquad\qquad}ccl@{}}
\toprule
$n$ & $\dn n$ & Approximation & $n$ & $\dn n$ & Approximation\\
\midrule
$1$ & $\cos(\pi/4)$  & $0.70710678$ & $5$ & $\sqrt{2p_5+1}/2$ & $0.95212894$\\
$2$ & $\cos(\pi/6)$  & $0.86602540$ & $6$ & $\sqrt{2+2A}/2$ & $0.96297396$\\
$3$ & $\cos(\pi/8)$  & $0.92387953$ & $7$ & $\sqrt{3+h_7}/2$ & $0.96316318$\\
$4$ & $\cos(\pi/10)$ & $0.95105652$ & $8,9$ & $\sqrt{2+T_8}/2$ & $0.97028831$\\
\bottomrule
\end{tabular}
\end{center}
Here $A$ is the root specified in Section~\ref{sec:even},
$T_8$ is $T$ in \eqref{eq:eight}, and $p_5,h_7$ are given below. 

Put $c=2\delta$, $T=c^2-2$, $\Delta=2-T$. Write $x=E(u)+sH(u)$
with $u=s^2$, using subscripts for coefficients and zeros outside
the degree range. Summing the plant identity at indices
$j,j-2,\ldots$ gives
\begin{equation}\label{eq:slack}
 I_j(c)=x_j+2\sum_{i\ge1}x_{j-2i}
              -c\sum_{i\ge0}x_{j-1-2i}
       =y_j+\sum_{i\ge0}z_{j-2i}\ge0 .
\end{equation}
For upper bounds we may use strict triples. Pad all entries by
a common power of $s+1$ to make $\deg x=n$ before orientation.
Reversal may add a zero to $y$ or $z$, for which we only need
coefficient signs. It preserves strict stability and full degree
of $x$. By the argument calculation in Section~\ref{sec:lists},
$H$ has simple negative roots, and $E$ has alternating signs
there starting negative in order of increasing modulus.

\step{Orders one and three}
At order one $cx_0\le x_1\le2x_0/c$, hence $c^2\le2$.
At order three assume $T>1$. With $S=x_0+x_2$, the four inequalities read
\[
  cx_0\le x_1,\quad cx_1\le S+x_0,\quad
  c S\le x_3+2x_1,\quad c(x_3+x_1)\le2 S .
\]
Here $S=0$ would give $x=0$. The first pair gives $x_2\ge T x_0$,
and the second pair gives $TS\le cx_1\le S+x_0$. Thus $(T-1)(1+T)\le1$, or $T\le\sqrt2$.
At the respective equalities $I_1,\ldots,I_{n+1}$ vanish.
They determine $y=x_0$, $z=s^{n+2}$ and
\[
  x=s+1/\sqrt2\quad(n=1),\qquad
  x=s^3+cs^2+(T+1)s+\delta T\quad(n=3).
\]
These solve the identity and have the required roots. The
inequalities hold also at degree loss, so equality is unique.

\step{Order five}
Let $p=p_5$ be the root of $2p^3+p^2-4p-1=0$ in $(1.3,4/3)$.
For $c=\sqrt{2p+1}$ and $r=p/(c(p+1))$ the optimum is
\begin{equation}\label{eq:five}
 x=(s^2+p)(s^3+cs^2+ps+r),\quad
 y=r(s^2+cp^2s+p),\quad z=s^7 .
\end{equation}
Indeed $c(p+1)(a_\delta x+by-s^7)=-s^2(s^2+p)(2p^3+p^2-4p-1)$,
and $cp>r$ gives stability of the cubic factor. The defining
polynomial increases across the interval and is negative at $1.31$,
so $\varphi=(1+\sqrt5)/2<2p-1<5/3<2A$.

For the upper bound write $H=(u+a)(u+b)=u^2+Bu+A_0$,
$0<a<b$, and assume $T>\varphi$. Put $J=E_0+E_1$, $S=1+B+A_0$. The six inequalities
in \eqref{eq:slack} are
\[
 \begin{array}{lll}
 c E_0\le A_0,& c A_0\le J+E_0,& cJ\le B+2A_0,\\
 c(A_0+B)\le 2J+E_2,& c(J+E_2)\le2S-1,& cS\le2(J+E_2).
 \end{array}
\]
Use the third to eliminate $J$ in the second and fourth. Adding
the first, fifth and sixth bounds then gives, for $v=T-1$,
\[
 B\ge vA_0,\qquad vB\le1+\Delta A_0,\qquad
           \Delta(1+B+A_0)\ge2 .
\]
Also $c(E_0+E_1)\le B+2A_0$, $cE_0\ge TA_0-B$ and
$cE_2\ge TB-\Delta A_0$. Thus $E(-a)<0$ requires
\[
  (1+1/a)(TA_0-B)+a(TB-\Delta A_0)-(B+2A_0)<0 .
\]
The expression increases with $T$ and at $\varphi$ equals
\[
 \frac{a-\varphi}{\varphi^2 a}
 \big[\varphi^3a^2+\varphi a+b\{\varphi-a(a-\varphi)\}\big].
\]
Since $B\ge vA_0>A_0/\varphi$, we have
$b(a-\varphi)<\varphi a$. The bracket is positive, so
$a<\varphi$. The second bound at $T=\varphi$ reads
$(\varphi-a)(\varphi-b)>0$, with strictness from $T>\varphi$.
Thus $b<\varphi$ too.

Put $t=B/2$. Using $A_0\le t^2$ gives
$\Delta(1+t)^2\ge2$ and $1-2vt+\Delta t^2\ge0$.
The first left side increases in $t$ and the second decreases
up to $\varphi$. Both are equalities at $T=2p-1$, $t=p$,
and increasing $T$ tightens both. Hence $T\le2p-1$, with
$a=b=p$ required in the limit at equality.

\step{Order seven}
The value is determined by a tangency. For $T=1+h$,
$\Delta=1-h$ and two variables $d,e$, put
\[
\begin{aligned}
 w&=d+e, & v&=wd-e, & g&=1-hd+\Delta e,\\
 k&=d-he, & l&=\Delta w-h, & a&=(w+1)g+vl,\\
 b&=d(w+1)g-(d-T)v,&&& F_h(d,e)&=ak-bg .
\end{aligned}
\]
There is a unique $(h,p)=(h_7,p_7)$ in
$(0.71073327,0.71073328)\times(0.989682,0.989684)$ where
$F_h(2p,p^2)$ and its $p$ derivative vanish. At this $h$,
\begin{equation}\label{eq:tangent}
 F_h(d,e)\le0\quad(1.7\le d\le17/4,\ 0\le e\le d^2/4),
 \qquad\text{with equality only at }(2p,p^2).
\end{equation}
Here are the arithmetic details. The upper edge gives the quintic
\[
\begin{aligned}
 J_h(p)&=F_h(2p,p^2)/p^2\\
       &=-h^2p^2(2p+3)^2+2h(p^5-7p^3-5p^2+3p)\\
       &\quad -2p^5+4p^4+14p^3+9p^2+2p-3.
\end{aligned}
\]
It decreases with $h$ on $0.85\le p\le17/8$ since $p^2<7$
and $-5p+3<0$. The following bounds use the endpoints of the
closed $h$ interval separately for $h,h^2$ in each coefficient,
after collection. We obtain
$J_h''(0.85+x)\le-5+4x-5x^2-11x^3<0$ for $x\ge0$.
With $p_-=0.989682$ and $p_+=0.989684$,
\[
 3<10^6J_h'(p_-)<5,\qquad -8<10^6J_h'(p_+)<-5 .
\]
At the lower $h$ endpoint, $J_h(p_-)>10^{-8}$. At the upper
endpoint, $J_h(p_-)<-4\cdot10^{-7}$ and the tangent at $p_-$
adds at most $5\cdot10^{-6}(p_+-p_-)$ to this. Thus the unique
maximum passes through zero exactly once.

It remains to see why the maximum lies on that edge.
The quadratic $\partial_e F_h$ is concave in $e$ since its
leading coefficient is $-3d\Delta$. At $e=0,d^2/4$ substitute
$d=1.7+x$. By the same interval rule both polynomials have
positive coefficients through degree two and negative
coefficients thereafter. Both exceed $13$ at $d=17/4$.
Dividing by $x^2$ gives decreasing functions on $x>0$.
Thus the derivative is positive at both ends and throughout,
which proves \eqref{eq:tangent}.

\step{The attaining triple}
At $d=2p,e=p^2$, set $c=\sqrt{3+h}$, $r=-k/g$,
$G_0=(u+p)^2$, $H=G_0\cdot(u+r)$ and
\[
 J=\frac{H_1+2H_0}c,\quad M=c(H_1+H_0)-2J,\quad
 B=\frac{wM-J}v,\quad C=\frac{dJ-eM}v .
\]
Then the order-seven solution is
\begin{equation}\label{eq:seven}
 \begin{aligned}
 x&=(s^2+p)^2(s^3+Bs^2+rs+C),\qquad
 y=I_0(c)+I_1(c)s+I_2(c)s^2,\\
 z&=s^7\big(1-cB+H_2+(B-c)s+s^2\big).
 \end{aligned}
\end{equation}
Use $1.9263263<c<1.9263264$ and the two isolating intervals.
Rational interval substitution in the order $g,k,r,H,J,M,B,C$
gives $-0.124<g<-0.123$, $10.39<r<10.40$,
$6.22<B<6.23$, $5.29<C<5.30$, and
\[
 \begin{array}{lll}
  5.18<y_0<5.19,& 0.19<y_1<0.20,&7.32<y_2<7.34,\\
  1.38<z_7<1.39,&4.29<z_8<4.30.&
 \end{array}
\] Thus $Br>C$ and the residual
factors are Hurwitz. The identity follows below.

\step{Why the tangency is sharp}
A strict triple above $c/2$ gives $I_j(c)>0$ for $1\le j\le8$,
since lowering the parameter increases each slack. Write
\[
 H=(u+P)(u+Q)(u+r)=G_0\cdot(u+r),\qquad
 G_0=u^2+du+e,\qquad 0<P<Q<r .
\]
Eliminating $E$ gives
\begin{equation}\label{eq:seven-ineq}
\begin{aligned}
 I_1+cI_2+I_3&=e+kr, & I_3+cI_4+I_5&=k+gr,\\
 I_5+cI_6+I_7&=g+lr, & 2I_7+cI_8&=\Delta(1+w)(1+r)-2 .
\end{aligned}
\end{equation}
Equations~\eqref{eq:seven-ineq} imply $T<d<17/4$,
$k>0$, $g<0$ and $r<-k/g$. Indeed if
$d\le T$ then $l<0$, $g=l+T-d$, and the last two inequalities
give $(2+T-d)(1+d/2)^2>2/\Delta$, impossible even at the
maximum $d=T$. More explicitly,
$0<l(1+r)+T-d<2+T-d-2/(\Delta(1+w))$ and
$1+w\le(1+d/2)^2$. Also
\[
 k^2-ge\ge d^2\left(\frac34-\frac{h^2}{4(h^2-\Delta)}\right)>0
\]
by using $e\le d^2/4$ in $d^2-e$ and completing the square in $e$,
while $k\le0$ would force $ge>k^2$
by the first two inequalities. Thus $0<e<d/h$.

If $d\ge3/h$, the affine function $k+gr$ of $e$ is
nonpositive at both ends of this interval. At zero it is
$d+(1-hd)r<0$ since $r>d/2$. At $d/h$ it is
$r(1-(h-\Delta/h)d)<0$ since $2h^2>3\Delta$.
Hence $d<3/h<17/4$. On $[T,17/4]$ the convex upper bound
$1-hd+\Delta d^2/4$ for $g$ is negative at both ends, proving
$g<0$ and $r<-k/g$.

The residues of $E/H$ in $u$ are negative. By partial fractions
\[
 E=(Bu+C)G_0+\lambda u(u+P)+\nu u(u+Q),\qquad\lambda,\nu\ge0 .
\]
For instance a term proportional to $u/(u+P)$ contributes
$uG_0+(r-P)u(u+Q)$ after multiplication by $H$.
The functional $D(E)=E_0+E_1-wE_2+vE_3$ kills $G_0,uG_0$
and gives $P-w,Q-w<0$ on the other two terms. Hence
\begin{align*}
 0<S&=c(w+1)I_4+(2w+1+2v)I_5+cv I_6\\
    &=ar+b+cD(E)\le ar+b .
\end{align*}
Since $b<0$ we have $a>0$, giving $0<a(-k/g)+b$, or
$F_h(d,e)>0$. This contradicts \eqref{eq:tangent}.
In \eqref{eq:seven} the formulas for $B,C$ set $I_3=I_4=0$.
Now $k+gr=0$ gives $I_5=0$, and $ar+b=D(E)=0$ gives $I_6=0$.
The first seven coefficients of $z$ vanish by \eqref{eq:slack},
as required.

\step{Equality, including possible degree loss}
At five and seven, $x_0>0$ since otherwise the constant term
forces a common zero, impossible at a strict increase. Thus
$x_1\ge cx_0>0$. Approach a relaxed optimum by the strict
triples from \eqref{eq:mobius}, before monic normalization.
At five the bound $b<\varphi$ holds near the optimum.
At seven evaluate the slacks at a slightly smaller $c$ tending
to the limiting one. The upper bound $r<-k/g$ is uniform
there since $d<17/4$ and $-g$ is bounded away from zero. Thus all root parameters
of $H$ stay bounded. Their product times $x_n$ is $x_1$, so
the leading coefficient cannot vanish.

At five $H=(u+p_5)^2$ and interlacing gives $E(-p_5)=0$.
Equality gives $I_3+cI_4+I_5=2I_5+cI_6=0$.
So $I_3=I_4=0$ fix $E_0+E_1,E_2$, the common root fixes
$E_0,E_1$ and $I_5=I_6=0$ force $z=s^7$. This determines
\eqref{eq:five}. At seven $0\le S\le ar+b$, $b<0$, $r\le-k/g$
force equality in \eqref{eq:tangent} and $S=0$. Thus
$P=Q=p_7$, $E(-p_7)=0$ and $D(E)=0$. On cubics divisible by
$u+p_7$ the latter kernel is spanned by $G_0,uG_0$, since
$D(u(u+p_7))\ne0$. We recover $I_3=\cdots=I_6=0$ and the same
$B,C$. Consequently $z_0,\ldots,z_6$ and $y_3,\ldots,y_6$
vanish. If $y_7>0$ then $y_0>0$ and real linear and quadratic
factorization imply $y_5>0$, by taking the constant term of
one quadratic or two linear factors in the leading product. This proves uniqueness of
\eqref{eq:seven} as well.

\clearpage
\section{Inputs to the finite comparisons}\label{sec:input}

This appendix specifies the four parent-first lists used in
Sections~\ref{sec:cert} and~\ref{sec:evencomp}. Only the order
of insertion is needed. At each step sort the current leaves
by increasing $qr(q+r)^2$, breaking ties by increasing mediant.
Rank them from zero. Insert the mediant of the leaf of the
indicated rank and repeat, starting from $[0,1]$.

Read the text in each block continuously, ignoring the row labels
and spaces. Number the following alphabet from zero.
\begin{center}
\texttt{123456789ABCDEFGHJKLMNPQRSTUVWXYZabcdefghijkmnopqrstuvwxyz}
\end{center}
Read one character of index $i$. For $i<26$ the rank is $i$.
Otherwise read the next character of index $j$ and take the rank
$26+58(i-26)+j$. A two-character integer may straddle a line.
For $H,X$ begin by making the indicated number of insertions of
$E$, then read the corresponding block. The sums below include
those initial insertions and use $r_i$ for the rank at step $i$,
starting with step one.
\begin{center}
\small
\begin{tabular}{@{}lrrrr@{}}
\toprule
List & Initial steps from $E$ & Total steps & $\sum r_i$ & $\sum i(r_i+1)$\\
\midrule
$E$ & 0 & 2600 & 361129 & 640335485\\
$S$ & 0 & 194 & 3232 & 444501\\
$H$ & 1025 & 2389 & 307231 & 505090434\\
$X$ & 1860 & 5000 & 1232196 & 4108910801\\
\bottomrule
\end{tabular}
\end{center}
\begingroup
\parindent=0pt\relax
\ttfamily\fontsize{7.15}{8.5}\selectfont
\raggedright
\microtypesetup{protrusion=false,expansion=false}
\vskip4pt
\noindent\makebox[19pt][l]{\color{ink}E01}\mbox{1212214142112616571217118319121391DD14F1132G8K2631L2M143M316PF118N25Q335115Q93T43E2T3384371T621T764T9ABTC16522}\par
\noindent\makebox[19pt][l]{\color{ink}E02}\mbox{MTE1FTF31TFA3TK7615TL4CGAT5TL2K552F1TL1HBA77TPCG13TVQ6NTU136TX98DT6111TX51TZK2956TcK1BATf74RTh32STHJ6TgT7P2QTk}\par
\noindent\makebox[19pt][l]{\color{ink}E03}\mbox{18BA951TnC1865HT8Tm2H2M1T21Tq5L2A9TsTKF15Tv1U1T77U3T5GFTLAU5SJ361DU7TEB6HTAUATT7SEUF32JH1T9UH219TN3AUKTC2CT5UN}\par
\noindent\makebox[19pt][l]{\color{ink}E04}\mbox{MTC1MLTHUP47CTB426UUTgTJTVT92T3367ABUQM8122TCURJH581UV329T1UYTATSGUXTJ8BLKUdTvT897B4Uf281TPUgTaThC1TXUjTpSRFTJ}\par
\noindent\makebox[19pt][l]{\color{ink}E05}\mbox{DTbUnT611TGRET3TWUv6G2ATGUx1U4CTPLUyT2T131DRTo6V2Th1T5TBHV32TFTN6TVCATXHV49TXTiT4T341Te6V615H2Ti2TJV4TvC8EU6GV}\par
\vskip1.4pt
\noindent\makebox[19pt][l]{\color{ink}E06}\mbox{7TgTt2VBET9T8K1TY42VGR8TRB2GVL1MT5VR14LPTnTNTNT8T71TbVQJAJLUSVS5Ts35171VX9GTwEHTpTuVbTT9TuT44T2UKHQVgU4U4C5VjT}\par
\noindent\makebox[19pt][l]{\color{ink}E07}\mbox{kT9NTVTP2VnU719TuLTPTBTAVqKTE342UYUGB3BVrGTjMTr2HU4TZVsT31NPK67VtT6TB1T954VzTV9J51W46KTq3WAUET5TZU1TbUXTVU2TgG}\par
\noindent\makebox[19pt][l]{\color{ink}E08}\mbox{Tj2TST4UnW6TFTETBN1TcC6WAJPT71LWEBUATqU5UEULF6WLTb6RFTETDWP2613PUJGWSUXUS2Uf5WWK9MTgTWV6WXU3TBFTKTJ2MRUZWcUZBT}\par
\noindent\makebox[19pt][l]{\color{ink}E09}\mbox{H6B2TkWi1RUg2TxTHTTUMTeWkT2UCUm1T3TNTMWkULDUdE1EWnUUT3TtT1321Wr86US3VLFT1T4WsQ646TMTLNTt1Wy1QUBHUvRX1UkGSTQX5T}\par
\noindent\makebox[19pt][l]{\color{ink}E10}\mbox{2UtTJTZTYXCU11T5V3VJT1UTTbXDG5TTTB5XGCU5VHVq83T4TZU5VK6XSUrT9JTfTeV1E3XTTCTEPMXX319UXTeVF1EUVUbU511UAXYTB22UqT}\par
\vskip1.4pt
\noindent\makebox[19pt][l]{\color{ink}E11}\mbox{KVA1VATfU6XYTyTcT6Tb6TPT9UwUHTB5NXcUCDDF33T517UbXg1JRT7TrUJUR8VHVp41BVNXhUfMVNT61VDVGTyTZTYVGXhTXEUr2UD9Xk4T2N}\par
\noindent\makebox[19pt][l]{\color{ink}E12}\mbox{KJTWTRXnVUTgUs79UcVXPT4UDXnTiTGTfDTd53QTnXrT5T72VFY13W6TCGUaV4Y4Ur7UMMTpToVdY9THTE2VRTLYDTTTvJU3T281UMTGT17JK1}\par
\noindent\makebox[19pt][l]{\color{ink}E13}\mbox{YGTWT831T1VFYMTEUMTjVaTiBUsJ4TxTA1U3YSP4T5TBTK3Vn9DYXVWUQBTzTRVuWaQV81VkYXTDVSTiUy1TnTmYZ1URTGTsYeTtUFTF4WMURV}\par
\noindent\makebox[19pt][l]{\color{ink}E14}\mbox{f6YkTJVUTBT4EVpW24YqTGTeTqTpTPVxTvUcYxT52HTJVy61V9VaNV6WFGYwTL23NUjDUFCVAWnYxAUd7Uv2TKVyDSUaUpTwZ5TvL7TFS2Z7V9}\par
\noindent\makebox[19pt][l]{\color{ink}E15}\mbox{TK9VxTRWQTZTdT7WJZ64TJ1LVoG1TFKUgVXSVt2ZET9TtTsZJTJ7T4THTLTtUi2ZM6TMWPW1VLWGU67ZRVkX4ATLZYTQUGVFU9VdVoU88221T2}\par
\vskip1.4pt
\noindent\makebox[19pt][l]{\color{ink}E16}\mbox{TdToZWHWk11UsTNTM6UtZc129TdVWUWT6U4WZ6UPZjTRQVCUuVSEU8U7ZmVVTULTFUdZmWNWSWqT17UeTaTG693ZnTUA4UnVtTPTvXXVZZvTC3}\par
\noindent\makebox[19pt][l]{\color{ink}E17}\mbox{VATFUBTEU9TTT18Zz8WHTTWmWfWJKAT23TvPTHSTQa524TD8T543UwWbUmW5WmKWZTzaCT41J1TJCVbU8U4UFU3aD7TFT5T3TJWdX1DU24WXWP}\par
\noindent\makebox[19pt][l]{\color{ink}E18}\mbox{X9TKaGCB4TGWpV1aM6T3TKHTaX4aQBEXnTeU6TMU5U63TPaRVmXMV7WsU761T3aU911V9LWoVNXBTMT3WCVsT6VWaaT94UqUdGVzVMTTUGacUF}\par
\noindent\makebox[19pt][l]{\color{ink}E19}\mbox{TQU2UQVqTCEVBaeTS1TSP56TFAHHapV22WHUeTyUBTTTTUKauTkV7T1T8T5TGWcCUhUxUGUF5TmJXKLXzavUQV1TM2TSVjJVmb27U1CTTbAUt2}\par
\noindent\makebox[19pt][l]{\color{ink}E20}\mbox{SXCVG5UyWvV7bCV8DUNUMTd1Tb1bHTB4WA13VLT4TYXbXPbQWZTYX5XfXVXZXT3XrULbPTfXLXqUZUYTTbRY6NTi3GU8T7Tu1YV5MTcbWTyVRS}\par
\vskip1.4pt
\noindent\makebox[19pt][l]{\color{ink}E21}\mbox{Wy7WCTKTfbcToWWWpX8WEUZTiXVXkXfTbKTgVPbd9AUTUSBVXTkbiUa2U2T2TkTgYGTmboUkMTkTEWeT7XLbsWEKWaUv8TMVbTUVTU2212ToBU}\par
\noindent\makebox[19pt][l]{\color{ink}E22}\mbox{YUXTfTi6VebwHXfXu4WA3byTi9YuTjTBT4X3TBc7VmXUY6TgU9ThcEUhT6WiXkYHUiWEWRUhT27T8R3AcDThU9TWTiTQVa2PViWvWccJ12T461}\par
\noindent\makebox[19pt][l]{\color{ink}E23}\mbox{X87TJViY74YJVwTd1cPUTTwTDTB6UkEWcUBUd59cTUaXtWo4WSTeYe27BXiQ5cWVpXvAC1TcUxTUTHBTZEcfVxX6UgUmZ6AA3FTaNYWVUcfUwU}\par
\noindent\makebox[19pt][l]{\color{ink}E24}\mbox{MTVTgUqTeYHUgUfXoYeYEAV9chT6WfY943VtTgcqXiTrU5XH1TRTNcuTmRVx4d3TPUrUqQUiT2E4Tj1WzTiYKd8Yq3U4U7T2UeUJY4TWVQWkKd}\par
\noindent\makebox[19pt][l]{\color{ink}E25}\mbox{HXYW5T2TkTjTDTo7T22WDdGTCZnW5GUvUuTrX7YfdMYuTTVidPTKLTTVMTuX5WBTCdVWCZc8Z1B44HZ91Tw1dYU2VDV7V6TwCT1TjGdcZi2VET}\par
\vskip1.4pt
\noindent\makebox[19pt][l]{\color{ink}E26}\mbox{wW1UoXPXyU3WCWA7dkXeTfAWHTsZD2TRLVUYjUbTwT2drTfTL61T7V7V6Uo2dtYVaNU2TFZJWMMZd2dwWjXm2Z7TFUWZ5T7YBTQDTX1YyTxZXZ}\par
\noindent\makebox[19pt][l]{\color{ink}E27}\mbox{3T5e2TRTmZkU3ZfYdYD4XNZRU4VfTae3TTU4WqV9XBV8T1YjWaTBe9XHTYZHUBTsU7eLV7UaTgALK4TSYyZxZRXTeQUYXf65WcTHU2B7HTATQ4}\par
\noindent\makebox[19pt][l]{\color{ink}E28}\mbox{63WHV9VxV8eRT8VEV8TXTvU9TfWsWyeVTDWL4aVUsTgRVVYHWwT2eWTyDU4U38RT5TKVaY5THXdDUZT6WaReXWK7ZZUAV7EV5UMTyXb5TzTtET}\par
\noindent\makebox[19pt][l]{\color{ink}E29}\mbox{C3ea15MTNTBYQUR3Wb1UF1WXecTSaAUtV4VwTcTqYLXRVgX3UeYfT1ehVYWuW4EU2GZpZA8UD7VAejV97XcA72ZVZ2eq9TwWJWdVFU2TpVoWVe}\par
\noindent\makebox[19pt][l]{\color{ink}E30}\mbox{u1TYWfYxTPaqAZyTyTiUoWdezVJVHTgT3U4UM2RZwT6Xnf5aaU3ZU1Y9XkTWT6YZ2RfB2YRWtY1VXTgZmZcTxUMTSfGT8VeTzWx9aMLVUVTGUB}\par
\vskip1.4pt
\noindent\makebox[19pt][l]{\color{ink}E31}\mbox{V3fPaCTwU11TkfU8UWCTPU96aWUAfaTKELNTia7WBL4UET6UwfiU9aHXYT2bUBTWTB3fm9YcUAaSfpVGTMAamaSH1HWafz1bFUFWDATuYYXdTN}\par
\noindent\makebox[19pt][l]{\color{ink}E32}\mbox{g9U8BT3aqTM8b3XrXqUGTuaagCVUXS3TS5TX1gGUL45VtTVYpT7a9gHTATPUDUN3TeWBWxEgPbHZZVLUQZGURTUTo1TVc2gQUS6Vwa8JT4F9Tm}\par
\noindent\makebox[19pt][l]{\color{ink}E33}\mbox{gTG122UQJTZgY9VSXnT8V6ZBgdUSaH2W6ZrgfTt8HUaATFUjgk1Wi1avW7YGU5TLbm9grUXT1UjT1TR3Ngv57ZNUZGT1TXVLLYQgxT2bccj2Ut}\par
\noindent\makebox[19pt][l]{\color{ink}E34}\mbox{T44RPh5UYcNWs5hGTZ28Ue159hKP8hM7UfYhVWKb85XQEhU2Up2hZV4V9ZkhcUw9hhWfTFV2dLbG1WKhrViYAhxVAcWVWGTWhzUEW8VJTg9i4T}\par
\noindent\makebox[19pt][l]{\color{ink}E35}\mbox{obgUzVRi75iE1VTDZXTjKAiGFT84UPVRiQ2bP9Y5T21iZTdVWT5ig1WhVdim8is1UAViizUi3Vuj8j8W59T2TYjGjQW7jWWHjdjgjqWUWbjxk2}\par
\vskip1.4pt
\noindent\makebox[19pt][l]{\color{ink}E36}\mbox{WjFWvk8kLkQX6XPkVkbkhkjXTXYXiXoY2YEYHYRYaYnYxZ5ZKZQZcZoZza7aFaUaaT8ZNHHWc7AadT6kpWjHWcYjaaWxWLU7afVQkxJTZYqP1T}\par
\noindent\makebox[19pt][l]{\color{ink}E37}\mbox{MVum8BaqccTxA3ZC1W8dTm9aLYaLan8Wx5WWTLaoUUDmDBUDTMY6V6XdWuataKmF1SYuTYTFMTKVUTjmRVo81c5T7b4RUbmUKQ2TpWMUdXaTDU}\par
\noindent\makebox[19pt][l]{\color{ink}E38}\mbox{L1b1cpajTvU7mZ1RGT5bYWkV6mcb4JUc1T9TEaX5TEWzWB35mmYfGVC5TLazTqQEUfb6UxVyA2msTFT1WFUGS1aub6AWNmvHe3TyAUvWTTTTGY}\par
\noindent\makebox[19pt][l]{\color{ink}E39}\mbox{cTPXgAn1bA7aJ21PcLY91n6cDCanbHYSD1VHVLB7Uqn9TmTwHYR39bqVfZ2bHUydFnCTJ1S1WHnMbU}\par
\vskip4pt
\noindent\makebox[19pt][l]{\color{ink}S01}\mbox{1212124142112616851217218391311A31DD14F1132G8K2351L2M143M316PF118N25Q335115Q93T4FT357CCEGKMT2T2T5T7T9TDTET5T6T}\par
\noindent\makebox[19pt][l]{\color{ink}S02}\mbox{8TCTDTGTGTXTS5CTHTADQC4T1T8JD4A9T67DSM183LE3KTXCTNQKT2E56J27131C6B21336Ti5BT95DCTeTwPNBUC9USUZT24RUjTt7TFTY3QF}\par
\noindent\makebox[19pt][l]{\color{ink}S03}\mbox{LT3R8DTWTJTQTHT7T6T6}\par
\endgroup
\clearpage
\begingroup
\parindent=0pt\relax
\ttfamily\fontsize{7.15}{8.2}\selectfont
\raggedright
\microtypesetup{protrusion=false,expansion=false}
\vskip4pt
\noindent\makebox[19pt][l]{\color{ink}H01}\mbox{Uc2TKDVwSTwZ5LTuW2Uo7TFS2Z6V9TK9TRTZTdT7WJZ74TJWL1VoG1LTFJUgVXS2VsZET9TtTsZJTJ7T4THTLTtUi2ZM6TMWPW1WGVLU67ZRVk}\par
\noindent\makebox[19pt][l]{\color{ink}H02}\mbox{X4VGATLZXTQUG8U8VcU7221VmTeTpT2ZWHWk11UsTNTM61Us2ZcTeVXUXT7U5WZ9UQ6ZjTRQVCVWUuU9EU7VSZkWQTULUeTFZk7SWSTaUdTG69}\par
\noindent\makebox[19pt][l]{\color{ink}H03}\mbox{TV3Zo49UnVtWm9TNTuXXVZZvTFTB3V8TDU9WoU8TSSWhZyLWJTTB31TwT1PTS13a6TFTE8PT53WC22UvUkW4WZWmJTyWZT3aBJT8TJVbDU8U4U}\par
\noindent\makebox[19pt][l]{\color{ink}H04}\mbox{FU3aDTG8WfX1T4U5FWaWSE5X8TLaF1B74TCWpTFV1aMT3TKHX4TaaQFUAXnBTeU6TMU53XMTPaQVmV7WsU7Wu2591T1VvaS1VPV9LT3TLT6WAa}\par
\noindent\makebox[19pt][l]{\color{ink}H05}\mbox{cVW4UrX5T8UdGVzTTUGacUFU3URTQVrVJTCDVA6aeTRC1TQ6LTEHapUgV22WGUDTzTUTUauULV9TmTAT7GT1CTFKWbUgUFUEUw5TkXKXzavLTM}\par
\vskip1.4pt
\noindent\makebox[19pt][l]{\color{ink}H06}\mbox{V1UP2TSVjJb27VmCTz1TSbAUs1XEV9RVEXB4UxWubBCUMULV7TcTb5bGTBXkWB24XQVMXWT5XYTZbNTZWa1XZ3ULbRXtTfXLXrUZUYTTbSY7NT}\par
\noindent\makebox[19pt][l]{\color{ink}H07}\mbox{i31FU7T6TtYWNWFTz5TcbVXMVRS7WYTgWuTKbbUaWEXYTiTnWnX6XkK9TZTfVPbdAXcUTUSBU3VWTkbi2UYT2TkTgTmYFboUkTmTFWfMVf2WCT}\par
\noindent\makebox[19pt][l]{\color{ink}H08}\mbox{6XJJbrU4WXUt7TUTr12TmBUYUXTg6VMbwVfXfTGH4XtWA3byTi9YuTjT4TAX3c7UBTBVkXTY5TgCXnTgcDWGUgT5Wh1UgUf62T6QNWNcETgTVY}\par
\noindent\makebox[19pt][l]{\color{ink}H09}\mbox{EU7ThTP1ATP7VhL1cJWsT2VTWXX8UW2Y5VhVwTecN4Wv7TwYETBUn1Y62WbUCTA4Uc8cRUa3AXrTd7YdWR5XicVVqAP19CXuBTbUwTTTGTZceX}\par
\noindent\makebox[19pt][l]{\color{ink}H10}\mbox{7VyUo3UgAZ49BVXFTaNYUceUwUMThTfUqTVYfUgYGUfAciT61Wf3Y7Vt2TfV6crXhTqU4XGTRcvTNTmR4VwTPd4QUrY6YLUqUi4TmT1X1Tk1d8}\par
\vskip1.4pt
\noindent\makebox[19pt][l]{\color{ink}H11}\mbox{3U5T3U7BUJY5UdWn2YkTVVPJXXdHT1W3TjTiT2TnWETB6dGTCGZnW5UvUuTrX7dMYfYuTTVidPTKVN1TTTu4X3J6W83W8dVT8ZaYy8GTwdYZ9U}\par
\noindent\makebox[19pt][l]{\color{ink}H12}\mbox{3VEV8V7T3TwJTkXndbZiTz3VGC1W1UoXP4U2WB7djW8XuWGTe6TRTqUc2KZBTvYiVSdrT17TJ1TbV7V6UoT6dtTFaMXnYTU1ZHTAWLMVs2du2W}\par
\noindent\makebox[19pt][l]{\color{ink}H13}\mbox{gZ3T4ZKTQZ2TDTTZ1USDY7TxZQT5Tne1Z2U41ZiTTZdZS4XLYbU3ZPTZe2TSYAU3WpV8XAV7WaYjTBe8XHZHTtUBUgUbU8TYTgeJFAXUV2KTT4}\par
\noindent\makebox[19pt][l]{\color{ink}H14}\mbox{ZvH6eQXe5Wc4U1TF7TC6T9GWHTMV9VxV8eSVFTx3TXWtU9TfV6WLWxeVUu4YBaVThFQDYET9VTWueWVdZ2TxU3U3RT6TLWdUcTJ8SUS3eXPEWH}\par
\noindent\makebox[19pt][l]{\color{ink}H15}\mbox{XX6T2ZX2V4V3UTTwTcXXTrTw3U3C5eYUT1T8WaLTMYLTAWYaBXV2eZV6VyUuZxYLTsVhATcUeehVZYgZEX2Wu1DU2F8UDVyVBejVA7XcN72ZWZ}\par
\vskip1.4pt
\noindent\makebox[19pt][l]{\color{ink}H16}\mbox{3eqATxVGWeWJU3VqTqeuWWTa1Wgar7YxZzU1TkUqAezTNTgU5T32RUKf5Zw1YAU3aZXkZSYUT5T6TV2YZfB2VZWuThY2ZcTyUNQZjTSaE9fFT7}\par
\noindent\makebox[19pt][l]{\color{ink}H17}\mbox{VdTyaLGKfNTwU11TkV3fU8UXCTPUA6aWUBfaTKELNTia7WBL4UFT6UyfiUAaHXZT2bUBTWTB3fm9YcUBaSfpVJTMAamaSH1HWcfz1bFUGWEATv}\par
\noindent\makebox[19pt][l]{\color{ink}H18}\mbox{YYXeTNg9U9BT3aqTM8b3XsXrUHTvaagCVUXT3TS5TX1gGUN45VuTWYpT7a9gHTATPUFUQ3TfWCWxEgPbHZZVLUSZGUTTVTp1TWc2gQUU6Vxa8J}\par
\noindent\makebox[19pt][l]{\color{ink}H19}\mbox{T4F9TngTG122USJTagY9VTXnT8V6ZBgdUUaH2W7ZrgfTv8HUaATGUjgk1Wj1avW8YGU7TMbm9grUXT1UjT1TS3Ngv57ZNUZGT2TZVMLYQgxT3b}\par
\noindent\makebox[19pt][l]{\color{ink}H20}\mbox{ccj2UuT54SQh5UYcNWt5hGTb28Ue159hKQ8hM7UgYhVXLb85XQFhU2Uq2hZV6VBZkhcUxAhhWgTHV4dLbG1WLhrVjYAhxVBcWVXHTYhzUEW9VK}\par
\vskip1.4pt
\noindent\makebox[19pt][l]{\color{ink}H21}\mbox{TiAi4TobgV2VSi75iE1VTEZXTjLBiGGTA4UQVSiQ2bPAY5T41iZTdVXT7ig1WhVeim9is2UBVjizUj4Vvj8j8W6AT4TYjGjQW7jWWHjdjgjqWU}\par
\noindent\makebox[19pt][l]{\color{ink}H22}\mbox{Wbjxk2WjHWvk8kLkQX6XPkVkbkhkjXTXYXiXoY2YEYHYRYaYnYxZ5ZKZQZcZoZza7aFaUaa}\par
\vskip4pt
\noindent\makebox[19pt][l]{\color{ink}X01}\mbox{Vz35V9V8eRWGT8VEV8TwUATXTfWsWyeVTDWL4aVUsTgRYHVVWweWT2DTxSU3U2TKT68WRVbTJDXbY2UZWaT6ReW7EZYU9V6V5UMTyXb5TzTt12}\par
\noindent\makebox[19pt][l]{\color{ink}X02}\mbox{TBeaC5MTXTNTBUQ3UFWZ11aBeaYJVyYNWVTcTqV5XRUeVgUsX2YfehT1WvVYW4HEU18ZAZoUD7VAejV9B77Xa2ZVZ2eq9TwWJVFWcU2TpVo1WU}\par
\noindent\makebox[19pt][l]{\color{ink}X03}\mbox{euTYWfYxTPaqZyATiTxUoezTgT3U4UM2VFVEWaZwRT6f5XmYAaYZSU31TWXkT6YZ2fBR2WtY1YPVXTgUMTxZbZjTSfGU1T8Vd9LaMGfPV31TvT}\par
\noindent\makebox[19pt][l]{\color{ink}X04}\mbox{zVRWuVQaZTkU7DfVUW8XzTPYqU96TnQfbMTHX2T9a7WCU54DUEaKUBUxKfjU9BT1TBbVTV6VSVRfnYd9U9aUVGaoDfqa3acZvaNas39HZaTHZ6}\par
\noindent\makebox[19pt][l]{\color{ink}X05}\mbox{abTmXcXQaLWEFWZXDYJU9b7ft2UBTtBT3YUTLg4UJXZXqau11VaV1VY6TJTqXkUBVPg7XDTRZtZK4UPgCVvUJ664TT2TTYTT9T5a5gEb52TLMW}\par
\vskip1.4pt
\noindent\makebox[19pt][l]{\color{ink}X06}\mbox{9TpVqTZWsUETRU3VbCVZQgMUJTn1VtVxTQUDV7XD4TTbwGgRZLSUFTbVfYPYsWnDUzTYUAX4gUV5aJ7E2147UEUDXEYUgYVHYpZia8T5UCVdVc}\par
\noindent\makebox[19pt][l]{\color{ink}X07}\mbox{V9XZ2Tu1gcUDUP5TiasghUdDVoWaTBYtZLULYAUYTdgiTQamYhadbJXSanVET1TF8TsbcTyVggoQVeUH5VFVmbKTGTQMP2a56gsbZRZWX8UHXX}\par
\noindent\makebox[19pt][l]{\color{ink}X08}\mbox{FSYETrUQUhgw2ZucbbPNTKWkR3bENcBTRTFh1UG4cAVpVoUTbu4hDAaSYvAVw7T28UL5ZoJhHVJXGXpJXjV6WCTRG5YSDTC12TChJUFTbTtWaV}\par
\noindent\makebox[19pt][l]{\color{ink}X09}\mbox{ZTkhTVrW7VqT5Eb2VRUGXjUfUNYwT9UjWsU59b1bZcHhUTFUUT1X7VrWHTBV3VkhYURURbuTmTBTbXnTU11UYTHhcTYFUNd2VxVwXeXqUuhnTZ}\par
\noindent\makebox[19pt][l]{\color{ink}X10}\mbox{bQU3ZJXvURT5YV4YoTgaATcbMc5hpURUHZ7cH4VxXZWNhuTK9XoQUSUXTvT1as5hzW6Wzc5W5YqUiXTCUei41YzTRTFTKaUJ675T8WDZJXWZhE}\par
\vskip1.4pt
\noindent\makebox[19pt][l]{\color{ink}X11}\mbox{VcWLVfcbW5i6WAcCU5LWX29WxUdUTXsW8TVVXaNcSUBi9Vq1LTYb2WTTyZqWzT6TmU9TaVYVxVwc7USiFciEbmcaYsUGcwbjXqiNc3dCXSaDTs}\par
\noindent\makebox[19pt][l]{\color{ink}X12}\mbox{VzUcWMTmYDZ43V3iSZSTKUUTSUDa9aW3T1TyW9WTTVTPUjUbiVYhcd9TAYjWATPW89c2UdTeic4aUY48TAUaU6cPUpW6Y22311ijUFbbY2KTP1}\par
\noindent\makebox[19pt][l]{\color{ink}X13}\mbox{4FZV1UcUZisUebpcPXTT1Tw7TnY2WAW9ipV7a5ad62cj8LUcU8ceajTVZZZyiwUbbvY9YX2TEdHViaBUiUcbDj37FaBaeDWZUkZcYsdfURH1j8}\par
\noindent\makebox[19pt][l]{\color{ink}X14}\mbox{AYHZoJ52YgUcWAW9WmTxY4T7jFV8UpbscGdLTRYN6TBbZUgjFUL2TbYQaSbcbuTL46GFUU5jMXNTm1UcTfTua1bNUTTxjUVxWNWMJSUYT1Ur32}\par
\noindent\makebox[19pt][l]{\color{ink}X15}\mbox{6GTcasUYjZX1TJTjTqVVUnT3YYYUWk5T4cpjeWaUgUccsWNEdkU7VujqUDTHDPZPZmUo7WQWPZuMTMUbjsYeeEb6a35UwXCVFTzdT3jxcVdGcp}\par
\vskip1.4pt
\noindent\makebox[19pt][l]{\color{ink}X16}\mbox{daUpTAcdTnU22jzKZgTCTLTM78GUQXgUhT3WcURk5UAWTWScSWxTbUHaJYrbpTJZok9UcYg11UoUfd5X8Tq9XvkFd7YbTST6TVTTV7DdQTTWrU}\par
\noindent\makebox[19pt][l]{\color{ink}X17}\mbox{qUgYrXDkRa8ZucmWnWm3dzkcVHcGGT2UmY2bHdZBde23TAkfT2UNU5aRU7UtesUs5VTkmHTZU6XGGGZ5XkWDXyktTiaNWwWvUzV7V5UMV1eCTg}\par
\noindent\makebox[19pt][l]{\color{ink}X18}\mbox{RYuCbgUjT1m4TMbse3VVVXTfZ3GDeGYWUgYzaUUsUAm7V795e67HTF62XEmDUWTQTs11UrUj49U1TmMKWpWodJe2mHTyejTxdx8DeWb4euTA9Q}\par
\noindent\makebox[19pt][l]{\color{ink}X19}\mbox{T4dFdqesYJUAUkf8mJebaPZ8KXH1bZbymQ4WQYgZWUsXaZR25EUbVXWdTUWSadATnVWUwTQmQWyccZBaafQVbc3UzW2VKCUsUQYsWsmVCbsT5T}\par
\noindent\makebox[19pt][l]{\color{ink}X20}\mbox{MToUYV8T2U6U4T2mfUJX8UrXTTLUxUBdFdhTZaxWQmj8UvcwU5TSdzerX3TeGUubhc9ZBmjLV1VDX8c8T4atbFU4Ww12EWi4TJ1X8mr4TxZNUr}\par
\vskip1.4pt
\noindent\makebox[19pt][l]{\color{ink}X21}\mbox{UfTPdgUNeQ24Uzn3V7ZHe4TUTpTSUtaAaen6X62TC2Uwb6YeXJVJDnDWbWyV4XH7b7UF1TdnHTJcMcoexd2g8W3T9ZMTpUiGRU9V4dvennPeWT}\par
\noindent\makebox[19pt][l]{\color{ink}X22}\mbox{SXUbGVxURUXYGWYXDZTasbCnTXqb9VATCcLWgSTWX9ZCUABTp5ZT9nWTUVaZTYeTeVPcDdgeDUCev6EV6WwWC2neTbaUTE3UwZicCTr4T4Y4dE}\par
\noindent\makebox[19pt][l]{\color{ink}X23}\mbox{epTDUSUPfuThnkZyaaVRXET8V6XrUicYnqXCZjY1ZbCbMMW4BVAUDVjYpZkcMns6KRWJU4fJfrdS6YZVHQTMnxRBVBTLUL8cjUDg3ZdXMo2gXU}\par
\noindent\makebox[19pt][l]{\color{ink}X24}\mbox{2eBVVXLVGWyQWgTjVWANo9bffb1aubj6UpeRf8gTcodA4T9oFTrTFU4VHV82VWXjUEoSUqVhZuexeVfyZQXSXrYkUVTBVHcqoZ7TbM12VjXJWZ}\par
\noindent\makebox[19pt][l]{\color{ink}X25}\mbox{WBLYY1aV1fxURXTTZKgoXwodT2eofXWsVE5fCg1VzZqWLbbXgTDBX6fLoeD1UuTbTETVVQdefzUeXNojXQWHV9LTJa8Tgd8Vaa3JT6ThFWUXBW}\par
\vskip1.4pt
\noindent\makebox[19pt][l]{\color{ink}X26}\mbox{NouYqfzNTaVKduTE1ZxKTKTrVaoybph3TK2DJXsUGPU6ZATNVGY4p5ZoZm17bJgEXJTLgSUMTeTxUoa2TtTpgXTjXfpC437DZmVAUnU1VCX8VL}\par
\noindent\makebox[19pt][l]{\color{ink}X27}\mbox{XuTCTBUseLh1TDpPfngxMUJWgVZavbLfsV9bwcQbSTYTQSX18VRpMYLb46VDTNUjVhVQaXfXbfJpTUBXJUZVCUETvWuXqTgd8ZuTmc2cTYUZAg}\par
\noindent\makebox[19pt][l]{\color{ink}X28}\mbox{TXDSY8pTV6YcbfVXTBXpaC92VCeoUkTQW5pbctdUVBTtY7fxatU8HV1a4XspcUWVDbx5Xb2T2VJdidapghcYwfBgEUuXWfB12VHEcvdXUJWGpn}\par
\noindent\makebox[19pt][l]{\color{ink}X29}\mbox{UtX9TDWgd7CWqVWWapxVNUUQbSaCUvTATMU2T9UXq77VtV8X1XYeXTQT5CT4hDVcVFYvYrc95q8U7ftXGXQ11TGTW7U2TdPUKejTuaDSZRWp4T}\par
\noindent\makebox[19pt][l]{\color{ink}X30}\mbox{AqG3YQZJVCThYUBVMqQfegBhpV9ceepVGXgQJqSWPgF2UrdiYTcNUT4gFhHVYXaai43TCaMTXqS8VEWHaGVXbEW1bXTREV8YMqacgi71YHgzCA}\par
\vskip1.4pt
\noindent\makebox[19pt][l]{\color{ink}X31}\mbox{VNaFTShtGVhMqnXYcvcWU8TSUdaU7YRXkaKXTdwhB18gshxqnVK1XvXfXSZ9ZcTJcTTWquUxZPFUWWuhhiaV1TDXEUrdwfvgWTdVkVPVAY26Ty}\par
\noindent\makebox[19pt][l]{\color{ink}X32}\mbox{qyVqfsZJTk4g9gzZRX1XoaZhcHr6VSUVK5HTZVkTYXgBc5UE1aVr9ZqTnUYcnYF7V6aXUeVPWarDW7TWaUepfFTEVpTugQh5VP5fJTecBcdd1V}\par
\noindent\makebox[19pt][l]{\color{ink}X33}\mbox{1LDrNVR8TPVBVPU7XubZTweBTDTseJrYVaj2dHXr2AJUSVPTMTaJT5rccsUnVqWS8hbapVn4d2fkrhVQUZXhhbfTiFXRATE2ekXzYeVsrmU8UH}\par
\noindent\makebox[19pt][l]{\color{ink}X34}\mbox{7V3VXdeXwaziHrsYo3f8fW11iFddaJTJUWWNWjaRVybUU6Y8rxVdh9T6buZe6TrdEUb15PJVtdvivivTjs8BVRDT5Y5VXU1ZosBTx2UeXYTZbD}\par
\noindent\makebox[19pt][l]{\color{ink}X35}\mbox{XyRU3TZcPQVGsGVZUGV992TwhdapZW1TCir9iqbJDiwT2Wt5ZjaETcTusUdoeAjdhAi6KVojcVSVSb5T4b7iHjJhnin5Vu8eydNsRV3T6XYY5b}\par
\vskip1.4pt
\noindent\makebox[19pt][l]{\color{ink}X36}\mbox{Rbh2V9T63hFhvjiesfVVtXzjQsUYEVVh1XvTUTKgET3YjsbTT5TBVrTn3VZaSVqT2UNV5siXSbPXifQZXdhTcYAZqAVespFTp4YPaKW1ZFhTC9}\par
\noindent\makebox[19pt][l]{\color{ink}X37}\mbox{WKZyY2UTTEYvUTTfgasrUfVPUXbEVfYZVUfpgJbHVcTyU3Vt1Z5t5Zw4UDZMD9FWiYUVftGYQWBcMfpVHTPcsUWg9tKdyYMgyVgkKVjdXgETZT}\par
\noindent\makebox[19pt][l]{\color{ink}X38}\mbox{YbgX6UntPdzVoT4UsWkYyUeT2NUtTudser9UDWaVotSUxUKiqYgjPfhjmkpjPkJTfY9VbCYWtcT6bgUveMVtWYUPYSf7faWFtiUo6NT5bmVQWv}\par
\noindent\makebox[19pt][l]{\color{ink}X39}\mbox{YMjz14jHdfe1iAj2VqtoVKTXT5UtXg5UNWKg1icTYUNtr6GUBNTg12aaYWU2X9VnL1eCbsdWUfUUh7u2fmTxV7W7dWYQUDTcTRTiTJUrT3ViTC}\par
\noindent\makebox[19pt][l]{\color{ink}X40}\mbox{TKuA6eQfCZQjQTk5iucme6c2jQkYWAVL1uB84TD2Pi8VmTHTabwUj95W9Zem5YfuKcGYFbjATJUJUbhRW5W3YY4Vo9uSjwTfTCVnUWUfeiTfTA}\par
\vskip1.4pt
\noindent\makebox[19pt][l]{\color{ink}X41}\mbox{4ubT4WA5UKT4TcXvbGjHkNcBViKiYS52ufdCgSTUYpgaiijLTx3EV7X5ViVFZruiYjYFcMUvUrVT1usbEXHczizjekqmg6VpTud6aqViv2kqet}\par
\noindent\makebox[19pt][l]{\color{ink}X42}\mbox{gmhukyXgBWW6VwZ8v4TaZ3DTxgPf5TyTHccWWWzTmT8EbUYvXVv6YoUBCcVAWWVWVz28Qj8k5KcAmkvCYDTFMUbc9ejWDbjVZTSRmNf1m6cGWN}\par
\noindent\makebox[19pt][l]{\color{ink}X43}\mbox{ZNhyW9a1vMceZ9WrVecdTFvR6YyaGV9gBYoWCb9WafwYBYzYU4YM3XTvTfjfyYoV9UbWKvbWjVv11d2iLhQTaUp8Xibhh4cvZx3kPjyVDvnWjY}\par
\noindent\makebox[19pt][l]{\color{ink}X44}\mbox{bZPfVJV1hyiVWJh4heVwYKWpXr1V3TdmZjBvq5UHZEDT2YKVDdtcGUXUeTNmQnRWHUATXWhvwe7kfmvURcra91erkNcrTikjVVhJvzerVUn5WL}\par
\noindent\makebox[19pt][l]{\color{ink}X45}\mbox{dFZNJTyfXddmoZYVvT71f8wATqUwTCnSjiX1ZTgaWSmvnyTVf5wKUCfHTvX4T7dFWATRWTVUaGwSmYUWWfXAWGVtZpX8fydTmrmbamZofxkLmF}\par
\vskip1.4pt
\noindent\makebox[19pt][l]{\color{ink}X46}\mbox{jB7TnZYYS9m6gmf3nDWGcxWRnNVTnCfhwRTRhr5XRb9nfhrWLTWPTHwcWVTaUHVrdqVp8djT89TJn7wsb3gMVsa1cWTLU8XPXpcGWZi9ZxTdYH}\par
\noindent\makebox[19pt][l]{\color{ink}X47}\mbox{VZmfwuUrjY8TkYhKbBTQWDT5UGeGWnnnV95guwvWPWWdbkwi9fNXPQ5T87W7ZhUJHx5bqVJX8UhWe9VTTReLgyo9aDXqT5URxCTsj4TMhkE1a7}\par
\noindent\makebox[19pt][l]{\color{ink}X48}\mbox{VxgVkcZrxBaxWcXYTmeAc5Yx3BihYg1LgWUkc9UVxFTGmTJhyWhnJXagwXJTfWiWXc51TRT2xLTT7aCb3ZxdK5a8UJU9Ze7V5drXV8TiWRT36X}\par
\noindent\makebox[19pt][l]{\color{ink}X49}\mbox{YU2ZynFxWWWdwbBgYUxTnUuTMVYXSYAT9TxYjknn3Ubb3o3xdiWYwTRVSVX9UMWQVLUZYzTjoFTmUtbJxke4T1VGTCjtWedcf2mpo4UAgtXYav}\par
\noindent\makebox[19pt][l]{\color{ink}X50}\mbox{aVTtdzUQm9aEUQxoWTHWsTJWNPUATna8Ti1Vsxu8VZ92VR8ah8WVoWih2gcUaVcHXNKVuWfy5nSbzUiUATVondw1TUFVjWRyA6kEbzVvmq2nqX}\par
\vskip1.4pt
\noindent\makebox[19pt][l]{\color{ink}X51}\mbox{5aEVvGW9omXNVE9TkjehpjEyBa9W8BTvWPXvnFWEUHgKZwdAbsgxgVyJWJUd6dUTDeDVwYafiUk3WVyWjJUwVtpYhnTecQeKhdcoZKjjTCPjrg}\par
\noindent\makebox[19pt][l]{\color{ink}X52}\mbox{V1aHyZoip9dkTzT8ThiPWZaED9Ui6dmTBeBygXbUrZoa2j2PbWcfjRjWAVSXTUrTKoV6RW6WWykcmUs4XcMYTmNhEotUJT9VZWRTsjkk8KbuV4}\par
\noindent\makebox[19pt][l]{\color{ink}X53}\mbox{XbyuHpTTbgHTFGWTVuaE8}\par
\endgroup

\clearpage
\markboth{Data and references}{}
\section*{Data, code and use of AI}
The finite comparisons use the tests of Sections~\ref{sec:boxes}--\ref{sec:evencomp}
and~\ref{sec:mirror}, with the ordered inputs in Appendix~\ref{sec:input}.
The accompanying archive provides optional implementations and a
table of optimal trees and threshold intervals through even order
$8192$. Instructions appear in \texttt{anc/README.md}.

The authors used OpenAI's ChatGPT to develop arguments, write
verification programs and prepare the manuscript. Google Gemini
commented on drafts and discussed ways to shorten the proofs,
including the estimates for changes in leaf count, boundary
comparisons and the evaluation of individual trees.

\begingroup
\small
\phantomsection

\endgroup

\addcontentsline{toc}{section}{References}
\begin{thebibliography}{9}
\markboth{References}{}
\setlength{\itemsep}{.38em}
\bibitem{Allender}
E.~Allender, P.~B\"urgisser, J.~Kjeldgaard-Pedersen and P.~Bro Miltersen,
\href{https://doi.org/10.1137/070697926}{On the complexity of numerical analysis},
\emph{SIAM J. Comput.} \textbf{38} (2009), 1987--2006.
\bibitem{Blondel}
V.~Blondel,
\href{https://doi.org/10.1007/3-540-19862-8}{\emph{Simultaneous Stabilization of Linear Systems}},
Lecture Notes in Control and Information Sciences, vol.~191, Springer, 1994.
\bibitem{BRS}
V.~Blomer, M.~S.~Risager and I.~E.~Shparlinski,
\href{https://doi.org/10.1112/jlms.70291}{Triple sums of Kloosterman sums and the discrepancy of modular inverses},
\emph{J. London Math. Soc.} \textbf{112} (2025), e70291 (\href{https://arxiv.org/abs/2411.17823v3}{arXiv:2411.17823v3}).
\bibitem{CB}
Z.~Charles and N.~Boston,
\href{https://doi.org/10.1007/s10898-018-0659-5}{Exploiting algebraic structure in global optimization and the Belgian chocolate problem},
\emph{J. Global Optim.} \textbf{72} (2018), 241--254 (\href{https://arxiv.org/abs/1708.08114v1}{arXiv:1708.08114v1}).
\bibitem{Huang}
J.-J.~Huang,
\href{https://doi.org/10.1215/00127094-2020-0004}{The density of rational points near hypersurfaces},
\emph{Duke Math. J.} \textbf{169} (2020), 2045--2077
(\href{https://arxiv.org/abs/1711.01390v4}{arXiv:1711.01390v4}).
\bibitem{JWY}
X.~Ji, L.~Wang and W.~Yu,
The exact stabilizability threshold for the Belgian chocolate problem,
\href{https://arxiv.org/abs/2611.38786v1}{arXiv:2611.38786v1} (2026).
\bibitem{LLN}
S.~P.~Lalley, G.~F.~Lawler and H.~Narayanan,
A geometric interpretation of half-plane capacity,
\href{https://arxiv.org/abs/0909.0488}{arXiv:0909.0488} (2009).
\bibitem{Liu}
M.~Liu,
\href{https://doi.org/10.5281/zenodo.24108157}{An analytical solution to the generalized Belgian chocolate problem},
Zenodo, record 24108157 (2026).
\end{thebibliography}
\end{document}